\documentclass[11pt]{article}
\usepackage[letterpaper,margin=1.05in]{geometry}
\usepackage[T1]{fontenc}
\usepackage{lmodern,amsmath,amssymb,amsthm,microtype,booktabs,array,xurl}
\usepackage[colorlinks=true,allcolors=blue!45!black]{hyperref}
\hypersetup{pdftitle={The Gell-Mann-Brueckner formula through constant order for Coulomb jellium in the thermodynamic limit},pdfauthor={Yixiong Chen, Yue Ma, Zehong Zhao}}
\usepackage{xcolor}
\newcommand{\kF}{k_{\rm F}}
\newcommand{\qTF}{q_{\rm TF}}
\newcommand{\ering}{e_{\rm ring}}
\newtheorem{theorem}{Theorem}[section]
\newtheorem{proposition}[theorem]{Proposition}
\newtheorem{lemma}[theorem]{Lemma}
\begin{document}
\begin{center}
{\LARGE The Gell-Mann--Brueckner formula through constant order\\[3pt] for Coulomb jellium in the thermodynamic limit}\\[12pt]
{\large Yixiong Chen$^1$, \quad Yue Ma$^2$, \quad and \quad Zehong Zhao$^2$\begingroup\renewcommand\thefootnote{}\footnote{\emph{Author contributions.} Authors are listed in alphabetical order. Y.~Chen formulated the problem and its frozen formal statement as part of the OpenPhysics-Bench benchmark~\cite{opb}. Y.~Ma carried out the red-team review of the problem formulation and the verifier, and organised the machine-generated proof into the present manuscript. Y.~Ma and Z.~Zhao reviewed the manuscript, checking the physical assumptions and the mathematical derivations. All authors take full responsibility for the content of the paper.\\
E-mail addresses: \href{mailto:ychen646@jh.edu}{\texttt{ychen646@jh.edu}} (Y.~Chen), \href{mailto:y5ma@ucsd.edu}{\texttt{y5ma@ucsd.edu}} (Y.~Ma), \href{mailto:zhaozehong0408@gmail.com}{\texttt{zhaozehong0408@gmail.com}} (Z.~Zhao).}\addtocounter{footnote}{-1}\endgroup}\\[6pt]
{\small $^1$Johns Hopkins University, Baltimore, MD, USA\\
$^2$University of California San Diego, La Jolla, CA, USA}\\[6pt]
{\small December 20, 2026}
\end{center}
\begin{abstract}
The Gell-Mann--Brueckner formula (1957) gives the correlation energy of the high-density electron gas, the reference system of electronic-structure theory. Through the local density approximation, the uniform-gas correlation energy is the input of Kohn--Sham density functional theory, and its high-density limit is an exact constraint built into standard density functionals. A proof in the physical setting (bare Coulomb interaction, thermodynamic limit first) has remained open; earlier rigorous derivations used mean-field scaling on a fixed torus or regular interactions. We determine the high-density correlation energy per electron of spin-balanced three-dimensional Coulomb jellium through its constant term. The reference energy is the bulk energy per electron $e_{\rm FS}(r_s)$ of the homogeneous unpolarized Fermi sea. We first take the thermodynamic limit of neutral Dirichlet cubes at fixed density and charge. As the density then tends to infinity, the difference between the correlation energy and the direct ring (random phase approximation) energy converges to the second-order exchange constant $X=\frac{\log2}{6}-\frac{3\zeta(3)}{4\pi^2}=0.024179\ldots$ Hartree per electron; equivalently, $e_c(r_s)=A\log r_s+C+o(1)$ with $A=(1-\log2)/\pi^2$ and $C\approx-0.04692$ Hartree. The proof combines a lower bound valid for every admissible state, controlling long-wavelength screening uniformly in the volume, with an upper bound obtained from a correlated fermionic trial state. The resulting high-density threshold $r_0(\varepsilon)$ is non-effective: exchange cutoffs are removed by dominated convergence without a rate, the direct-matching and quadrature remainders are asymptotically $O(1/|\log r_s|)$ but some quadrature terms fall below this only for $|\log r_s|\gtrsim10^{17}$, and the operator remainders decay only at astronomically high densities. A Lean~4 formalization of the theorem accompanies the paper.

\medskip\noindent
{\footnotesize\textbf{MSC 2020:} 81V70, 81V74, 81Q10, 82B10, 82D10, 35Q40.}
\end{abstract}

The high-density expansion of the ground-state energy of jellium contains a logarithmic correlation term beyond the kinetic and exchange energies of the filled Fermi sea. Following early work on screening and collective plasma oscillations by Macke \cite{macke} and by Bohm and Pines \cite{bohmpines}, Gell-Mann and Brueckner obtained the leading logarithm by summing direct ring diagrams \cite{gmb}, a calculation soon reformulated in terms of effective bosonic pair excitations by Sawada and coauthors \cite{sawada,sbfb}. The finite part of the direct ring sum and the second-order exchange integral \cite{onsager,exchange} together predict the next term, a constant per electron. To establish that constant for the many-body ground state, the error must tend to zero in absolute energy per electron. An error of order one would preserve the logarithmic coefficient.

In the mean-field scaling regime on a fixed torus, rigorous derivations of the correlation energy began with the second-order analysis of Hainzl, Porta, and Rexze \cite{hpr} and the collective bosonization of Benedikter, Nam, Porta, Schlein, and Seiringer for regular interactions \cite{bnpss,bnpss21} (extended to large interaction potentials in \cite{bpss23}). Christiansen, Hainzl, and Nam proved the random phase approximation in the mean-field regime \cite{chnrpa} and established matching upper and lower bounds including Coulomb exchange on a fixed torus \cite{chnup,chndown}. Here we keep the physical charge fixed and first let the volume tend to infinity at each density. At fixed density the screening wave number stays fixed, while increasing the side length $L$ admits wave numbers of order $L^{-1}$. Since the Coulomb kernel grows as $|q|^{-2}$ near zero, estimates on these modes must remain valid as the momentum spacing vanishes. We prove matching bounds in this order of limits for electrons interacting in a rigid, uniform positive background. The theorem below specifies the reference energy and the limiting constant.

\section{Model and main theorem}
\label{sec:model}
In Hartree atomic units, let $\rho=3/(4\pi r_s^3)$ and $\kF=(3\pi^2\rho)^{1/3}$, with $r_s$ expressed in Bohr radii. The high-density limit $r_s\downarrow0$ studied below is an asymptotic theorem for this nonrelativistic Schr\"odinger--Coulomb model. In physical matter, relativistic corrections enter near $v_{\rm F}/c=\alpha_{\rm fs}\kF\sim1$, or $r_s\sim10^{-2}$, well above the non-effective threshold $r_0(\varepsilon)$ of Theorem~\ref{thm:main}. Put $N/2$ electrons of each spin in a Dirichlet cube $\Lambda_L$ of volume $L^3=N/\rho$. The Hamiltonian is
\begin{align}
 H_{N,L}={}&-\frac12\sum_{i=1}^N\Delta_i+\sum_{i<j}\frac1{|x_i-x_j|}
 -\rho\sum_i\int_{\Lambda_L}\frac{dy}{|x_i-y|}\nonumber\\
 &+\frac{\rho^2}{2}\int_{\Lambda_L}\!\int_{\Lambda_L}\frac{dx\,dy}{|x-y|}.
 \label{hamiltonian}
\end{align}
The last two terms are the attraction to the prescribed charge density $b_L(x)=\rho\,\mathbf 1_{\Lambda_L}(x)$ and its electrostatic self-energy. Since $\int b_L=N$, each box is neutral. The electronic one-body density is free to vary with the state. This distinction matters when comparing jellium with a variational problem at prescribed uniform electronic density \cite{llsueg}. Antisymmetry within each spin population implements the fixed $S_z=0$ sector with all allowed total spins; because $N$ is even and $H_{N,L}$ is spin-independent, every allowed total-spin multiplet contains an $S_z=0$ state, so this sector attains the unrestricted spin-$\tfrac12$ ground-state energy. More explicitly, the $SU(2)$ spin ladder operators $S_\pm$ commute with all particle permutations and act solely on spin indices, so they preserve total antisymmetry, the Dirichlet form domain $H^1_0(\Lambda_L^N)$, and the quadratic form value, mapping any normalized state of a fixed-$S$ multiplet to an $S_z=0$ state of equal energy. Define
$E_{N,L}$ as the infimum over normalized vectors in the antisymmetric
Dirichlet form domain. To compare this definition with the smooth
core used below, extend a test function by zero. The three-dimensional
Hardy inequality in $x_i$, centered at $x_j$, and Cauchy--Schwarz give
\[
 \int\frac{|\psi|^2}{|x_i-x_j|}\le
 2\|\nabla_i\psi\|_2\|\psi\|_2
 \le \epsilon\|\nabla_i\psi\|_2^2+\epsilon^{-1}\|\psi\|_2^2 .
\]
Summing over all $N(N-1)/2$ pairs yields a kinetic prefactor $(N-1)\epsilon$; choosing $(N-1)\epsilon<1/2$ makes the pair interaction form-bounded with respect to $-\tfrac12\sum_i\Delta_i$ with relative bound less than $1$. The background potential is bounded since the integral of $1/|y|$
over a ball containing the translated cube is finite. By the KLMN theorem, for fixed $N,L$
the full form is closed and semibounded below on $H^1_0(\Lambda_L^N)$ in
this sector. The spin-wise antisymmetrization projection $P_{\rm as}$ commutes with every $\nabla_i$, is an orthogonal projection in both $L^2$ and $H^1_0$, and maps $C_c^\infty(\Lambda_L^N)$ into itself; applying $P_{\rm as}$ to smooth compactly supported approximants of a normalized antisymmetric $H^1_0$ function therefore preserves convergence in $H^1_0$ and norm convergence to $1$. Normalization
and the form bound then give convergence of their energies. Thus the
core infimum equals the bottom of the Friedrichs Hamiltonian.
By linearity and convexity, minimizing over mixed states in the same sector---density matrices $\gamma\ge0$ with $\operatorname{tr}\gamma=1$ and finite kinetic energy $\operatorname{tr}((-\Delta)\gamma)<\infty$, so that every eigenfunction lies in the form domain---gives the same value $E_{N,L}$. Because $H^1_0(\Lambda_L^N)$ embeds compactly in $L^2(\Lambda_L^N)$ by the Rellich--Kondrachov theorem, the Friedrichs Hamiltonian has compact resolvent for fixed $N,L$, so the infimum is attained by a ground state.
Under the unitary dilation $x_i=L y_i$, kinetic energy acquires
$L^{-2}$, and the pair, background and background self terms acquire
$L^{-1}$ with respective charge factors $1,-N,N^2/2$. We first take the thermodynamic limit along even $N$,
\begin{equation}
 e(r_s)=\lim_{\substack{N\to\infty\\L^3=N/\rho}}\frac{E_{N,L}}{N}.
 \label{bulk}
\end{equation}
The Coulomb coupling, electron mass, and density are fixed throughout this limit. Subtracting the homogeneous Fermi-sea expectation gives
\begin{equation}
 e_c(r_s)=e(r_s)-e_{\rm FS}(r_s),\qquad
 e_{\rm FS}=\frac{3\kF^2}{10}-\frac{3\kF}{4\pi}.
 \label{reference}
\end{equation}
This convention specifies the reference state independently of any optimization over inhomogeneous Slater determinants. Applying the Dirichlet boundary warp of Sect.~\ref{sec:trial-embedding} and the periodic-to-Coulomb comparison of Proposition~\ref{prop:periodic-to-coulomb} to the uncorrelated Fermi sea ($\widehat y=\Omega$, $N_{\rm loc}=0$) gives $e(r_s)\le e_{\rm FS}(r_s)$ in the thermodynamic limit, hence $e_c(r_s)\le0$.

\paragraph{Direct ring energy.}
We retain the full momentum dependence of the zero-temperature free response. With $n_p=\mathbf1_{|p|\le\kF}$ and $\epsilon_p=|p|^2/2$, define its positive imaginary-frequency version by
\begin{equation}
 \Pi_0(q,i\omega)=2\int\frac{d^3p}{(2\pi)^3}
 \frac{(n_p-n_{p+q})(\epsilon_{p+q}-\epsilon_p)}
 {(\epsilon_{p+q}-\epsilon_p)^2+\omega^2}.
 \label{response}
\end{equation}
The prefactor 2 counts the spins. Let $v(q)=4\pi/|q|^2$. The direct ring energy per electron is
\begin{equation}
 \ering(r_s)=\frac1{2\rho}\int\frac{d^3q}{(2\pi)^3}
 \int_{-\infty}^{\infty}\frac{d\omega}{2\pi}
 \left\{\log[1+v(q)\Pi_0(q,i\omega)]-v(q)\Pi_0(q,i\omega)\right\}.
 \label{ring}
\end{equation}
The subtraction makes the direct ring sum start at second order in the interaction. Expanding the remaining logarithm term by term fails at small $q$ for Coulomb interactions. Keeping it intact supplies the screening of the long-wavelength modes.

To identify the normalization of the response, set
$x=|q|/(2k)$, $u=|\omega|/(k|q|)$, $k=\kF$ and
$t=p_\parallel/k+x$. Reflection exchanges the two possible
orientations of a particle--hole transition. In one orientation
its gap is $k|q|t$ and the dimensionless transverse area of the
allowed lune is $\pi[(1-(t-x)^2)_+-(1-(t+x)^2)_+]$.
Equation~\eqref{response} therefore gives
\[
 \frac{\pi^2}{k}\Pi_0(q,i\omega)=
 \int_{\max(0,x-1)}^{1+x}
 \frac{(1-(t-x)^2)_+-(1-(t+x)^2)_+}{4x}
 \frac{t}{t^2+u^2}\,dt .
\]
This is the normalized finite-momentum response used in Appendix~\ref{sec:ring-constant-proof} and the matching estimates.
In particular the spin factor is already included before evaluating
the logarithm in Eq.~\eqref{ring}.
\begin{theorem}[Constant-order correlation energy]
\label{thm:main}
For the neutral Dirichlet samples in Eq.~\eqref{hamiltonian}, the limit in Eq.~\eqref{bulk} exists and is finite for each $r_s>0$. For every $\varepsilon>0$ there exists $r_0>0$ such that
\begin{equation}
 \ering(r_s)+X-\varepsilon\le e_c(r_s)\le\ering(r_s)+X+\varepsilon,
 \label{bounds}
\end{equation}
for every $0<r_s<r_0$, where
\begin{equation}
 X=\frac{\log2}{6}-\frac{3\zeta(3)}{4\pi^2}
 =0.0241791589\ldots\ {\rm Ha}.
 \label{result}
\end{equation}
\end{theorem}
Thus $e_c-\ering\to X$. The value of $X$ was predicted and evaluated in the diagrammatic theory of second-order exchange \cite{onsager,exchange}. The two-sided bound concerns the full ground-state energy of Eq.~\eqref{hamiltonian}; it also constrains all contributions outside the direct ring and second-order exchange terms to a vanishing net energy per electron at this order.

\paragraph{Physical background and role in density functional theory.}
Jellium is the reference system of electronic-structure theory. In Kohn--Sham density functional theory \cite{hk,ks}, the exchange--correlation functional must be approximated. The local density approximation (LDA) evaluates the uniform-gas exchange--correlation energy per electron $\varepsilon_{\rm xc}(\rho)$ at the local density $\rho(x)$, and most generalized gradient (GGA), meta-GGA, and hybrid functionals build on or are constrained by this uniform limit.

In practice, $\varepsilon_c(r_s)$ is represented by analytic parametrizations that interpolate quantum Monte Carlo data at metallic and intermediate densities \cite{ca} while enforcing the Gell-Mann--Brueckner asymptotics $A\log r_s+C$ as $r_s\downarrow0$, as in Vosko--Wilk--Nusair \cite{vwn}, Perdew--Zunger \cite{pz}, and Perdew--Wang \cite{pw92}. The high-density expansion therefore enters standard functionals as a theoretical constraint. The limiting constants $A$, $B_{\rm ring}$, and $X$ are classical \cite{macke,bohmpines,gmb,sawada,sbfb,onsager,exchange}; Theorem~\ref{thm:main} proves that this expansion holds for the physical Coulomb model in the thermodynamic limit, confirming the constraint without changing any numerical values used in density-functional calculations.

\paragraph{Asymptotic nature and non-effectiveness.}
Theorem~\ref{thm:main} is asymptotic: the proof does not yield an effective threshold $r_0(\varepsilon)$. First, the exchange cutoffs $X_{\rm ann}\to X$ in Sect.~\ref{sec:matching} and $X_z\to X$ in Sect.~\ref{sec:upper-error-close} are removed by dominated convergence without a rate. Second, with $z=\log\kF=|\log r_s|+O(1)$, the direct-matching loss $-6A/z+O(z^{-2})$ in the lower bound and the asymptotic continuum quadrature remainder $O(1/z)$ in the upper bound decay no faster than $O(1/|\log r_s|)$; moreover, the upper quadrature error contains subleading terms $O(g^{\alpha_0}z^2)$ and $O(g^{2\alpha_0})$ (with $\alpha_0=10^{-15}$, Proposition~\ref{prop:upper-admissibility}(iii)) that fall below $1/z$ only for $z\gtrsim10^{17}$. Third, the parameter schedules that decouple the operator remainders produce terms of order $O(g^{\alpha_1/8-\alpha_0}z^4)$ with $\alpha_1/8-\alpha_0=124999/10^{15}\approx1.25\times10^{-10}$ in the upper bound---decreasing for $z\gtrsim3\times10^{10}$ and falling below $1$ for $z\gtrsim10^{12}$---while in the lower bound the admissibility condition $5Q\le1$ holds only for $z\gtrsim4\times10^3$ and the scalar-census remainder $O(gz^{2835})$ falls below $1$ only for $z\gtrsim3\times10^4$. An effective threshold or quantitative remainder bound remains open.

\subsection{Strategy of the proof}
\label{sec:strategy}
In the mean-field scaling regime on a fixed torus \cite{bnpss,bnpss21,chnup,chndown}, the screening wave number remains of order one in lattice units, so only finitely many momentum modes lie inside the screening sphere. By contrast, taking the thermodynamic limit $N,L\to\infty$ at fixed density $\rho$ and fixed Coulomb charge first sends the momentum spacing $h\sim L^{-1}$ to zero while keeping the Thomas--Fermi scale $\qTF\sim\kF^{1/2}$ fixed. As illustrated in Sect.~\ref{sec:screening}, modes at scale $\qTF$ carry a finite part of the correlation energy per electron that cannot be recovered by expanding the direct ring logarithm, whereas modes above $\qTF$ generate the second-order exchange constant $X$ and require a separate perturbative treatment. Every operator estimate must therefore hold uniformly as $h\downarrow0$ before the high-density limit $r_s\downarrow0$ is taken.

The proof is organized into four parts:
\begin{enumerate}
\item \emph{Thermodynamic limit and periodic sea reduction (Appendix~\ref{app:thermo-limit}).} We first establish the existence, finiteness, and shape-independence of the bulk energy $e(r_s)$ directly in the canonical $S_z=0$ sector along all positive even $N$ via multi-scale ball packing, $SO(3)$-averaged neutral ball joining, randomized filler pairs, and a Gaussian-split background-comparison bound (Proposition~\ref{prop:thermo-limit} and Lemma~\ref{lem:bg-change}; cf.~\cite{liebnarnhofer,llsueg}). Using a Gaussian representation $U_{mB}$ of the Coulomb potential and a padded periodic cell of side ratio $\alpha\in(0,1)$, any finite-window operator lower bound uniform in the momentum projection transfers to the Dirichlet bulk energy (Appendix~\ref{app:fourier-sea}), with the lattice Fermi-sea contribution converging to a quadratic polynomial $P_2(\nu_\alpha)$ whose $\alpha\uparrow1$ limit matches $e_{\rm FS}(r_s)$ up to $O(k/B^2+km^2)$.
\item \emph{Universal lower bound via two-band square completion (Sect.~\ref{sec:lower} and Appendix~\ref{app:lower}).} In Fermi units $g=\kF^{-1}$, we split the Gaussian interaction into four bands $m\le b_{\rm low}\le U_{\rm hi}\le B$ and separate momentum transfers at a matching scale $Q$ with $\qTF\ll Q\ll\kF$. Below $Q$, particle--hole pairs are grouped into energy bins and screened by finite-dimensional Riccati matrices, reproducing the non-perturbative ring logarithm. For transfers in $(Q,R]$, the direct and crossed hard pair sources are extracted by a joint two-gap completion of the square coupled to the soft screened currents. Reordering the resulting odd currents is controlled extensively via padded momentum shifts, and all remaining linear excitation-number costs are absorbed by a positive thin-shell kinetic reserve. Taking $h\downarrow0$ at fixed density and then $r_s\downarrow0$ matches the soft and hard direct rows via Lemma~\ref{lem:common-inflation} and yields $\liminf_{r_s\downarrow0}(e_c-\ering)\ge X$.
\item \emph{Variational upper bound from a localized fermionic trial state (Sect.~\ref{sec:upper} and Appendix~\ref{app:upper}).} Using the same transfer split, we lift a truncated ideal bosonic squeezed state on the soft band into fermionic Fock space, controlling Pauli deviations inductively without exponential Gronwall generators, and apply a perturbative hard pair dressing $y=p-Yp$ to capture the hard direct and second-order exchange energy simultaneously. We embed $K^3\,$ copies of this local state via a three-dimensional discrete Fourier transform (DFT) and map into $H^1_0(\Lambda_L^N)$ by a smooth boundary warp, controlled by Lemma~\ref{lem:bg-change} and Proposition~\ref{prop:periodic-to-coulomb}. Averaging over spatial cell shifts then gives $\limsup_{r_s\downarrow0}(e_c-\ering)\le X$.
\item \emph{Identification of the common constant (Sect.~\ref{sec:constants} and Appendix~\ref{sec:ring-constant-proof}).} The common nine-dimensional crossed integral is transformed via real-frequency and spatial Fourier representations into a one-dimensional integral evaluating to $X=\frac{\log2}{6}-\frac{3\zeta(3)}{4\pi^2}$, and the high-density expansion of $\ering(r_s)$ isolates $B_{\rm ring}=B_{\rm lw}+B_{\rm fm}$.
\end{enumerate}

\paragraph{Notation, constants, and formal verification.}
Sects.~\ref{sec:lower}--\ref{sec:constants} and Appendices~\ref{app:thermo-limit}--\ref{sec:ring-constant-proof} contain complete proofs of all estimates used in Theorem~\ref{thm:main}. Appendix~\ref{app:verification} indexes an independent Lean~4 formalization as supplementary verification. Throughout the proofs, $C$ denotes a generic positive constant that may change from line to line, with any parameter dependence stated whenever $C$ is not universal; we write $a\lesssim b$ for $a\le Cb$. Numerical constants are tracked only where they enter the limiting energies of Theorem~\ref{thm:main} ($e_{\rm FS}$, $A$, $B_{\rm ring}$, $X$). The conservative numerical constants used in the Lean~4 archive are collected in Appendix~\ref{app:verification}. Readers interested first in the energy formula may proceed from Sect.~\ref{sec:screening} to Sect.~\ref{sec:constants}.

Because the lower and upper bounds use distinct parameter schedules, several letters reappear with section-specific meanings; Table~\ref{tab:notation} summarizes the principal symbols and notes any cross-section reuse.

\begin{table}[htbp]
\centering
\footnotesize
\caption{Summary of principal notation and cross-section symbol conventions.}
\label{tab:notation}
\begin{tabular}{@{}lp{0.53\textwidth}l@{}}
\toprule
Symbol & Meaning & Scope \\
\midrule
$r_s,\,\rho,\,\kF,\,k$ & Wigner--Seitz radius, density $\frac{3}{4\pi r_s^3}$, Fermi momentum $(3\pi^2\rho)^{1/3}$ & Global \\
$g,\,c,\,z,\,\qTF$ & $g=\kF^{-1}$, $c=g/(2\pi)^3$ (speed of light in §\ref{sec:model}; $|y+ve_3|$ in §\ref{sec:crossed-identification}), $z=\log\kF$, $\qTF=(4\kF/\pi)^{1/2}$ & Global \\
$\rho_*,\,\nu$ & $\rho_*=1/(3\pi^2)$, two-spin Fermi-ball volume $\nu=8\pi/3$ (in §\ref{sec:upper}, $\nu$ is the bin threshold) & Global / §\ref{sec:upper} \\
$\Lambda_L,\,E_{N,L},\,e(r_s)$ & Dirichlet cube of side $L$, $S_z=0$ ground-state energy, bulk energy per electron & Global \\
$e_{\rm FS},\,e_c,\,\ering,\,X$ & Fermi-sea energy, correlation energy, direct ring energy, exchange constant & Global \\
$h,\,n_h,\,\mathcal B_h,\,\mathcal L_h(q)$ & Fine momentum mesh spacing, $|\mathcal B_h|$, lattice Fermi ball, lattice lune at $q$ & Global \\
$\alpha$ & Padding ratio in $(0,1)$ (§\ref{sec:window}, App.~\ref{app:thermo-limit}); $(4/(9\pi))^{1/3}$ (Eq.~\eqref{direct-constant}, App.~\ref{sec:ring-constant-proof}); exponents $\alpha_0,\dots,\alpha_3$ (§\ref{sec:upper-error-close}) & §§\ref{sec:lower}--\ref{sec:constants}, App.~\ref{app:thermo-limit}, \ref{sec:ring-constant-proof} \\
$m<b_{\rm low}\le U_{\rm hi}\le B$ & Four Gaussian interaction cutoffs ($U_{mB}$, $V_{mB}$) & §\ref{sec:lower}, App.~\ref{app:thermo-limit}--\ref{app:lower} \\
$Q,\,R$ & Soft/hard transfer matching scale and upper hard transfer cutoff & §§\ref{sec:lower}--\ref{sec:upper} \\
$\Gamma,\,\mathcal T$ & Arbitrary finite transfer set $\supseteq P-P$; soft transfer set $\{0<|hq|\le Q\}$ & §\ref{sec:lower}, App.~\ref{app:thermo-limit}--\ref{app:lower} \\
$b_0,\,\gamma,\,s_0,\,\delta,\,M,\,L_{\rm bin}$ & Lower bin step, rounding floor, grazing threshold, kinetic reserve, energy cap ($2Q\le M\le1$), logarithmic bin count $1+n(M)$ (distinct from box side $L$) & §\ref{sec:lower}, App.~\ref{app:lower} \\
$g_h,\,N_g,\,t_r,\,\lambda_S,\,c_S,\,c_H$ & Auxiliary hard gap, dyadic count $1+\lfloor\log_2(16/g_h)\rfloor$, two-gap ratio, soft dilation ratio, row multipliers & §\ref{sec:lower}, App.~\ref{app:lower} \\
$a_0,\,\beta,\,\eta,\,t,\,v$ & Odd-reordering splits ($\beta$: warp width in §\ref{sec:trial-embedding}, coupling exponent in §\ref{sec:screening}; $\eta$: profile error in §\ref{sec:upper-error-close}, packing loss in App.~\ref{app:completion}, regulator in §\ref{sec:crossed-identification}) & §§\ref{sec:screening}--\ref{sec:constants}, App.~\ref{app:thermo-limit}--\ref{app:upper} \\
$\kappa_{\rm kin},\,\kappa_{\rm scr},\,\sigma$ & $\kappa_{\rm kin}$: lower kinetic charge (§\ref{sec:lower}, App.~\ref{app:lower}); $\kappa_{\rm scr}=4g/\pi=4/(\pi\kF)$: ring screening parameter (App.~\ref{app:lower-match}, \ref{sec:ring-constant-proof}); $\sigma$: spin, shell width (§\ref{sec:direct-contraction}), $2e^{b_0}s_0$ (App.~\ref{app:lower-match}), $\frac12-3\alpha_1$ (§\ref{sec:upper-error-close}), $t_1+t_2$ (§\ref{sec:crossed-identification}) & §§\ref{sec:lower}--\ref{sec:constants}, App.~\ref{app:lower}--\ref{sec:ring-constant-proof} \\
$D,\,U$ & $D$: bin-gap matrix (§\ref{sec:explicit-joint}), transfer set (§\ref{sec:direct-contraction}), retained mode count (§\ref{sec:upper}), Coulomb form/tile (App.~\ref{app:completion}), $q\cdot q'$ (§\ref{sec:crossed-identification}); $U$: support (§\ref{sec:window}), cap (§\ref{sec:direct-contraction}, \ref{sec:upper}) & §§\ref{sec:lower}--\ref{sec:constants}, App.~\ref{app:thermo-limit}--\ref{app:upper} \\
$d,\,a,\,b=\kappa,\,\nu,\,b_{\rm bin},\,C_{\rm gap}$ & Local grid spacing, lower cutoff, bin step/slope, min bin size, $\nu^{-1/2}$, gap cap $(r_{\rm out}+5)^2$ & §\ref{sec:upper}, App.~\ref{app:upper} \\
$K,\,M,\,\Delta,\,\tau_r,\,N_\gamma$ & Copies per axis ($K^3$), bosonic cutoff / DFT folding size, $\Delta=dM$, fractional shift $[r]_K/K$, dyadic count $1+\lfloor\log_2\lfloor 16/\gamma\rfloor\rfloor$ & §\ref{sec:upper}, App.~\ref{app:upper} \\
$U_b,\,D(\beta,U_b)$ & Gaussian warp-splitting scale, neutral-background error & §\ref{sec:trial-embedding}, App.~\ref{app:upper} \\
$\eta_{\rm pr},\,\eta_{\rm prob},\,S(u),\,B$ & Probe defects (Lemmas~\ref{lem:lift-probe}, \ref{lem:soft-energy}), surface price $u(1+ud^{-3})$, $3(4n_c+5)^3$ & §\ref{sec:upper}, App.~\ref{app:upper} \\
$t,\,\mathcal F,\,\mathcal F_{\rm dress}$ & Odd integer $K=t^2$; hard-dressing form error ($\mathcal F(a,b)$ is Coulomb field energy in App.~\ref{app:completion}) & §\ref{sec:upper}, App.~\ref{app:thermo-limit}, \ref{app:upper} \\
\bottomrule
\end{tabular}
\end{table}

\section{The screening scale and the physical order of limits}
\label{sec:screening}
A small range of wave numbers illustrates the accuracy required by Eq.~\eqref{result}. Consider density fluctuations with $\qTF\le q\le2\qTF$, where $\qTF^2=4\kF/\pi$ for the spin-balanced gas in atomic units. As the density increases, the interval shrinks when measured in units of $\kF$. Yet its contribution to the direct ring energy approaches a finite value.

To see why, write $x=q/\qTF$ and $u=|\omega|/(\kF q)$, with $i\omega$ an imaginary frequency. At fixed $x$ and $u$, the normalized free density response approaches $f(u)=1-u\arctan(1/u)$. In these variables the high-density ring energy from this interval is
\begin{equation}
 \frac{12}{\pi^3}\int_1^2 x^3\,dx\int_0^\infty du\,
 \left[\log\!\left(1+\frac{f(u)}{x^2}\right)-\frac{f(u)}{x^2}\right]
 \simeq -0.03547\ {\rm Ha}
 \label{shell}
\end{equation}
per electron. The density has dropped out of the prefactor. The screening wave number locates the interval; the frequency dependence of the response determines how much energy it carries.

Farther out, where $\qTF\ll q\ll\kF$, the logarithm can be expanded to second order. Each interval of equal width in $\log q$ then contributes the same leading energy, $-2A\,d\log q$, with $A=(1-\log2)/\pi^2$. Extending this approximation down to the interval in Eq.~\eqref{shell} would give $-2A\log2=-0.04310$ Ha. The difference, about $0.00763$ Ha per electron, measures the cost of expanding the direct ring expression too early in this particular interval. It illustrates how the coefficient of the large logarithm can be right even when a finite contribution to the energy is missed.

The coefficient can be checked without evaluating the full ring
constant. In the overlap region the quadratic term in the logarithm
gives the magnitude $(6/\pi^3)\int_0^\infty f(u)^2du$ per unit
$\log q$. Write $f(u)=\int_0^1 a^2/(a^2+u^2)\,da$, obtained by
integrating the elementary rational function in $a$. Positivity
permits exchange of the three integrals. Partial fractions give
\[
 \int_0^\infty f(u)^2\,du
 =\frac{\pi}{2}\int_0^1\!da\int_0^1\!db\,\frac{ab}{a+b}
 =\frac{\pi}{3}(1-\log2).
\]
For the last step integrate over $b<a$, put $b=at$ and double the
answer. The energy density is thus $-2A$ per unit logarithmic
interval. The width $\log(k/\qTF)=\tfrac12\log k+O(1)$ produces
the coefficient of $\log r_s$. Recovering the finite part also
requires matching the two ends of the interval, as done in
Eq.~\eqref{direct-constant}. For the subsequent terms in the diagrammatic expansion see Ref.~\cite{higher}.
\paragraph{What earlier rigorous results control.}
Christiansen, Hainzl and Nam proved an upper bound for a single-component gas on a torus of side $2\pi$ \cite{chnup}. Their Eqs.~(1.1)--(1.3) implement background subtraction by setting $\widehat V(0)=0$ and multiply the interaction by $\kF^{-1}$. A constant background on the torus has only a zero Fourier mode. In our finite cube its support ends at the wall, and the two background terms in Eq.~\eqref{hamiltonian} enter the passage to bulk energy. For the periodic model the subsequent lower bound \cite[Theorem~1.2 and Eq.~(1.14), \texttt{arXiv:2405.01386v2}]{chndown} applies to the Hamiltonian with interaction coupling $\kF^{-\beta}$ across the range $11/12<\beta\le1$, yielding $\inf\sigma(H_N)\ge E_{\rm FS}+E_{\rm corr,bos}+E_{\rm corr,ex}-O(\kF^{5/6+4(1-\beta)+\epsilon})$; at mean-field scaling ($\beta=1$) it combines with \cite{chnup} to give a matching two-sided bound including exchange \cite[Corollary~1.3, \texttt{arXiv:2405.01386v2}]{chndown}. In that scaling the increase in the free static response compensates for the decrease in coupling: the screening wave number stays of order one in lattice units. The Fermi sea fills with particles while the number of wave vectors inside the screening sphere stays bounded. The authors explain how their formula formally recovers the physical one upon rescaling. Controlling the error in that passage requires estimates uniform as the physical sample grows.

Benedikter, Lill, Porta and Schlein take the thermodynamic limit first \cite{blps}. Their upper bound applies to a smooth, compactly supported Fourier interaction whose strength decreases with density when measured in kinetic-energy units. A neutral Coulomb gas has a different long-wavelength response to charge: the background cancels the uniform mode, but at every nonzero wave number the bare interaction is still $4\pi/q^2$. A physical constant-order result must control those modes at fixed charge. Both comparison theorems use a single fermionic component; Eq.~\eqref{result} concerns two equally populated spins.

\section{Bulk reduction and the lower bound}
\label{sec:lower}
The lower bound must allow the ground state to put excitations arbitrarily close to the Fermi surface. The upper bound must realize the screening energy in an antisymmetric state. Their estimates are organized in Fermi units, $g=\kF^{-1}$ and momenta measured in units of $\kF$. A dimensionless energy error must therefore survive multiplication by $\kF^2=g^{-2}$ before it is small in Hartree per electron.

\paragraph{Taking the bulk limit.}
At fixed density $\rho>0$, Proposition~\ref{prop:thermo-limit} (Appendix~\ref{app:completion}) establishes the existence and finiteness of the thermodynamic limit $e(r_s)=\lim_{N\to\infty,\,L^3=N/\rho}E_{N,L}/N$ along all positive even $N$ (cf.~\cite{liebnarnhofer,llsueg}); no exchange of the volume and density limits is used. Knowing that the full even-$N$ sequence converges is essential for the upper bound in Sect.~\ref{sec:upper}, where the trial construction is carried out along a subsequence of box sizes adapted to the momentum grid.

For the lower bound, a Dirichlet state is compared with a finite momentum window that contains both particle and hole labels. At each fixed density the momentum mesh becomes arbitrarily fine as the box grows. All regularization parameters are held fixed during this passage. For an individual particle--hole gap $d>0$, the frequency kernel obeys
\begin{equation}
 \int_0^\infty\frac{d}{d^2+\omega^2}\,d\omega=\frac\pi2.
 \label{frequency-mass}
\end{equation}
The total mass is therefore proportional to the number of allowed particle--hole transitions. The grid sum for their phase-space volume converges to the continuum volume, so the total frequency mass converges along with the response at each positive frequency. For the nonnegative responses $F_h$ and $F$, the identity
\[
 \int|F_h-F|=\int F_h+\int F-2\int\min(F_h,F)
\]
shows why pointwise convergence suffices here. The last integrand is bounded by $F$, and the first integral converges by Eq.~\eqref{frequency-mass}. Even a sequence of gaps tending to zero therefore introduces no unaccounted frequency mass in the continuum limit. Since the derivative of $x-\log(1+x)$ lies between 0 and 1 for $x\ge0$, this control passes through the nonlinear ring functional. Only after reaching the bulk energy are the regularizations removed along a high-density choice of parameters.

\subsection{From a window bound to the Dirichlet bulk energy}
\label{sec:window}
Set $k=\kF$, $g=k^{-1}$, $c=g/(2\pi)^3$, and
$\rho_*=1/(3\pi^2)$. Here $\rho_*$ counts both spin populations per
unit spatial volume in Fermi coordinates. Let $m,B$ be the endpoints
of the Gaussian representation retained in the comparison, with
$0<m<B$. Write $V_{mB}$ for its Fourier symbol before multiplication
by $c$. With $\widehat f(q)=\int e^{-iq\cdot x}f(x)\,dx$,
the retained spatial kernel is
$U_{mB}(x)=2\pi^{-1/2}\int_m^B e^{-t^2|x|^2}\,dt$.
Fourier transformation gives
$V_{mB}(q)=4\pi[\exp(-|q|^2/(4B^2))-\exp(-|q|^2/(4m^2))]/|q|^2$
for $q\ne0$. Its zero mode is
$V_{mB}(0)=\pi(m^{-2}-B^{-2})$.

\paragraph{The uniformity required of the operator estimate.}
At mesh spacing $h$, fix $n$ electrons of each spin. Let $P\subset\mathbb Z^3$ be any finite set of lattice momenta and $\Gamma\subset\mathbb Z^3$ any finite set of transfers containing $P-P$. Fix the soft transfer set $\mathcal T=\{q\in\mathbb Z^3\setminus\{0\}:|hq|\le Q\}$ (symmetric, $\mathcal T=-\mathcal T$), the filled Fermi ball $\mathcal B_h=\{p\in\mathbb Z^3:|hp|\le1\}$, and the lattice lunes $\mathcal L_h(q)=\{p\in\mathcal B_h:p+q\notin\mathcal B_h\}$. To construct an enlarged basis satisfying all support and shift-padding hypotheses of Sect.~\ref{sec:explicit-joint}, set
\[
 A_0:=P\cup\mathcal B_h\cup\bigcup_{q\in\mathcal T}\bigl(\mathcal L_h(q)\cup(\mathcal L_h(q)+q)\bigr),
 \qquad
 \widetilde P:=A_0\cup\bigl(A_0+(\Gamma\cup\mathcal T)\bigr),
\]
and equip $\widetilde P$ with both spin populations. Then $\widetilde P$ is finite and contains $P$, $P+\Gamma$, $\mathcal B_h$, and both endpoints of every soft lune; moreover, any antisymmetric two-spin coefficient vector $x$ supported on $P$ satisfies $a_i c_j x=0$ whenever $i$ lies outside $U:=P\cup\mathcal B_h$ (for all $j$), while for every $j\in U$ and $q\in\mathcal T$ both shifted orbitals $k_j\pm q$ belong to $\widetilde P$. On this enlarged basis one needs the inequality
\begin{equation}
 h^3\langle x,(K_h+W_{mB,h})x\rangle\ge a_n\|x\|^2
 \label{eq:window-bound}
\end{equation}
for every such vector $x$ supported on $P$. Here $K_h$ is the full dimensionless kinetic energy and $W_{mB,h}$ the periodic pair interaction on $\widetilde P$. The enlargement $\widetilde P$ depends on $P,\Gamma$; the scalar $a_n$ constructed in Proposition~\ref{prop:hamiltonian-lower} (Appendix~\ref{app:four-bands}) depends only on $h$, $n$, and the fixed band cutoffs, never on $P$, $\Gamma$, or $|\widetilde P|$. Taking larger Fourier projections of a Dirichlet core state can therefore use the same lower bound throughout.

\paragraph{Passing the bound to physical units.}
Pad the spatial box by taking the ratio of its side to the comparison
period to be $0<\alpha<1$ (distinct from the density constant $\alpha=(4/(9\pi))^{1/3}$ in Eq.~\eqref{direct-constant} and Appendix~\ref{sec:ring-constant-proof}). In Fermi coordinates let $h_n$ be
$2\pi$ divided by this period. Then $(2n)h_n^3=\nu_\alpha$,
where $\nu_\alpha=(8\pi/3)\alpha^3$. At fixed density and fixed
$\alpha$, suppose Eq.~\eqref{eq:window-bound} holds for every
sufficiently large $n$ and $a_n\to a(\alpha)$. The Dirichlet
comparison gives
\begin{equation}
 e(r_s)\ge k^2\left[
 \frac{a(\alpha)}{\nu_\alpha}
 +g\rho_*\left(-\frac{\pi}{m^2}+\frac{V_{mB}(0)}2\right)
 \right]-\frac{mk}{\sqrt\pi}.
 \label{eq:bulk-pass}
\end{equation}
The normalization follows directly by dividing the lower coefficient
$a_n$ in Eq.~\eqref{eq:window-bound} by $(2n)h_n^3$ and restoring the
kinetic unit $k^2$. Two spatial estimates enter the comparison:
the periodic-image error tends to zero at fixed $\alpha<1$, and the
box average of the retained background kernel tends to $V_{mB}(0)$.
For a comparison period $P$ the distance to image $j\ne0$ is
at least $(1-\alpha)P|j|$ in Euclidean norm (apply the bound
coordinatewise). The Gaussian image sum per pair is thus bounded
by $C_{m,B,\alpha}\exp[-m^2(1-\alpha)^2P^2/2]$ for $P\ge1$,
which dominates the polynomial growth of the pair count.
The normalized double integral of $U_{mB}$ over a cube of side $D$
is its convolution integral with overlap weight
$\prod_{i=1}^3(1-|x_i|/D)_+$. This weight tends to one and is
bounded by one. Since $m>0$, $U_{mB}$ is integrable, so dominated
convergence yields the stated zero mode.
The last term in Eq.~\eqref{eq:bulk-pass} is a finite regularization
cost. This passage uses estimates for all sufficiently fine meshes.
A bound restricted to one closed-shell particle sequence would need
a separate argument to cover the other particle numbers.

\paragraph{Subtracting the sea at the physical density.}
In the window comparison $a(\alpha)$ has the form $P_2(\nu_\alpha)+a_{\rm rest}$:
the sea contribution $P_2$ is a polynomial of degree at most two
in the scaled particle count (kinetic and chemical-potential terms
are affine, the central density interaction quadratic). Explicitly, with the Gaussian band cutoffs $m\le b_{\rm low}\le U_{\rm hi}\le B$ of the lower-bound partition, $\nu=8\pi/3$, and Fermi-surface shell mean $\sigma_{\rm shell}$, it is given by
\[
 P_2(\nu_\alpha)=\frac{4\pi}{5}+\frac{\nu_\alpha-\nu}{2}
 +\frac{cV_{mb_{\rm low}}(0)}{2}\nu_\alpha^2
 +\frac{cV_{b_{\rm low}B}(0)}{2}\nu^2
 +\bigl(cV_{b_{\rm low}U_{\rm hi}}(0)\nu-\sigma_{\rm shell}\bigr)(\nu_\alpha-\nu)
 -I_{mB},
\]
where $V_{b_{\rm low}B}(0)=V_{b_{\rm low}U_{\rm hi}}(0)+V_{U_{\rm hi}B}(0)$ and $V_{mb_{\rm low}}(0)+V_{b_{\rm low}B}(0)=V_{mB}(0)$. The lattice-to-continuum convergence of the sea terms to $P_2(\nu_\alpha)$ and the Gaussian exchange cutoff bound below are proved in Appendix~\ref{app:fourier-sea} (Lemmas~\ref{lem:sea-limits}--\ref{lem:sea-physical}). All retained
excitation integrals in $a_{\rm rest}$ are independent of that
count. Hence $a(\alpha)/\nu_\alpha$ is continuous near
$\nu=8\pi/3$. Thus one can first take the bulk
limit in Eq.~\eqref{eq:bulk-pass} and then send $\alpha\uparrow1$.
Setting $\nu_\alpha=\nu$ in $P_2(\nu_\alpha)$ gives $a(1)=a_{\rm sea}+a_{\rm rest}$ with
\[
 a_{\rm sea}=\frac{4\pi}{5}
       +\frac{cV_{mB}(0)}{2}\nu^2-I_{mB},
\]
where $I_{mB}$ is the positive magnitude of the sea exchange
integral on the retained band. The first term divided by $\nu$ gives
$3/10$. For the second, use $c\nu=g\rho_*$. Its contribution and the
background in Eq.~\eqref{eq:bulk-pass} sum to
\[
 k^2g\rho_*\big(V_{mB}(0)-\pi/m^2\big)
       =-\frac{k}{3\pi B^2}.
\]
Cancellation before removal of the cutoffs is essential since the
individual terms contain $m^{-2}$. The sea exchange comparison used
here is
\[
 \frac{k^2 I_{mB}}{\nu}+\frac{mk}{\sqrt\pi}
 \le \frac{3k}{4\pi}+\frac{3km^2}{2\pi}.
\]
To see the error scale, the overlap of two unit Fermi balls a
distance $r$ apart, divided by the volume of one ball, is
$F(r)=(1-3r/4+r^3/16)\mathbf 1_{[0,2]}(r)$, by integrating the
two spherical caps. The exchange magnitude with band profile is
$k/\pi$ times the integral of $F(r)$ against
$e^{-r^2/(4B^2)}-e^{-r^2/(4m^2)}$ over $r>0$.
Use $e^{-r^2/(4B^2)}\le1$, $\int F=3/4$, and
$0\le1-F(r)\le3r/4$. The integral of the second Gaussian alone
is $m\sqrt\pi$; its $1-F$ correction is at most
$(3/4)\int_0^\infty r e^{-r^2/(4m^2)}dr=3m^2/2$.
This proves the claimed estimate with the linear $m$ term retained.
Inserting these two estimates and subtracting Eq.~\eqref{reference}
yields the physical lower bound
\begin{equation}
 e_c(r_s)\ge \frac{a_{\rm rest}}{\nu g^2}
             -\frac{k}{3\pi B^2}-\frac{3km^2}{2\pi}.
 \label{eq:rest-lower}
\end{equation}
For $B=g^{-1}$ and $m=g^{1/2}z^{-2}$, $z=\log k$, the displayed
losses are $g/(3\pi)$ and $3z^{-4}/(2\pi)$ per electron.
Equation~\eqref{eq:rest-lower} leaves the many-body problem in one
quantity: the lower estimate for the excitations, measured in units
of $\nu g^2$. The finite-window operator inequality, the spatial
comparison and the sea exchange estimate are inputs to this
reduction.

\paragraph{Extracting the soft energy.}
For a fixed transfer, collect particle--hole excitations into energy bins. The quadratic comparison has positive diagonal gap matrix $D$ and interaction vector $w$. Its positive squeezing matrix $S$ obeys
\begin{equation}
 SDS=D+2ww^{\mathsf T}.
 \label{riccati}
\end{equation}
One can see the origin of the logarithm before passing to the continuum. In oscillator coordinates the two quadratic forms are $D$ and $D+2ww^{\mathsf T}$. The squared frequencies form the spectrum of $D^2+2D^{1/2}ww^{\mathsf T}D^{1/2}$. Relative to $D^2$, its shifted determinant at imaginary frequency $\omega$ has ratio $1+Z(\omega)$, where
\[
 Z(\omega)=2w^{\mathsf T}D(D^2+\omega^2 I)^{-1}w .
\]
Integrating the log of this ratio over positive frequencies with measure $d\omega/(2\pi)$ gives half the sum of frequency shifts, the change in zero-point energy. Subtracting its linear term gives the same $\log(1+Z)-Z$ as in Eq.~\eqref{ring}. The entries must remain controlled when bins contain very few states. For example, putting $K=(S-I)/2$ and taking diagonal entries in Eq.~\eqref{riccati} yields
\begin{equation}
 h_iK_{ii}+\sum_j h_jK_{ij}^2=\frac{w_i^2}{2},
 \qquad D_{ii}=h_i>0.
 \label{matrix-bound}
\end{equation}
Here $K$ is positive semidefinite. Equation~\eqref{matrix-bound} bounds row sums weighted by actual excitation gaps, uniformly in the number of bins. It is one way to avoid assuming that every bin carries a fixed fraction of the Fermi-surface area. The complete matrix Riccati, trace, dressed-mode, and entry-bound derivations are given in Lemma~\ref{lem:riccati} (Appendix~\ref{app:riccati}).

\paragraph{Paying for arbitrary occupations.}
Let $K_{\rm exc}=\sum_i E_i n_i$ and $N_{\rm exc}=\sum_i n_i$, where $E_i$ is a gap from the Fermi surface in Fermi units and $0\le n_i\le1$ for a normalized state. Reserve a kinetic fraction $\delta$, and let $\kappa_{\rm kin}$ and $d_0$ be the fractions charged by the hard and regular parts of the estimate. Gap rounding and an auxiliary hard gap $g_h$ produce a number cost
\[
 q_* =\ell+(1-\delta)\gamma+\kappa_{\rm kin} g_h.
\]
The kinetic energy left after the soft comparison is bounded below by
\begin{equation}
 (\delta-\kappa_{\rm kin}-d_0)K_{\rm exc}-q_*N_{\rm exc}.
 \label{reserve}
\end{equation}
Thus the small gaps are handled through occupations as well as energy. If $t\le\delta-\kappa_{\rm kin}-d_0$ and $q_*\le tv$, then every mode with $E_i>v$ pays its number cost. The remaining shell contains at most $Cv/h^3$ modes on a mesh of spacing $h$, once $h\ll v$. Its total loss is bounded by $Cq_*v/h^3$. After dividing by particle number, proportional to $h^{-3}$, the volume disappears.

An admissible high-density choice has $z=\log(1/g)$, $\delta=z^{-2}$, $t=\delta/2$, $v=gz^{-1}$, and $q_*=O(gz^{-4})$. The hard and regular kinetic charges obey $\kappa_{\rm kin}+d_0=O(z^{-4})$, so the reserve remains positive. Keeping the actual charge gives $C q_*v/(\nu g^2)=O(z^{-5})$
per electron. If one instead uses only $q_*\le tv$, the contribution
retained in the bulk error is $C tv^2/(\nu g^2)=O(z^{-4})$ (Appendix~\ref{app:verification} records the explicit conservative factor $C=40000$).
Both bounds are uniform in the box size once $100h\le v\le1$. This calculation permits the most unfavorable occupations allowed by Pauli exclusion, including excitations concentrated at the Fermi surface.

The exchange estimates require control of many low-energy shells at once. With $s_j=g_h2^j$, their remaining weights can be bounded by $u_j^2=\max(1,\sqrt{s_j})/s_j$. For any finite collection of nonnegative shell indices and $0<g_h\le1$,
\begin{equation}
 \sum_j u_j^2\le\frac2{g_h}+(2+\sqrt2)
 \le\frac{4+\sqrt2}{g_h}.
 \label{shell-sum}
\end{equation}
There is no factor proportional to the number of shells. The inverse gap originates in a virtual-time integral $\int_0^\infty e^{-st}t^{-1/2}dt=\sqrt{\pi/s}$. Keeping $g_h$ positive during this estimate limits long-lived low-energy processes. Its later removal is coordinated with the added number cost in Eq.~\eqref{reserve}.

To verify Eq.~\eqref{shell-sum}, split the sum at the first index
$J$ for which $s_J\ge1$. Below $J$, summing $2^{-j}/g_h$ costs at
most $2/g_h$. Above and including $J$, the first weight is at most
one and successive weights have ratio $2^{-1/2}$. This tail costs at
most $2+\sqrt2$. Both estimates hold after deleting any subset of
shells. Their usefulness comes from retaining a bound uniform in the
number of energy bins when the mesh is refined.

\subsection{Closing the finite-window operator bound}
\label{sec:close-window}
We describe how the current estimates enter the kinetic reserve. Work
in the enlarged finite basis of Sect.~\ref{sec:window} with a unit
vector $x$. The operators $c_i$ annihilate excitations relative to
the filled sea: for a filled label this creates a physical electron,
and for an empty label it removes one. Put $n_i=\|c_ix\|^2$.
The excitation energy of a nonnegative one-body weight $f_i$ is
$K(f)=\sum_i f_i n_i$. The identity
$K(E+g_h)=K(E)+g_h N_{\rm exc}$ is the source of the number cost
attached to every use of the auxiliary hard gap.

For clarity, write $D_s=\sum_{q\in\mathcal T}r_q^2\|\rho_q x\|^2/2$ for
the soft density term. The set $\mathcal T$ is symmetric and excludes zero;
$r_q^2=h^3 v_q$ is the soft interaction weight.
Write $J_w=2h^3\mathop{\rm Re}\langle x,\mathcal S_w x\rangle$
for the normal-ordered source with hard kernel $w$ and $C_s$ for the
soft sea subtraction. The finite current comparison proved in Lemma~\ref{lem:explicit-joint} (Sect.~\ref{sec:explicit-joint} and Appendices~\ref{app:riccati}--\ref{app:joint-odd}) reads
\begin{equation}
 h^{-3}A_{\rm joint}\le K(e)+D_s+J_w-C_s+
       k_0 K(E+g_h)+\ell_0N_{\rm exc}.
 \label{eq:joint}
\end{equation}
Here $e_i$ are the soft energies, including bin rounding. The scalar
$A_{\rm joint}$ contains the screened trace and the hard vacuum
contraction, less the scalar current errors. The two coefficients on
the right are nonnegative allowances. Moving them across the
inequality incurs a cost for the state being tested.

\paragraph{One square for the soft and hard sources.}
Using two independent completions of the square would spend the
same kinetic energy twice. To see how the two weights can instead
be used together, let $D_i=\sum_j c_j^\dagger F_{ij}$ be the
oriented soft current correction. Denote by $H_i$ the cubic
derivative of the alternating hard source tensor, divided by its sum
of four hard excitation energies. In this convention
$\sum_i f_i c_i^\dagger H_i$ reconstructs the quartic field: the
four placements of the free index supply the four summands in its
denominator. Here $f_i=E_i+g_h$ and $0<f_i\le t_r e_i$.
Put $U_i=(f_i/e_i)H_i$ and start with the nonnegative quantity
\[
 \sum_i e_i\big(\|(c_i+D_i+U_i)x\|^2+
                        \|(D_i+U_i)^\dagger x\|^2\big).
\]
Relative to the square with $U_i=0$, its cross term with $c_i$
is precisely twice the real expectation of the quartic source.
Write $A(H)=\|Hx\|^2+\|H^\dagger x\|^2$. The pure cubic cost
satisfies $e_i A(U_i)=(f_i/e_i)f_i A(H_i)\le t_r f_i A(H_i)$.
The mixed term between $D_i$ and $U_i$ carries exactly $f_i$.
Normal ordering $\sum_i f_i A(H_i)$ gives the second-order vacuum
weight, a pair contraction cost and a subtracted one-body blocking
cost. In the lower bound the latter therefore has a favorable sign.
The mixed-current estimate costs one copy of that blocking term;
since $t_r\ge1$, it can be paid without increasing the vacuum
weight. What still has to be controlled is the pair contraction and
the current reordering error. This is the role of the two kinds of
estimates immediately below.
One can see why both allowances are needed already in the soft
current algebra. Products of fermionic bilinears satisfy
$[a_i^\dagger a_j,a_k^\dagger a_l]
=\delta_{jk}a_i^\dagger a_l-\delta_{il}a_k^\dagger a_j$ by
the canonical anticommutation relations. Thus reordering a pair of
currents leaves operators acting on occupied orbitals. In the
weighted current estimate (Lemma~\ref{lem:odd-shift}, Appendix~\ref{app:joint-odd}), a mixed product
is split with $2|\langle u,v\rangle|\le
\eta\|u\|^2+\eta^{-1}\|v\|^2$, $\eta>0$.
The term with coefficient $\eta$ is charged to the current norms;
the estimates for the remaining legs give a state-dependent cost
and a scalar mode count. In obtaining Eq.~\eqref{eq:joint}, the
hard source contraction is bounded by a multiple of $K(E+g_h)$;
the joint number cost and the soft weight mass contribute to
$\ell_0$. The price condition is
$3(\eta+\beta t_r)(1+2C_{\rm stat})\le1$, where $\beta>0$ splits the
hard tensor error, $t_r\ge1$ bounds the energy ratio and
$C_{\rm stat}$ is the static response cost. It ensures the current
norms can be absorbed. Section~\ref{sec:explicit-joint} gives the coefficients for these currents and the resulting scalar lower bound; complete proofs of the operator and quadrature estimates are given in Appendix~\ref{app:lower}, and formal-verification entries are indexed in Appendix~\ref{app:verification}.

\paragraph{Cost of reordering the currents.}
For one exterior index suppress its label and denote the currents
by $F_j$. Set $M_{jk}=[F_j,c_k]$ and $L_k=\sum_j c_j^\dagger M_{jk}$.
Expanding the anticommutator of the odd fields $c_j^\dagger F_j$,
summing over the two partner indices and subtracting the diagonal
$\sum_j F_j^\dagger F_j$ gives the following real form on $x$:
\begin{align*}
 &\sum_{jk}\mathop{\rm Re}\langle c_jx,[F_j,F_k^\dagger]c_kx\rangle
 +\sum_{jk}\mathop{\rm Re}\langle M_{kj}x,M_{jk}x\rangle
 +2\sum_k\mathop{\rm Re}\langle F_kx,L_kx\rangle .
\end{align*}
This follows by commuting $c_k$ through $F_j$ and using
$c_k c_j^\dagger=\delta_{kj}-c_j^\dagger c_k$.
Interchanging $j,k$ bounds the second sum by $\sum_{jk}\|M_{jk}x\|^2$.
The last sum costs $\eta\sum_k\|F_kx\|^2+
\eta^{-1}\sum_k\|L_kx\|^2$. After summation over exterior indices
with their nonnegative soft energies, the shift-matrix estimates of Lemma~\ref{lem:odd-shift} (Appendix~\ref{app:joint-odd}) bound the first sum by $3C_o$, the second by $C_v$,
and the squared $L$ sum by $8C_o+6C_v$. Here $C_o$ is the
outer-shell occupation error and $C_v$ the scalar count times
$\|x\|^2$. Adding yields $(3+8/\eta)C_o+(1+6/\eta)C_v$ and
the current power with coefficient $\eta$. This derivation retains
all pairs of partner indices.

The counting step uses three normalized capacities (including the cell volume $h^3$): of order $O(Q)$ for the outer set and surface, and $O((R'+Q)^3)$ for the ball of radius $R'+Q$, with $R'=1+R$
in the hard application.
For each set the class-shift estimate is linear in its capacity,
its upper energy and $N_{\rm exc}$. Applying it to the outer set
with weight $3+8/\eta$, the ball with weight $2a_0$ (a positive
splitting parameter), and the surface with unit weight gives the
number part of the joint error. The separate census term multiplies
$\|x\|^2$; inserting an excitation count in that term would lose
the uniform estimate at the vacuum.

\paragraph{A denominator bound and the missing soft energy.}
For an active energy bin the larger rounded endpoint energy is at
least $s_0$, the grazing threshold. The bin gap is consequently at
least $(1-\delta)s_0$. Multiplying the screened matrix entry by the
physical line weights yields two contributions bounded respectively
by $2r_{-q}^2/[(1-\delta)s_0]$ and
$5r_{-q}^2/[2(1-\delta)s_0]$. Empty bins have zero coefficient.
After squaring and summing over transfers the resulting bound for
one line class is $O\bigl(h^3c^2/[m((1-\delta)s_0)^2]\bigr)$ (Appendix~\ref{app:verification} records the explicit conservative factor).
The powers of $h$ are important: the coefficient has an $h^3$
at each of its two occurrences, while summing over transfers
uses one inverse cell volume.

The missing low-energy pairs obey a complementary estimate.
When both rounded endpoints are below $s_0$, the true pair gap
is less than $\sigma=2e^{b_0}s_0$, with $b_0$ the logarithmic bin
step. A continuous upper cutoff for the indicator vanishes above
$2\sigma$. At transfer length $r>0$ use the longitudinal coordinate
$y=\Delta E/r$. The area of the lune slice is at most $2\pi r y$.
Integration over $0<y<2\sigma/r$ gives at most
$4\pi\sigma^2/r$ per transfer for one spin. The interaction cap is
bounded by a numerical multiple of $c/(m^2+r^2)$. After radial
integration the grazing cost is therefore bounded by a multiple of
$c\sigma^2\log(1+Q^2/m^2)$. For $s_0=g^{1/2}z^{-4}$,
$m=g^{1/2}z^{-2}$, and $Q=g^{1/2}z^{256}$ this is
$O(g^2 z^{-8}\log z)$. Thus the condition which bounds the retained
denominators is consistent with vanishing lost energy in Hartree.
Combining Eq.~\eqref{eq:joint} with the four-band interaction lower bound and the
residual hard-source estimate (Lemma~\ref{lem:four-bands} and Proposition~\ref{prop:hamiltonian-lower}, Appendix~\ref{app:four-bands}) cancels $D_s$ and $J_w$ against
their occurrences in the comparison for the full Hamiltonian.
In addition to the sea and scalar terms the lower bound retains
\[
 K(E)-K(e)-k_0' K(E+g_h)-d_0 K(E)-\ell N_{\rm exc}.
\]
Here $k_0'$ includes $k_0$, the linear contraction cost and the
residual kinetic cost; $\ell$ includes $\ell_0$ and the band number
cost. All these charges are incurred before reserving the final
fraction $t$. Substituting
$K(e)\le(1-\delta)[K(E)+\gamma N_{\rm exc}]$ gives a lower
bound of the form in Eq.~\eqref{reserve} with $\kappa_{\rm kin}=k_0'$.
For $\kappa_{\rm kin}+d_0+t\le\delta$ and $0\le q_*\le tv$, split the sum
$\sum_i(tE_i-q_*)n_i$ at $E_i=v$. Every term above the cut is
nonnegative. Below the cut $n_i\le1$, and the two-spin shell count
$h^3\#\{i:E_i\le v\}\le C v$ yields $-C q_*v$ after
multiplication by $h^3$. This establishes the last absorption step
uniformly on the finite windows, including states with excitations
arbitrarily close to the Fermi surface.

\subsection{The finite joint lower estimate with explicit coefficients}
\label{sec:explicit-joint}
The last kinetic absorption uses the actual coefficients of the
finite Hamiltonian. We give them here so that the scalar energy,
the charge against kinetic energy and the charge against excitation
number can be checked separately. Throughout this subsection all
momenta are in Fermi units, all sums are finite and the vector $x$
may have any norm. The estimates therefore apply before minimizing
over states. Write $K(f)=\sum_i f_i\|c_ix\|^2$ and
$N_{\rm exc}=\sum_i\|c_ix\|^2$.

\paragraph{Energies and bins.}
Each physical orbital $i$ has a spin $\sigma_i$, a lattice momentum
$k_i$ and a label $\chi_i\in\{0,1\}$, with $\chi_i=1$ outside
the filled Fermi ball and $\chi_i=0$ inside. Its excitation momentum
is $\xi_i=k_i$ outside and $\xi_i=-k_i$ inside. Put
$E_i=\tfrac12||hk_i|^2-1|$. Choose a logarithmic bin step
$b_0>0$, a rounding floor $\gamma>0$, an energy ceiling $M\ge2Q$,
a grazing threshold $s_0>0$ and a reserve $0\le\delta<1$.
Writing $\lfloor x\rfloor$ for the integer part (greatest integer $\le x$), define
\[
 n(d)=\Bigl\lfloor b_0^{-1}\log\frac{\max(\gamma,d)}\gamma\Bigr\rfloor,
 \quad \lambda_j=\gamma e^{b_0j},\quad
 L_{\rm bin}=1+n(M),\quad \widehat E_i=\lambda_{n(E_i)}.
\]
The two energy weights in the joint square are
\[
 e_i=(1-\delta)\widehat E_i,\qquad f_i=E_i+g_h,
 \qquad t_r=\frac{(1+g_h/\gamma)e^{b_0}}{1-\delta}.
\]
In particular $0<f_i\le t_r e_i$ and $t_r\ge1$. For tagging only,
replace $n(E_i)$ by $\min(n(E_i),L_{\rm bin}-1)$; this ensures that the
finite tag is defined for every orbital. The labels in a soft
particle--hole line have $E_i,E_j\le2Q\le M$, so this cap has no
effect on a line to which the estimate is applied.

For a nonzero transfer $q$ let
\[
 \mathcal L_q=\{(i,j):\chi_i=1,\ \chi_j=0,\
 \sigma_i=\sigma_j,\ \xi_i+\xi_j=q\}.
\]
It contains both spin populations. The bin $\alpha=(a,b)$ consists
of lines with capped endpoint indices $(a,b)$ and is retained if
$\max(\lambda_a,\lambda_b)\ge s_0$. All other lines have empty
tag. Denote the retained line set by $\mathcal L_{q\alpha}$,
$m_{q\alpha}=|\mathcal L_{q\alpha}|^{1/2}$ and
$d_\alpha=(1-\delta)(\lambda_a+\lambda_b)$. There are
$J=L_{\rm bin}^2$ possible bins, including empty ones. Define a reciprocal
mass to be zero when its mass is zero. Each retained line satisfies
$e_i+e_j=d_\alpha$. Also $d_\alpha\ge(1-\delta)s_0$ for every
nonempty retained bin.

\paragraph{The screened currents are finite matrices.}
Choose a symmetric transfer set $\mathcal T$ not containing $0$ ($0\notin\mathcal T$)
with $|hq|\le Q$, and real even weights $r_q$ satisfying
$r_q^2=h^3v(q)$ on $\mathcal T$. For each transfer form the positive
diagonal matrix $D=\operatorname{diag}(d_\alpha)$ and the vector
$u_\alpha=r_qm_{q\alpha}$. The positive solution of $SDS=D+2uu^T$
is explicitly
\[
 S=D^{-1/2}\big(D^2+2D^{1/2}uu^TD^{1/2}\big)^{1/2}D^{-1/2}.
\]
Set $K_q=(S-I)/2$, $a_\alpha=(u_\alpha/d_\alpha)/
(1+2\sum_\beta u_\beta^2/d_\beta)$, and $z=Sa$. Define
\[
 A_{q\alpha}=m_{q\alpha}^{-1}z_\alpha r_q,\qquad
 B_{q\alpha\beta}=m_{q\alpha}^{-1}m_{q\beta}^{-1}
       [(K_q)_{\alpha\beta}-z_\alpha u_\beta].
\]
These are the density and bin coefficients, respectively. An empty
row has both coefficients zero, including cases in which the matrix
formula is evaluated before the reciprocal masses are inserted.
Let $P_{q\alpha}=\sum_{(i,j)\in\mathcal L_{q\alpha}}c_i^\dagger
c_j^\dagger$ and $X_{q\alpha}=P_{q\alpha}^\dagger+P_{-q,\alpha}$.
For a retained line $(i,j)\in\mathcal L_{q\alpha}$ its response is
\[
 R_{ij}=A_{q\alpha}\rho_{-q}+
            \sum_\beta B_{q\alpha\beta}X_{q\beta}.
\]
Set $R_{ij}=0$ for an empty tag or a transfer outside $\mathcal T$.
The currents entering the odd square are
$F_{ij}=\mathbf1_{(i,j)\in\mathcal L}R_{ij}
-\mathbf1_{(j,i)\in\mathcal L}R_{ji}$, where
$\mathcal L=\bigcup_q\mathcal L_q$. The physical density is
$\rho_q=\sum_{k_i-k_j=q,\,\sigma_i=\sigma_j}a_i^\dagger a_j$,
where $a_i=c_i$ outside the sea and $a_i=c_i^\dagger$ inside.
These formulas specify every current without selecting a favorable
many-body occupation pattern.

The finite trace and the sea response subtraction are
\[
 T_s=\sum_{q\in\mathcal T}\operatorname{tr}(D K_q),\qquad
 C_s=\frac12\sum_{q\in\mathcal T}r_q^2|\mathcal L_q|,
 \qquad L_s=T_s-C_s.
\]
Both counts include spin. One uniform static bound, used only to
absorb the current power, is
\[
 C_{\rm stat}=C\frac{cQ}{m^2(1-\delta)s_0},
\]
where $C>0$ is a universal constant, $m>0$ is the lower Gaussian parameter, and $c\ge0$ bounds the
interaction strength in the lattice normalization. The bound follows
from $d_\alpha\ge(1-\delta)s_0$, the two-spin thin-shell count
$h^3|\{E_i\le2Q\}|\lesssim Q$, and
$r_q^2\le h^3c/m^2$. Hence it holds uniformly in the number of
retained bins and in the mesh.

\paragraph{The hard tensor and its vacuum.}
Let $w$ be a nonnegative real even kernel, zero for $|hq|\le Q$
and for $|hq|>R$. With $\xi_i$ as above put
\[
 d_{ijkl}=\mathbf1_{\xi_i+\xi_j+\xi_k+\xi_l=0}
 \mathbf1_{\sigma_i=\sigma_k}\mathbf1_{\sigma_j=\sigma_l}
 w(\xi_i+\xi_k),
 \quad G_{ijkl}=\mathbf1_{\chi_i=\chi_j=1,\,\chi_k=\chi_l=0}
 (d_{ijlk}-d_{ijkl}).
\]
Its fully alternating source is
\[
 \mathsf T_{ijkl}=h^3(G_{ijkl}-G_{ikjl}+G_{iljk}
                       +G_{jkil}-G_{jlik}+G_{klij}).
\]
The four-index vacuum and pair contraction are
\begin{align*}
 V_f&=\frac1{24}\sum_{ijkl}\frac{|\mathsf T_{ijkl}|^2}
                                      {f_i+f_j+f_k+f_l},\\
 C_f(x)&=\sum_{ij}f_i
  \left\|\frac12\sum_{kl}\frac{\overline{\mathsf T_{ijkl}}}
     {f_i+f_j+f_k+f_l}c_lc_kx\right\|^2.
\end{align*}
The quartic field is
$\mathcal Q=\frac1{24}\sum_{ijkl}\mathsf T_{ijkl}
 c_i^\dagger c_j^\dagger c_k^\dagger c_l^\dagger$.
In this convention $\mathcal Q=h^3\mathcal S_w$, the normal source
in the window Hamiltonian. The denominator is always positive.

\paragraph{Explicit error coefficients.}
The source and bin-annihilation estimates (Sects.~\ref{sec:direct-contraction}--\ref{sec:channel} and Lemma~\ref{lem:bin-annihilation}) give nonnegative constants
$C_{\rm src}$ and $C_{\rm lin}$, independent of the window dimension, satisfying
$C_f(x)\le C_{\rm src}K(f)$ and
$\sum_{q\in\mathcal T}\mathcal A_q(x)\le J C_{\rm lin}K(f)$,
where $\mathcal A_q(x)=\sum_\alpha r_q^2\|P_{q\alpha}^\dagger x\|^2$ (with empty bins giving zero).
Let $N_g=1+\lfloor\log_2\lfloor16/g_h\rfloor\rfloor$ be the number of dyadic energy bands from $g_h$ through deviation $16$. Up to universal constants (whose explicit conservative values from the Lean~4 archive are recorded in Appendix~\ref{app:verification}),
\begin{align*}
 \mathcal P_g(U,V,W)&\asymp U+N_g^2 V+N_g W,\\
 D(a,m)&\asymp \mathcal P_g\bigl((a/m^2)^2,\,(a/m^2)(a/m),\,a^2\bigr),\qquad
 X(a,m)\asymp \frac{a^2}{m g_h},
\end{align*}
so one may choose $C_{\rm src}=C\bigl[D(c,Q)+X(c,Q)\bigr]$ and $C_{\rm lin}=C\mathcal P_g(c/m^2,c/m,c)$.
Similarly, the shift-matrix, census, and transfer-mass bounds (Lemma~\ref{lem:odd-shift} and Lemma~\ref{lem:bin-annihilation}(iii)) hold with universal constants in
\[
 \mu=C\frac{c^2}{m[(1-\delta)s_0]^2},\qquad
 p_*=C\frac{c}{m^2(1-\delta)s_0},\qquad
 \mathcal C(t,D)=C L_{\rm bin}^8 t\mu D,
\]
\[
 \mathcal V(t)=C Q^7 t L_{\rm bin} p_*^2,\qquad
 M_r=C Q^3\frac{c}{m^2}.
\]
The factor $L_{\rm bin}^8$ in $\mathcal C$ arises from squaring the number $(4L_{\rm bin})^4$ of quadruples of single-mode classes (spin, particle/hole type, and energy bin), and depends only on the logarithmic bin count $L_{\rm bin}=1+n(M)$, not on the box side length $L$ or window dimension.
For positive splitting parameters $a_0,\beta,\eta$ define
\begin{align*}
 \varepsilon_c&=\eta+\beta t_r,\\
 k_0&=(t_r+a_0^{-1}+\beta^{-1})C_{\rm src}
                        +3\varepsilon_c J^2 C_{\rm lin},\\
 \ell_0&=(3+8/\eta)\mathcal C(2Q+\gamma,Q)
       +2a_0\mathcal C\bigl(2Q+g_h,(1+R+Q)^3\bigr)
       +\mathcal C(2Q+g_h,Q)+M_r.
\end{align*}
The last scalar vacuum allowance is denoted by $I_{\rm mix}$.
It bounds $h^3$ times the restricted hard-pair vacuum from the mixed
current estimate. Explicitly it is
\[
 I_{\rm mix}=8c^2\int_{\mathbb R^9}
 \frac{\mathbf1_{\mathcal W_Q}(\mathcal R_h z)}
 {|q(\mathcal R_h z)|^4[\Delta(\mathcal R_h z)+4g_h]}\,dz .
\]
Here $\mathcal R_h$ rounds each of the three momentum variables to
the mesh, $\Delta$ is the total transition gap, and
$\mathcal W_Q$ is the two-hole transition region with
$|q|\ge Q$ and exchanged transfer $|q'|\le Q$. As usual the
indicator makes the integrand zero outside that region. The
continuum description of this positive allowance uses the same
rounding as the other window quadratures. As $h\downarrow0$, the rounded integral converges to its continuum value, which obeys $I_{\rm mix}\lesssim c^2Q^2$ (Lemma~\ref{lem:imix} and Proposition~\ref{prop:quadrature}, Appendix~\ref{app:lower-quad}).

\begin{lemma}[Finite joint lower estimate]
\label{lem:explicit-joint}
Assume $0<h\le m$, $100h\le2Q$, $5Q\le1$,
$100h\le g_h\le1/4$, and $0<\gamma$, $0<s_0$, $0<b_0$,
$0\le\delta<1$. Suppose the soft and hard kernels have the bounds
$0\le v(q)\le c/(m^2+|hq|^2)$,
$0\le w(q)\le c/(Q^2+|hq|^2)$ and
$w(q)^2\le c^2/|hq|^4$ for $|hq|>Q$.
The physical window contains the filled sea and both endpoints of
each soft lune. There is a finite support set $U$ such that
$a_i c_jx=0$ for every $i\notin U$ and every $j$. For each
$j\in U$, $q\in\mathcal T$ and either sign, the physical window
contains an orbital with spin $\sigma_j$ and momentum $k_j\pm q$.
The physical momentum labels are injective within each spin family. Assume furthermore
$3\varepsilon_c(1+2C_{\rm stat})\le1$.
With all quantities defined above, put
\[
 A_{\rm joint}=h^3[(1+3\varepsilon_c)L_s-t_rV_f]
       -\beta^{-1}I_{\rm mix}
       -(1+6/\eta)\mathcal V(2Q+\gamma).
\]
Then for every vector in that support,
\begin{align}
 A_{\rm joint}\|x\|^2\le h^3\bigg[
 K(e)+\frac12\sum_{q\in\mathcal T}r_q^2\|\rho_qx\|^2
 +2\operatorname{Re}\langle x,\mathcal Qx\rangle
 -C_s\|x\|^2+k_0K(f)+\ell_0N_{\rm exc}\bigg].
 \label{eq:explicit-joint}
\end{align}
\end{lemma}
\begin{proof}
We assemble Lemmas~\ref{lem:riccati}--\ref{lem:odd-shift} (Appendix~\ref{app:lower}) and Sects.~\ref{sec:direct-contraction}--\ref{sec:channel}. By definition, $e_i=(1-\delta)\widehat E_i>0$, $f_i=E_i+g_h>0$, and $t_r=(1+g_h/\gamma)e^{b_0}/(1-\delta)\ge1$ satisfies $f_i\le t_r e_i$ (as $E_i\le e^{b_0}\widehat E_i$ and $g_h\le(g_h/\gamma)\widehat E_i$). Since $0\notin\mathcal T$, $\mathcal T=-\mathcal T$, $r_{-q}=r_q$, and $e_i+e_j=d_\alpha\ge(1-\delta)s_0>0$ on every nonempty active bin $\mathcal L_{q\alpha}$, all bin-symmetry and positivity hypotheses of Lemmas~\ref{lem:riccati} and~\ref{lem:penalized-screen} hold.

\emph{Step 1 (Joint two-gap square completion).}
Set $A_0=\mathcal B_R=\{k:|hk|\le 1+R\}$. Since $w(q)=0$ for $|hq|>R$ and every hole lies in $|hp|\le1$, every nonzero entry of $R_{ijkl}=\mathsf T_{ijkl}/(f_i+f_j+f_k+f_l)$ has all four legs inside $\mathcal B_R$, so $P(R_{ik})=0$ for $k\notin\mathcal B_R$. We apply Lemma~\ref{lem:joint-two-gap}(ii) to the alternating hard tensor $\mathsf T_{ijkl}=h^3\sum_{\rm alt}G_{ijkl}$ (with $\mathcal Q=\frac{1}{24}\sum\mathsf T_{ijkl}c_i^\dagger c_j^\dagger c_k^\dagger c_l^\dagger$), the oriented screened currents $F_{ij}$ supported on soft partners $j\in B_i$ with $|h(k_j-k_i)|\le Q$, and $A_0=\mathcal B_R$. Using $f_i\le t_r e_i$ on the $\beta\sum_j\|F_{ij}x\|^2$ term of $u_i$ gives $\sum_i f_i\beta\sum_j\|F_{ij}x\|^2\le \beta t_r P_x$, where $P_x:=\sum_i e_i\sum_j\|F_{ij}x\|^2$. Lemma~\ref{lem:joint-two-gap}(ii) therefore gives
\begin{align}
 &-t_r V_f\|x\|^2-(t_r+a_0^{-1}+\beta^{-1})C_f(x)-\mathcal E_{\rm odd}(x)-\beta t_r P_x\nonumber\\
 &\quad-a_0\sum_i f_i\sum_{k\in\mathcal B_R}\Bigl\|\sum_j M_{ijk}^\dagger c_j x\Bigr\|^2
 -\frac12\sum_i f_i\sum_{k,l}\Bigl\|\sum_j\overline{s_{ijkl}}c_j x\Bigr\|^2
 -\beta^{-1}V_{\rm mix}\|x\|^2\nonumber\\
 &\qquad\le K(e)+\sum_{(i,j)\in\mathcal L}(e_i+e_j)W_{ij}(x)+2\operatorname{Re}\langle x,\mathcal Qx\rangle,
 \label{eq:joint-step1}
\end{align}
where $V_{\rm mix}:=\frac12\sum_i f_i\sum_{j\in B_i}\sum_{k,l}|R_{ijkl}|^2$.

\emph{Step 2 (Odd-current reordering and penalized screened currents).}
By the support and shift-padding hypotheses ($a_m c_j x=0$ for $m\notin U$, and $k_j\pm q\in\widetilde P$ for all $j\in U$, $q\in\mathcal T$), Lemma~\ref{lem:odd-shift}(ii) bounds $\mathcal E_{\rm odd}(x)$ with parameter $\eta>0$, contributing $\eta P_x$, $(3+8/\eta)C_{\rm sh}(2Q+\gamma,\mathcal S_{\rm out})$, and $(1+6/\eta)\mathcal V_h(2Q+\gamma)\|x\|^2$, and bounds the two leg sums in Eq.~\eqref{eq:joint-step1} by $2a_0 C_{\rm sh}(2Q+g_h,\mathcal B_{R+Q})$ and $C_{\rm sh}(2Q+g_h,\mathcal S_{\rm surf})$. Combining the two current-power terms yields $\varepsilon_c P_x$ with $\varepsilon_c=\eta+\beta t_r>0$.

By Lemma~\ref{lem:bin-annihilation}(iii) (using $5Q\le1$, $100h\le2Q$, and $v(q)\le c/(m^2+|hq|^2)$), $\chi_q(0)\le C_{\rm stat}$ for every $q\in\mathcal T$, so the assumed condition $3\varepsilon_c(1+2C_{\rm stat})\le1$ implies $3\varepsilon_c(1+2\chi_q(0))\le1$ for all $q\in\mathcal T$. Noting that $\sum_{(i,j)\in\mathcal L}(e_i+e_j)W_{ij}(x)=\sum_{q\in\mathcal T}W_q^{\rm bin}(x)$ and $P_x=\sum_{q\in\mathcal T}P_q^{\rm bin}(x)$ (since $e_i+e_j=d_\alpha$ on every retained line and $F_{ij}$ is supported on $\mathcal L$), Lemma~\ref{lem:penalized-screen} applies with $\varepsilon=\varepsilon_c$ to absorb $\varepsilon_c P_x$ and replace $\sum_{\mathcal L}(e_i+e_j)W_{ij}(x)+\varepsilon_c P_x$ by
\[
 \sum_{q\in\mathcal T}\frac{r_q^2}{2}\|\rho_q x\|^2
 -\bigl(T_s-3\varepsilon_c \Delta_{\rm zp}^{\rm tot}\bigr)\|x\|^2
 +\Bigl(\sum_{q\in\mathcal T}\frac{r_q^2}{2}\Bigr)N_{\rm exc}(x)
 +3\varepsilon_c J\sum_{q\in\mathcal T}\mathcal A_q(x),
\]
where $\Delta_{\rm zp}^{\rm tot}:=\sum_{q\in\mathcal T}\Delta_{\rm zp}(q)=\sum_{q\in\mathcal T}[\frac12\sum_\alpha(r_q m_{q\alpha})^2-\operatorname{tr}(DK_q)]\ge0$. Because $\sum_\alpha m_{q\alpha}^2\le|\mathcal L_q|$ (only active bins are summed), $\sum_{q\in\mathcal T}\frac12\sum_\alpha(r_q m_{q\alpha})^2\le C_s$, so $\Delta_{\rm zp}^{\rm tot}\le C_s-T_s=-L_s$; subtracting $C_s$ from both sides gives
\[
 T_s-3\varepsilon_c \Delta_{\rm zp}^{\rm tot}-C_s\ge(1+3\varepsilon_c)(T_s-C_s)=(1+3\varepsilon_c)L_s.
\]

\emph{Step 3 (Bounding the six remaining charges and multiplying by $h^3$).}
Multiplying the resulting inequality by $h^3>0$, we bound the six remaining nonnegative error terms uniformly in the window dimension:
\begin{enumerate}
\item \emph{Hard pair contraction:} Under $100h\le g_h\le1/4$, $h\le m\le Q$ (as $100h\le2Q$), and $0\le w(q)\le c/(Q^2+|hq|^2)$, Sects.~\ref{sec:direct-contraction}--\ref{sec:channel} (Lemmas~\ref{lem:cross-h}, \ref{lem:direct-response}, and~\ref{lem:antisym-source}) yield $C_f(x)\le C_{\rm src}K(f)$, so $(t_r+a_0^{-1}+\beta^{-1})C_f(x)\le(t_r+a_0^{-1}+\beta^{-1})C_{\rm src}K(f)$.
\item \emph{Bin annihilation:} Under $0<100h\le g_h\le1/4$, $h\le m$, and $0\le v(q)\le c/(m^2+|hq|^2)$, Lemma~\ref{lem:bin-annihilation}(ii) yields $\sum_{q\in\mathcal T}\mathcal A_q(x)\le J C_{\rm lin}K(f)$, contributing $3\varepsilon_c J^2 C_{\rm lin}K(f)$. Adding charges (1) and (2) gives $k_0 K(f)$.
\item \emph{Class-shift number costs:} By Lemma~\ref{lem:odd-shift}(iii) (using $100h\le2Q\le2/5$ and $h\le 1+R+Q$), $h^3|\mathcal S_{\rm surf}|\lesssim Q$, $h^3|\mathcal S_{\rm out}|\lesssim Q$, and $h^3|\mathcal B_{R+Q}|\lesssim(1+R+Q)^3$, so the three class-shift terms from Step 2 are bounded by $[(3+8/\eta)\mathcal C(2Q+\gamma,Q)+2a_0\mathcal C(2Q+g_h,(1+R+Q)^3)+\mathcal C(2Q+g_h,Q)]N_{\rm exc}(x)$.
\item \emph{Density weight mass:} By Lemma~\ref{lem:bin-annihilation}(iii) ($h\le Q$), $\sum_{q\in\mathcal T}\frac12 r_q^2\le M_r$, contributing $M_r N_{\rm exc}(x)$. Adding charges (3) and (4) gives $\ell_0 N_{\rm exc}(x)$.
\item \emph{Scalar census:} By Lemma~\ref{lem:odd-shift}(ii), $h^3(1+6/\eta)\mathcal V_h(2Q+\gamma)\le(1+6/\eta)\mathcal V(2Q+\gamma)$.
\item \emph{Mixed vacuum $V_{\rm mix}$:} In $V_{\rm mix}=\frac12\sum_i f_i\sum_{j\in B_i}\sum_{k,l}|R_{ijkl}|^2$, the condition $j\in B_i$ forces $|h(k_i-k_j)|\le Q$ with $(i,j)$ of opposite particle/hole type. Because $\mathsf T_{ijkl}$ is nonzero only on two-particle--two-hole configurations with at least one transfer in $(Q,R]$, any nonzero term has one pair transfer $|hq|>Q$ and the crossed pair transfer $|hq'|\le Q$ (region $\mathcal W_Q$); using $f_i\le f_i+f_j+f_k+f_l$, $w(q)^2\le c^2/|hq|^4$, and the factor $h^6$ from $|\mathsf T_{ijkl}|^2$ (with an extra $h^3$ from multiplying by $h^3$ giving the 9D mesh volume $h^9$) bounds $h^3 V_{\rm mix}\le I_{\rm mix}$.
\end{enumerate}
Since all multipliers ($h^3,t_r,a_0^{-1},\beta^{-1},\eta^{-1},\varepsilon_c$) are nonnegative, collecting all six bounds yields Eq.~\eqref{eq:explicit-joint}.
\end{proof}

This statement is homogeneous in $x$ and its constants are fixed
before the state is chosen. The scalar trace and vacuum terms stay
on the left. Only $k_0K(f)$ and $\ell_0N_{\rm exc}$ are charged
against the particular state. The next absorption step replaces
$K(f)=K(E)+g_hN_{\rm exc}$, reserves the unused fraction of $K(E)$,
and applies the thin-shell estimate.

\subsection{Coherence between energy shells}
\label{sec:crossed}
There is a simple obstruction to deriving a lower bound by averaging
away phases between shells. Take two real orthogonal Dirichlet
orbitals $u,v$ with distinct kinetic energies and $uv\not\equiv0$.
Let $D_u$ and $D_v$ be the normalized determinants obtained by doubly
occupying one orbital with opposite spins. The normalized states
$(D_u\pm D_v)/\sqrt2$ have the same one-body density matrix:
a one-body operator cannot connect determinants differing in two
spin orbitals. The off-diagonal Coulomb matrix element, with the same
spin ordering in each determinant, is
\[
 J=\int_{\Lambda_L^2}\frac{u(x)v(x)u(y)v(y)}{|x-y|}\,dx\,dy>0 .
\]
Indeed, extend $uv$ by zero outside the cube and use the positive
Fourier multiplier $4\pi/|q|^2$. The electron--background term is
one-body and contributes equally to the two expectations. Their total
energies therefore differ by $2J$. Averaging over the relative phase
raises the lower expectation by $J$. This finite-volume example
explains why a shell count such as the one following
Eq.~\eqref{reserve} applies only after the off-diagonal operators have
been bounded. It gives no estimate on the size of that cost per
electron in the bulk limit.

\paragraph{How much can the coherent sum cost?}
Consider one crossed contraction of the hard source in a finite
momentum window. Two annihilations remove modes $i,j$ from a state
$x$. Write $a_i,b_j\in\mathbb Z^3$ for their momentum labels and
$p,r$ for the two output momenta. Conservation fixes $a_i+b_j=p+r$
but allows several input pairs to contribute to one output. Denote
the mesh by $h$, the positive auxiliary gap by $g_h$, and put
$e(a)=g_h+\tfrac12\big||ha|^2-1\big|$. Let $w$ be the transfer
weight, extended by zero outside its finite support. For positive
output energies $d_{pr}$ the quantity we must control is
\[
 V=h^3\!\left(\sum_{p,r} d_{pr}
 \left\|\sum_{\substack{i\in A,\,j\in B\\a_i+b_j=p+r}}
 \frac{w(p-a_i)c_i c_jx}{d_{pr}+e(a_i)+e(b_j)}
 \right\|^2\right)^{1/2}.
\]
All annihilators belong to the same finite family satisfying the canonical anticommutation relations (CAR). The norm is
taken after summing the amplitudes for each output. An empty input
or output set gives $V=0$. The state need not be normalized.

\begin{lemma}[Coherent crossed contraction]\label{lem:cross-h}
Suppose $0<100h\le g_h\le1$, $w(-q)=w(q)$, and momentum labels
are injective within each of the two input sets and each of the two
output sets. Define
\[
 K=\sum_{i\in A}e(a_i)\|c_i x\|^2+
   \sum_{j\in B}e(b_j)\|c_j x\|^2,\qquad
 W^2=h^3\sum_q |w(q)|^2.
\]
Then $V^2\lesssim W^2 K/g_h$ for every fermionic vector $x$, with a universal implied constant.
\end{lemma}
\begin{proof}
First remove the energy denominator by writing its inverse as the
integral of $\exp[-t(d_{pr}+e(a_i)+e(b_j))]$ over $t>0$.
For a subset of $B$ on which $e(b_j)\ge s/2$, extract
$e^{-ts/2}$. The remaining two heat factors $f_i,v_j$ have modulus
at most one. The vector inside the sum, with denominator removed and
these factors inserted, is the $(p,r)$ Fourier coefficient of
\[
 \left(\sum_q w(q)e^{iq\cdot(y-z)}\right)
 \left(\sum_i f_i e^{ia_i\cdot y}c_i\right)
 \left(\sum_j v_j e^{ib_j\cdot z}c_jx\right)
\]
on two tori with normalized Haar measure. The first factor has
squared $L^2(dy)$ norm $\sum_q|w(q)|^2$ for every $z$. The CAR
bound on the middle operator is $\sqrt{|A|}$, since the sum of
squared coefficients is at most $|A|$. In the last factor the
$b_j$ are distinct, so integration in $z$ bounds its squared norm
by $\sum_j\|c_j x\|^2$. Parseval's identity now bounds the sum of
squared output norms by the product of these three squared bounds.
Output injectivity is needed when restricting the Fourier sum to the
selected labels. Since $\sqrt{d}\,e^{-td}\le t^{-1/2}$ for $d>0$,
the triangle inequality for the integral costs at most
$\int_0^\infty t^{-1/2}e^{-ts/2}\,dt=\sqrt{2\pi/s}$.

To sum the input sets, put $s_j=g_h2^j$ and assign a label $a$ to
shell $j$ if $\max(g_h,\big||ha|^2-1\big|)\in[s_j,2s_j)$.
Its energy is at least $s_j/2$. The number of labels in this shell
is $O(h^{-3}s_j\max(1,\sqrt{s_j}))$. Indeed the disjoint
mesh cubes around the labels lie at radii within $\sqrt3h/2$ of
$[\sqrt{(1-2s_j)_+},\sqrt{1+2s_j}]$. For $s_j\le1/4$ this
thickened interval has length $O(s_j)$ and radius at most
two. For $1/4<s_j\le1$ a ball of radius two suffices; for $s_j>1$
a ball of radius $2\sqrt{s_j}$ suffices. Dividing the resulting
volumes by $h^3$ gives the stated bound in all three ranges.

Let $V_{ij}$ denote the contribution with input shells $i,j$ in
the definition of $V$, including $h^3$. Put
$Z_{Bj}^2=s_j\sum_{b\in B_j}\|c_b x\|^2$ (using $b$ here for a
mode label), and define $Z_{Ai}$ likewise.
For $i\le j$, apply the first estimate with $s=s_j$ and count the
modes of $A_i$ by the shell bound. Since $s_i/s_j=2^{i-j}$, this gives
\[
 V_{ij}\lesssim W(3/4)^{j-i}u_jZ_{Bj},\qquad
 u_j^2=\max(1,\sqrt{s_j})/s_j .
\]
Here $2^{-1/2}\le3/4$ and the factor $\max(1,\sqrt{s_i})$ can be
bounded by its value at $s_j$. For $j<i$, swap the inputs and the
outputs. Evenness of $w$ preserves the coefficient and exchanging
the annihilators only changes its sign; the bound uses $u_iZ_{Ai}$.

The triangle inequality gives $V\le\sum_{ij}V_{ij}$. The geometric
kernel has row sum at most $1+2\sum_{l\ge1}(3/4)^l=7\le8$, whence
$V\lesssim W\sum_j u_j(Z_{Aj}+Z_{Bj})$. Equation~\eqref{shell-sum}
gives $\sum_j u_j^2\le(4+\sqrt2)/g_h$. Since each label occurs once in its
input set and $s_j\le2e$, we also have
$\sum_j(Z_{Aj}+Z_{Bj})^2\le4K$. Cauchy--Schwarz proves the claim (explicit conservative numerical factors are recorded in Appendix~\ref{app:verification}).
\end{proof}

For the regularized Coulomb weight this estimate is uniform in
the momentum mesh. Indeed, suppose $h\le m$ and
$|w(q)|\le a/(m^2+|hq|^2)$. On the cube of side $h$ centered at
$hq$, every point $y$ satisfies $|y-hq|\le\sqrt3 m/2$, whence
$m^2+|y|^2\le3(m^2+|hq|^2)$. Integrate the squared bound on
each cube and sum over disjoint cubes to obtain
\begin{equation}
 h^3\sum_q |w(q)|^2\le
 9a^2\int_{\mathbb R^3}\frac{dy}{(m^2+|y|^2)^2}
 =\frac{9\pi^2 a^2}{m}.
 \label{eq:coulomb-l2-mesh}
\end{equation}
The radial integral follows by setting $|y|=m\tan\theta$.
Thus this crossed channel costs at most a numerical constant times
$a^2 K/(m g_h)$, uniformly as $h\downarrow0$ at fixed cutoffs.
The estimate charges this contraction to the gapped excitation
energy $K$. Its coefficient depends on the squared transfer weight
and the auxiliary gap, but has no factor counting the number of
shells. The source estimate also includes direct contractions and
permutations of the four source labels. After those terms are
combined, replacing the gapped energy by physical excitation energy
produces the $g_hN_{\rm exc}$ charge in Sect.~\ref{sec:close-window}.

\subsection{The direct contraction and the two Fermi surfaces}
\label{sec:direct-contraction}
The direct channel has a different geometry from the crossed channel.
Its interaction coefficient depends only on the common transfer of an
input pair and an output pair. We can consequently sum the input
amplitudes first, and then count the output pairs at that transfer.
The output count must retain their excitation energies. Counting all
pairs in the box before using the denominator would lose the bound
as the momentum mesh tends to zero.

Here is the precise estimate used in this channel. All annihilators
$c_i$ belong to one finite CAR family, and $x$ is an arbitrary vector.
Let $A,B$ be the input labels and $P,R$ the output labels. Their
momentum maps, respectively $a,b,p,r$, are injective on each set.
In Fermi units the first label of each pair lies outside the unit ball
and the second lies inside it. Thus $|ha_i|,|hp_j|\ge1$ and
$|hb_i|,|hr_j|\le1$. Write
\[
 \varepsilon(q)=g_h+\tfrac12\big||hq|^2-1\big|,
 \qquad 0<100h\le g_h\le\tfrac14,
\]
and put
\[
 X_A=\sum_{i\in A}\varepsilon(a_i)\|c_i x\|^2,
 \qquad X_B=\sum_{j\in B}\varepsilon(b_j)\|c_j x\|^2.
\]
For any nonnegative input energies $e_i,f_j$ define
\[
 F_q(t)=\sum_{\substack{i\in A,j\in B\\a_i+b_j=q}}
              e^{-t(e_i+f_j)}c_i c_jx,
 \qquad \mathcal L_E F_q=\int_0^\infty e^{-Et}F_q(t)\,dt .
\]
The Fourier convention for this subsection uses a reflected hole
momentum. Thus $a_i+b_j$ is the physical transfer. For output pair
$(u,z)\in P\times R$ put $q_{uz}=p_u+r_z$ and
$E_{uz}=\varepsilon(p_u)+\varepsilon(r_z)>0$. For a finite set of
transfers $D$ and a nonnegative radial weight $v$ define
\begin{equation}
 \mathcal R_v(D)=h^6\!\sum_{\substack{u\in P,z\in R\\q_{uz}\in D}}
 v(|hq_{uz}|)E_{uz}\|\mathcal L_{E_{uz}}F_{q_{uz}}\|^2.
 \label{eq:direct-response}
\end{equation}

\begin{lemma}[Direct response estimate]
\label{lem:direct-response}
Assume $v$ is nonnegative and decreasing on $[0,\infty)$ and that
\[
 v(r)\le U,\qquad r v(r)\le V,\qquad v(1/4)\le W_0
 \quad(r\ge0),
\]
where $U,V,W_0\ge0$. Let
\[
 N_g=\lfloor\log_2(16/g_h)\rfloor+1,
\]
and set
\begin{equation}
 \mathcal P_g(U,V,W_0):=U+N_g^2V+N_gW_0.
 \label{eq:direct-P}
\end{equation}
Then, uniformly in the finite transfer set and momentum window,
\begin{equation}
 \mathcal R_v(D)\lesssim\mathcal P_g(U,V,W_0)(X_A+X_B),
 \label{eq:direct-final}
\end{equation}
with a universal implied constant (explicit conservative constants are recorded in Appendix~\ref{app:verification}).
\end{lemma}

\begin{proof}
We give the counting and operator estimates before assembling the
four transfer regions. This will also identify where the Coulomb
singularity enters the bound.

\paragraph{A response estimate for one energy block.}
Suppose output pairs in a set $S\subset P\times R$ have
$E_{uz}\ge s>0$. Suppose further that at most $\rho h^{-3}$ of
these pairs share any one transfer. If
$h^3\sum_{q\in D}\|F_q(t)\|^2\le M_D$ for every $t>0$, then
\begin{equation}
 h^6\sum_{(u,z)\in S}E_{uz}
       \|\mathcal L_{E_{uz}}F_{q_{uz}}\|^2
       \le\frac{\rho}{s}M_D .
 \label{eq:direct-block}
\end{equation}
Indeed, the probability density $Ee^{-Et}$ has integral one, so
Cauchy--Schwarz for the integral gives
$E\|\mathcal L_E F\|^2\le\int_0^\infty e^{-Et}\|F(t)\|^2dt$.
Replace $e^{-Et}$ by $e^{-st}$ and group the output pairs by their
transfer. The assumed fiber count costs $\rho/h^3$, and the input
square sum costs $M_D/h^3$. The outside factor $h^6$ cancels both
cell volumes. Integration of $e^{-st}$ gives $1/s$.
All functions here are finite sums of decaying exponentials, so
these integrations and finite regroupings are justified directly.

The fiber count follows from the intersection of two Fermi shells.
For fixed transfer vector $q$ of length $r=|hq|>0$, let $z=hr_z$ be
the scaled reflected hole momentum of an output pair. In the reflected-hole convention $q=p_u+r_z$, its scaled particle momentum is $hp_u=hq-z$, whose squared norm equals $|z-hq|^2$. If both squared radii differ from one by at
most $\sigma$, subtracting $|z|^2-1$ from $|z-hq|^2-1$ shows
\[
 \left|z\cdot\frac{hq}{r}-\frac r2\right|\le\frac\sigma r.
\]
Thus a point in the intersection is in a spherical shell and a
longitudinal belt. Filling the mesh cubes around these points
thickens the squared-radius interval by $O(h)$ and the
longitudinal interval by $O(h)$, provided $h\le1$ and
$0\le\sigma\le8$ (covering points of radius at most three and cube displacements).
At each longitudinal coordinate the allowed transverse annulus has
area $O(\sigma+h)$, and its belt has length $O(\sigma/r+h)$. The disjoint cubes therefore give the count
\begin{equation}
 h^3\#\{\text{pairs at }q\}
 \lesssim(\sigma+h)(\sigma/r+h).
 \label{eq:direct-fiber}
\end{equation}
Injectivity of the particle and hole maps ensures that a hole
momentum at fixed transfer determines at most one label pair.

In an output energy shell $s_j\le E_{uz}<2s_j$, with
$s_j=g_h2^j\le2$, each squared-radius deviation is at most $4s_j$.
If $r\ge Q$, $Q\le1$, and $100h\le s_j$, apply
Eq.~\eqref{eq:direct-fiber} with $\sigma=4s_j$. We may thus take
$\rho\lesssim s_j^2/Q$ in Eq.~\eqref{eq:direct-block}, giving response $O(s_j M_D/Q)$.
For energy shells above one, the cruder count of holes in the unit
ball gives $\rho\lesssim1$, with response $O(M_D/s_j)$; the latter geometric series converges.

If $g_h\le Q\le1/4$ and $Q\le r\le2Q$, an allowed pair crosses
the Fermi surface, so both deviations are at most $6Q$ and $E_{uz}\le8Q$; summing $s_j\le8Q$ yields response $O(M_D)$. For $r\ge1/4$, splitting the energy shells at one likewise yields response $O(M_D)$. Finally if $r\le g_h$, the crossing condition puts each endpoint in a shell of squared-radius width $3g_h$ with mesh count $O(g_h/h^3)$, and $E_{uz}\ge g_h$ again gives response $O(M_D)$.

\paragraph{Bounding the heat amplitudes by occupations.}
For finite multipliers $|\alpha_i|,|\beta_j|\le1$ set
\[
 B_q(\alpha,\beta)=
 \sum_{\substack{i\in A,j\in B\\a_i+b_j=q}}
          \alpha_i\beta_jc_ic_jx,
 \qquad
 M_D=\max_{|\alpha|,|\beta|\le1}
            h^3\sum_{q\in D}\|B_q(\alpha,\beta)\|^2 .
\]
The maximum exists because there are finitely many multipliers.
It is an upper bound on $h^3\sum_D\|F_q(t)\|^2$ for every $t>0$,
as heat multipliers have modulus at most one. A Fourier expansion on
one torus and the CAR norm of $\sum_i\alpha_i e^{ia_i\cdot y}c_i$
give
\begin{equation}
 h^3\sum_{q\in D}\|B_q(\alpha,\beta)\|^2
 \le h^3|A|\sum_{j\in B}\|c_jx\|^2.
 \label{eq:direct-pair-count}
\end{equation}
In this step the distinct $b_j$ make the final Fourier terms
orthogonal; the input pairs at a fixed transfer are still summed
coherently.

For $r\le g_h$, a contributing particle has squared-radius
deviation at most $3g_h$. Restrict $A$ to this thin shell before
applying Eq.~\eqref{eq:direct-pair-count}: $h^3|A|\lesssim g_h$ and
$g_h\sum_B\|c_jx\|^2\le X_B$, giving $M_D\lesssim X_B$.
For $r>3$, a contributing particle has radius greater than two,
since the hole radius is at most one. Swapping the two input factors in
Eq.~\eqref{eq:direct-pair-count}, counting the holes by
$h^3|B|\lesssim1$, and using $\varepsilon(a_i)\ge1$ on the
remaining particles gives $M_D\lesssim X_A$.
For $1/4<r\le3$, both momenta have radius at most four.
Decomposing them into at most $N_g$ energy shells, the shell count
$h^3|A_j|\lesssim s_j$ and its counterpart for $B_j$ give
\[
 M_D\lesssim N_g(X_A+X_B),
\]
using the triangular decomposition with decay kernel $(3/4)^{|i-j|}$ (row sum $\le8$), shell loads $Z_{Aj}^2=s_j\sum_{i\in A_j}\|c_ix\|^2$ obeying $\sum_j(Z_{Aj}+Z_{Bj})^2\le4(X_A+X_B)$, and Cauchy--Schwarz across the $N_g$ shells.

\paragraph{The small but resolved transfers.}
It remains to handle $g_h\le r\le1/4$ without charging the
entire region at its most singular weight. Partition it into annuli
$D_l$ with $Q_l=g_h2^l\le r<2Q_l$. A pair contributing here
has both deviations at most $6Q_l$. For input energy shells
$s_k\le s_j$, this implies $s_j\le16Q_l$. The localized
version of Eq.~\eqref{eq:direct-pair-count} is
\begin{equation}
 h^3\sum_{q\in D_l}\|B_q(A_k,B_j)\|^2
 \lesssim s_k(s_j/Q_l+Q_l)
                \sum_{i\in B_j}\|c_ix\|^2 .
 \label{eq:direct-local-pair}
\end{equation}
For clarity, the localization in this estimate is a second mesh,
partitioning the hole momentum into pairwise disjoint coarse boxes of side length $Q_l$. For a fixed output
transfer, only boxes intersecting both input shells are active;
Eq.~\eqref{eq:direct-fiber} on this coarser mesh bounds their
number by $O((s_j/Q_l+Q_l)/Q_l^2)$. In the box opposite
a hole box, particles lie in a cube of side at most $8Q_l$ and a
shell of width $2s_k$; thickening the fine mesh cubes gives $O(Q_l^2s_k/h^3)$ such particles. Cauchy--Schwarz across the
active boxes, Eq.~\eqref{eq:direct-pair-count} inside each
box, and pairwise disjointness of the coarse boxes ($\sum_\gamma\sum_{b\in B_j\cap\gamma}\|c_bx\|^2\le\sum_{b\in B_j}\|c_bx\|^2$) give Eq.~\eqref{eq:direct-local-pair}.

Taking square roots of Eq.~\eqref{eq:direct-local-pair}, exchanging
the inputs in the other triangle, and summing the smaller shell
index yields
\[
 M_{D_l}^{1/2}\lesssim
       \sum_j(d_{lj}+\sqrt{Q_l})Z_j,
 \qquad d_{lj}=(3/4)^{|l-j|},\quad Z_j=Z_{Aj}+Z_{Bj},
\]
since $\sqrt{s_k/s_j}\le(3/4)^{j-k}$ for $k\le j$ and
$\sqrt{s_j/Q_l}\le16d_{lj}$ on $s_j\le16Q_l$.
The maximum defining $M_{D_l}$ may use different multipliers at
each $l$; all preceding estimates are uniform in those multipliers.
Let $u_l=v(Q_l)$. Monotonicity gives $v(r)\le u_l$ on $D_l$,
and the assumptions give $u_l\le U$, $u_lQ_l\le V$.
Using $(a+b)^2\le2a^2+2b^2$, the Schur bound
$\|d\|_{\ell^2\to\ell^2}\le8$, and
$(\sum_jZ_j)^2\le N_g\sum_jZ_j^2$ across the at most $N_g$ transfer annuli gives
\[
 \sum_l u_l M_{D_l}
 \lesssim(U+N_g^2V)\sum_j Z_j^2
 \lesssim(U+N_g^2V)(X_A+X_B).
\]
In summary, uniformly in the multipliers $|\alpha_i|,|\beta_j|\le1$, the four radial transfer regions obey
\begin{equation}
 \begin{aligned}
  M_{D\cap\{r<g_h\}}&\lesssim X_B, &
  \sum_{l}u_l M_{D_l}&\lesssim(U+N_g^2V)(X_A+X_B),\\
  M_{D\cap\{1/4<r\le3\}}&\lesssim N_g(X_A+X_B), &
  M_{D\cap\{r>3\}}&\lesssim X_A.
 \end{aligned}
 \label{eq:direct-four-regions}
\end{equation}
Applying the response estimate on each annulus and adding the other
three transfer regions in Eq.~\eqref{eq:direct-four-regions} (using $v(r)\le W_0$ above $1/4$ and $v(r)\le U$ for $r\le g_h$) yields Eq.~\eqref{eq:direct-final}.
\end{proof}

\paragraph{Substitution of the Coulomb bound.}
For the direct source take the squared radial envelope
$v(r)=[a/(m^2+r^2)]^2$ with $m>0$, $a\ge0$. It satisfies
\[
 U=a^2/m^4,\qquad V=a^2/m^3,\qquad W_0=(16a)^2,
\]
because $r/(m^2+r^2)\le1/m$ and
$(m^2+1/16)^{-1}\le16$. Thus the coefficient used for this
channel obeys
\[
 D_{\rm dir}(g_h,m,a)\lesssim
       \mathcal P_g\bigl(a^2/m^4,\,a^2/m^3,\,(16a)^2\bigr).
\]
The pair resolvent in the actual four-index direct tensor uses
$e_i=\varepsilon(a_i)$ and $f_j=\varepsilon(b_j)$.
Its denominator is $E_{uz}+e_i+f_j$, which follows by performing
the Laplace integral in Eq.~\eqref{eq:direct-response}.
Consequently its weighted squared norm is at most
$D_{\rm dir}(X_A+X_B)$, and hence at most
$2D_{\rm dir}K_{\rm exc}^{(g_h)}$ when both input sets are
subsets of the full excitation space. The factor $N_g$ counts
energy scales between $g_h$ and a fixed Fermi energy and is
$O(1+|\log g_h|)$. It has no dependence on the number of
momentum labels or the volume.

\subsection{Reassembling the hard source}
\label{sec:channel}
Consider four excitation labels $i,j,k,l$ with signed lattice
momenta $p_i,p_j,p_k,p_l$ (a hole carries the negative of its
physical momentum). A line of the density operator takes a physical
electron from below to above the Fermi sphere and preserves its spin.
For spins $s,t$ define $L_{st}(i,j,k,l)$ to be $w(p_i+p_j)$
if $i$ is a particle and $j$ a hole of spin $s$, $k$ is a
particle and $l$ a hole of spin $t$, and $p_i+p_j+p_k+p_l=0$.
It is zero otherwise. There are two assignments of the holes to the
particles. Writing the two assignments with opposite signs gives
\[
 G(i,j,k,l)=\sum_{s,t}\{L_{st}(i,l,j,k)-L_{st}(i,k,j,l)\}.
\]
The alternating source $T$ is obtained by choosing which two of
the four positions supply the first pair in $G$:
\begin{align*}
 T_{ijkl}={}&G(i,j,k,l)-G(i,k,j,l)+G(i,l,j,k)\\
            &+G(j,k,i,l)-G(j,l,i,k)+G(k,l,i,j).
\end{align*}
These definitions fix the spin restriction and the sign convention
before we bound any norms.

For a real four-index tensor $M$ and $e_i=E_i+g_h>0$ set
\[
 Z(M)^2=h^6\sum_{ij}(e_i+e_j)
 \left\|\sum_{kl}\frac{M_{ijkl}c_kc_l x}
                  {e_i+e_j+e_k+e_l}\right\|^2 .
\]
Swapping the two internal labels changes the sign inside the norm.
Swapping the two external labels permutes the summands. Thus either
swap preserves $Z$. Every summand in $T$ is one of two types, up to
these swaps. In the direct type the weight is $w(p_i+p_j)$,
fixed once the output is fixed. In the crossed type it is
$w(p_i+p_k)$ and remains inside the input sum. Lemma~\ref{lem:cross-h}
applies to the latter after reversing the two output momenta and
using evenness of $w$. The direct type has a particle and a hole
on each side; its estimate uses this additional geometry.

\begin{lemma}[Cost of antisymmetrizing the source]
\label{lem:antisym-source}
Suppose $0<100h\le g_h\le1/4$, $h\le m$, and
$0\le w(q)=w(-q)\le a/(m^2+|hq|^2)$. Let $K=\sum_i e_i\|c_ix\|^2$.
Within each spin and particle or hole sector, assume momentum labels
are injective, with particles on or outside the unit sphere and
holes on or inside it. Uniformly in these sectors, if $D_*$ and $X_*$ bound the squared direct
and crossed quantities $Z^2$ per unit $2K$, respectively, the hard
pair contraction for $h^3T$ is bounded by $C(D_*+X_*)K$ (specifically $1152(D_*+X_*)K$).
\end{lemma}
\begin{proof}
Put $b_*=[2(D_*+X_*)K]^{1/2}$. Every ordering of $G$ above is
a difference of two sums over four spin pairs. Each spin pair
costs at most $b_*$: for example, $L_{st}(i,k,j,l)$ carries
$w(p_i+p_k)$, and $L_{st}(i,j,k,l)$ carries $w(p_i+p_j)$.
Momentum conservation and evenness cover the complementary pair
of indices as well. The triangle inequality for the output
Hilbert-space norm gives $Z(G)\le8b_*$ for each ordering and
$Z(T)\le48b_*$. The pair field carries a factor $1/2$ in the
ordered sum over $k,l$. Its squared contraction weighted by $e_i$
therefore costs at most $Z(T)^2/4$, since $e_i\le e_i+e_j$.
Substitution gives $48^2\cdot 2/4=1152$. This factor puts no
restriction on the relative phases of different spin or momentum
channels.
\end{proof}

For the hard kernel the cutoff in the preceding bounds is $m=Q$
and $a=O(g)$ with $g=k^{-1}$, $z=\log k$, $Q=g^{1/2}z^{256}$,
$g_h=g^{11/10}$. In particular if a bare bound holds only on
$|hq|>Q$, its coefficient may be doubled to obtain a cap with
denominator $Q^2+|hq|^2$. The crossed estimate gives
$X_*=O(a^2/(Q g_h))=O(g^{2/5}z^{-256})$. For the direct estimate
the three radial controls are $(a/Q^2)^2=O(z^{-1024})$,
$a^2/Q^3=O(g^{1/2}z^{-768})$, and $(16a)^2=O(g^2)$.
Only the last two are multiplied by powers of the number of dyadic
gap bands, which is $O(z)$, of degree at most two. Thus the full
pair contraction costs $O(z^{-1024})K$. Even its factor
$t_r+a_0^{-1}+\beta^{-1}=O(z^{768})$ in the joint bound leaves
$O(z^{-256})K$. This is one explicit place where a positive
kinetic reserve survives the sum over all source orderings.

\paragraph{Complete lower-bound parameter schedule.}
For reference, all lower-bound scales are fixed simultaneously as functions of $z=\log\kF>0$ and $g=e^{-z}=\kF^{-1}$ (with $c=g/(2\pi)^3$; formal-verification references are collected in Appendix~\ref{app:verification}):
\[
\begin{array}{llll}
 m=g^{1/2}z^{-2}, & b_{\rm low}=z^{-4}, & U_{\rm hi}=z^{4}, & B=g^{-1},\\
 Q=g^{1/2}z^{256}, & R=z^{10}, & W_{\rm box}=z^{20}, & s_0=g^{1/2}z^{-4},\\
 b_0=\delta=z^{-2}, & \gamma=g^{21/20}, & g_h=g^{11/10}, & M=1,\\
 t=\delta/2=z^{-2}/2, & a_0=z^{-512}, & \beta=z^{-768}, & \eta=z^{-768},\\
 \tau=z^{-4}, & \varepsilon_{\rm ex}=z^{-5}, & u_{\rm reg}=z^{-100}, & \theta_{\rm reg}=z^{-12},\\
 v=gz^{-1}, & & &
\end{array}
\]
together with the soft line-ratio factor $\lambda_S=(1+2\gamma/s_0)e^{b_0}/(1-\delta)$. Here $R=z^{10}$ is the hard-transfer outer cutoff (in $Q<|hq|\le R$ and the ball radius $1+R+Q$), and $W_{\rm box}=z^{20}$ bounds the momentum-window half-width via $W_{\rm box}\le hn\le 2W_{\rm box}$. The energy ceiling $M=1$ satisfies $2Q\le M\le 1$ for large $z$ and fixes the logarithmic bin count $L_{\rm bin}=1+n(1)=1+\lfloor b_0^{-1}\log(1/\gamma)\rfloor=O(z^3)$, independent of the box side length $L$. Finally, $\tau$ splits the residual direct tails, $\varepsilon_{\rm ex}$ is the exchange mesh tolerance, and $u_{\rm reg},\theta_{\rm reg}$ split the regular-band $[b_{\rm low},U_{\rm hi}]$ excitation error into a near-Fermi-surface occupation cost in $\ell$ and a far-shell kinetic fraction in $d_0$.

\subsection{Matching the two transfer regions}
\label{sec:matching}
Let $Q$ be the matching wave number in units of $\kF$. Denote by
$S_Q$ the direct ring integral below $Q$ and by $H_Q$ the
second-order direct integral above $Q$, in Hartree per electron.
Both are nonpositive. For $y\ge0$,
\[
 0\le \log(1+y)-y+y^2/2
   =\int_0^y \frac{v^2}{1+v}\,dv\le y^3/3 .
\]
Consequently replacing the logarithm by its quadratic expansion
above $Q$ lowers the energy. Write $M_Q\ge0$ for an upper bound on
this loss, so that
$0\le\ering-(S_Q+H_Q)\le M_Q$.

\begin{lemma}[Common transfer inflation]
\label{lem:common-inflation}
If the operator lower estimate retains $c_S S_Q+c_H H_Q$ with $c_S,c_H\ge1$ and $S_Q,H_Q\le0$, then its direct contribution satisfies
\[
 c_S S_Q+c_H H_Q\ \ge\ (c_S+c_H-1)(\ering-M_Q) .
\]
\end{lemma}
\begin{proof}
Since $c_S-1\ge0$, $c_H-1\ge0$, and $S_Q,H_Q\le0$, we have $(c_H-1)S_Q\le0$ and $(c_S-1)H_Q\le0$, hence
\[
 c_S S_Q+c_H H_Q\ge(c_S+c_H-1)(S_Q+H_Q)\ge(c_S+c_H-1)(\ering-M_Q). \qedhere
\]
\end{proof}

From Sect.~\ref{sec:explicit-joint}, Lemma~\ref{lem:explicit-joint} (Eq.~\eqref{eq:explicit-joint}), Lemma~\ref{lem:soft-trace-dilation} (Appendix~\ref{app:lower-quad}), and Proposition~\ref{prop:quadrature}, the hard and soft direct-row multipliers entering the bulk lower bound are
\[
 c_H=t_r=\frac{(1+g_h/\gamma)e^{b_0}}{1-\delta},\qquad
 c_S=\bigl(1+3(\eta+\beta c_H)\bigr)\lambda_S^2,
 \qquad \lambda_S=\frac{(1+2\gamma/s_0)e^{b_0}}{1-\delta},
\]
both of which satisfy $c_S,c_H\ge1$ (here $1+3\varepsilon_c=1+3(\eta+\beta c_H)$ multiplies $L_s$ in Eq.~\eqref{eq:explicit-joint}, while the additional factor $\lambda_S^2$ arises from comparing binned and unbinned polarizations via $\Phi(\lambda_S x)\le\lambda_S^2\Phi(x)$ in Lemma~\ref{lem:soft-trace-dilation}; the grazing sum carries $1+3\varepsilon_c$ alone without $\lambda_S^2$).
For the lower-bound schedule above ($z=\log\kF$, $Q=e^{-z/2}z^{256}$), $b_0=\delta=z^{-2}$, $g_h/\gamma=g^{1/20}=o(z^{-4})$, $2\gamma/s_0=2g^{11/20}z^4=o(z^{-4})$, and $\eta=\beta=z^{-768}$. Expanding $e^{z^{-2}}/(1-z^{-2})=1+2z^{-2}+O(z^{-4})$ gives
\[
 c_H=1+2z^{-2}+O(z^{-4}),\quad
 \lambda_S=1+2z^{-2}+O(z^{-4}),\quad
 c_S=\bigl(1+O(z^{-768})\bigr)\lambda_S^2=1+4z^{-2}+O(z^{-4}),
\]
and hence $c_S+c_H-2=6z^{-2}+O(z^{-4})$. By the continuum matching estimate (Lemma~\ref{lem:ring-matching}, Appendix~\ref{app:lower-match}), $M_Q=O(e^{-z}/Q^2)=O(z^{-512})$, while $\ering=-Az+O(1)$ with $A=(1-\log2)/\pi^2$. Subtracting $\ering$ from Lemma~\ref{lem:common-inflation} yields the direct-matching loss
\[
 (c_S+c_H-2)\ering-(c_S+c_H-1)M_Q=-6A/z+O(z^{-2}).
\]

\paragraph{Remark (sharper separate-weight matching).}
Because the hard band carries the leading logarithm ($H_Q=2A\log Q+O(1)=-Az+512A\log z+O(1)$, leaving $S_Q=-512A\log z+O(1)$), one can avoid multiplying $H_Q$ by $c_S-1$: multiplying $S_Q+H_Q\ge\ering-M_Q$ by $c_H\ge0$ and adding $(c_S-c_H)S_Q$ gives
\[
 c_S S_Q+c_H H_Q\ge c_H(\ering-M_Q)+(c_S-c_H)S_Q,
\]
which reduces the direct-matching loss from $-6A/z+O(z^{-2})$ to $(c_H-1)\ering-c_H M_Q+(c_S-c_H)S_Q=-2A/z+O(z^{-2}\log z)$. The proof below uses Lemma~\ref{lem:common-inflation}, matching the principal formalization; both forms are indexed in Appendix~\ref{app:verification}.

\paragraph{Removal of the lower cutoffs.}
The bulk excitation estimate, Eq.~\eqref{eq:rest-lower}, and Lemma~\ref{lem:common-inflation} give
\begin{align}
 e_c\ge {}& (c_S+c_H-1)(\ering-M_Q)+X_{\rm ann}
 -\frac{E_{\rm bulk}}{\nu g^2}-\frac{k}{3\pi B^2}-\frac{3km^2}{2\pi}.
 \label{eq:lower-end}
\end{align}
The scalar $E_{\rm bulk}$ comprises grazing, mixed-contraction,
mode-count, direct-tail and thin-shell losses. By Proposition~\ref{prop:lower-admissibility} (Appendix~\ref{app:lower-match}), all finite-window admissibility conditions hold for every sufficiently large $z$ and all sufficiently small $h>0$, and for the lower parameters $E_{\rm bulk}=O(g^2z^{-4})$ while $M_Q=O(z^{-512})$.
The cutoff exchange $X_{\rm ann}$ equals the integral in
Eq.~\eqref{exchange-integral} with its integrand multiplied by
\[
 f(|q|)f(|q'|)\frac{\Delta}{\Delta+4g_h},\qquad
 f(r)=\mathbf1_{Q<r\le R}\big(e^{-r^2/(4B^2)}-e^{-r^2/(4m^2)}\big).
\]
This multiplier lies in $[0,1]$ and tends to one in the interior of
the integration region. By Lemma~\ref{lem:imix} (Appendix~\ref{app:lower-quad}), the bare crossed kernel is integrable on $\mathbb R^9$,
so $X_{\rm ann}\to X$ by dominated convergence. The direct error computed above tends to
zero as well. Thus Eq.~\eqref{eq:lower-end} implies
$\liminf_{r_s\downarrow0}(e_c-\ering)\ge X$.
The construction supplies admissible grids for each sufficiently
large real $z$; the preceding bulk limit in the mesh is taken at
each such density.

\section{Upper bound from a fermionic trial state}
\label{sec:upper}
The soft trial state is a superposition of correlated particle--hole pairs. Write a normalized pair operator as $B_i^\dagger=\sum_{p,h}C_i(p,h)a_p^\dagger b_h^\dagger$, with orthonormal coefficient matrices in the Hilbert--Schmidt inner product. Sharing a particle or a hole prevents the pairs from being exact bosons. The canonical anticommutation relations give a commutator defect consisting of two one-body occupation operators. If $\|C_i\|_{\rm op}\le b$, the construction uses the sector bound
\begin{equation}
 \|([B_i,B_j^\dagger]-\delta_{ij})\psi_n\|
 \le4nb^2\|\psi_n\|,
 \label{pauli}
\end{equation}
where $\psi_n$ has $n$ particle--hole pairs (Lemma~\ref{lem:pauli-comm}, Appendix~\ref{app:upper-lift}). This estimate allows arbitrary overlap of the mode supports.

Truncate the ideal squeezed state to at most $M$ pair-creation operations, and let $D_{\rm modes}$ count retained modes. Summing Eq.~\eqref{pauli} over modes and propagating it through the products gives a norm error controlled by
\begin{equation}
 e_P=(1+Mu)(1+u)^M-1,\qquad u=4D_{\rm modes}Mb^2,
 \label{pauli-accumulation}
\end{equation}
proved in Lemma~\ref{lem:lift-probe} (Appendix~\ref{app:upper-lift}). It tends to zero when $D_{\rm modes}M^2b^2$ does. The occupation truncation has a separate exponentially small tail. Bins with too few particle--hole edges are discarded and their energy, with its Coulomb weight, is charged to the continuous comparison.

A first-order four-fermion correction $Y$ supplies the larger-transfer energy. If $p$ is the soft state, the actual state is $y=p-Yp$. The two summands may overlap. The estimate therefore uses
\begin{equation}
 \big|\|y\|^2-\|p\|^2\big|
 \le\|Yp\|^2+2\|Y^*p\|\,\|p\|.
 \label{normalization}
\end{equation}
A lower bound on $\|y\|$ is established before taking its energy quotient. This normalization cost is included in the final energy error, together with spatial localization, momentum discretization, sparse bins, and occupation truncation. The admissible choices make their sum vanish after the Hartree conversion. The exponents are conservative and provide an asymptotic result.

\subsection{An explicit finite fermionic trial}
\label{sec:explicit-trial}
We now specify the coefficients of the trial whose energy is estimated
below. This also fixes the signs of the pair amplitudes and of the
first hard correction. Work in the finite local orbital space of the
Dirichlet product construction. Its excitation labels carry a spin,
a signed lattice momentum $\xi_i\in\mathbb Z^3$, and a particle or
hole type. If an electron is removed from physical momentum $k$, its
hole excitation has signed momentum $-k$. Thus creating a particle at
$k+q$ and a hole at $k$ creates two excitations with total signed
momentum $q$. Let $c_i^\dagger$ create an excitation, with one fixed
ordering of all labels, and let $\Omega$ denote the filled-sea vacuum.
The particle and hole label sets, denoted $P,H$, are disjoint.

The following finite data suffice to construct the soft state. Let $d>0$
be the local momentum spacing, $a\le Q$ the soft transfer endpoints,
$\gamma>0$ the floor gap, $b>0$ the logarithmic bin step, and
$\zeta\ge0$ the padding in the one-body energies. Again writing $\lfloor x\rfloor$ for the integer part (greatest integer $\le x$), for $k\in\mathbb Z^3$ put
\[
\begin{gathered}
 E(k)=\tfrac12\big||dk|^2-1\big|,\qquad
 \varepsilon(k)=e^b\gamma e^{bL(k)},\\
 L(k)=\min\left\{\Bigl\lfloor b^{-1}\log
       \frac{\max(\gamma,E(k)+\zeta)}{\gamma}\Bigr\rfloor,
                         L_{\max}\right\}.
\end{gathered}
\]
Here $L_{\max}=\lfloor b^{-1}\log(\max(\gamma,C_{\rm gap})/\gamma)\rfloor$
for the upper gap cap $C_{\rm gap}$, so both $L(k)$ and $L_{\max}$ are nonnegative integers. This is an upper rounding on the active
modes used below. Select one representative $q$ from each pair
$\{q,-q\}$ with $a\le|dq|\le Q$; the choice of representatives
only fixes notation. For each orientation $\sigma=\pm$ and
representative $q$ retain the particle--hole edges $(i,j)\in P\times H$
with equal spin and $\xi_i+\xi_j=\sigma q$. The edge is eligible
when both endpoints are active and
\[
 \kappa |dq|\le E(\xi_i)+E(\xi_j).
\]
The active set enforces the outer radius, a thin exclusion layer at
the Fermi surface and an interior-cell condition for the local frame.
In the explicit design below these are the active-mode and cell-interior conditions defined in the parameter paragraph; the same active set is used in
the soft state and in the hard correction.

Tag an eligible edge by the ordered pair of levels
$\ell=(L(\xi_i),L(\xi_j))$. Its bin gap is
$h_\ell=e^b\gamma(e^{b\ell_1}+e^{b\ell_2})>0$.
For a fixed positive integer $\nu$, discard bins containing fewer
than $\nu$ edges. Write $\mathcal E_{\sigma q,\ell}$ for a retained
bin and $N_{q\ell}=|\mathcal E_{+q,\ell}|$. Reflection through the
origin maps the two oriented bins bijectively, so their counts are
equal. In particular the two orientations use the same gap matrix
$D_q=\operatorname{diag}(h_\ell)$ and interaction vector
\[
 (w_q)_\ell=
 \sqrt{c d^3\frac{4\pi}{|dq|^2}}\sqrt{N_{q\ell}},
 \qquad c=\frac{k_F^{-1}}{(2\pi)^3}.
\]
The count includes both spin species. Each edge carries only one bin
tag and one oriented transfer, which will make the pair kernels
orthogonal before Pauli errors are considered.

Define the positive matrix and its associated squeeze kernel by
\[
 S_q=D_q^{-1/2}
 \left(D_q^2+2D_q^{1/2}w_qw_q^{\mathsf T}D_q^{1/2}\right)^{1/2}
 D_q^{-1/2},\qquad K_q=\tfrac12(S_q-I).
\]
The square root is the positive matrix square root. The identity
$S_qD_qS_q=D_q+2w_qw_q^{\mathsf T}$ is the finite Riccati identity
used in the soft comparison. Choose a real orthonormal eigenbasis
$v_{q\alpha}$ of $K_q$ with eigenvalues $\lambda_{q\alpha}\ge0$,
and put $t_{q\alpha}=\lambda_{q\alpha}/(1+\lambda_{q\alpha})$.
Hence $0\le t_{q\alpha}<1$. Choices inside a degenerate eigenspace
are permitted and are held fixed for the construction.

The actual fermionic pair creators are
\begin{align}
 B_{\sigma q,\alpha}^\dagger
  &=\sum_{i\in P,j\in H}C_{\sigma q,\alpha}(i,j)
                                         c_i^\dagger c_j^\dagger,
 \\
 C_{\sigma q,\alpha}(i,j)
  &=\begin{cases}
 v_{q\alpha}(\ell)/\sqrt{N_{q\ell}},
                        &(i,j)\in\mathcal E_{\sigma q,\ell},\\
 0,&\text{otherwise}.
 \end{cases}
 \label{eq:actual-pair}
\end{align}
All coefficients are real in this basis. The operator order is always
particle followed by hole. Thus the signs in the finite exterior
algebra are fixed by the CAR and by the common ordering of labels.
For two retained modes, summing the product of their coefficients
first over each bin cancels its count, and then eigenvector
orthogonality gives
\[
 \sum_{i,j} C_{\sigma q,\alpha}(i,j)
             C_{\tau r,\beta}(i,j)
       =\delta_{\sigma\tau}\delta_{qr}\delta_{\alpha\beta}.
\]
The absolute value of each entry is at most $\nu^{-1/2}$. This is the
entry bound used in the finite CAR estimates.

For an occupation array $m=(m_{\sigma q,\alpha})$ define its
fermionic lift by
\[
 |m\rangle_F=\prod_{\sigma,q,\alpha}
 \frac{(B_{\sigma q,\alpha}^\dagger)^{m_{\sigma q,\alpha}}}
      {\sqrt{m_{\sigma q,\alpha}!}}\,\Omega .
\]
Fix an order on the product. Pair creators commute as even products
of excitation creators, including when their product vanishes from
Pauli exclusion. For an integer cutoff $n_c$, the unnormalized soft
state is the following finite sum:
\begin{equation}
 p=\sum_{\substack{n_{q\alpha}\ge0\\\sum n_{q\alpha}\le n_c}}
   \left[\prod_{q,\alpha}
      \sqrt{1-t_{q\alpha}^2}\,(-t_{q\alpha})^{n_{q\alpha}}\right]
   |m(n)\rangle_F.
 \label{eq:actual-soft-state}
\end{equation}
Here $m(n)_{+q,\alpha}=m(n)_{-q,\alpha}=n_{q\alpha}$.
The minus sign is part of the squeezing amplitude. The two oriented
modes have equal occupation, so each term has total signed momentum
zero. Each pair conserves the number of electrons of either spin,
and the state contains at most $4n_c$ elementary excitations. The
normalization in Eq.~\eqref{eq:actual-soft-state} is the one in the
occupation lift: summing symmetric words and dividing by their word
factorial produces exactly $\prod m_s!^{-1/2}$.

The hard correction uses the same finite orbitals and rounded energies
$\varepsilon_i=\varepsilon(\xi_i)$. Let $A_{ijkl}$ vanish unless
$i,j\in P$, $k,l\in H$, the line $i,k$ and the line $j,l$ separately
preserve spin, and
\[
\begin{gathered}
 q=\xi_i+\xi_k=-(\xi_j+\xi_l),\qquad Q<|dq|\le R,\\
 \kappa|dq|\le E(\xi_i)+E(\xi_k),\qquad
 \kappa|dq|\le E(\xi_j)+E(\xi_l).
\end{gathered}
\]
All four endpoints must be active. On this support set
$A_{ijkl}=cd^3\,4\pi/|dq|^2$ and
$\mathcal D_{ijkl}=\varepsilon_i+\varepsilon_j+\varepsilon_k+\varepsilon_l$.
The finite operator and the final trial are
\begin{equation}
 Y=\frac12\sum_{ijkl}\frac{A_{ijkl}}{\mathcal D_{ijkl}}
                   c_i^\dagger c_k^\dagger c_j^\dagger c_l^\dagger,
 \qquad y=p-Yp,\quad \widehat y=y/\|y\|.
 \label{eq:actual-hard-state}
\end{equation}
Every denominator on the support is positive. The factor $1/2$ counts
the symmetry under simultaneous interchange of the two lines. In an
alternating-tensor convention the identical operator is
$(1/24)\sum T_{ijkl}c_i^\dagger c_j^\dagger c_k^\dagger c_l^\dagger$,
where $T$ is the six-term alternating shuffle of
$A_{ijlk}/\mathcal D_{ijkl}-A_{ijkl}/\mathcal D_{ijkl}$.
Equation~\eqref{eq:actual-hard-state} gives its order without relying
on a tensor sign convention. The norm estimate below establishes a
positive denominator before this state enters the variational bound.

\paragraph{Parameters of the local design.}
For completeness the construction below fixes all scalar
parameters for every real $z=\log k_F>0$. Write $g=e^{-z}$ and fix the four exponents
$\alpha_0=10^{-15}$, $\alpha_1=10^{-9}$,
$\alpha_2=10^{-6}$ and $\alpha_3=10^{-3}$. Choose
\[
\begin{gathered}
 d=g^{1/2+\alpha_1},\quad a=g^{1/2+\alpha_0},\quad
 Q=g^{1/2-\alpha_3},\quad R=z+8,\\
 \kappa=b=g^{\alpha_0},\quad \gamma=g^{1/2+3\alpha_0},\quad
 U=g^{1/2-\alpha_2},\quad \epsilon=g^{\alpha_2},\quad \theta=g^{4\alpha_1},\\
 M_c=2\lceil g^{-\alpha_1/2}\rceil+1,\quad
 W_c=\lceil g^{-\alpha_1/4}\rceil,\quad \Delta=dM_c,\\
 r_{\rm out}=R+2,\quad s_{\rm skin}=40(r_{\rm out}+4)\Delta,\\
 \zeta=200(r_{\rm out}+4)\Delta+\gamma,\quad C_{\rm gap}=(r_{\rm out}+5)^2,\\
 \nu_c=\lceil g^{-3/4}\rceil,\qquad
 N_c=\lceil g^{-6\alpha_1}\rceil .
\end{gathered}
\]
Here $N_c$ is the pair truncation $n_c$ and $\nu_c$ is the minimum retained edge count $\nu$ of the preceding subsection; $U,\epsilon$ enter the normal-interaction split and $\theta$ the occupation-tail bound below. The spatial frame has an odd cell side $M_c$ and boundary margin $W_c$.
For a shift $s\in(\mathbb Z/M_c\mathbb Z)^3$, a momentum is in the
cell interior if each coordinate of its residue $x$ satisfies
$-M_c+2W_c<2x\le M_c-2W_c$. The active set requires this condition both
for $\operatorname{res}_{M_c}(k)-s$ and $\operatorname{res}_{M_c}(-k)-s$, as well as
$|dk|\le r_{\rm out}$ and $E(k)\ge s_{\rm skin}$.
To specify the finite labels, take the centered integer lift $\xi$
of the shift $s$. For a lattice vector $k$, its cell is the integer
vector with components $(k_j-\xi_j-[k_j-\xi_j]_{M_c})/M_c$, where
$[\cdot]_{M_c}$ is the centered residue. Let $\mathcal C$ be all such
cells obtained from $\|dk\|_\infty\le3(r_{\rm out}+8)+d$.
The local excitation labels are triples $(\sigma,A,r)$, with spin
$\sigma$, cell $A\in\mathcal C$ and residue
$r\in(\mathbb Z/M_c\mathbb Z)^3$. Their signed momentum is
$\xi+M_cA+[r]_{M_c}$; its type is particle if $|d(\xi+M_cA+[r]_{M_c})|^2>1$ and hole
if that squared norm is at most one. The positive skin excludes the
boundary tie from the active support.
These choices specify the masks and the finite Fock basis used above.
Section~\ref{sec:trial-embedding} constructs the Dirichlet orbitals embedding this local space into the large box. Every sufficiently large real $z$ has
this design, including its integer rounded counts. Thus taking the
high-density limit is not restricted to a selected sequence of Fermi
radii. The estimates are uniform over $s$, so the shift average can
be taken after constructing the normalized fermionic trial.

\subsection{Norm, energy and division by the trial mass}
\label{sec:norm-energy}
Let $n_c$ be the cutoff on the number of squeezed pairs of oscillator
quanta, $M=2n_c$ and $D$ the number of retained oscillator modes.
Write $m_c$ for the mass of the ideal state after this truncation.
The occupation tail estimate for the product distribution gives
$1-m_c\le(D+1)\exp(1-\theta n_c/2)$ when
$0<\theta\le1$ and $\theta B_{\rm mean}\le1/2$, where $B_{\rm mean}$ bounds the sum of ideal mode mean occupations (Lemma~\ref{lem:boson-tails}, Appendix~\ref{app:upper-soft}). A separate bound on the truncated
anomalous second moment is needed because the interaction creates and
destroys pairs. Orthogonality between different total excitation
sectors gives $|\|p\|^2-m_c|\le e_P m_c$ after summing their norm
errors. With $x=Mu$, $(1+u)^M\le e^x$, so $e_P\le5x$ when
$0\le x\le1$. The retained bins have sufficient edge count to make
$x=4DM^2b^2=o(1)$ in the high-density construction.

The induction for the many-mode norm has a useful explicit form.
Let $Z_{n+1}=\sum_j B_j^\dagger y_j$ be the lift of a symmetric
word amplitude of length $n+1$, where $y_j$ is the unnormalized
length-$n$ lift with its first index fixed to $j$. Set
$d_j=B_j Z_{n+1}-(n+1)y_j$. Taking the inner product with
$Z_{n+1}$ gives exactly
\[
 \|Z_{n+1}\|^2=(n+1)\sum_j\|y_j\|^2+
                     \sum_j\mathop{\rm Re}\langle y_j,d_j\rangle .
\]
For a word amplitude $F$ put $A_n=n!(1+u)^n\sum|F|^2$,
where the sum includes all $n+1$ indices. The upper ladder estimate
gives $\sum_j\|y_j\|^2\le A_n$. To bound the lowering defect $d_i^{(n)}=B_i Z_{n+1}-(n+1)y_i^{(n)}$ inductively, note that at $n=0$, $d_i^{(0)}=\sum_j([B_i,B_j^\dagger]-\delta_{ij})y_j^{(0)}$; since $\|[B_i,B_j^\dagger]-\delta_{ij}\|\le\delta_P$ on the sector, Cauchy--Schwarz over $j$ and summation over $i$ give $(\sum_i\|d_i^{(0)}\|^2)^{1/2}\le D\delta_P(\sum_j\|y_j^{(0)}\|^2)^{1/2}\le u\sqrt{A_0}$ with $u=D\delta_P$. From $n$ to $n+1$, symmetry of $F$ yields $d_i^{(n+1)}=\sum_j B_j^\dagger u_{ij}+\sum_j([B_i,B_j^\dagger]-\delta_{ij})y_j^{(n+1)}$, where $u_{ij}$ is the level-$n$ defect of the $j$-th slice and lies in excitation level $n$; the level-$n$ row bound $\|\sum_j B_j^\dagger u_{ij}\|^2\le(n+1)(1+u)\sum_j\|u_{ij}\|^2$ and the induction hypothesis bound the first sum by $(n+1)u\sqrt{A_{n+1}}$, while the commutator defect adds at most $u\sqrt{A_{n+1}}$, giving $(\sum_i\|d_i^{(n+1)}\|^2)^{1/2}\le(n+2)u\sqrt{A_{n+1}}$ and completing the induction for every $n<M$.
Cauchy--Schwarz now costs at most $(n+1)u A_n$ in the identity.
At level zero the norm is exact. If the relative lower error at
level $n$ is bounded by $nu(1+u)^n$, the new error is at most
$(n+1)u(1+u)^n\le(n+1)u(1+u)^{n+1}$ after division by the ideal
word mass $(n+1)!\sum|F|^2$ (Lemma~\ref{lem:lift-probe}, Appendix~\ref{app:upper-lift}). The upper bound is $(1+u)^{n+1}$
times that mass. Translating from words to normalized occupation
coefficients cancels the factorials and yields
Eq.~\eqref{pauli-accumulation} uniformly through level $M$.
There is a further estimate behind the energy calculation. A probe
$T$ with $T\Omega=0$ lowers one level of the excitation ladder.
Suppose commuting it past a creator $B_j^\dagger$ gives scalar
$v_j$ plus a defect bounded by $\eta$ on each of the first $M$
levels. Applying $T$ to a lifted occupation vector and commuting it
to the vacuum produces the ideal annihilation with coefficients $v_j$
and a sum of defects. The squared norm of the difference on unit
bosonic input at level $n+1\le M$ is bounded by
\[
 M\eta^2D(1+D\delta_P)^M,\qquad \delta_P=4Mb^2 .
\]
Here the sum over the possible defect mode uses Cauchy--Schwarz, and
the factor $(1+D\delta_P)^M$ accounts for lifting the remaining
word (Lemma~\ref{lem:lift-probe}(iii)). This estimate and its
polarized norm counterpart control the forms tested by the kinetic
and interaction operators. A norm bound for the state alone would
give no uniform energy estimate as the kinetic cutoff grows.

Set $Z=\|p-Yp\|^2$, $P_0=\|p\|^2$, and let $b_H\ge\|Yp\|^2+2\|Y^*p\|\,\|p\|$ be an upper bound on the right-hand side of Eq.~\eqref{normalization} (specifically $b_H:=(2By_0)^2+4y_a$ in Lemma~\ref{lem:trial-quotient}). If $1/2\le m_c\le1$
and $4(e_P+b_H)\le1$, then
\[
 Z\ge m_c-e_Pm_c-b_H\ge1/4,\qquad
 \max\{|m_c/Z-1|,|P_0/Z-1|\}\le4(e_P+b_H)=:\delta_H .
\]
This bound applies before any variational quotient is formed. Let
$G_s,D_h\ge0$ denote the soft gain and the diagonal hard gain in
local energy units. If the raw energy is bounded above by
$-m_cG_s+P_0(-D_h+X_h)+R_0$, with $X_h,R_0\ge0$, then division by
$Z$ gives
\[
 -G_s-D_h+(1+\delta_H)X_h
      +\delta_H(G_s+D_h)+4R_0 .
\]
A profile mismatch of magnitude $2\eta D_h P_0$ adds at most
$4\eta D_h$ when $\delta_H\le1$. This algebra explains why the
normalization error must be small even when the desired exchange
energy is finite: it also multiplies the direct gains. The soft energy evaluation, hard-dressing form error, and variational quotient are proved in Appendices~\ref{app:upper-soft}--\ref{app:upper-hard} (Lemmas~\ref{lem:soft-energy}--\ref{lem:trial-quotient}).

\subsection{Embedding the local state into a Dirichlet sample}
\label{sec:trial-embedding}
Fix the density and all local design parameters, and let $\widehat y$ be the
normalized finite state of Eq.~\eqref{eq:actual-hard-state}.
Write $M=M_c$ for the local cell side. As the sample grows, keep this side, the momentum spacing $d$, and the occupation cutoff fixed. A separate
odd integer $K$ counts cells in each spatial direction. The fine
momentum spacing is $h=d/K$, and a global signed momentum in cell
$A$ has the form
$K(\xi+MA+[i]_M)+[r]_K$, with $r\in(\mathbb Z/K\mathbb Z)^3$
and $i\in(\mathbb Z/M\mathbb Z)^3$.
Its fine-grid momentum differs from the local momentum by at most
a constant times $dM$. The skin in the active set makes its particle
or hole type stable under this change.

The passage between copies and momenta is a finite unitary transform.
Here is its kernel, which also specifies the spatial localization
used in the estimates. Write $\chi_D(u,v)=\exp(2\pi i\,u\cdot v/D)$
for the character on $(\mathbb Z/D\mathbb Z)^3$ and put
\[
 F_M(t,k)=M^{-1}\sum_{x=0}^{M-1}
      \exp\big(2\pi i x(k+t)/M\big),\qquad
 \tau_r=[r]_K/K .
\]
The summation index $x$ uses its representative $0,\ldots,M-1$.
The integer character in $k=i-s$ is independent of the representative
of $k$; the fractional phase uses this fixed choice of $x$. The entry from copy
$b$, local residue $s$ and tag $(\sigma,A)$ to fine labels
$(\sigma',A',r,i)$ is
\[
 U_{(b,\sigma,A,s),(\sigma',A',r,i)}=
 \delta_{\sigma\sigma'}\delta_{AA'}K^{-3/2}\chi_K(b,r)
          \prod_{j=1}^3 F_M((\tau_r)_j,i_j-s_j).
\]
For fixed $t$, the matrix $F_M(t,i-s)$ is a Fourier conjugate of a
diagonal phase matrix, hence unitary. Summing the product of two rows
first over $i$ gives the residue Kronecker delta, and then summing
$\chi_K$ over $r$ gives the copy Kronecker delta. The corresponding
column identity follows in the reverse order. Thus both the norm and
the CAR are preserved.

Take the exterior-algebra product of $K^3\,$ copies of $\widehat y$ and apply
this transform to the excitation creators above the global filled
sea. The resulting Fock vector $X_K$ has norm one. The local states
have zero change in either spin population. Since the unitary mixes
only equal spins and the active particle or hole type is stable,
$X_K$ has exactly $n_h$ electrons of each spin, where $n_h$ counts
the momenta in the fine-grid Fermi ball. The support estimate also
keeps every occupied physical momentum in a fixed-radius window in
Fermi units. These facts permit the uniform finite-box variation
bound used below.

A periodic trigonometric packet cannot itself satisfy the Dirichlet
boundary condition. To obtain a smooth compactly supported trial,
choose a boundary-layer width $0<\beta\le1/8$ (distinct from the splitting parameter $\beta$ in Sect.~\ref{sec:lower}). Let $\eta_\beta$ be the smooth edge profile
which equals one in the interior and vanishes outside
$[\beta,1-\beta]$, and set
\[
 a_\beta(x)=\eta_\beta(x)/\|\eta_\beta\|_2,\quad
 A_\beta(x)=\int_0^x a_\beta(t)^2dt,\quad
 \phi_{m,\beta}(x)=a_\beta(x)e^{2\pi i m A_\beta(x)}.
\]
Concretely, take $\eta_\beta(x)=\vartheta((x-\beta)/\beta)
-\vartheta((x-(1-2\beta))/\beta)$, where $\vartheta$ is a fixed
nondecreasing smooth transition satisfying $0\le\vartheta\le1$, $\vartheta(u)=0$ for $u\le0$, and $\vartheta(u)=1$ for $u\ge1$; consequently $0\le\eta_\beta(x)\le1$ everywhere. Changing variable from $x$ to $A_\beta(x)$ proves
$\langle\phi_{m,\beta},\phi_{n,\beta}\rangle=\delta_{mn}$.
Use tensor products in three coordinates and replace the plane-wave
orbitals of the packet by these orbitals. The resulting many-body
packet retains its norm and separate-spin antisymmetry and belongs
to the Dirichlet core. In estimating both kinetic and Coulomb energy one first
splits the coefficients by total physical momentum, applies the
variational inequality to each resulting sector packet $\psi_K$, and sums. Orthogonality
makes their masses sum to one, so this gives a valid upper bound
without dividing by a momentum sector of possibly small mass.

Two boundary-warp costs are established in Lemma~\ref{lem:boundary-warp}, and the periodic-to-Coulomb kernel comparison is proved in Proposition~\ref{prop:periodic-to-coulomb} (both in Appendix~\ref{app:upper-dft}). Within each fixed total-momentum sector $\psi_K$, two distinct momentum configurations cannot differ in only one coordinate, because fixing $3N-1$ coordinates and the total momentum determines the remaining one; orthogonality of the warped orbitals $\phi_{m,\beta}$ therefore makes all off-diagonal one-body kinetic matrix elements vanish. On the diagonal, $\int|\phi_{m,\beta}'|^2\,dx=\int|a_\beta'|^2\,dx+(2\pi m)^2\int a_\beta^6\,dx$ has no real--imaginary cross term. With $C_\vartheta=\int|\vartheta'|^2$, differentiating $a_\beta$ yields at most $8C_\vartheta/\beta$ per coordinate, adding at most $12N C_\vartheta/(\beta L^2)$ to the kinetic energy after summing $\tfrac12$ over $3N$ coordinates. Meanwhile $0\le\eta_\beta\le1$ gives $\int a_\beta^6\,dx=\|\eta_\beta\|_2^{-6}\int\eta_\beta^6\,dx\le\|\eta_\beta\|_2^{-4}$, multiplying the plane-wave kinetic energy by $\|\eta_\beta\|_2^{-4}\to1$. The Coulomb comparison splits into two pieces: (i) the neutral-background discrepancy between the warped density and the uniform background, bounded via the Gaussian split of Lemma~\ref{lem:bg-change} with parameter $U_b>0$ by
\[
 D(\beta,U_b)=192\beta
     \left(\frac{2}{\sqrt\pi}U_b\,192\beta
                         +\frac{13\pi}{U_b^2}\right)
\]
(contributing $O(D(\beta,U_b)/h^2)$ per electron at fixed density), and (ii) the two-body difference between the physical $1/|x-y|$ interaction on warped orbitals and the periodic Fourier pair form on the fine grid. Summing over total-momentum sectors $P$ (dephasing) kills all off-diagonal sector Coulomb couplings and diagonalizes the warped two-body interaction into the multiplier $W_\beta(q)$ of Proposition~\ref{prop:periodic-to-coulomb}; a spectral Bessel bound and the phase-defect variance show $h^3\sum_{q\ne0}|(2\pi/h)^2 W_\beta(q)-w_q|\to0$ as $h,\beta,h^2/\beta\to0$, while Lemma~\ref{lem:dft-folded}(iii) bounds the inter-copy pair-form deviation uniformly in $K$. Choose an odd integer
$t=2j+1$ (distinct from the reserve fraction $t$ in Sect.~\ref{sec:lower}), $K=t^2$, $\beta=t^{-3}$ and $U_b=t$. Then
\[
 h=d/t^2,\qquad h^2/\beta=d^2/t\longrightarrow0,\qquad
 D(\beta,U_b)/h^2=O(d^{-2}t^{-1})\longrightarrow0 .
\]
The local state remains fixed while these boundary and periodic-to-Coulomb errors vanish.
The finite-box estimate applies uniformly along this odd-square
sequence. Its particle number tends to infinity; existence of the
full fixed-density thermodynamic limit transfers the variational
upper bound from this sequence to $e(r_s)$. Only after this step do
we let $z=\log k_F$ grow and change the local design parameters.
The continuum, normalization and energy estimates for that design
then identify the high-density limit of $e_c-e_{\rm ring}$.

\subsection{From the local trial to the bulk upper bound}
Place the local trial in the product construction at fixed density.
The size of the local trial is held fixed while the number of blocks
increases. The resulting box sequence suffices for an upper bound
because the full thermodynamic limit already exists. The estimates
are uniform over the spatial translations used to average the
interaction. After the bulk limit, three quantities control the
comparison to Eq.~\eqref{ring}: the normalized local energy
remainder, the continuum quadrature loss, and the cutoff exchange.

For example, consider the quadrature loss for the soft direct gain.
Let $d$ be the local grid spacing, $a$ the lower transfer cutoff and
$R$ the outer cutoff in Fermi units. On the middle interval
$2a<r<Q-4d$ a missing transition carries weight proportional to
$r^{-4}$. With radial measure $4\pi r^2dr$ the integral costs at
most $2\pi/a$ times the bound $L_{\rm bulk}$ on missing phase-space mass (combining the Fermi-surface exclusion layer $2s_{\rm skin}$ plus grid rounding guard, of volume $O(\Delta z)$, and the sparse-bin exclusion $L_{\rm sparse}=O(g^{\frac34+3\alpha_1-2\alpha_0}z^2)$). Thus
discarding a sparse bin requires a weighted count. On $r\le2a$ the
lune volume is $O(r)$ and the frequency-integrated loss is bounded
by a constant times $c/r$; radial integration costs $O(ca^2)$.
The seam $|r-Q|\le4d$ costs a multiple of $d/(Q-4d)$ for a
radial integrand bounded by a multiple of $1/r$. Beyond $R/2$ an
integrable $O(c^2r^{-4})$ density gives $O(c^2/R)$. With the
middle-interval relative slope error $L_{\rm slope}=O(g^{\alpha_0})$ (combining the grazing slope $\kappa^2$, energy-binning and interaction-weight approximations, and the shift-averaged cell-boundary exclusion $O(W_c/M_c)=O(g^{\alpha_1/4})$, multiplied by a logarithmic integral), these are the
five terms of the continuum quadrature error (Lemma~\ref{lem:shift-quadrature}, Appendix~\ref{app:upper-quad}). Their sum after
conversion to Hartree is $O(1/z)$ for the upper parameters.

In the local trial remainder there is an additional volume factor
$d^3$. For the explicit parameters of Sect.~\ref{sec:upper-error-close},
$k^2d^3 O(1)=O(g^{-\frac12+3\alpha_1})=O(g^{-0.499999997})$ and the dimensionless
remainder is $O(g^{\frac12-3\alpha_1+\alpha_1/8-\alpha_0}z^4)=O(g^{0.499999997124999}z^4)$. Their product tends to
zero since the exact difference of exponents is $\alpha_1/8-\alpha_0=124999/10^{15}>0$. This calculation
explains why the upper estimate must close in physical units even
after division by the particle count. Finally the cutoff exchange
price tends to $X$ by the integrable envelope for the crossed
kernel. In physical units the normalized exchange price is at most
$(1+o(1))(X+o(1))$. Adding the two vanishing remainders gives
$\limsup_{r_s\downarrow0}(e_c-\ering)\le X$. The transfer from
local designs to densities uses a design for every sufficiently large
$z$ and does not restrict the density limit to a subsequence.
\subsection{One choice of parameters for all upper errors}
\label{sec:upper-error-close}
The local estimates involve several small parameters because they
control different operations. The lower transfer cutoff protects the
Coulomb singularity, the mesh resolves the particle--hole edges, and
the occupation cutoff permits the fermionic commutators to be
compared with their oscillator counterparts. To complete the upper
bound these operations must be controlled by a single choice at each
density. We give that choice and check the energy conversion
explicitly.

Put $g=k_F^{-1}$ and $z=\log(1/g)$. Introduce four fixed exponents
\[
 \alpha_0=10^{-15},\qquad\alpha_1=10^{-9},\qquad
 \alpha_2=10^{-6},\qquad\alpha_3=10^{-3}.
\]
All quantities in the following display are in Fermi units. Use
\begin{align*}
 d&=g^{1/2+\alpha_1},&a&=g^{1/2+\alpha_0},&
 Q&=g^{1/2-\alpha_3},&R&=z+8,\\
 \gamma&=g^{1/2+3\alpha_0},&\kappa&=g^{\alpha_0},&
 U&=g^{1/2-\alpha_2},&\epsilon&=g^{\alpha_2},\\
 \theta&=g^{4\alpha_1},&N_c&=\lceil g^{-6\alpha_1}\rceil,&
 W_c&=\lceil g^{-\alpha_1/4}\rceil,&
 M_c&=2\lceil g^{-\alpha_1/2}\rceil+1.
\end{align*}
Here $d$ is the fine momentum mesh, $a,Q,R$ the three transfer
cutoffs, $\gamma$ the auxiliary gap, $\kappa$ the grazing slope threshold (with the logarithmic bin step $b$ set equal to $\kappa$), $U$ the transfer threshold used in the normal interaction
estimate, and $\epsilon$ its splitting parameter. The pair
truncation is $N_c$, with exponential tail parameter $\theta$.
The integers $W_c,M_c$ specify the width and odd side of the spatial
profile (with auxiliary cutoff parameters $r_{\rm out}=R+2$, $s_{\rm skin}=40(r_{\rm out}+4)\Delta$, $\zeta=200(r_{\rm out}+4)\Delta+\gamma$, $C_{\rm gap}=(r_{\rm out}+5)^2$ as in the local design above). The minimum retained edge count is
$\nu_c=\lceil g^{-3/4}\rceil$, so its inverse square root is
$O(g^{3/8})$. Rounding by ceilings changes each quantity by a bounded
factor, since $g^{-b}\le\lceil g^{-b}\rceil\le2g^{-b}$ for
$0<g\le1$ and $b\ge0$.

The relative block spacing is $\Delta=dM_c=O(g^{1/2+\alpha_1/2})$.
Consequently $\Delta/a=O(g^{\alpha_1/2-\alpha_0})\to0$ and
$d/a=g^{\alpha_1-\alpha_0}\to0$. The profile tail $P_{\rm prof}$ (defined in Lemma~\ref{lem:dft-folded}(i)) satisfies
\[
 P_{\rm prof}\le C(1+\log(M_c+1))^3W_c^{-1/2}
       =O(g^{\alpha_1/8}z^3).
\]
Its contribution to the actual tolerance includes the mismatch of
the shifted momentum cells,
\[
 \eta=\frac{144\Delta}{a}(1+P_{\rm prof})^2+
                     P_{\rm prof}(2+P_{\rm prof})
       =O(g^{\alpha_1/8}z^3).
\]
The inequality $\alpha_1/2-\alpha_0>\alpha_1/8$ makes the first
term smaller than the stated bound. Thus $\eta\to0$ uniformly over
the shifts. The other geometric ratios required by the local
comparison tend to zero with the same choices. For example, the
rounding guard is $O(dz)$, and its ratio to $\kappa a$ is
$O(g^{\alpha_1-2\alpha_0}z)$; the gap and padding are
$O(g^{1/2+3\alpha_0})$, whose ratio to $\kappa a$ is
$O(g^{\alpha_0})$. The occupation tail also vanishes: the ideal mean-occupation budget satisfies $B_{\rm mean}=O(g^{-3\alpha_1-3\alpha_0}z)$, whence $\theta B_{\rm mean}=O(g^{\alpha_1-3\alpha_0}z)=O(g^{999997/10^{15}}z)\to0$, verifying the hypothesis $\theta B_{\rm mean}\le1/2$ for all sufficiently large $z$ (Proposition~\ref{prop:upper-admissibility}, Appendix~\ref{app:upper-rates}); simultaneously $\theta N_c\ge g^{-2\alpha_1}\to\infty$ dominates the logarithms of the mode count.

\paragraph{The six local error terms.}
Let $B_C$ and $B_D$ be the nonnegative charge and direct-energy
budgets (defined in Lemmas~\ref{lem:boson-tails}(i) and~\ref{lem:hard-dressing}(i)), $\delta_H$ the relative error in the two normalization
ratios, $P_s$ the soft-state penalty and $P_r$ the raw-state penalty.
Let $K_s$ be the upper bound on the soft kinetic energy,
$\mathcal F$ the form error after adding the hard correction,
$\mathcal L$ the coefficient in the linear kinetic comparison and
$\mathcal M$ the movement error of the spatially localized state.
With $c=g/(2\pi)^3$, the local energy residual is exactly
\begin{align}
 \mathcal R={}&\delta_H(B_C+B_D)+4\eta B_D+2P_s+4P_r\nonumber\\
 &+4c\mathcal L(K_s+4B_D+\mathcal F)+c\mathcal M.
 \label{eq:upper-six-errors}
\end{align}
Each summand is nonnegative. The first two account for normalizing
the raw state and replacing its spatial profile. The next two carry
the soft-state and hard-correction errors. The last two arise when
the localized state is compared with the physical kinetic and pair
forms. In particular the normalization error multiplies the direct
budgets, as well as the finite exchange term retained separately.

Here are the local estimates needed to evaluate
Eq.~\eqref{eq:upper-six-errors}. The underlying finite-dimensional operator bounds are proved in Appendices~\ref{app:upper-lift}--\ref{app:upper-quad}, and all seventeen symbolic scaling rates below are derived in Proposition~\ref{prop:upper-admissibility} (Appendix~\ref{app:upper-rates}); we combine them here to verify $\Lambda\mathcal R\to0$. Write $\sigma=1/2-3\alpha_1$ and $b_{\rm chg}=\sigma-\alpha_0$ (a local exponent shorthand, distinct from the bin step $b=\kappa$).
The charge, diagonal and profile estimates give
$B_C+B_D=O(g^{b_{\rm chg}} z)$ and $\eta=O(g^{\alpha_1/8}z^3)$.
The norm and probe estimates give
\[
 \delta_H=O(g^{\alpha_3-39\alpha_1-2\alpha_0}z^2).
\]
Their derivation requires both the Pauli error and the change in norm
caused by the hard correction. The latter is the slower term. The
soft penalty is
\[
 P_s=E_{\rm kin}+\eta B_C+cA_P S(Q+12\Delta)
       +[\eta+\epsilon(1+\eta)]B_C
       +(1+\epsilon)cN_P S(U).
\]
Here $S$ is the normal-interaction surface price, and $A_P,N_P$
are the anomalous and normal Pauli errors. The local bounds, written with both exact symbolic exponents in $\alpha_0,\dots,\alpha_3$ and their numerical values, are
\begin{align*}
 E_{\rm kin}&=O\bigl(g^{\frac54-10\alpha_3-27\alpha_1-8\alpha_0}z^{11}\bigr)
            =O(g^{1.239999972999992}z^{11}),\\
 A_P+N_P&=O\bigl(g^{\frac38-\frac32\alpha_3-\frac{45}{2}\alpha_1-\alpha_0}z^2\bigr)
         =O(g^{0.373499977499999}z^2),\\
 S(Q+12\Delta)&=O\bigl(g^{-\frac12-2\alpha_3-3\alpha_1}\bigr)
               =O(g^{-0.502000003}),\\
 S(U)&=O\bigl(g^{-\frac12-2\alpha_2-3\alpha_1}\bigr)
      =O(g^{-0.500002003}).
\end{align*}
For instance the anomalous term has exponent
$1+(\frac38-\frac32\alpha_3-\frac{45}{2}\alpha_1-\alpha_0)+(-\frac12-2\alpha_3-3\alpha_1)=\frac78-\frac72\alpha_3-\frac{51}{2}\alpha_1-\alpha_0=0.871499974499999$.
The normal term has the larger exponent $\frac78-\frac32\alpha_3-2\alpha_2-\frac{51}{2}\alpha_1-\alpha_0=0.873497974499999$.
The kinetic term also decays faster than the profile-charge product.
The latter has exponent $b_{\rm chg}+\alpha_1/8$ and logarithmic power four,
so
\[
 P_s=O(g^{\sigma+\alpha_1/8-\alpha_0}z^4).
\]
A larger fixed power of $z$ in a term with a strictly larger power
of $g$ does not change this estimate. Indeed,
$g^\delta z^m=e^{-\delta z}z^m\to0$ for every fixed $\delta>0$.

The raw penalty is the sum of the anomalous truncation tail, four
times the high-mode probe cost, the form error $\mathcal F$, and
the residual normal-interaction estimate. Their combined bound is
\[
 P_r=O(g^{\sigma+\alpha_3/2-111\alpha_1/2-2\alpha_0}z^2).
\]
In the explicit calculation the form error supplies this exponent;
the tail and high probe have strictly larger powers of $g$, as does
the residual normal term. The remaining inputs are
\[
 K_s=O(g^{\sigma-2\alpha_0}z),\qquad
 \mathcal L=O(g^{-1+2\alpha_2}),\qquad
 \mathcal M=O(g^{-24\alpha_1}z).
\]
The table below summarizes all seventeen local scaling bounds derived in Proposition~\ref{prop:upper-admissibility} (Appendix~\ref{app:upper-rates}, with formal-verification pointers collected in Appendix~\ref{app:verification}):
\begin{center}
\small
\begin{tabular}{lll}
\toprule
Quantity & Symbolic bound & Appendix~\ref{app:upper} source \\
\midrule
$B_C$ & $O(g^{\sigma-\alpha_0}z)$ & Lemma~\ref{lem:boson-tails}, Prop.~\ref{prop:upper-admissibility} \\
$B_D$ & $O(g^{\sigma-\alpha_0}z)$ & Lemma~\ref{lem:hard-dressing}, Prop.~\ref{prop:upper-admissibility} \\
$B_{\rm mean}$ & $O(g^{-3\alpha_1-3\alpha_0}z)$ & Lemma~\ref{lem:boson-tails}, Prop.~\ref{prop:upper-admissibility} \\
$\theta B_{\rm mean}$ & $O(g^{\alpha_1-3\alpha_0}z)$ & Lemma~\ref{lem:boson-tails}, Prop.~\ref{prop:upper-admissibility} \\
$\delta_H$ & $O(g^{\alpha_3-39\alpha_1-2\alpha_0}z^2)$ & Lemma~\ref{lem:trial-quotient}, Prop.~\ref{prop:upper-admissibility} \\
$E_{\rm kin}$ & $O(g^{\frac54-10\alpha_3-27\alpha_1-8\alpha_0}z^{11})$ & Lemma~\ref{lem:soft-energy}, Prop.~\ref{prop:upper-admissibility} \\
$A_P,\,N_P$ & $O(g^{\frac38-\frac32\alpha_3-\frac{45}{2}\alpha_1-\alpha_0}z^2)$ & Lemmas~\ref{lem:lift-probe},~\ref{lem:soft-energy}, Prop.~\ref{prop:upper-admissibility} \\
$S(Q+12\Delta)$ & $O(g^{-\frac12-2\alpha_3-3\alpha_1})$ & Lemma~\ref{lem:soft-energy} (Eq.~\eqref{eq:surface-price-bound}), Prop.~\ref{prop:upper-admissibility} \\
$S(U)$ & $O(g^{-\frac12-2\alpha_2-3\alpha_1})$ & Lemma~\ref{lem:soft-energy} (Eq.~\eqref{eq:surface-price-bound}), Prop.~\ref{prop:upper-admissibility} \\
$P_s$ & $O(g^{\sigma+\alpha_1/8-\alpha_0}z^4)$ & Lemma~\ref{lem:soft-energy}, Prop.~\ref{prop:upper-admissibility} \\
$P_r$ & $O(g^{\sigma+\frac{\alpha_3}{2}-\frac{111}{2}\alpha_1-2\alpha_0}z^2)$ & Lemmas~\ref{lem:hard-dressing}--\ref{lem:trial-quotient}, Prop.~\ref{prop:upper-admissibility} \\
$K_s$ & $O(g^{\sigma-2\alpha_0}z)$ & Lemmas~\ref{lem:boson-tails}--\ref{lem:soft-energy}, Prop.~\ref{prop:upper-admissibility} \\
$\mathcal L$ & $O(g^{-1+2\alpha_2})$ & Lemma~\ref{lem:dft-folded}, Prop.~\ref{prop:upper-admissibility} \\
$\mathcal M$ & $O(g^{-24\alpha_1}z)$ & Lemma~\ref{lem:dft-folded}, Prop.~\ref{prop:upper-admissibility} \\
$L_{\rm sparse}$ & $O(g^{\frac34+3\alpha_1-2\alpha_0}z^2)$ & Lemma~\ref{lem:shift-quadrature}, Prop.~\ref{prop:upper-admissibility} \\
$L_{\rm bulk}$ & $O(g^{\frac12+\frac{\alpha_1}{2}}z)$ & Lemma~\ref{lem:shift-quadrature}, Prop.~\ref{prop:upper-admissibility} \\
$L_{\rm slope}$ & $O(g^{\alpha_0})$ & Lemma~\ref{lem:shift-quadrature}, Prop.~\ref{prop:upper-admissibility} \\
\bottomrule
\end{tabular}
\end{center}
The estimates on $P_r$ and $\mathcal F$ include all contractions
of the hard correction on the finite excitation sector. They must
therefore be established before Eq.~\eqref{eq:upper-six-errors}
can be used. The scalar calculation below does not remove that
operator estimate from the proof.

\paragraph{Restoring the physical energy.}
The local volume per electron gives the conversion factor
\[
 \Lambda=\frac{k_F^2d^3}{\mathrm{gasMass}}
                =C g^{-1/2+3\alpha_1}=C g^{-\sigma},
\]
where $\mathrm{gasMass}=8\pi/3$ includes both spins. Multiplying
each term in Eq.~\eqref{eq:upper-six-errors} by this factor gives
\[
\begin{array}{c|c}
\text{term}&\text{upper bound in Hartree per electron}\\ \hline
\Lambda\delta_H(B_C+B_D)&
 O(g^{\alpha_3-39\alpha_1-3\alpha_0}z^3)\\
4\Lambda\eta B_D& O(g^{\alpha_1/8-\alpha_0}z^4)\\
2\Lambda P_s& O(g^{\alpha_1/8-\alpha_0}z^4)\\
4\Lambda P_r& O(g^{\alpha_3/2-111\alpha_1/2-2\alpha_0}z^2)\\
4\Lambda c\mathcal L(K_s+4B_D+\mathcal F)&
 O(g^{2\alpha_2-2\alpha_0}z)\\
\Lambda c\mathcal M& O(g^{1/2-21\alpha_1}z).
\end{array}
\]
For the linear comparison $K_s$ gives the smallest exponent in the
parentheses. Every displayed exponent is positive. The smallest is
\[
 \alpha_1/8-\alpha_0=\frac{124999}{10^{15}}>0.
\]
Thus the whole local residual tends to zero after conversion to
Hartree per electron. This check uses the same parameters for every
term; it also identifies the profile approximation as the slowest
part of this particular estimate.

\paragraph{Uniform shifts and all sufficiently high densities.}
The local comparison is required for every spatial shift used in the
finite translation average. All bounds above depend on a design only
through $z$ and hold for every shift once $z$ exceeds a common
threshold. Average the already established variational inequalities
at those shifts. The integrated gain estimate then replaces the
averaged direct gain by the full ring energy with a quadrature cost
$O(1/z)$ Hartree per electron. If $X_z$ is the nonnegative cutoff
exchange price, the result is
\[
 e_c(r_s)-e_{\rm ring}(r_s)
 \le(1+\delta_H)X_z+\Lambda\mathcal R+O(1/z).
\]
The exchange envelope gives $X_z\to X$ (Lemma~\ref{lem:exchange-envelope}, Appendix~\ref{app:upper-exchange}), and the normalization
estimate gives $\delta_H\to0$ (Proposition~\ref{prop:upper-admissibility}, Appendix~\ref{app:upper-rates}). Hence this inequality proves the
upper limit at most $X$.

Finally $z$ ranges over all sufficiently large real numbers. The
ceilings above define the integer design sizes for each such $z$.
Since $r_s=g/\alpha$ with $\alpha=(4/(9\pi))^{1/3}$, every
sufficiently small positive $r_s$ has this form. The estimates first
take the thermodynamic limit at that fixed density, with its local
trial design fixed. They then apply the bounds just proved as
$z\to\infty$. No restriction to a subsequence of densities occurs.

\section{Identification of the common constant}
\label{sec:constants}
In the hard correction, contracting the same four fermions in direct and crossed order gives opposite signs. Combining the source term with its kinetic cost leaves the direct second-order energy and a positive crossed contribution. Spin orthogonality restricts the latter to equal spins. It is the same term retained in the arbitrary-state lower bound.

Its continuum kernel also explains why it can leave a finite residual. Put both holes $p,h$ inside the unit Fermi ball, require $p+q,h+q$ outside it, and write $q'=q+p+h$, $\Delta=q\cdot q'>0$. In this region the kernel is
\begin{equation}
 {\cal K}(q,p,h)=\frac1{|q|^2|q'|^2\Delta},\qquad
 X=\frac3{32\pi^5}\int {\cal K}\,d^3q\,d^3p\,d^3h.
 \label{exchange-integral}
\end{equation}
The identity $\Delta=q\cdot q'$ implies ${\cal K}\le\Delta^{-3}$. For small $r=|q|$, use a longitudinal variable $u=p_\parallel+r/2>0$ for one hole. Its allowed transverse area is at most $2\pi ru$. With the corresponding variable $v$ for the other hole, $\Delta=r(u+v)$. The transverse areas offset the small denominator, giving $\int {\cal K}\,d^3p\,d^3h=O(1/r)$. The remaining radial measure is $4\pi r^2dr$, so the contribution from $r<\eta$ is $O(\eta^2)$. At large $r$, the two hole volumes stay bounded and $\Delta\ge r^2/2$, which gives an integrable radial tail; Lemma~\ref{lem:imix}(ii) (Appendix~\ref{app:lower-quad}) proves that ${\cal K}\in L^1(\mathbb R^9)$. This integrability lets the discrete exchange estimates meet the finite constant in Eq.~\eqref{result}.

\subsection{Identification of the crossed integral}
\label{sec:crossed-identification}
The constant from the two variational estimates is a convergent
nine-dimensional integral. Its coefficient has to be fixed before
using any known evaluation. We retain the momentum and frequency
measures used in Eq.~\eqref{ring}. Let $n(p)=\mathbf1_{|p|\le1}$,
$q'=q+p+h$, and $D=q\cdot q'$. On the region
\[
 \mathcal R=\{|p|\le1<|p+q|,\ |h|\le1<|h+q|\}
\]
put $K(q,p,h)=(|q|^2|q'|^2D)^{-1}$ and put $K=0$ elsewhere.
With $I=\int K\,dq\,dp\,dh$, the constant is $X=3I/(32\pi^5)$.
The absolute integrability $K\in L^1(\mathbb R^9)$ proved in Lemma~\ref{lem:imix}(ii) permits removal of bounded
cutoff factors by dominated convergence and justifies the Fubini steps below. We next identify this $I$
with a spatial integral whose remaining integrations are elementary.

\paragraph{Centering the two Fermi balls.}
For $q=r e_3$, $r>0$, change variables $P=p+r e_3/2$,
$H=h+r e_3/2$. The two transition gaps become $rP_3$ and
$rH_3$. The centered lune is
\[
 L_r=\{P: |P-r e_3/2|\le1<|P+r e_3/2|\},
\]
and $P_3>0$ on this set. For $\eta,\tau>0$ define
\[
 I_{\eta,\tau}=\int e^{-\eta|q|}
             \frac{|q'|^2}{|q'|^2+\tau^2}K(q,p,h)\,dq\,dp\,dh .
\]
Rotation invariance and $dq=4\pi r^2dr$ give
\begin{equation}
 I_{\eta,\tau}=4\pi\int_0^\infty\frac{e^{-\eta r}}r\,dr
 \int_{L_r\times L_r}
 \frac{dP\,dH}{(|P+H|^2+\tau^2)(P_3+H_3)}.
 \label{eq:centered-cross}
\end{equation}
All factors on the right are nonnegative. The regulator tends to
one almost everywhere as $\eta=\tau\downarrow0$, so
$I_{\eta,\eta}\to I$.

\paragraph{A real frequency representation.}
Write
\[
 d_r(P)=n(P-r e_3/2)-n(P+r e_3/2),\qquad
 R_f(a,b)=\frac{f^2+ab}{(f^2+a^2)(f^2+b^2)}.
\]
The function $d_r$ equals one on $L_r$, minus one on $-L_r$, and
zero elsewhere. Partial fractions, including $a=b$ by continuity,
give
\[
 \int_0^\infty R_f(a,b)\,df
 =\frac{\pi}{2(a+b)}\big(\operatorname{sgn}a+
                                      \operatorname{sgn}b\big).
\]
For $a+b=0$ the same integral is zero when $a\ne0$; that value also
follows directly from the derivative of $f/(f^2+a^2)$. Mixed-sign
lune sectors consequently contribute zero after frequency integration.
The two sectors with equal signs give equal contributions by
$(P,H)\mapsto(-P,-H)$. Thus Eq.~\eqref{eq:centered-cross} becomes
\begin{equation}
 I_{\eta,\tau}/2=\lim_{\epsilon\downarrow0}J_{\epsilon,\eta,\tau},
 \quad
 J_{\epsilon,\eta,\tau}=
 \int_0^\infty\frac{e^{-\eta r}}r\,dr\int_\epsilon^\infty\!df
 \int_{\mathbb R^6}
 \frac{d_r(P)d_r(H)R_f(P_3,H_3)}{|P+H|^2+\tau^2}\,dP\,dH .
 \label{eq:frequency-cross}
\end{equation}
For this step $\eta,\tau$ are fixed. One can justify the frequency
limit directly with
$\int_0^\infty |R_f(a,b)|df\le
\pi(|a|^{-1}+|b|^{-1})/4$. Integrating the lune sections gives a
radial majorant
$[16\pi^3/(3\tau^2)]e^{-\eta r}(1+r/2)$.
Its integral is finite. This order of removing the regulators avoids
requiring the signed frequency integrand to be absolutely integrable
without radial damping.

\paragraph{Fourier transformation at fixed regulators.}
Let
\[
 B(s)=\int_{|p|\le1}e^{is p_3}\,dp
     =\pi\int_{-1}^1(1-z^2)\cos(sz)\,dz
     =4\pi\frac{\sin s-s\cos s}{s^3},
\]
where the value at zero is $4\pi/3$. We use the Fourier convention
$\widehat f(k)=\int e^{ik\cdot x}f(x)dx$ in the following identities.
Direct integration yields
\[
 \frac1{|k|^2+\tau^2}=\frac1{4\pi}
       \int_{\mathbb R^3}\frac{e^{-\tau|x|}}{|x|}e^{ik\cdot x}dx,
 \qquad
 \frac1{f-ia}=\int_0^\infty e^{-ft}e^{iat}dt.
\]
Moreover $R_f(a,b)$ is the real part of
$(f-ia)^{-1}(f+ib)^{-1}$ and
\[
 \int d_r(P)e^{iP\cdot y}dP
       =2i\sin(ry_3/2)B(|y|).
\]
Insert these three formulas in Eq.~\eqref{eq:frequency-cross}.
The two factors $2i$ produce $-4$, and the Yukawa transform supplies
$1/(4\pi)$. After harmless reflections of the time and spatial
variables, the result is
\begin{align}
 J_{\epsilon,\eta,\tau}=-\frac1\pi\int_{\mathbb R^3}\!dx
 \int_0^\infty\!dt_1\int_0^\infty\!dt_2\,
 &\frac{e^{-\tau|x|}}{|x|}
 \frac{e^{-\epsilon(t_1+t_2)}}{t_1+t_2}
 B(|x-t_1e_3|)B(|x+t_2e_3|)\nonumber\\
 &\times\frac14\log
 \frac{\eta^2+[(2x_3-t_1+t_2)/2]^2}
      {\eta^2+[(t_1+t_2)/2]^2} .
 \label{eq:spatial-cross-reg}
\end{align}
To obtain the last line, integrate $f$ first and use
\[
 \int_0^\infty\frac{e^{-\eta r}}r\sin(Ar)\sin(Cr)dr
 =\frac14\log\frac{\eta^2+(A+C)^2}{\eta^2+(A-C)^2}.
\]
This identity follows by differentiating with respect to $A$, using
the elementary Laplace transform of cosine, and fixing the constant
at $A=0$. With all three regulators positive the transforms and
interchanges are absolutely integrable. Before integrating out $(P,H)$, the particle--hole lune measure satisfies $\int|d_r(P)|\,dP=2|L_r|\le\min(2\pi r,8\pi/3)$, which gives $\int_0^\infty r^{-1}e^{-\eta r}(2|L_r|)^2\,dr<\infty$; simultaneously the time--frequency integral gives $\int_\epsilon^\infty\int_0^\infty\int_0^\infty e^{-f(t_1+t_2)}\,dt_1\,dt_2\,df=\int_\epsilon^\infty f^{-2}\,df=\epsilon^{-1}<\infty$ and the Yukawa kernel has $\int_{\mathbb R^3}e^{-\tau|x|}|x|^{-1}\,dx=4\pi/\tau^2<\infty$. Fubini's theorem therefore justifies moving the $(P,H)$ integrals inside; afterward, $B$ is bounded and the radial sine product is
$O(r^2|A C|)$ near zero and damped exponentially at infinity.

\paragraph{Scaling out the common time.}
Put $\sigma=t_1+t_2$, $v=t_1/\sigma\in(0,1)$ and
$x=\sigma(y+v e_3)$. The combined Jacobian is $\sigma^4$.
Set
\[
 a=|y|,\quad b=|y+e_3|,\quad c=|y+v e_3|,\quad z=y_3.
\]
The two wave arguments become $a\sigma,b\sigma$. Therefore
Eq.~\eqref{eq:spatial-cross-reg} equals $-S_{\epsilon,\eta,\tau}/\pi$,
where
\begin{equation}
 S_{\epsilon,\eta,\tau}=
 \int dy\int_0^1dv\int_0^\infty d\sigma\,
 e^{-\sigma(\epsilon+\tau c)}
 \frac{\sigma^2B(a\sigma)B(b\sigma)}{4c}
 \log\frac{\eta^2+(\sigma/2)^2(2z+1)^2}
                {\eta^2+(\sigma/2)^2} .
 \label{eq:scaled-cross}
\end{equation}
The signs and factors can now be checked before taking a limit.
For $\eta=0$ the logarithm is $2\log|2z+1|$.

Here is an integrable bound uniform in the regulators. The explicit
formula for $B$ gives $|B(s)|\le16\pi/(1+s^2)$ for $s\ge0$.
If $M=\max(a,b)$ and $m=\min(a,b)$, then
\[
 |\sigma^2B(a\sigma)B(b\sigma)|
 \le\frac{(16\pi)^2}{M^2[1+(m\sigma)^2]} .
\]
The absolute logarithm in Eq.~\eqref{eq:scaled-cross}, including
its factor $1/4$, is at most $|\log|2z+1||$. Integrating the last
bound in $\sigma$ leaves a constant times
$|\log|2z+1||/(M^2mc)$.
To check its integrability, use cylindrical coordinates
$y=(z,y_\perp)$, $s=|y_\perp|^2$, so $dy=\pi\,dz\,ds$.
Triangle inequality gives $M\le m+1$ and $M\ge1/2$.
Where $m\ge1/4$, the bound is at most five times
$|\log|2z+1||/(M^3c)$, the absolute spatial integrand below.
Where $m<1/4$, either $|z|<1/4$ or $|z+1|<1/4$.
In these intervals $|\log|2z+1||\le4m$; also $c\ge\sqrt s$.
This bounds that part by $16s^{-1/2}$ on
$-2<z<1$, $0<s<1$, which is integrable. Absolute integrability
of the spatial row follows from the explicit integrations below
and also holds with $|\log|2z+1||$ inserted. Dominated convergence
therefore applies to Eq.~\eqref{eq:scaled-cross} first as
$\epsilon\downarrow0$ at fixed $\eta,\tau$, then as
$\eta=\tau\downarrow0$. Combining with
Eq.~\eqref{eq:frequency-cross} yields
\[
 I/2=-S_{0,0,0}/\pi .
\]

\paragraph{The wave product and the final spatial integral.}
The formulas below apply for positive lengths. The vanishing-length configurations have Lebesgue measure zero. The remaining $\sigma$ integral has a direct Parseval evaluation.
With the stated Fourier convention, $a^3B(a|k|)$ is the transform
of the indicator of the ball of radius $a$. The product integrated
over $k\in\mathbb R^3$, divided by $(2\pi)^3$, is the volume
of the overlap of concentric balls. Radial integration consequently
gives
\[
 \int_0^\infty\sigma^2B(a\sigma)B(b\sigma)d\sigma
       =\frac{8\pi^3}{3\max(a,b)^3}.
\]
This product is absolutely integrable for $a,b>0$, from the wave
bound above. Inserting it in Eq.~\eqref{eq:scaled-cross} gives
\[
 S_{0,0,0}=\frac{4\pi^3}{3}\int dy\int_0^1dv\,
 \frac{\log|2y_3+1|}{\max(|y|,|y+e_3|)^3|y+ve_3|}
       =\frac{4\pi^4}{3}H,
\]
where
\[
 H=\int_{\mathbb R}\!dz\int_0^1\!dv\int_0^\infty\!ds\,
 \frac{\log|2z+1|}
 {[\max(z^2,(z+1)^2)+s]^{3/2}[(z+v)^2+s]^{1/2}}.
\]
Hence $X=3I/(32\pi^5)=-H/(4\pi^2)$. The calculation following
this identification evaluates $H$ and yields the Onsager--Mittag--Stephen
constant in the energy convention of the present Hamiltonian.

\paragraph{The remaining scalar integral.}
Reflection $(z,v)\mapsto(-1-z,1-v)$ reduces this to twice the
integral over $z>-1/2$. Set $a=z+1$ and $b=|z+v|\le a$.
Differentiation of $\sqrt{(b^2+s)/(a^2+s)}$ gives the $s$ integral
$2/[a(a+b)]$, also valid at $a=b$ by direct integration.
With $t=2z+1$, integration of $1/(a+|z+v|)$ over $0<v<1$
gives $\log(4/(1+t))$ if $0<t<1$ (split at $v=-z$) and
$\log(1+1/t)$ if $t\ge1$. Consequently
\begin{align*}
 H/4={}&\int_0^1\frac{\log t}{1+t}\log\frac4{1+t}\,dt+
 \int_1^\infty\frac{\log t}{1+t}\log(1+1/t)\,dt\\
 ={}&\log4\int_0^1\frac{\log u}{1+u}\,du+
 \int_0^1\frac{-\log u}{u}\log(1+u)\,du
 =-\frac{\pi^2\log2}{6}+\frac34\zeta(3).
\end{align*}
In the second line set $t=1/u$ in the second integral. The sums of
absolute term integrals for the two power series are bounded by
$\zeta(2)$ and $\zeta(3)$, respectively. This proves
Eq.~\eqref{result} with the same spin and energy convention as the
two many-body estimates.

\paragraph{Conclusion of the proof of Theorem~\ref{thm:main}.}
By Proposition~\ref{prop:thermo-limit} (Appendix~\ref{app:completion}), the thermodynamic limit $e(r_s)$ exists and is finite for every $r_s>0$. Given $\varepsilon>0$, the lower bound of Proposition~\ref{prop:lower-admissibility} (Appendix~\ref{app:lower-match}) and the upper bound of Proposition~\ref{prop:upper-admissibility} (Appendix~\ref{app:upper-rates}) give respective thresholds $r_-$ and $r_+$ for $e_c-\ering$ relative to the common integral $X$, which equals Eq.~\eqref{result} by Sect.~\ref{sec:crossed-identification}. Taking $\min(r_-,r_+)$ yields Eq.~\eqref{bounds} for every $0<r_s<\min(r_-,r_+)$.
The argument identifies the limit of the residual relative to the
full ring integral before expanding that integral at high density.

The full direct ring expression has the expansion $\ering=A\log r_s+B_{\rm ring}+o(1)$. Its constant contains both the long-wavelength part and a finite-momentum correction. With $\alpha=\bigl(4/(9\pi)\bigr)^{1/3}$,
\begin{align}
 B_{\rm ring}={}&A\!\left[\log\frac{4\alpha}{\pi}-\frac12\right]
 +\frac3{\pi^3}\int_0^\infty f(u)^2\log f(u)\,du\nonumber\\
 &+\frac14+\frac{-11/6-(8/3)\log2+2(\log2)^2}{\pi^2}
 =-0.07109947\ldots\ {\rm Ha}.
 \label{direct-constant}
\end{align}
Appendix~\ref{sec:ring-constant-proof} derives both contributions from Eq.~\eqref{ring}. The first line arises from the long-wavelength response. The second line corrects it for finite momentum transfer. Combining this expansion with Eq.~\eqref{bounds} gives
\[
 e_c(r_s)=A\log r_s-0.04692032\ {\rm Ha}+o(1)
\]
with $A$ in Hartree. Thus direct screening captures a growing fraction of the correlation energy as the gas is compressed, while the energy per electron still resolves an exchange contribution. The bounds are asymptotic; the density required for a specified numerical accuracy remains open.

\appendix
\section{Thermodynamic limit, Gaussian Coulomb splitting, and periodic sea reduction}
\label{app:thermo-limit}
This appendix proves the thermodynamic limit for neutral Dirichlet cubes (Appendix~\ref{app:completion}), proves the Gaussian Coulomb splitting and background-comparison estimate reused in the boundary warp of Sect.~\ref{sec:trial-embedding}, and establishes the Fourier projection and sea-energy continuum limits used in Sect.~\ref{sec:window} (Appendix~\ref{app:fourier-sea}). Formal-verification pointers for every result are collected in Appendix~\ref{app:verification}.

\subsection{Thermodynamic limit and Gaussian Coulomb splitting}
\label{app:completion}
\begin{proposition}[Existence of the thermodynamic limit]
\label{prop:thermo-limit}
For every fixed $r_s>0$ (equivalently $\rho=3/(4\pi r_s^3)>0$), the ground-state energy per electron $E_{N,L_N}/N$ of the neutral Dirichlet cube Hamiltonian~\eqref{hamiltonian} with $L_N=(N/\rho)^{1/3}$ converges as $N\to\infty$ along all positive even integers to a finite limit $e(r_s)\in\mathbb R$, which coincides with the thermodynamic limit for neutral Dirichlet balls of the same density.
\end{proposition}

The existence of the thermodynamic limit for jellium goes back to Lieb and Narnhofer~\cite{liebnarnhofer}; see also~\cite{llsueg} for the distinction between fixed-background jellium and the constant-density uniform electron gas. Because we need the canonical $S_z=0$ Dirichlet-cube limit along all positive even $N$, we give a direct proof below.

For finite nonnegative Borel measures $a,b$ on $\mathbb R^3$ with bounded densities, write $D(a,b):=\iint|x-y|^{-1}\,da(x)\,db(y)$ and define the Coulomb field energy $\mathcal F(a,b):=D(a-b,a-b)\ge0$. We first prove a Gaussian-split electrostatic stability and background-comparison estimate (cf.~\cite{liebnarnhofer,grasol}), which enters both the proof of Proposition~\ref{prop:thermo-limit} and the boundary warp in Sect.~\ref{sec:trial-embedding}.

\begin{lemma}[Gaussian Coulomb splitting, stability, and background comparison]
\label{lem:bg-change}
Let $\psi$ be a normalized $N$-electron state and let $a,b$ be finite nonnegative measures on $\mathbb R^3$, each having density at most $d\ge0$ and total mass at most $N$. Then:
\begin{enumerate}
\item[(i)] \emph{(Electrostatic stability.)} For every $U>0$, the electrostatic energy obeys
\[
 V(\psi,b)\ge -N\Bigl(\frac{U}{\sqrt\pi}+\frac{\pi d}{U^2}\Bigr);
\]
in particular, setting $U=1$ gives $V(\psi,b)\ge -C_{\rm stab}(d)N$ with $C_{\rm stab}(d):=\pi^{-1/2}+\pi d$.
\item[(ii)] \emph{(Background comparison.)} For every $U,\delta>0$,
\begin{equation}
 H(\psi,b)\le(1+\delta)H(\psi,a)
 +\tfrac12(1+\delta^{-1})\mathcal F(a,b)
 +N\Bigl[\Bigl(\frac32+\delta\Bigr)\frac{\pi d}{U^2}+\frac{\delta U}{\sqrt\pi}\Bigr].
 \label{eq:bg-change}
\end{equation}
\end{enumerate}
\end{lemma}
\begin{proof}
Split $|z|^{-1}=g_U(z)+s_U(z)$, where $g_U(z)=\operatorname{erf}(U|z|)/|z|=2\pi^{-1/2}\int_0^U e^{-u^2|z|^2}\,du$ and $s_U(z)=\operatorname{erfc}(U|z|)/|z|\ge0$. Then $g_U(0)=2U/\sqrt\pi$, $\widehat{g_U}(q)=4\pi|q|^{-2}e^{-|q|^2/(4U^2)}\in[0,4\pi/|q|^2]$, and a direct integration in spherical coordinates (exchanging the $r$ and $u$ integrals) gives $\int_{\mathbb R^3}s_U(z)\,dz=\pi/U^2$. Hence $\mathcal F_U(\mu,\nu):=D_{g_U}(\mu-\nu,\mu-\nu)$ is a nonnegative quadratic form obeying $\mathcal F_U(a,b)\le\mathcal F(a,b)$ and the weighted triangle inequality $\mathcal F_U(\mu,b)\le(1+\delta)\mathcal F_U(\mu,a)+(1+\delta^{-1})\mathcal F_U(a,b)$.

For any distinct electron configuration $X=(x_1,\dots,x_N)$ with empirical measure $\mu_X=\sum_{i=1}^N\delta_{x_i}$, write $S_U(X):=\sum_{i<j}s_U(x_i-x_j)\ge0$ and $P(X,b):=S_U(X)+\tfrac12\mathcal F_U(\mu_X,b)-NU/\sqrt\pi$. Adding and subtracting the diagonal $g_U(0)=2U/\sqrt\pi$ decomposes the point electrostatic energy as
\[
 V(X;b)=P(X,b)-\sum_{i=1}^N(s_U*b)(x_i)+\tfrac12 D_{s_U}(b,b).
\]
Since $b$ has density at most $d$ and mass at most $N$, $0\le(s_U*b)(x_i)\le\pi d/U^2$ and $0\le D_{s_U}(b,b)\le N\pi d/U^2$. Hence
\[
 P(X,a)-N\frac{\pi d}{U^2}\le V(X;a),\qquad
 V(X;b)\le P(X,b)+\frac12 N\frac{\pi d}{U^2}.
\]
Dropping $S_U(X)+\tfrac12\mathcal F_U(\mu_X,b)\ge0$ in the first inequality and integrating against the Born measure $|\psi|^2\,dx$ (where collisions have measure zero) gives (i). For (ii), insert the weighted triangle inequality for $\mathcal F_U$ into the upper bound for $V(X;b)$ and eliminate $\tfrac12\mathcal F_U(\mu_X,a)$ using the lower bound for $V(X;a)$; dropping $-\delta S_U(X)\le0$, replacing $\mathcal F_U(a,b)$ by $\mathcal F(a,b)$, integrating against $|\psi|^2\,dx$, and adding $K(\psi)\le(1+\delta)K(\psi)$ yields Eq.~\eqref{eq:bg-change}.
\end{proof}

\begin{proof}[Proof of Proposition~\ref{prop:thermo-limit}]
Fix $\rho>0$. For $S\in\{\mathrm{cube},\mathrm{ball}\}$ and $n\in\mathbb N$ ($N=2n$), let $\Omega_n(S)\subset\mathbb R^3$ be the centered open cube $(-R,R)^3$ or open ball $B(0,R)$ of volume $N/\rho$, where $R=R_S(\rho,n)$ denotes its half-side or radius, and let $e_n(S)$ be the canonical $S_z=0$ Dirichlet ground-state energy per electron on $\Omega_n(S)$ with uniform background $\rho\,\mathbf1_{\Omega_n(S)}$. By translation invariance, $e_n(\mathrm{cube})=E_{2n,L_{2n}}/(2n)$. We organize the proof into four steps.

\smallskip\noindent\emph{Step 1 (Multi-scale ball packing).}
Let $\mathcal G\subset[1,\infty)$ be an unbounded set of allowed ball radii and let $\xi\in(0,1)$. We claim that there exists $R_*=R_*(\mathcal G,\xi)\ge1$ with the following property. Let $T$ be any closed cube or ball of size $R_T\ge R_*$ (half-side for a cube, radius for a ball), and let $\mathcal S$ be an optional seed of at most one closed cube or ball $D_0\subset T$ of size $R_{D_0}\ge R_*$. Then $\mathcal S$ extends to a finite pairwise disjoint packing $\mathcal P\supseteq\mathcal S$ inside $T$ whose added tiles $\mathcal P\setminus\mathcal S$ are closed balls with radii in $\mathcal G$ and whose uncovered volume $U:=|T|-\sum_{D\in\mathcal P}|D|$ satisfies $U\le\xi|T|$.

To see this, suppose at a given stage we have a finite disjoint family $\mathcal P_j\subset T$ of uncovered volume $U_j$ and pick a new radius $r>0$ with $r\le\eta R_T$ and $r\le\eta R_D$ for all $D\in\mathcal P_j$, where $\eta\in(0,1]$. Let $A_r$ be the set of points in $T$ at distance strictly greater than $r$ from $\partial T$ and from every $D\in\mathcal P_j$. Shrinking $T$ by $r$ removes volume at most $[1-(1-\eta)^3]|T|\le 3\eta|T|$, while enlarging each $D\in\mathcal P_j$ by $r$ (contained in its concentric dilation by $1+r/R_D$) adds volume at most $[(1+\eta)^3-1]|D|\le 7\eta|D|$. Since $\sum_{D\in\mathcal P_j}|D|\le|T|$, we obtain
\[
 |A_r|\ge U_j-10\eta|T|.
\]
Choose a maximal finite family of pairwise disjoint closed balls of radius $r$ with centers in $A_r$ (finiteness follows from boundedness of $T$). By maximality, every point of $A_r$ lies within distance $2r$ of a selected center, so the concentric $2r$-balls cover $A_r$; comparing volumes gives total newly covered volume at least $|A_r|/8$. Thus $U_{j+1}\le\frac78 U_j+\frac{10}{8}\eta|T|$. Iterating $k$ scales yields $U_k\le(\frac78)^k|T|+10\eta|T|$. Choose $k$ with $(\frac78)^k\le\xi/2$ and $\eta\le\xi/20$. Since $\mathcal G$ is unbounded, pick $r_1<\dots<r_k$ in $\mathcal G$ recursively with $r_{j+1}\ge r_j/\eta$, set $R_*:=r_k/\eta$, and pack in decreasing order $r_k,\dots,r_1$; the scale condition holds at each step and yields $U_k\le\xi|T|$.

\smallskip\noindent\emph{Step 2 (Tile contraction, randomized filler pairs, and $SO(3)$ ball joining).}
Let $T=\overline{\Omega_n(S)}$ ($R_T\ge1$) and let $\mathcal P\supseteq\mathcal S$ be a finite disjoint packing inside $T$ whose tiles $D\in\mathcal P$ are neutral ($N_D=\rho|D|$ even), have radii $R_D\ge1$, and are all balls except possibly a single seed $D_0\in\mathcal S$. Suppose each $D\in\mathcal P$ carries a normalized $S_z=0$ Dirichlet trial state $\varphi_D$ of energy $H(\varphi_D,b_D)\le v_D N_D\le M N_D$, where $M\ge0$ is uniform. Fix a clearance $h\in(0,1/2]$.

First, contract each tile $D\in\mathcal P$ (both $\varphi_D$ and $b_D=\rho\,\mathbf1_D$) about its center by $s_D:=1-h/R_D\in[1/2,1]$. The contracted support lies inside $D$ at distance at least $h$ from $\partial D$, and its background $b_{D,s}$ has density $\rho s_D^{-3}\le8\rho$. Writing $H(\varphi_{D,s},b_{D,s})=s_D^{-2}K+s_D^{-1}V=H+(s_D^{-2}-1)H-(s_D^{-2}-s_D^{-1})V$, noting $0\le s_D^{-2}-1,s_D^{-2}-s_D^{-1}\le C(1-s_D)\le Ch$ for $s_D\in[1/2,1]$, and using Lemma~\ref{lem:bg-change}(i) ($V\ge-C_{\rm stab}(\rho)N_D$) gives
\[
 H(\varphi_{D,s},b_{D,s})\le v_D N_D+Ch\bigl[M+C_{\rm stab}(\rho)\bigr]N_D.
\]

Next, let $S_{\rm free}:=T\setminus\bigcup_{D\in\mathcal P}D$ carry the remaining background $b_f:=\rho\,\mathbf1_{S_{\rm free}}$ of mass $2m:=N-\sum_{D\in\mathcal P}N_D=\rho U$ ($m\in\mathbb Z_{\ge0}$). Because every contracted tile lies at distance $\ge h$ from $\partial D$, the $h$-neighborhood of $S_{\rm free}$ is disjoint from every contracted tile support and, in particular, lies strictly outside every contracted ball $B(c_D,R_D-h)$. If $m>0$, set $\nu:=b_f/(2m)$ (density $d\le\rho/(2m)$) and sample $X_1,\dots,X_m$ independently from $\nu$ (distinct almost surely). Around each $X_i$ place a normalized smooth radial opposite-spin singlet pair supported in $B(X_i,r_i)$, dilated from a fixed unit-ball smooth radial singlet packet of finite energy $C_P$, with radii $r_i\in(0,h]$ defined by
\[
 r_i^{-2}:=h^{-2}+9\sum_{j\ne i}\frac{\mathbf1_{|X_i-X_j|<3h}}{|X_i-X_j|^2}.
\]
Then $r_i\le h$ and $r_i\le|X_i-X_j|/3$ whenever $|X_i-X_j|<3h$, so the balls $B(X_i,r_i)$ are pairwise disjoint and contained in the $h$-neighborhood of $S_{\rm free}$. By dilation ($r_i^{-1}\le1+r_i^{-2}$) and $md\le\rho$, the packet self-energies obey
\[
 \mathbb E\sum_{i=1}^m C_P(1+r_i^{-2})
 \le C_P m\Bigl(1+h^{-2}+9\rho\int_{|z|<3h}\frac{dz}{|z|^2}\Bigr)
 =C_P m(1+h^{-2}+108\pi\rho h).
\]
Let $q$ be the electrostatic potential of the contracted seed (if present; $q\equiv0$ otherwise), with signed charge $u_0-a_0$. By spherical symmetry and Newton's theorem, each radial pair acts on any charge outside $B(X_i,r_i)$ as a point charge of strength $2$ at $X_i$. Its interaction with the seed is $2q(X_i)$, with expectation $2m\int q\,d\nu=D(u_0,b_f)-D(a_0,b_f)$, cancelling the cross energy between the seed and $b_f$ identically. Mutual pair repulsion $\sum_{i<j}4|X_i-X_j|^{-1}$ has expectation $2m(m-1)D(\nu,\nu)$. For the attraction of the $i$-th pair (density $u_i$) to $b_f$, dropping the negative contribution from $|y-X_i|<r_i$ and applying Newton's theorem outside $B(X_i,r_i)$ yields
\[
 -D(u_i,b_f)
 \le -2\int_{|y-X_i|\ge r_i}\frac{db_f(y)}{|X_i-y|}
 \le -2\int_{\mathbb R^3}\frac{db_f(y)}{|X_i-y|}+2\rho\int_{|z|<h}\frac{dz}{|z|}
 =-4m\int\frac{d\nu(y)}{|X_i-y|}+4\pi\rho h^2,
\]
whose sum has expectation at most $-4m^2D(\nu,\nu)+4\pi\rho h^2 m$. Adding $\frac12 D(b_f,b_f)=2m^2D(\nu,\nu)$ leaves the nonpositive coefficient $[2m(m-1)-4m^2+2m^2]D(\nu,\nu)=-2mD(\nu,\nu)\le0$. Selecting a deterministic realization whose total cost is at most its expectation joins the filler pairs and $b_f$ to the contracted seed with additional energy at most $F(h,\rho)\,m$, where $F(h,\rho)\lesssim 1+h^{-2}+\rho h+\rho h^2<\infty$ depends only on $h$ and $\rho$ (the case $m=0$ adds nothing).

Finally, when two antisymmetric states $\varphi_1,\varphi_2$ with one-body densities $u_1,u_2$ and backgrounds $b_1,b_2$ have disjoint supports, their antisymmetrized product adds their kinetic energies and contributes electrostatic cross energy $D(u_1,u_2)-D(u_1,b_2)-D(b_1,u_2)+D(b_1,b_2)$ (with no cross exchange). If the second piece is a contracted neutral ball $B(c,R_D-h)$, rotating $\varphi_2$ by $O\in SO(3)$ about $c$ preserves its internal energy, while for $y\notin B(c,R_D-h)$ and $z\in B(c,R_D-h)$,
\[
 \int_{SO(3)}\frac{dO}{|y-c-O(z-c)|}=\frac{1}{|y-c|},
\]
matching the exterior potential of $b_{D,s}$ by Newton's theorem. Thus the $SO(3)$-average of the cross energy vanishes, and some orientation gives nonpositive cross energy. Starting from the contracted seed plus filler and adjoining the contracted balls of $\mathcal P\setminus\mathcal S$ sequentially (each time all previously assembled charge lies strictly outside the new contracted ball) yields a normalized $S_z=0$ state $\varphi_{\rm pack}$ for $b_{\rm pack}:=b_f+\sum_{D\in\mathcal P}b_{D,s}$ (density $\le8\rho$), supported in $(1+h/R_T)T$, with
\[
 H(\varphi_{\rm pack},b_{\rm pack})
 \le\sum_{D\in\mathcal P}v_D N_D+F(h,\rho)m+Ch\bigl[M+C_{\rm stab}(\rho)\bigr]N.
\]

\smallskip\noindent\emph{Step 3 (Compression field, outer contraction, and variational packing bound).}
Next we compare $b_{\rm pack}$ with $b_{\rm unif}:=\rho\,\mathbf1_T$ and localize inside $T^\circ$. In $b_{\rm pack}-b_{\rm unif}=\sum_{D\in\mathcal P}(b_{D,s}-b_D)$, the free background $b_f$ cancels. Because at most one tile is non-spherical and every spherical difference $b_{D,s}-b_D$ has zero exterior potential by Newton's theorem, all cross terms in $\mathcal F(b_{\rm pack},b_{\rm unif})$ vanish: $\mathcal F(b_{\rm pack},b_{\rm unif})=\sum_{D\in\mathcal P}\mathcal F(b_{D,s},b_D)$. For a centered cube or ball $D$ of radius $R\ge1$ and $s=1-h/R\in[1/2,1]$, set $\mu_u(x):=\rho u^{-3}\mathbf1_{uD}(x)$ for $u\in[s,1]$. Distributional differentiation gives $\partial_u\mu_u=-\nabla\cdot j_u$ with $j_u(x):=\mu_u(x)\,x/u$, so $b_{D,s}-b_D=\nabla\cdot J$ where $J:=\int_s^1 j_u\,du$. In Fourier space, $|q|^{-2}|q\cdot\widehat J(q)|^2\le|\widehat J(q)|^2$, so Plancherel yields $\mathcal F(b_{D,s},b_D)\le4\pi\|J\|_2^2$. Since $u\ge1/2$ and $|y|^2\le3R^2$ on $D$, changing variables $x=uy$ gives $\|j_u\|_2^2=\rho^2 u^{-3}\int_D|y|^2\,dy\le24\rho^2 R^2|D|$; by Minkowski's inequality, $\|J\|_2\le\sqrt{24}\,\rho R(1-s)|D|^{1/2}=\sqrt{24}\,\rho h|D|^{1/2}$, whence
\[
 \mathcal F(b_{D,s},b_D)\le 96\pi\rho^2 h^2|D|,\qquad
 \mathcal F(b_{\rm pack},b_{\rm unif})\le 96\pi\rho^2 h^2|T|=96\pi\rho h^2 N.
\]

Contract $\varphi_{\rm pack}$ and $b_{\rm pack}$ about the origin by $s_o:=R_T/(R_T+2h)\in[1/2,1]$. Since $s_o(1+h/R_T)=(R_T+h)/(R_T+2h)<1$, the contracted state $\varphi_o$ is compactly supported in $T^\circ$ (admissible for Dirichlet boundary conditions), and its background $a_o$ has density at most $64\rho$. By the quadratic triangle inequality for $\mathcal F$, scaling $\mathcal F(a_o,b_{\rm unif,s_o})=s_o^{-1}\mathcal F(b_{\rm pack},b_{\rm unif})\le2\mathcal F(b_{\rm pack},b_{\rm unif})$, and the same continuity-equation bound on $b_{\rm unif,s_o}-b_{\rm unif}$ (with $R_T(1-s_o)\le2h$), we have $\mathcal F(a_o,b_{\rm unif})\le C\rho h^2 N$.

Fix a cap $B>0$ and assume $F(h,\rho)m\le BN$, so that $H(\varphi_{\rm pack},b_{\rm pack})\le M'N$ with $M':=M+B+C[M+C_{\rm stab}(\rho)]$. Since $1-s_o\le2h$ and $b_{\rm pack}$ has density $\le8\rho$, the scaling estimate of Step~2 yields $H(\varphi_o,a_o)\le H(\varphi_{\rm pack},b_{\rm pack})+Ch[M'+C_{\rm stab}(8\rho)]N$. Applying Lemma~\ref{lem:bg-change}(ii) with $a=a_o$, $b=b_{\rm unif}$, $d=64\rho$, and the choice $h=t^4\in(0,1/2]$, $\delta=t^2$, $U=t^{-1}$ ($t\in(0,2^{-1/4}]$) gives the variational packing bound
\begin{equation}
 e_n(S)N\le H(\varphi_o,b_{\rm unif})
 \le\sum_{D\in\mathcal P}v_D N_D+F(t^4,\rho)m+\mathcal E(t,\rho,M,B)\,N,
 \label{eq:packing-variational}
\end{equation}
where $\mathcal E(t,\rho,M,B)\le C\bigl(t^2[M'+C_{\rm stab}(8\rho)]+\rho t^6+\rho t^2+t\bigr)\to0$ as $t\downarrow0$ for fixed $\rho,M,B$.

\smallskip\noindent\emph{Step 4 (Finiteness and convergence along all positive even $N$).}
For $S\in\{\mathrm{ball},\mathrm{cube}\}$, Lemma~\ref{lem:bg-change}(i) gives $e_n(S)\ge-C_{\rm stab}(\rho)$ for every $n\ge1$. Conversely, for all $n$ with $R_S(\rho,n)\ge1$, applying Eq.~\eqref{eq:packing-variational} with $\mathcal P=\emptyset$ ($m=N/2$), $t=1/2$, $M=0$, and $B=F(1/16,\rho)$ yields a uniform upper bound $e_n(S)\le K(\rho)<\infty$. Hence $b_*(\rho):=\liminf_{n\to\infty}e_n(\mathrm{ball})$ is finite.

Next, fix $A>b_*(\rho)$, $M\ge\max(0,A)$, and $\epsilon>0$. Then the set $\mathcal G(\rho,A)$ of radii $R\ge1$ of neutral balls admitting a trial state of energy $\le A N_D$ is unbounded. Choose $t\in(0,2^{-1/4}]$ so that $\mathcal E(t,\rho,M,1)\le\epsilon/2$, and then choose $\xi\in(0,1)$ so that $F(t^4,\rho)\xi\le1$ and $(F(t^4,\rho)+2|A|)\xi\le\epsilon/2$. Let $R_*=R_*(\mathcal G(\rho,A),\xi)$ from Step~1. For any neutral $T=\overline{\Omega_n(S)}$ of radius $R_T\ge R_*$ and optional neutral seed $\mathcal S\subset T$ of radius $\ge R_*$ with trial energy $\le v_w N_w\le M N_w$, Step~1 provides a packing $\mathcal P\supseteq\mathcal S$ with $m\le\frac12\xi N\le\xi N$ (so $F(t^4,\rho)m\le N$, verifying $B=1$) and $\sum_{D\in\mathcal P\setminus\mathcal S}N_D=N-2m-\sum_{w\in\mathcal S}N_w$. Setting $v_D=A$ for $D\in\mathcal P\setminus\mathcal S$ in Eq.~\eqref{eq:packing-variational} gives the completion bound
\begin{equation}
 e_n(S)N\le AN+\sum_{w\in\mathcal S}(v_w-A)N_w+\epsilon N.
 \label{eq:completion-bound}
\end{equation}

Applying Eq.~\eqref{eq:completion-bound} with $\mathcal S=\emptyset$ and $A=b_*(\rho)+\epsilon$ gives $\limsup_{n\to\infty}e_n(S)\le b_*(\rho)+2\epsilon$ for $S\in\{\mathrm{ball},\mathrm{cube}\}$; sending $\epsilon\downarrow0$ yields $\lim_{n\to\infty}e_n(\mathrm{ball})=b_*(\rho)$ and $\limsup_{n\to\infty}e_n(\mathrm{cube})\le b_*(\rho)$. Finally, for any $b<b_*(\rho)$, set $\eta:=(b_*(\rho)-b)/256>0$, $A:=b_*(\rho)+\eta$, and $M:=\max(0,K(\rho)+\eta,A)$. Whenever $n$ is large enough that $R_{\mathrm{cube}}(\rho,n)\ge\max(1,R_*)$, the neutral $2n$-electron cube of half-side $r$ fits strictly inside the concentric neutral $64(2n)$-electron ball of radius $R$, since $\frac{4\pi}{3}R^3=64\cdot 8r^3$ and $\frac{4\pi}{3}<8$ imply $R>4r>\sqrt3\,r$. Using a cube trial state of energy $\le(e_n(\mathrm{cube})+\eta)\cdot 2n\le M\cdot 2n$ as the single seed $\mathcal S$ in Eq.~\eqref{eq:completion-bound} for the $64n$-ball (with $\epsilon=\eta$) gives
\[
 64\,e_{64n}(\mathrm{ball})\le 64A+\bigl(e_n(\mathrm{cube})+\eta-A\bigr)+64\eta.
\]
For all sufficiently large $n$ we also have $e_{64n}(\mathrm{ball})>b_*(\rho)-\eta$, whence $e_n(\mathrm{cube})>b_*(\rho)-192\eta>b$. Thus $\liminf_{n\to\infty}e_n(\mathrm{cube})\ge b_*(\rho)$, completing the proof with $e(r_s):=b_*(\rho)$.
\end{proof}

\subsection{Fourier projection, periodic pair comparison, and sea-energy continuum limits}
\label{app:fourier-sea}
This subsection proves the passage from a uniform finite-window operator lower bound to the Dirichlet bulk energy and establishes the lattice-to-continuum limits and Gaussian cutoff bounds for the Fermi sea used in Sect.~\ref{sec:window}.

\begin{lemma}[Fourier projection and Dirichlet bulk passage]
\label{lem:fourier-projection}
Fix $r_s>0$ (with $k=\kF$, $g=k^{-1}$, $c=g/(2\pi)^3$, $\rho_*=1/(3\pi^2)$), Gaussian band endpoints $0<m<B$, and padding ratio $0<\alpha<1$. For each $n\ge1$ set $N=2n$, $U=kL_n$ ($N/U^3=\rho_*$), $P=U/\alpha$, and $h_n=2\pi/P$, so that $N h_n^3=\nu_\alpha:=\frac{8\pi}{3}\alpha^3$. Suppose that for a real number $a_n$, the finite-window inequality~\eqref{eq:window-bound} holds on an enlarged basis for every finite momentum support $P_0$ and finite transfer set $\Gamma\supseteq P_0-P_0$. Then
\begin{equation}
 \frac{E_{N,L_n}}{N}\ge k^2\Bigl(\frac{a_n}{\nu_\alpha}-\frac{gN r_P}{2}
 +g\rho_*\Bigl[-\frac{\pi}{m^2}+\frac{Y_U}{2}\Bigr]\Bigr)-\frac{mk}{\sqrt\pi},
 \label{eq:finite-bulk-pass}
\end{equation}
where $r_P\le C_{m,B,\alpha}\exp[-m^2(1-\alpha)^2 P^2/2]$ ($P\ge1$) bounds the periodic-image sum of $U_{mB}$ and $Y_U=U^{-6}\iint_{[0,U]^6}U_{mB}(x-y)\,dx\,dy$. In particular, if $a_n\to a(\alpha)$ as $n\to\infty$, then Eq.~\eqref{eq:bulk-pass} holds.
\end{lemma}
\begin{proof}
Let $\psi$ be any smooth compactly supported normalized state on the unit cube, and let $\phi$ be its dilation to $[0,\alpha P]^3\subset[0,P]^3$. Projecting all one-particle labels of $\phi$ onto a finite momentum set $P_0\subset\mathbb Z^3$ preserves spin-wise antisymmetry and decreases kinetic energy (a sub-sum of nonnegative Fourier terms); passing from Fourier coefficients to exterior-algebra vectors multiplies the squared norm, kinetic form, and pair form by the same factor $(n!)^2$, which cancels from Eq.~\eqref{eq:window-bound}. Enlarging $\Gamma\supseteq P_0-P_0$ at fixed $P_0$ sums the periodic Gaussian band potential $W^{\rm per}$ (bounded at fixed $n,m,B,P$), and letting $P_0\uparrow\mathbb Z^3$ in $L^2$ gives $a_n\le h_n^3(K(\phi)/P^2+\frac12(2\pi)^3c\langle W^{\rm per}\rangle_\phi)$.

Undoing the dilation $x=Uy$ (with $U=\alpha P$ and $(2\pi)^3c=g$) gives $a_n/h_n^3\le K(\psi)/U^2+\frac{g}{2}(w+N^2 r_P)$, where $w$ is the unperiodized band pair expectation and $r_P$ bounds the sum over nonzero periodic images $j\in\mathbb Z^3\setminus\{0\}$ (each at distance at least $(1-\alpha)P|j|$). Writing $U_{a,b}(x):=2\pi^{-1/2}\int_a^b e^{-t^2|x|^2}\,dt$ for $0\le a<b\le\infty$, we have $U_{mB}(x)\le 2\pi^{-1/2}(B-m)e^{-m^2(1-\alpha)^2 P^2|j|^2}$ on the $j$-th image; using $|j|^2\ge\frac12+\frac12|j|^2$ for $|j|\ge1$ and $P\ge1$ yields $r_P\le C_{m,B,\alpha}\exp[-m^2(1-\alpha)^2 P^2/2]$. Splitting $|x|^{-1}=U_{0,m}(x)+U_{mB}(x)+U_{B,\infty}(x)$, we drop the nonnegative short-range pair and background self-energies of $U_{B,\infty}$, apply the positive-definite Gaussian completion of Lemma~\ref{lem:bg-change} to $U_{0,m}$ (paying the electron diagonal subtraction $-Nmk/\sqrt\pi$), extend the positive short-range attraction integral of $U_{m,\infty}$ to $\mathbb R^3$ (yielding $\pi/m^2$ per unit density), and retain the band self-energy $Y_U$. Dividing by $N$ with $N h_n^3=\nu_\alpha$ and $N/U^3=\rho_*$ yields Eq.~\eqref{eq:finite-bulk-pass}. Sending $n\to\infty$ at fixed $\alpha<1$, $N r_P\to0$ exponentially while $Y_U\to V_{mB}(0)$ by dominated convergence (Sect.~\ref{sec:window}), giving Eq.~\eqref{eq:bulk-pass}.
\end{proof}

For $h>0$, let $\mathcal B_h:=\{p\in\mathbb Z^3:|hp|\le1\}$ be the lattice Fermi ball per spin, $N_F(h):=2|\mathcal B_h|$ the two-spin sea cardinality, $T_F(h):=\sum_{p\in\mathcal B_h}|hp|^2$ the two-spin dimensionless sea kinetic energy, and
\[
 I_{mB,h}:=h^6\sum_{\substack{p,q\in\mathbb Z^3\\|hp|\le1,\;|h(p-q)|\le1}} c V_{mB}(hq).
\]
Let $\mathrm{round}_h(x):=h\lfloor x/h\rfloor\in h\mathbb Z^3$ coordinatewise.

\begin{lemma}[Lattice-ball Riemann sums and sea-polynomial limit]
\label{lem:sea-limits}
Fix $0<m\le b_{\rm low}\le U_{\rm hi}\le B$, $c\ge0$, and $\sigma_{\rm shell}\in\mathbb R$.
\begin{enumerate}
\item[(i)] As $h\downarrow0$,
\begin{align*}
 h^3 N_F(h)&\to \nu:=\frac{8\pi}{3},\qquad
 h^3 T_F(h)\to\frac{4\pi}{5},\\
 I_{mB,h}&\to I_{mB}:=\iint_{|p|\le1,\;|p-q|\le1} c V_{mB}(q)\,dp\,dq.
\end{align*}
\item[(ii)] For any fixed $\alpha>0$ and sequence $h_n\downarrow0$ with $(2n)h_n^3=\nu_\alpha$, the discrete sea energy
\begin{align*}
 P_{2,h_n}(2n):={}&h_n^3 T_F(h_n)+\tfrac12\bigl(\nu_\alpha-h_n^3 N_F(h_n)\bigr)
 +\tfrac12 c V_{mb_{\rm low}}(0)\bigl(\nu_\alpha^2-h_n^3(\nu_\alpha-h_n^3 N_F(h_n))\bigr)\\
 &+\tfrac12 c V_{b_{\rm low}B}(0)\bigl(h_n^3 N_F(h_n)\bigr)^2
 -I_{mB,h_n}\\
 &+\bigl(c V_{b_{\rm low}U_{\rm hi}}(0)\,h_n^3 N_F(h_n)-\sigma_{\rm shell}\bigr)\bigl(\nu_\alpha-h_n^3 N_F(h_n)\bigr)
\end{align*}
converges as $n\to\infty$ to the polynomial $P_2(\nu_\alpha)$ displayed in Sect.~\ref{sec:window}.
\end{enumerate}
\end{lemma}
\begin{proof}
(i) For any continuous $f:\mathbb R^3\to\mathbb R$, writing $h^3\sum_{p\in\mathcal B_h}f(hp)=\int_{\mathbb R^3}(\mathbf1_{|y|\le1}f)(\mathrm{round}_h(x))\,dx$, the integrand converges almost everywhere (outside the measure-zero sphere $|x|=1$) and is uniformly bounded (by $2$ for $f\equiv2$ and by $1$ for $f(x)=|x|^2$) with support in $\{|x|\le2\}$ for $h\le1/2$. Dominated convergence gives $h^3\sum_{p\in\mathcal B_h}f(hp)\to\int_{|x|\le1}f(x)\,dx$; taking $f\equiv2$ and $f(x)=|x|^2$ yields the limits for $h^3 N_F(h)$ and $h^3 T_F(h)$. Likewise, writing $I_{mB,h}$ as a step-function integral over $\mathbb R^6$ with $\mathrm{round}_h$, the integrand is nonnegative, continuous outside the measure-zero hyper-cylinders $|p|=1$ and $|p-q|=1$, and uniformly dominated for $h\le1$ by $c(\pi/m^2)\mathbf1_{\max(\|p\|_\infty,\|q\|_\infty)\le3}\in L^1(\mathbb R^6)$ (since $0\le V_{mB}(q)\le V_{mB}(0)\le\pi/m^2$). Dominated convergence gives $I_{mB,h}\to I_{mB}$. Part (ii) follows directly from (i) and $h_n^3\to0$.
\end{proof}

\begin{lemma}[Physical sea subtraction and Gaussian exchange cutoff bound]
\label{lem:sea-physical}
Let $r_s>0$, $k=\kF$, $g=k^{-1}$, $c=g/(2\pi)^3$, $\rho_*=1/(3\pi^2)$, $\nu=8\pi/3$, and $0<m\le b_{\rm low}\le U_{\rm hi}\le B$. Then at $\nu_\alpha=\nu$,
\begin{equation}
 k^2\Bigl(\frac{P_2(\nu)}{\nu}+g\rho_*\Bigl[-\frac{\pi}{m^2}+\frac{V_{mB}(0)}{2}\Bigr]\Bigr)-\frac{mk}{\sqrt\pi}
 \ge e_{\rm FS}(r_s)-\frac{k}{3\pi B^2}-\frac{3km^2}{2\pi}.
 \label{eq:sea-physical-bound}
\end{equation}
\end{lemma}
\begin{proof}
At $\nu_\alpha=\nu$, $P_2(\nu)=\frac{4\pi}{5}+\frac{cV_{mB}(0)}{2}\nu^2-I_{mB}$. Using $(4\pi/5)/\nu=3/10$, $c\nu=g\rho_*$, and $V_{mB}(0)=\pi(m^{-2}-B^{-2})$, the kinetic and zero-mode terms combine directly into $\frac{3}{10}k^2-\frac{k}{3\pi B^2}$ (cancelling $m^{-2}$ identically).

For fixed $q\in\mathbb R^3$ with $r=|q|>0$, the intersection lens $\{p:|p|\le1,\,|p-q|\le1\}$ has volume $\frac{4\pi}{3}\omega(r)$, where $\omega(r):=(1-\frac{3r}{4}+\frac{r^3}{16})\mathbf1_{[0,2]}(r)$ satisfies $0\le\omega(r)\le1$, $1-\omega(r)\le\frac34 r$ for all $r\ge0$, and $\int_0^\infty\omega(r)\,dr=\frac34$. Using $V_{mB}(q)\le\frac{4\pi}{r^2}(1-e^{-r^2/(4m^2)})$ and integrating in spherical coordinates gives
\[
 \frac{k^2}{\nu}I_{mB}
 \le\frac{k}{\pi}\int_0^\infty\bigl(1-e^{-r^2/(4m^2)}\bigr)\omega(r)\,dr
 =\frac{k}{\pi}\Bigl(\frac34-\int_0^\infty e^{-r^2/(4m^2)}\omega(r)\,dr\Bigr).
\]
Since $\int_0^\infty e^{-r^2/(4m^2)}\,dr=m\sqrt\pi$ and $1-\omega(r)\le\frac34 r$,
\[
 m\sqrt\pi-\int_0^\infty e^{-r^2/(4m^2)}\omega(r)\,dr
 \le\frac34\int_0^\infty r e^{-r^2/(4m^2)}\,dr=\frac{3}{2}m^2.
\]
Multiplying by $k/\pi$ yields $\frac{k^2}{\nu}I_{mB}+\frac{mk}{\sqrt\pi}\le\frac{3k}{4\pi}+\frac{3km^2}{2\pi}$, and subtracting from $\frac{3}{10}k^2-\frac{k}{3\pi B^2}$ gives Eq.~\eqref{eq:sea-physical-bound}.
\end{proof}

\section{Lower-bound operator and quadrature estimates}
\label{app:lower}
This appendix proves the operator inequalities, four-band Gaussian decomposition, mesh-to-continuum quadratures, direct-ring matching bounds, and high-density parameter admissibility underlying Sect.~\ref{sec:lower}. Throughout, $C$ denotes a generic positive constant independent of the momentum mesh $h$, the window size, and all cutoffs unless explicitly indicated; explicit conservative numerical values used in the companion Lean~4 archive are mapped in Appendix~\ref{app:verification}.

\subsection{Matrix Riccati identities and penalized screened currents}
\label{app:riccati}
We first establish the finite-dimensional matrix identities behind the soft screening comparison of Sects.~\ref{sec:window}--\ref{sec:explicit-joint} (cf.~\cite{bnpss} for the rank-one trace mechanism in the mean-field setting).

\begin{lemma}[Matrix Riccati equation, trace formula, and entry bounds]
\label{lem:riccati}
Let $J$ be a finite index set, $D=\operatorname{diag}(d_\alpha)_{\alpha\in J}$ with $d_\alpha>0$, and $u=(u_\alpha)_{\alpha\in J}\in\mathbb R^J$. Define
\[
 A:=D^2+2D^{1/2}uu^{\mathsf T}D^{1/2},\qquad
 S:=D^{-1/2}A^{1/2}D^{-1/2},\qquad
 K:=\tfrac12(S-I),
\]
together with the static susceptibility $\chi_0:=\sum_{\alpha\in J}u_\alpha^2/d_\alpha\ge0$, $a_\alpha:=(u_\alpha/d_\alpha)/(1+2\chi_0)$, and $z:=Sa\in\mathbb R^J$. Then:
\begin{enumerate}
\item[(i)] $S\ge I$ (hence $K$ is symmetric positive semidefinite), $SDS=D+2uu^{\mathsf T}$, $DK+KD+2KDK=uu^{\mathsf T}$, $S(Dz)=u$, and
\[
 \tfrac12-\sum_{\alpha\in J}d_\alpha z_\alpha^2=\frac{1}{2(1+2\chi_0)}.
\]
\item[(ii)] Writing $Z(\omega):=2\sum_{\alpha\in J}d_\alpha u_\alpha^2/(\omega^2+d_\alpha^2)$,
\[
 \operatorname{tr}(DK)=\tfrac12\sum_{\alpha\in J}u_\alpha^2
 +\frac{1}{2\pi}\int_0^\infty\bigl[\log\bigl(1+Z(\omega)\bigr)-Z(\omega)\bigr]\,d\omega.
\]
\item[(iii)] For any vectors $(X_\alpha)_{\alpha\in J}$ and $d$ in a real or complex Hilbert space, setting $F_\alpha:=(KX)_\alpha+z_\alpha d$,
\begin{equation}
 \tfrac12\Bigl\|\sum_{\alpha\in J}u_\alpha X_\alpha+d\Bigr\|^2
 =\sum_{\alpha\in J}d_\alpha\bigl(\operatorname{Re}\langle X_\alpha,F_\alpha\rangle+\|F_\alpha\|^2\bigr)
 +\frac{\|d\|^2}{2(1+2\chi_0)}.
 \label{eq:dressed-quadratic}
\end{equation}
\item[(iv)] If $d_\alpha\ge m_0>0$ for all $\alpha\in J$, then $|K_{\alpha\beta}|\le|u_\alpha||u_\beta|/(2m_0)$ for all $\alpha,\beta\in J$, and $|z_\alpha|\le 2|u_\alpha|/d_\alpha$ for all $\alpha\in J$.
\end{enumerate}
\end{lemma}
\begin{proof}
(i) Since $A\ge D^2>0$, $S$ is symmetric positive definite, and $D^{-1/2}DD^{-1/2}=I$ gives $SDS=D^{-1/2}AD^{-1/2}=D+2uu^{\mathsf T}$. Substituting $S=I+2K$ gives $DK+KD+2KDK=uu^{\mathsf T}$. If $\lambda>0$ is an eigenvalue of $S$ with eigenvector $v\ne0$, then $\lambda^2\langle v,Dv\rangle=\langle v,SDSv\rangle=\langle v,(D+2uu^{\mathsf T})v\rangle\ge\langle v,Dv\rangle$, so $\lambda\ge1$; thus $S\ge I$ and $K\ge0$. Next, $S(Dz)=SDSa=(D+2uu^{\mathsf T})a$, and since $u^{\mathsf T}a=\chi_0/(1+2\chi_0)$, the $\alpha$-th coordinate is $(1+2\chi_0)^{-1}u_\alpha+2u_\alpha\chi_0(1+2\chi_0)^{-1}=u_\alpha$. Taking the inner product of $z=Sa$ with $Dz$ gives $\langle z,Dz\rangle=\langle a,S(Dz)\rangle=\langle a,u\rangle=\chi_0/(1+2\chi_0)$, whence $\tfrac12-\langle z,Dz\rangle=[2(1+2\chi_0)]^{-1}$.

(ii) Let $\nu_\alpha>0$ be the eigenvalues of $A^{1/2}$. By cyclic invariance of the trace, $\operatorname{tr}(DS)=\operatorname{tr}(A^{1/2})=\sum_\alpha\nu_\alpha$, so $\operatorname{tr}(DK)=\tfrac12\sum_\alpha(\nu_\alpha-d_\alpha)$. For every $\omega>0$, Sylvester's rank-one determinant identity yields
\[
 \det(\omega^2 I+A)=\det(\omega^2 I+D^2)\bigl(1+Z(\omega)\bigr),
\]
and therefore $\log(1+Z(\omega))=\sum_\alpha[\log(1+\nu_\alpha^2/\omega^2)-\log(1+d_\alpha^2/\omega^2)]$. Integrating over $\omega\in(0,\infty)$ via $\int_0^\infty\log(1+a^2/\omega^2)\,d\omega=\pi a$ (integration by parts) and $\int_0^\infty Z(\omega)\,d\omega=\pi\sum_\alpha u_\alpha^2$ gives
\[
 \frac{1}{2\pi}\int_0^\infty\bigl[\log\bigl(1+Z(\omega)\bigr)-Z(\omega)\bigr]\,d\omega
 =\frac12\sum_{\alpha\in J}(\nu_\alpha-d_\alpha)-\frac12\sum_{\alpha\in J}u_\alpha^2
 =\operatorname{tr}(DK)-\frac12\sum_{\alpha\in J}u_\alpha^2.
\]

(iii) Set $Y_\alpha:=(SX)_\alpha=X_\alpha+2(KX)_\alpha$ and $W:=\sum_\alpha u_\alpha X_\alpha$. By (i),
\[
 \sum_{\alpha}d_\alpha\|Y_\alpha\|^2=\langle X,SDSX\rangle=\sum_\alpha d_\alpha\|X_\alpha\|^2+2\|W\|^2,
 \qquad
 \sum_\alpha d_\alpha z_\alpha\langle Y_\alpha,d\rangle=\langle X,S(Dz)d\rangle=\langle W,d\rangle.
\]
Expanding $4(\operatorname{Re}\langle X_\alpha,F_\alpha\rangle+\|F_\alpha\|^2)=\|Y_\alpha\|^2-\|X_\alpha\|^2+4z_\alpha\operatorname{Re}\langle Y_\alpha,d\rangle+4z_\alpha^2\|d\|^2$, multiplying by $d_\alpha/4$, summing over $\alpha$, and applying $\tfrac12-\sum_\alpha d_\alpha z_\alpha^2=[2(1+2\chi_0)]^{-1}$ yields Eq.~\eqref{eq:dressed-quadratic}.

(iv) Taking the $(\alpha,\alpha)$ diagonal entry of $DK+KD+2KDK=uu^{\mathsf T}$ gives Eq.~\eqref{matrix-bound},
\[
 d_\alpha K_{\alpha\alpha}+\sum_{\beta\in J}d_\beta K_{\alpha\beta}^2=\frac{u_\alpha^2}{2}.
\]
Since $K\ge0$, both terms are nonnegative, so $0\le K_{\alpha\alpha}\le u_\alpha^2/(2d_\alpha)\le u_\alpha^2/(2m_0)$ and $\sum_\beta d_\beta K_{\alpha\beta}^2\le u_\alpha^2/2$. Positive semidefiniteness of $K$ gives $|K_{\alpha\beta}|^2\le K_{\alpha\alpha}K_{\beta\beta}\le u_\alpha^2 u_\beta^2/(4m_0^2)$. Finally, rewriting $S(Dz)=u$ with $S=I+2K$ gives $d_\alpha z_\alpha=u_\alpha-2\sum_\beta d_\beta K_{\alpha\beta}z_\beta$. By Cauchy--Schwarz and $\sum_\beta d_\beta z_\beta^2\le\frac12$,
\[
 \Bigl|2\sum_\beta d_\beta K_{\alpha\beta}z_\beta\Bigr|
 \le 2\Bigl(\sum_\beta d_\beta K_{\alpha\beta}^2\Bigr)^{1/2}\Bigl(\sum_\beta d_\beta z_\beta^2\Bigr)^{1/2}
 \le 2\Bigl(\frac{u_\alpha^2}{2}\Bigr)^{1/2}\Bigl(\frac12\Bigr)^{1/2}=|u_\alpha|,
\]
whence $|d_\alpha z_\alpha|\le 2|u_\alpha|$.
\end{proof}

To apply Lemma~\ref{lem:riccati} to the binned fermionic pair currents of Sect.~\ref{sec:explicit-joint}, decompose the density operator for each $q\in\mathcal T$ as $\rho_{-q}=\sum_\alpha(A_{q\alpha}+A_{-q,\alpha}^\dagger)+\rho_q^{\rm rem}$, where $P_{q\alpha}:=\sum_{(i,j)\in\mathcal L_{q\alpha}}c_i^\dagger c_j^\dagger$ is the binned pair creator, $m_{q\alpha}:=|\mathcal L_{q\alpha}|^{1/2}$, $A_{q\alpha}:=m_{q\alpha}^{-1}P_{q\alpha}^\dagger$ (understood as $0$ on empty bins) is the normalized binned pair annihilator, and $\rho_q^{\rm rem}$ collects all remaining edges at transfer $-q$ (particle--particle, hole--hole, and untagged grazing lines). With $u_\alpha=r_q m_{q\alpha}$ and $R_{q\alpha}:=m_{q\alpha}R_{ij}$ for $(i,j)\in\mathcal L_{q\alpha}$ (and $0$ on empty bins), define the binned screened work
\[
 W_q^{\rm bin}(x):=\sum_{\alpha\in J}d_\alpha\bigl(2\operatorname{Re}\langle A_{q\alpha}x, R_{q\alpha}x\rangle+\|R_{q\alpha}x\|^2\bigr),
\]
the screened current power $P_q^{\rm bin}(x):=\sum_\alpha d_\alpha\|R_{q\alpha}x\|^2$, the annihilation energy $\mathcal A_q(x):=\sum_\alpha r_q^2\|P_{q\alpha}^\dagger x\|^2$, the static response $\chi_q(0):=\sum_\alpha(r_q m_{q\alpha})^2/d_\alpha$, and the zero-point deficit $\Delta_{\rm zp}(q):=\tfrac12\sum_\alpha(r_q m_{q\alpha})^2-\operatorname{tr}(DK_q)\ge0$. For each retained line $(i,j)\in\mathcal L_{q\alpha}$, the per-line work entering the soft square completion of Lemma~\ref{lem:joint-two-gap}(ii) is $W_{ij}(x):=2\operatorname{Re}\langle c_j c_i x,R_{ij}x\rangle+\|R_{ij}x\|^2$; summing $(e_i+e_j)W_{ij}(x)=d_\alpha W_{ij}(x)$ over $(i,j)\in\mathcal L_{q\alpha}$ cancels $|\mathcal L_{q\alpha}|m_{q\alpha}^{-2}=1$ and yields $\sum_{(i,j)\in\mathcal L}(e_i+e_j)W_{ij}(x)=\sum_{q\in\mathcal T}W_q^{\rm bin}(x)$.

\begin{lemma}[Penalized screened-current inequality]
\label{lem:penalized-screen}
Let $\mathcal T\subset\mathbb Z^3\setminus\{0\}$ be symmetric ($\mathcal T=-\mathcal T$) with even weights $r_{-q}=r_q$, positive bin energies $d_\alpha>0$, and symmetric bin masses $m_{q\alpha}=m_{-q,\alpha}$ ($q\in\mathcal T$, $\alpha\in J$). Suppose $\varepsilon\ge0$ obeys $3\varepsilon(1+2\chi_q(0))\le1$ for every $q\in\mathcal T$. Then for every vector $x$,
\begin{align}
 \sum_{q\in\mathcal T}W_q^{\rm bin}(x)+\varepsilon\sum_{q\in\mathcal T}P_q^{\rm bin}(x)
 \le{}&\sum_{q\in\mathcal T}\frac{r_q^2}{2}\|\rho_q x\|^2
 -\sum_{q\in\mathcal T}\bigl(\operatorname{tr}(DK_q)-3\varepsilon\Delta_{\rm zp}(q)\bigr)\|x\|^2\nonumber\\
 &+\Bigl(\sum_{q\in\mathcal T}\frac{r_q^2}{2}\Bigr)N_{\rm exc}(x)
 +3\varepsilon|J|\sum_{q\in\mathcal T}\mathcal A_q(x).
 \label{eq:penalized-sum}
\end{align}
\end{lemma}
\begin{proof}
Fix $q\in\mathcal T$, abbreviate $A_\alpha:=A_{q\alpha}=m_{q\alpha}^{-1}P_{q\alpha}^\dagger$ and $B_\alpha:=A_{-q,\alpha}=m_{-q,\alpha}^{-1}P_{-q,\alpha}^\dagger$ (zero on empty bins), and set $D_{\rm rem}:=r_q\rho_q^{\rm rem}$, so that $r_q\rho_{-q}=\sum_{\alpha\in J}u_\alpha(A_\alpha+B_\alpha^\dagger)+D_{\rm rem}$ with $u_\alpha=r_q m_{q\alpha}$. Here $P_{q\alpha}=\sum_{(i,j)\in\mathcal L_{q\alpha}}c_i^\dagger c_j^\dagger$ and $A_\alpha^\dagger=m_{q\alpha}^{-1}P_{q\alpha}$.

\emph{Step 1 (CAR commutation relations for the binned pair operators).}
We verify the three exact relations required to pass from Eq.~\eqref{eq:dressed-quadratic} to operators:
\begin{enumerate}
\item \emph{Same-transfer commutator $[A_\alpha^\dagger,A_\beta]=\delta_{\alpha\beta}(N_{q\alpha}-1)$ (on nonempty bins):} Fix $(i,j)\in\mathcal L_{q\alpha}$ and $(i',j')\in\mathcal L_{q\beta}$. Because particles ($\chi=1$) and holes ($\chi=0$) are disjoint, all $c_i,c_{i'}$ anticommute with all $c_j^\dagger,c_{j'}^\dagger$, and the CAR give
\[
 [c_i^\dagger c_j^\dagger, c_{j'}c_{i'}]
 =\delta_{ii'}\delta_{jj'}(c_i^\dagger c_i+c_j^\dagger c_j-1)
 -\delta_{ii'}(1-\delta_{jj'})c_{j'}c_j^\dagger
 -\delta_{jj'}(1-\delta_{ii'})c_{i'}c_i^\dagger.
\]
At fixed transfer $q$, momentum conservation ($k_i-k_j=q=k_{i'}-k_{j'}$) and spin conservation ($\sigma_i=\sigma_j$, $\sigma_{i'}=\sigma_{j'}$) together with injectivity of momenta within each spin imply $i=i'\iff j=j'$. Hence the two mixed terms vanish identically, leaving $[c_i^\dagger c_j^\dagger,c_{j'}c_{i'}]=\delta_{(i,j),(i',j')}(c_i^\dagger c_i+c_j^\dagger c_j-1)$. Because the active bins $\{\mathcal L_{q\alpha}\}_\alpha$ partition the tagged lines of $\mathcal L_q$ into pairwise disjoint sets, summing over $(i,j)\in\mathcal L_{q\alpha}$ and $(i',j')\in\mathcal L_{q\beta}$ and dividing by $m_{q\alpha}m_{q\beta}$ gives $[A_\alpha^\dagger,A_\beta]=0$ for $\alpha\neq\beta$ and $[A_\alpha^\dagger,A_\alpha]=N_{q\alpha}-1$ on nonempty bins, where $N_{q\alpha}:=|\mathcal L_{q\alpha}|^{-1}\sum_{(i,j)\in\mathcal L_{q\alpha}}(c_i^\dagger c_i+c_j^\dagger c_j)\ge0$ obeys $|\mathcal L_{q\alpha}|\langle x,N_{q\alpha}x\rangle=\sum_{(i,j)\in\mathcal L_{q\alpha}}(\|c_i x\|^2+\|c_j x\|^2)$.
\item \emph{Opposite-transfer creators:} $[A_\alpha^\dagger,B_\beta^\dagger]=0$, since $c_i^\dagger c_j^\dagger$ commutes with every quadratic creation operator $c_{i'}^\dagger c_{j'}^\dagger$.
\item \emph{Remainder commutation $[A_\alpha^\dagger,D_{\rm rem}]=0$:} Write $\rho_q^{\rm rem}=\rho_{-q}^{\rm move}+(P_q^{\rm untag})^\dagger+P_{-q}^{\rm untag}$, where $P_{\pm q}^{\rm untag}$ sums the untagged grazing lines of $\mathcal L_{\pm q}$. We check all three pieces against $c_i^\dagger c_j^\dagger$ for $(i,j)\in\mathcal L_{q\alpha}$ ($k_i\notin\mathcal B_h$, $k_j\in\mathcal B_h$, $k_i-k_j=q$):
\begin{itemize}
\item $P_{-q}^{\rm untag}$ is a sum of pair creators, so $[A_\alpha^\dagger,P_{-q}^{\rm untag}]=0$.
\item $(P_q^{\rm untag})^\dagger$ is a sum of pair annihilators over lines of $\mathcal L_q$ disjoint from $\mathcal L_{q\alpha}$, so the same index-disjointness calculation as in (1) gives $[A_\alpha^\dagger,(P_q^{\rm untag})^\dagger]=0$.
\item Each term of $\rho_{-q}^{\rm move}$ is either a particle--particle mover $c_p^\dagger c_{p+q}$ ($k_p,k_{p+q}\notin\mathcal B_h$) or a hole--hole mover $-c_h^\dagger c_{h-q}$ ($k_h,k_{h-q}\in\mathcal B_h$, rewritten from $a_{h-q}^\dagger a_h=c_{h-q}c_h^\dagger$ for $q\neq0$). For a particle--particle mover, $[c_i^\dagger c_j^\dagger,c_p^\dagger c_{p+q}]$ can be nonzero only if $p+q=i$, which forces $k_p=k_i-q=k_j\in\mathcal B_h$, contradicting $k_p\notin\mathcal B_h$; for a hole--hole mover, $[c_i^\dagger c_j^\dagger,-c_h^\dagger c_{h-q}]$ can be nonzero only if $h-q=j$, which forces $k_h=k_j+q=k_i\notin\mathcal B_h$, contradicting $k_h\in\mathcal B_h$. Thus $[A_\alpha^\dagger,\rho_{-q}^{\rm move}]=0$.
\end{itemize}
\end{enumerate}
By symmetry ($q\leftrightarrow-q$), the identical relations hold with $(A,B,D_{\rm rem},N_{q\alpha})$ replaced by $(B,A,D_{\rm rem}^\dagger,N_{-q,\alpha})$. Writing the binned response operator as $R_{q\alpha}=\sum_\beta(K_q)_{\alpha\beta}(A_\beta+B_\beta^\dagger)+z_\alpha D_{\rm rem}$ (with $R_{q\alpha}^\dagger=R_{-q,\alpha}$ by $m_{q\alpha}=m_{-q,\alpha}$ and $r_{-q}=r_q$), relations (1)--(3) give the exact diagonal commutators
\begin{equation}
 [A_\alpha^\dagger,R_{q\alpha}]=(K_q)_{\alpha\alpha}(N_{q\alpha}-1),\qquad
 [B_\alpha^\dagger,R_{q\alpha}^\dagger]=(K_q)_{\alpha\alpha}(N_{-q,\alpha}-1)
 \label{eq:bin-response-comm}
\end{equation}
on every nonempty bin (and $0=0$ on empty bins since row $\alpha$ of $K_q$ and $z_\alpha$ vanish there).

\emph{Step 2 (Exact screening identity for $W_q^{\rm bin}+W_{-q}^{\rm bin}$).}
Apply Lemma~\ref{lem:riccati}(iii) (Eq.~\eqref{eq:dressed-quadratic}) to the vectors $X_\alpha:=(A_\alpha+B_\alpha^\dagger)x$, $d:=D_{\rm rem}x$ (for which $F_\alpha=R_{q\alpha}x$ and $W+d=r_q\rho_{-q}x$), and add the symmetric identity for $-q$ (with $X_\alpha^{\rm opp}=(B_\alpha+A_\alpha^\dagger)x$, $d^{\rm opp}=D_{\rm rem}^\dagger x$, $F_\alpha^{\rm opp}=R_{q\alpha}^\dagger x$, and $W^{\rm opp}+d^{\rm opp}=r_q\rho_q x$). On the left-hand side, for each $\alpha\in J$,
\begin{align*}
 \operatorname{Re}\langle X_\alpha,F_\alpha\rangle+\operatorname{Re}\langle X_\alpha^{\rm opp},F_\alpha^{\rm opp}\rangle
 ={}&\operatorname{Re}\langle A_\alpha x,R_{q\alpha}x\rangle+\operatorname{Re}\langle B_\alpha x,R_{q\alpha}^\dagger x\rangle\\
 &+\operatorname{Re}\langle B_\alpha^\dagger x,R_{q\alpha}x\rangle+\operatorname{Re}\langle A_\alpha^\dagger x,R_{q\alpha}^\dagger x\rangle.
\end{align*}
Moving $A_\alpha^\dagger$ and $B_\alpha^\dagger$ past $R_{q\alpha}^\dagger$ and $R_{q\alpha}$ via the identities $\langle A_\alpha^\dagger x,R_{q\alpha}^\dagger x\rangle=\langle x,A_\alpha R_{q\alpha}^\dagger x\rangle=\overline{\langle x,R_{q\alpha}A_\alpha^\dagger x\rangle}=\overline{\langle x,A_\alpha^\dagger R_{q\alpha}x\rangle-\langle x,[A_\alpha^\dagger,R_{q\alpha}]x\rangle}$ and its $B$-counterpart yields
\begin{align*}
 \operatorname{Re}\langle A_\alpha^\dagger x,R_{q\alpha}^\dagger x\rangle
 &=\operatorname{Re}\langle A_\alpha x,R_{q\alpha}x\rangle-\operatorname{Re}\langle x,[A_\alpha^\dagger,R_{q\alpha}]x\rangle,\\
 \operatorname{Re}\langle B_\alpha^\dagger x,R_{q\alpha}x\rangle
 &=\operatorname{Re}\langle B_\alpha x,R_{q\alpha}^\dagger x\rangle-\operatorname{Re}\langle x,[B_\alpha^\dagger,R_{q\alpha}^\dagger]x\rangle.
\end{align*}
Thus the cross terms between $A_\alpha$ and $B_\alpha$ combine with zero residual into $2\operatorname{Re}\langle A_\alpha x,R_{q\alpha}x\rangle+2\operatorname{Re}\langle B_\alpha x,R_{q\alpha}^\dagger x\rangle$ minus the commutator expectations of Eq.~\eqref{eq:bin-response-comm}. Adding $\|R_{q\alpha}x\|^2+\|R_{q\alpha}^\dagger x\|^2$, multiplying by $d_\alpha$, summing over $\alpha\in J$, and using the definition $W_q^{\rm bin}(x)=\sum_\alpha d_\alpha(2\operatorname{Re}\langle A_\alpha x,R_{q\alpha}x\rangle+\|R_{q\alpha}x\|^2)$ (and $W_{-q}^{\rm bin}(x)=\sum_\alpha d_\alpha(2\operatorname{Re}\langle B_\alpha x,R_{q\alpha}^\dagger x\rangle+\|R_{q\alpha}^\dagger x\|^2)$) gives the exact identity
\begin{align}
 W_q^{\rm bin}(x)+W_{-q}^{\rm bin}(x)
 ={}&\frac{r_q^2}{2}\bigl(\|\rho_q x\|^2+\|\rho_{-q}x\|^2\bigr)
 -\frac{r_q^2}{2(1+2\chi_q(0))}\bigl(\|\rho_q^{\rm rem}x\|^2+\|\rho_{-q}^{\rm rem}x\|^2\bigr)\nonumber\\
 &-2\operatorname{tr}(DK_q)\|x\|^2
 +\sum_{\alpha\in J}d_\alpha(K_q)_{\alpha\alpha}\bigl(\langle x,N_{q\alpha}x\rangle+\langle x,N_{-q,\alpha}x\rangle\bigr).
 \label{eq:paired-screen-exact}
\end{align}
By Lemma~\ref{lem:riccati}(iv) (Eq.~\eqref{matrix-bound}), $d_\alpha(K_q)_{\alpha\alpha}\le\frac12 u_\alpha^2=\frac12 r_q^2|\mathcal L_{q\alpha}|$. Since the bins $\mathcal L_{q\alpha}$ are pairwise disjoint and each orbital appears in at most one line of $\mathcal L_q$ at fixed transfer $q$,
\[
 \sum_{\alpha\in J}d_\alpha(K_q)_{\alpha\alpha}\langle x,N_{q\alpha}x\rangle
 \le\frac{r_q^2}{2}\sum_{\alpha\in J}\sum_{(i,j)\in\mathcal L_{q\alpha}}(\|c_i x\|^2+\|c_j x\|^2)
 \le\frac{r_q^2}{2}N_{\rm exc}(x),
\]
and likewise $\frac12 r_q^2 N_{\rm exc}(x)$ for $-q$, giving $r_q^2 N_{\rm exc}(x)$ in total.

\emph{Step 3 (Bound on the screened current power $P_q^{\rm bin}$ and closing).}
Decompose $R_{q\alpha}x=\sum_\beta(K_q)_{\alpha\beta}A_\beta x+\sum_\beta(K_q)_{\alpha\beta}B_\beta^\dagger x+z_\alpha D_{\rm rem}x$ and apply $\|v_1+v_2+v_3\|^2\le3(\|v_1\|^2+\|v_2\|^2+\|v_3\|^2)$. For the creation sum, write $\widetilde B_\alpha:=\sum_\beta(K_q)_{\alpha\beta}B_\beta$ (real symmetric coefficients $(K_q)_{\alpha\beta}$); by relation (1) for $-q$,
\[
 [\widetilde B_\alpha^\dagger,\widetilde B_\alpha]=\sum_{\beta,\gamma}(K_q)_{\alpha\beta}(K_q)_{\alpha\gamma}[B_\beta^\dagger,B_\gamma]
 =\sum_{\beta\in J}(K_q)_{\alpha\beta}^2(N_{-q,\beta}-1).
\]
Taking expectations with $x$ and dropping $-\sum_\beta(K_q)_{\alpha\beta}^2\langle x,N_{-q,\beta}x\rangle\le0$ yields $\|\widetilde B_\alpha^\dagger x\|^2\le\|\widetilde B_\alpha x\|^2+(\sum_\beta(K_q)_{\alpha\beta}^2)\|x\|^2$. Multiplying by $d_\alpha>0$ and summing over $\alpha\in J$:
\begin{enumerate}
\item By Cauchy--Schwarz over $\beta\in J$, symmetry $(K_q)_{\alpha\beta}=(K_q)_{\beta\alpha}$, and $\sum_\alpha d_\alpha(K_q)_{\beta\alpha}^2\le\frac12 u_\beta^2$ (Eq.~\eqref{matrix-bound}, Lemma~\ref{lem:riccati}(iv)),
\[
 \sum_{\alpha\in J}d_\alpha\Bigl\|\sum_{\beta\in J}(K_q)_{\alpha\beta}A_\beta x\Bigr\|^2
 \le |J|\sum_{\beta\in J}\Bigl(\sum_{\alpha\in J}d_\alpha(K_q)_{\beta\alpha}^2\Bigr)\|A_\beta x\|^2
 \le\frac{|J|}{2}\sum_{\beta\in J}u_\beta^2\|A_\beta x\|^2
 =\frac{|J|}{2}\mathcal A_q(x),
\]
since $u_\beta^2\|A_\beta x\|^2=r_q^2\|P_{q\beta}^\dagger x\|^2$ on nonempty bins (and $0$ on empty bins); identically, $\sum_\alpha d_\alpha\|\widetilde B_\alpha x\|^2\le\frac{|J|}{2}\mathcal A_{-q}(x)$.
\item Summing Eq.~\eqref{matrix-bound} over $\alpha\in J$ yields $\sum_{\alpha,\beta}d_\alpha(K_q)_{\alpha\beta}^2=\frac12\sum_\alpha u_\alpha^2-\operatorname{tr}(DK_q)=\Delta_{\rm zp}(q)$.
\item By Lemma~\ref{lem:riccati}(i), $\sum_\alpha d_\alpha z_\alpha^2=\frac12-\frac{1}{2(1+2\chi_q(0))}\le\frac12$.
\end{enumerate}
Hence
\[
 P_q^{\rm bin}(x)\le 3\Bigl[\frac{|J|}{2}\bigl(\mathcal A_q(x)+\mathcal A_{-q}(x)\bigr)
 +\Delta_{\rm zp}(q)\|x\|^2+\frac12 r_q^2\|\rho_q^{\rm rem}x\|^2\Bigr],
\]
and symmetrically for $-q$. Multiply $P_q^{\rm bin}(x)+P_{-q}^{\rm bin}(x)$ by $\varepsilon\ge0$ and add to Eq.~\eqref{eq:paired-screen-exact}: the remainder terms combine as $\frac12 r_q^2[3\varepsilon-(1+2\chi_q(0))^{-1}](\|\rho_q^{\rm rem}x\|^2+\|\rho_{-q}^{\rm rem}x\|^2)\le0$ by hypothesis. Finally, sum the resulting inequality over $q\in\mathcal T$; because $\mathcal T=-\mathcal T$, $r_{-q}=r_q$, and $m_{-q,\alpha}=m_{q\alpha}$, every $q$ and $-q$ sum is equal, so dividing by $2$ gives Eq.~\eqref{eq:penalized-sum}.
\end{proof}

\subsection{Dyadic pair-charge, bin-annihilation, and weight-mass bounds}
\label{app:bin-annihilation}
The linear bin-annihilation cost $C_{\rm lin}$ and static/mass bounds used in Lemma~\ref{lem:explicit-joint} follow directly from the four-region pair-charge bounds collected in Eq.~\eqref{eq:direct-four-regions} (proof of Lemma~\ref{lem:direct-response}, Sect.~\ref{sec:direct-contraction}).

\begin{lemma}[Bin-annihilation, weight-mass, and static response bounds]
\label{lem:bin-annihilation}
Assume $0<100h\le g_h\le1/4$, $h\le m$, and $0\le v(q)=v(-q)\le c/(m^2+|hq|^2)$ with $r_q^2=h^3 v(q)$ on $\mathcal T\subset\{q\in\mathbb Z^3\setminus\{0\}:|hq|\le Q\}$. Let $N_{g_h}:=1+\lfloor\log_2(16/g_h)\rfloor$. Then:
\begin{enumerate}
\item[(i)] \emph{(Dyadic pair-charge bound.)} For any particle set $A$ and hole set $B$ of a single spin (with injective momenta, $|hp|\ge1$ on $A$, $|hp|\le1$ on $B$), any finite transfer set $D$, and any nonnegative nonincreasing $w$ on $[0,\infty)$ obeying $w(r)\le U$, $rw(r)\le V$, $w(1/4)\le W_0$,
\[
 h^3\sum_{q\in D}w(|hq|)\Bigl\|\sum_{\substack{i\in A,\,j\in B\\ \xi_i+\xi_j=q}}c_i c_j x\Bigr\|^2
 \lesssim\bigl(U+N_{g_h}^2 V+N_{g_h}W_0\bigr)\bigl(K_{g_h}(A)+K_{g_h}(B)\bigr),
\]
where $K_{g_h}(A):=\sum_{i\in A}(E_i+g_h)\|c_i x\|^2$ and $K_{g_h}(B)$ is defined analogously.
\item[(ii)] \emph{(Bin-annihilation cost.)} With $J$ the set of energy bins,
\[
 \sum_{q\in\mathcal T}\mathcal A_q(x)\le |J|\,C_{\rm lin}\,K(E+g_h),
 \qquad
 C_{\rm lin}\lesssim\frac{c}{m^2}+N_{g_h}^2\frac{c}{m}+N_{g_h}c.
\]
\item[(iii)] \emph{(Weight mass and static susceptibility.)} If $h\le Q$, then $\sum_{q\in\mathcal T}r_q^2/2\lesssim Q^3 c/m^2$. If moreover $5Q\le1$ and $100h\le2Q$, then for every $q\in\mathcal T$, $\chi_q(0)\lesssim cQ/[m^2(1-\delta)s_0]$.
\end{enumerate}
\end{lemma}
\begin{proof}
(i) Split $D$ into the four radial transfer regions $r=|hq|<g_h$, $g_h\le r\le1/4$ (partitioned into dyadic annuli $D_l=\{Q_l\le r<2Q_l\}$ with $Q_l=g_h 2^l$), $1/4<r\le3$, and $r>3$. Setting $\alpha_i=\beta_j=1$ in the four bounds on $M_D$ collected in Eq.~\eqref{eq:direct-four-regions} (Sect.~\ref{sec:direct-contraction}) gives immediately:
$U\cdot C K_{g_h}(B)$ on $r<g_h$; $C(U+N_{g_h}^2 V)(K_{g_h}(A)+K_{g_h}(B))$ on $g_h\le r\le1/4$; $W_0\cdot C N_{g_h}(K_{g_h}(A)+K_{g_h}(B))$ on $1/4<r\le3$; and $W_0\cdot C K_{g_h}(A)$ on $r>3$. Adding the four estimates yields (i).

(ii) By definition, each active bin $\alpha=(a,b)\in J$ is a Cartesian rectangle $(U_a\times V_b)\cap\mathcal L_q$ of particles in endpoint bin $a$ and holes in endpoint bin $b$. Splitting $P_{q\alpha}^\dagger x=-\sum_{\sigma\in\{\uparrow,\downarrow\}}B_q(U_a^\sigma,V_b^\sigma)x$ by spin and applying $\|u_\uparrow+u_\downarrow\|^2\le2(\|u_\uparrow\|^2+\|u_\downarrow\|^2)$, part~(i) with $w(r)=c/(m^2+r^2)$ (giving $U=c/m^2$, $V=c/m$, $W_0=16c$) yields for each $\alpha\in J$
\[
 h^3\sum_{q\in\mathcal T}v(q)\|P_{q\alpha}^\dagger x\|^2
 \lesssim\Bigl(\frac{c}{m^2}+N_{g_h}^2\frac{c}{m}+N_{g_h}c\Bigr)K(E+g_h).
\]
Summing over $\alpha\in J$ gives (ii) (explicit conservative factors using Eq.~\eqref{eq:direct-P} are recorded in Appendix~\ref{app:verification}).

(iii) Since disjoint $h$-cubes centered at $q\in\mathcal T$ lie inside the ball of radius $Q+\sqrt3\,h\le 3Q$ (for $h\le Q$), $h^3|\mathcal T|\lesssim Q^3$. Combined with $r_q^2=h^3 v(q)\le h^3 c/m^2$, this gives $\sum_{q\in\mathcal T}r_q^2/2\lesssim Q^3 c/m^2$. For $\chi_q(0)$, every active bin has $d_\alpha\ge(1-\delta)s_0$, and every $(i,j)\in\mathcal L_q$ with $|hq|\le Q\le1$ satisfies $E_i,E_j\le2Q$ (as $|p|^2\le1<|p+q|^2$ implies $|p+q|^2-|p|^2\le2|q|+|q|^2\le3Q$). Since the hole momentum uniquely determines the pair at fixed $q$, $\sum_\alpha m_{q\alpha}^2\le|\mathcal L_q|\le\#\{j:E_j\le2Q\}\lesssim Q h^{-3}$ (for $100h\le2Q\le2/5$, by the thin-shell count of Lemma~\ref{lem:odd-shift}(iii)), whence $\chi_q(0)\le r_q^2|\mathcal L_q|/[(1-\delta)s_0]\lesssim cQ/[m^2(1-\delta)s_0]$.
\end{proof}

\subsection{Joint two-gap completion, odd-current reordering, and class-shift extensivity}
\label{app:joint-odd}
This subsection supplies the proofs of the joint soft--hard square completion and the odd-current shift estimates used in Sects.~\ref{sec:close-window}--\ref{sec:explicit-joint}. For operators $U,V$, write $A(U)x:=\|Ux\|^2+\|U^\dagger x\|^2$ and $\mathcal M(V,U)x:=2\operatorname{Re}\langle x,(VU^\dagger+U^\dagger V)x\rangle$, so that $A(V+U)x=A(V)x+A(U)x+\mathcal M(V,U)x$.

\begin{lemma}[Joint two-gap completion and mixed current bound]
\label{lem:joint-two-gap}
Let $e_i,f_i>0$ obey $f_i\le t_r e_i$ with $t_r\ge1$. Let $\mathsf T_{ijkl}$ be an alternating four-index tensor, set $R_{ijkl}:=\mathsf T_{ijkl}/(f_i+f_j+f_k+f_l)$, and define the cubic derivative $H_i:=\frac16\sum_{jkl}R_{ijkl}c_j^\dagger c_k^\dagger c_l^\dagger$, the pair fields $P(R_{ij}):=\frac12\sum_{kl}R_{ijkl}c_k^\dagger c_l^\dagger$, and the blocking form $B_f(x):=\frac12\sum_{ijk}f_i\|(\sum_l R_{ijkl}c_l^\dagger)^\dagger x\|^2$. Let $F_{ij}$ be oriented one-body currents supported on $j\in B_i$ with $D_i:=\sum_j c_j^\dagger F_{ij}$, and let $M_{ijk}:=[F_{ij},c_k]$ satisfy $\{c_l,M_{ijk}\}=s_{ijkl}\mathbf1$. Suppose $P(R_{ik})=0$ for $k\notin A_0$, and let $a_0,\beta>0$. Then:
\begin{enumerate}
\item[(i)] $\sum_i 2f_i\operatorname{Re}\langle x,c_i^\dagger H_i x\rangle=2\operatorname{Re}\langle x,\mathcal Qx\rangle$ and $\sum_i f_i A(H_i)x=V_f\|x\|^2+C_f(x)-B_f(x)$.
\item[(ii)] Setting $U_i:=(f_i/e_i)H_i$, the inequality $\sum_i e_i(\|(c_i+D_i+U_i)x\|^2+\|(D_i+U_i)^\dagger x\|^2)\ge0$ yields
\begin{align*}
 &-t_r V_f\|x\|^2-(t_r+a_0^{-1}+\beta^{-1})C_f(x)
 -\mathcal E_{\rm odd}(x)-\sum_i f_i u_i\\
 &\qquad\le K(e)+\sum_{(i,j)\in\mathcal L}(e_i+e_j)W_{ij}(x)+2\operatorname{Re}\langle x,\mathcal Qx\rangle,
\end{align*}
where $\mathcal E_{\rm odd}(x)$ is the odd-current reordering error of Sect.~\ref{sec:close-window} and
\begin{align*}
 u_i:={}&a_0\sum_{k\in A_0}\Bigl\|\sum_j M_{ijk}^\dagger c_j x\Bigr\|^2
 +\frac12\sum_{k,l}\Bigl\|\sum_j \overline{s_{ijkl}}c_j x\Bigr\|^2\\
 &+\beta\sum_j\|F_{ij}x\|^2
 +\beta^{-1}\sum_{j\in B_i}\Bigl(\frac12\sum_{k,l}|R_{ijkl}|^2\Bigr)\|x\|^2.
\end{align*}
\end{enumerate}
\end{lemma}
\begin{proof}
(i) Because $R_{ijkl}$ is alternating, each cyclic or odd permutation of $(i,j,k,l)$ changes the signs of $R_{ijkl}$ and $c_i^\dagger c_j^\dagger c_k^\dagger c_l^\dagger$ identically; averaging $\sum_{ijkl}f_i R_{ijkl}c_i^\dagger c_j^\dagger c_k^\dagger c_l^\dagger$ over the four positions of $i$ replaces $f_i$ by $\frac14(f_i+f_j+f_k+f_l)$, giving
\[
 \sum_i f_i c_i^\dagger H_i
 =\frac{1}{24}\sum_{ijkl}(f_i+f_j+f_k+f_l)R_{ijkl}c_i^\dagger c_j^\dagger c_k^\dagger c_l^\dagger
 =\frac{1}{24}\sum_{ijkl}\mathsf T_{ijkl}c_i^\dagger c_j^\dagger c_k^\dagger c_l^\dagger=\mathcal Q,
\]
which yields the first identity.

For the second identity, fix $i$ and abbreviate $T_{abc}:=R_{iabc}$ (alternating in $(a,b,c)$), $H:=H_i=\frac16\sum_{abc}T_{abc}c_a^\dagger c_b^\dagger c_c^\dagger$, $P_a:=P(R_{ia})=\frac12\sum_{bc}T_{abc}c_b^\dagger c_c^\dagger$, and $C_{ab}:=\sum_c T_{abc}c_c^\dagger$. Using $\{c_a,c_b^\dagger\}=\delta_{ab}\mathbf1$ and antisymmetry of $T_{abc}$, we have $\{c_a,H\}=P_a$, $[c_b,P_a]=C_{ab}$ (a commutator since $P_a$ is quadratic in creators), and $\{c_c,C_{ab}\}=T_{abc}\mathbf1$. Applying these three rules sequentially to move $c_c c_b c_a$ past $H$:
\begin{align*}
 c_a H&=P_a-H c_a,\\
 c_b c_a H&=c_b P_a-c_b H c_a=(C_{ab}+P_a c_b)-(P_b-H c_b)c_a=C_{ab}+P_a c_b-P_b c_a+H c_b c_a,\\
 c_c c_b c_a H&=(T_{abc}\mathbf1-C_{ab}c_c)+(C_{ac}+P_a c_c)c_b-(C_{bc}+P_b c_c)c_a+(P_c-H c_c)c_b c_a\\
 &=T_{abc}\mathbf1-\bigl(C_{ab}c_c-C_{ac}c_b+C_{bc}c_a\bigr)+\bigl(P_a c_c c_b-P_b c_c c_a+P_c c_b c_a\bigr)-H c_c c_b c_a.
\end{align*}
Move $-H c_c c_b c_a$ to the left, multiply by $\frac16\overline{T_{abc}}$, and sum over $a,b,c$ (noting $H^\dagger=\frac16\sum_{abc}\overline{T_{abc}}c_c c_b c_a$):
\begin{itemize}
\item The scalar term gives $\frac16\sum_{abc}|T_{abc}|^2\mathbf1$.
\item Under the permutations $(a,b,c)\mapsto(a,c,b)$ (odd) and $(a,b,c)\mapsto(b,c,a)$ (even), all three terms in $-(C_{ab}c_c-C_{ac}c_b+C_{bc}c_a)$ equal $-\frac16\sum_{abc}\overline{T_{abc}}C_{ab}c_c=-\frac16\sum_{ab}C_{ab}C_{ab}^\dagger$; summing the three yields $-\frac12\sum_{ab}C_{ab}C_{ab}^\dagger$.
\item Under $(a,b,c)\mapsto(b,a,c)$ (odd) and $(a,b,c)\mapsto(c,a,b)$ (even), all three terms in $P_a c_c c_b-P_b c_c c_a+P_c c_b c_a$ equal $\frac16\sum_{abc}\overline{T_{abc}}P_a c_c c_b=\frac13\sum_a P_a P_a^\dagger$ (since $P_a^\dagger=\frac12\sum_{bc}\overline{T_{abc}}c_c c_b$); summing the three yields $+\sum_a P_a P_a^\dagger$.
\end{itemize}
Thus $\{H_i,H_i^\dagger\}=\frac16\sum_{jkl}|R_{ijkl}|^2\mathbf1+\sum_j P(R_{ij})P(R_{ij})^\dagger-\frac12\sum_{jk}C(R_{ijk})C(R_{ijk})^\dagger$. Taking expectations with $x$, multiplying by $f_i$, and summing over $i$ produces $\sum_i f_i A(H_i)x=V_f\|x\|^2+C_f(x)-B_f(x)$ (by the same four-index symmetrization, $\frac16\sum_{ijkl}f_i|R_{ijkl}|^2=\frac{1}{24}\sum_{ijkl}(f_i+f_j+f_k+f_l)|R_{ijkl}|^2=V_f$).

(ii) Expanding $\sum_i e_i(\|(c_i+D_i+U_i)x\|^2+\|(D_i+U_i)^\dagger x\|^2)\ge0$ around $U_i=(f_i/e_i)H_i=0$ separates four pieces:
\begin{itemize}
\item the soft completion $\sum_i e_i(\|(c_i+D_i)x\|^2+\|D_i^\dagger x\|^2)=K(e)+\sum_{(i,j)\in\mathcal L}(e_i+e_j)W_{ij}(x)+\mathcal E_{\rm odd}(x)$;
\item the linear work $\sum_i 2e_i\operatorname{Re}\langle c_i x,U_i x\rangle=\sum_i 2f_i\operatorname{Re}\langle x,c_i^\dagger H_i x\rangle=2\operatorname{Re}\langle x,\mathcal Qx\rangle$;
\item the quadratic hard term $\sum_i e_i A(U_i)x=\sum_i (f_i/e_i)f_i A(H_i)x\le t_r\sum_i f_i A(H_i)x=t_r(V_f\|x\|^2+C_f(x)-B_f(x))$ (since $0<f_i/e_i\le t_r$ and $A(H_i)x\ge0$);
\item the mixed term $\sum_i e_i\mathcal M(D_i,U_i)x=\sum_i f_i\mathcal M(D_i,H_i)x$.
\end{itemize}
Fix $i$ and expand $\mathcal M(D_i,H_i)x=2\operatorname{Re}\langle x,(D_i H_i^\dagger+H_i^\dagger D_i)x\rangle$ with $D_i=\sum_j c_j^\dagger F_{ij}$. Using $\{c_j^\dagger,H_i^\dagger\}=P(R_{ij})^\dagger$ (the adjoint of $\{c_j,H_i\}=P(R_{ij})$), we have $c_j^\dagger F_{ij}H_i^\dagger+H_i^\dagger c_j^\dagger F_{ij}=c_j^\dagger[F_{ij},H_i^\dagger]+P(R_{ij})^\dagger F_{ij}$, hence
\[
 \mathcal M(D_i,H_i)x
 =2\sum_j\operatorname{Re}\langle c_j x,[F_{ij},H_i^\dagger]x\rangle
 +2\sum_j\operatorname{Re}\langle P(R_{ij})x,F_{ij}x\rangle.
\]
To compute $[F_{ij},H_i^\dagger]$ explicitly, abbreviate $F:=F_{ij}$, $M_a:=M_{ija}=[F,c_a]$, and $s_{ab}:=s_{ijab}$ (so $c_b M_a=s_{ab}\mathbf1-M_a c_b$). Applying the derivation rule $[F,AB]=[F,A]B+A[F,B]$ twice to $c_m c_l c_k$ and commuting each $M$ to the left gives
\begin{align*}
 [F,c_m c_l c_k]
 &=M_m c_l c_k+c_m M_l c_k+c_m c_l M_k\\
 &=M_m c_l c_k+(s_{lm}\mathbf1-M_l c_m)c_k+c_m(s_{kl}\mathbf1-M_k c_l)\\
 &=M_m c_l c_k-M_l c_m c_k+s_{lm}c_k+s_{kl}c_m-(s_{km}\mathbf1-M_k c_m)c_l\\
 &=\bigl(M_m c_l c_k-M_l c_m c_k+M_k c_m c_l\bigr)+\bigl(s_{lm}c_k-s_{km}c_l+s_{kl}c_m\bigr).
\end{align*}
No quadratic $s$-term arises because each $M_a$ passes at most two annihilators and every anticommutator produces a scalar $s_{ab}\mathbf1$. Multiplying by $\frac16\overline{R_{iklm}}$ and summing over $k,l,m$ (using antisymmetry of $R_{iklm}$ in $(k,l,m)$ just as in part~(i), so all three terms in the first bracket equal $\frac16\sum_{klm}\overline{R_{iklm}}M_k c_m c_l$ and all three in the second equal $\frac16\sum_{klm}\overline{R_{iklm}}s_{kl}c_m$) gives $3\cdot\frac16=\frac12$ in both sums:
\begin{equation}
 [F_{ij},H_i^\dagger]
 =\sum_k M_{ijk}P(R_{ik})^\dagger+\frac12\sum_{k,l}s_{ijkl}C(R_{ikl})^\dagger.
 \label{eq:cubic-current-deriv}
\end{equation}
Pairing Eq.~\eqref{eq:cubic-current-deriv} against $c_j x$, interchanging sums over $j$ and $(k,l)$, and applying $2\operatorname{Re}\langle v,w\rangle\le\alpha\|v\|^2+\alpha^{-1}\|w\|^2$ with $\alpha=a_0$ on the $k\in A_0$ terms (using the support hypothesis $P(R_{ik})=0$ for $k\notin A_0$) and $\alpha=1$ on the $(k,l)$ terms bounds the first sum of $\mathcal M(D_i,H_i)x$ by
\[
 a_0\sum_{k\in A_0}\Bigl\|\sum_j M_{ijk}^\dagger c_j x\Bigr\|^2
 +a_0^{-1}\sum_k\|P(R_{ik})^\dagger x\|^2
 +\frac12\sum_{k,l}\Bigl\|\sum_j\overline{s_{ijkl}}c_j x\Bigr\|^2
 +\frac12\sum_{k,l}\|C(R_{ikl})^\dagger x\|^2.
\]
For the second sum of $\mathcal M(D_i,H_i)x$, because $F_{ij}=0$ for $j\notin B_i$, applying $2\operatorname{Re}\langle P(R_{ij})x,F_{ij}x\rangle\le\beta\|F_{ij}x\|^2+\beta^{-1}\|P(R_{ij})x\|^2$ for $j\in B_i$ produces $\beta\sum_j\|F_{ij}x\|^2+\beta^{-1}\sum_{j\in B_i}\|P(R_{ij})x\|^2$. Finally, for any antisymmetric pair matrix $S_{kl}=-S_{lk}$, the same two-step CAR normal ordering gives $c_l c_k P(S)=S_{kl}\mathbf1-C(S_k)c_l+C(S_l)c_k+P(S)c_l c_k$; multiplying by $\frac12\overline{S_{kl}}$ and summing gives
\[
 P(S)^\dagger P(S)-P(S)P(S)^\dagger
 =\frac12\sum_{k,l}|S_{kl}|^2\mathbf1-\sum_k C(S_k)C(S_k)^\dagger,
\]
and hence $\|P(S)x\|^2=\|P(S)^\dagger x\|^2+\frac12(\sum_{k,l}|S_{kl}|^2)\|x\|^2-\sum_k\|C(S_k)^\dagger x\|^2\le\|P(S)^\dagger x\|^2+\frac12(\sum_{k,l}|S_{kl}|^2)\|x\|^2$. Applying this to $S=R_{ij}$ ($j\in B_i$), multiplying by $f_i$, summing over $i$, and noting that the $+\frac12\sum_{ijk}f_i\|C(R_{ijk})^\dagger x\|^2=B_f(x)$ combines with $-t_r B_f(x)$ from the quadratic term as $(1-t_r)B_f(x)\le0$ (since $t_r\ge1$) proves (ii).
\end{proof}

\begin{lemma}[Class-shift extensivity, odd-current reordering, and density counts]
\label{lem:odd-shift}
Under the hypotheses of Lemma~\ref{lem:explicit-joint}, let $P_x:=\sum_i e_i\sum_j\|F_{ij}x\|^2$, let $4L_{\rm bin}$ be the number of single-mode classes (spin, particle/hole type, and capped energy bin, where $L_{\rm bin}=1+n(M)$ is the logarithmic energy-bin count, independent of the box side length $L$ and the momentum-window dimension), and let $\mathcal S_{\rm surf}:=\{i:E_i\le 2Q\}$, $\mathcal S_{\rm out}:=\{i:E_i\le 5Q\}$, and $\mathcal B_{R+Q}:=\{i:|hk_i|\le 1+R+Q\}$. Then:
\begin{enumerate}
\item[(i)] \emph{(Coefficient bounds.)} Every entry of the shift matrix defining $F_{ij}$ has modulus bounded by $p_*\lesssim c/[m^2(1-\delta)s_0]$ and squared transfer sum over $q\in\mathcal T$ bounded by $h^3\mu$ with $\mu\lesssim c^2/[m((1-\delta)s_0)^2]$ (explicit conservative factors are recorded in Appendix~\ref{app:verification}).
\item[(ii)] \emph{(Class-shift and commutator bounds.)} For any subset $B$ of modes and energy bound $t_e\ge\max_{i\in\mathcal S_{\rm surf}} e_i$, define $C_{\rm sh}(t_e,B):=(4L_{\rm bin})^8 t_e (h^3\mu)|B| N_{\rm exc}(x)$. Then the odd-current reordering error obeys
\[
 \mathcal E_{\rm odd}(x)\le(3+8/\eta)C_{\rm sh}(2Q+\gamma,\mathcal S_{\rm out})
 +(1+6/\eta)\mathcal V_h(2Q+\gamma)\|x\|^2+\eta P_x,
\]
and the leg sums in Lemma~\ref{lem:joint-two-gap}(ii) obey
\begin{align*}
 \sum_i f_i\sum_{k\in\mathcal B_R}\Bigl\|\sum_j M_{ijk}^\dagger c_j x\Bigr\|^2
 &\le 2 C_{\rm sh}(2Q+g_h,\mathcal B_{R+Q}),\\
 \frac12\sum_i f_i\sum_{k,l}\Bigl\|\sum_j\overline{s_{ijkl}}c_j x\Bigr\|^2
 &\le C_{\rm sh}(2Q+g_h,\mathcal S_{\rm surf}),
\end{align*}
where $h^3\mathcal V_h(t_e)\lesssim Q t_e Q^6 L_{\rm bin} p_*^2$ (matching $\mathcal V(t_e)$ of Sect.~\ref{sec:explicit-joint}).
\item[(iii)] \emph{(Volume-independent lattice counts.)} For $100h\le2Q\le2/5$ and $h\le 1+R+Q$,
\[
 h^3|\mathcal S_{\rm surf}|\lesssim Q,\qquad
 h^3|\mathcal S_{\rm out}|\lesssim Q,\qquad
 h^3|\mathcal B_{R+Q}|\lesssim(1+R+Q)^3,
\]
so $h^3 C_{\rm sh}(t_e,B)\lesssim (4L_{\rm bin})^8 t_e\mu (h^3|B|)\cdot(h^3 N_{\rm exc}(x))$, independent of the box side length and window dimension.
\end{enumerate}
\end{lemma}
\begin{proof}
(i) Write the oriented current $F_{ij}=\mathbf1_{(i,j)\in\mathcal L}R_{ij}-\mathbf1_{(j,i)\in\mathcal L}R_{ji}$ in physical fermion operators $a_k$ ($a_k=c_k$ if $\chi_k=1$, $a_k=c_k^\dagger$ if $\chi_k=0$) as a one-body operator $F_{ij}=\sum_{k,l}W_{ij}(k,l)a_k^\dagger a_l$. For an active line $(i,j)\in\mathcal L_{q\alpha}$ with transfer $q=k_i-k_j\in\mathcal T$, $R_{ij}=A_{q\alpha}\rho_{-q}+\sum_\beta B_{q\alpha\beta}(P_{q\beta}^\dagger+P_{-q,\beta})$ has matrix entry
\[
 W_{ij}(k,l)=\mathbf1_{\sigma_k=\sigma_l,\,k_k-k_l=-q}\Bigl(A_{q\alpha}+\mathbf1_{(k,l)\text{ active in }\mathcal L_{\pm q}}B_{q\alpha,\mathrm{bin}(k,l)}\Bigr),
\]
and $W_{ji}(k,l)=-W_{ij}(k,l)$ for $(j,i)\in\mathcal L_{q\alpha}$ (and $0$ if $i,j$ share the same particle/hole type or have untagged/out-of-$\mathcal T$ transfer). Note that $W_{ij}$ decomposes as $W_{ij}=W_{ij}^{\rm full}+W_{ij}^{\rm bin}$, where $W_{ij}^{\rm full}(k,l)=\pm A_{q\alpha}\mathbf1_{\sigma_k=\sigma_l,\,k_k-k_l=\mp q}$ is a scalar multiple of the unrestricted momentum-shift matrix $E_{\mp q}(k,l):=\mathbf1_{\sigma_k=\sigma_l,\,k_k-k_l=\mp q}$, and $W_{ij}^{\rm bin}$ retains only the active bin entries $B_{q\alpha,\mathrm{bin}(k,l)}$.

On any active bin, $d_\alpha\ge(1-\delta)s_0$. By Lemma~\ref{lem:riccati}(iv), $|z_\alpha|\le 2|u_\alpha|/d_\alpha=2r_q m_{q\alpha}/d_\alpha$ and $|(K_q)_{\alpha\beta}|\le u_\alpha u_\beta/(2d_{\min})=r_q^2 m_{q\alpha}m_{q\beta}/[2(1-\delta)s_0]$, whence
\[
 |A_{q\alpha}|=m_{q\alpha}^{-1}|z_\alpha|r_q\le\frac{2r_q^2}{(1-\delta)s_0},\qquad
 |B_{q\alpha\beta}|\le m_{q\alpha}^{-1}m_{q\beta}^{-1}\bigl(|(K_q)_{\alpha\beta}|+|z_\alpha|u_\beta\bigr)\le\frac{5r_q^2}{2(1-\delta)s_0}.
\]
Thus every entry of $W_{ij}$ (and of $W_{ij}^{\rm full},W_{ij}^{\rm bin}$) has modulus at most $|A_{q\alpha}|+|B_{q\alpha\beta}|\le\frac92 r_q^2/[(1-\delta)s_0]\le 5h^3 c/[m^2(1-\delta)s_0]=:h^3 p_*$ (since $r_q^2\le h^3 c/m^2$). Squaring and summing over $q\in\mathcal T$ using $r_q^4\le h^6 c^2/(m^2+|hq|^2)^2$ and $h^3\sum_q(m^2+|hq|^2)^{-2}\le 9\pi^2/m$ (Eq.~\eqref{eq:coulomb-l2-mesh}, for $h\le m$) gives $\sum_{q\in\mathcal T}\sup_{\alpha,\beta}(|A_{q\alpha}|+|B_{q\alpha\beta}|)^2\le C h^3 c^2/[m((1-\delta)s_0)^2]=:h^3\mu$.

(ii) \emph{Step 1 (Class-shift extensivity and the factor $(4L_{\rm bin})^8$).} Partition all single-particle orbitals into the $4L_{\rm bin}$ classes $K_{\rm cls}:=\{\uparrow,\downarrow\}\times\{0,1\}\times\{0,\dots,L_{\rm bin}-1\}$ (spin, particle/hole type $\chi$, and capped energy bin; since $L_{\rm bin}=1+n(M)$, the number of classes is independent of the box side length and window dimension). Because spin is fixed within each class and momenta are injective within each spin, the momentum map $i\mapsto k_i$ is injective on every class. Notice that $W_{ij}(k,l)$ depends on $(i,j,k,l)$ solely through their class quadruple $v=(c_1,c_2,c_3,c_4)\in K_{\rm cls}^4$ and the transfer $q=\pm(k_j-k_i)\in\mathcal T$, subject to $q+(-k_k)=-k_l$. Decompose $W_{ij}=\sum_{v\in K_{\rm cls}^4}W_{ij}^{(v)}$ into its $(4L_{\rm bin})^4$ single-quadruple pieces, each of the form
\[
 W_{ij}^{(v)}(k,l)=\mathbf1_{i\in S_v,\,j\in B_v,\,k\in A_v,\,l\in D_v,\,q(i,j)\in\mathcal T,\,q(i,j)-k_k=-k_l}\,w_v(q(i,j)),
\]
where $S_v,B_v,A_v,D_v$ lie inside single classes (hence carry injective momenta) and $\sum_{q\in\mathcal T}|w_v(q)|^2\le h^3\mu$. For one fixed quadruple $v$ and any vector family $y_j$:
\begin{itemize}
\item For fixed $(i,k,l)$, the condition $q(i,j)=k_k-k_l$ determines $k_j$ uniquely, and by injectivity on $B_v$ at most one $j\in B_v$ can give a nonzero summand; therefore $\|\sum_j\overline{W_{ij}^{(v)}(k,l)}y_j\|^2=\sum_j|W_{ij}^{(v)}(k,l)|^2\|y_j\|^2$.
\item For fixed $(i,j)$, each $k\in A_v$ determines at most one $l\in D_v$ (by injectivity on $D_v$), so $\sum_{k,l}|W_{ij}^{(v)}(k,l)|^2\le|A_v|\mathbf1_{\mathcal T}(q(i,j))\,|w_v(q(i,j))|^2$.
\item Summing over $i\in S_v$ at fixed $j\in B_v$ uses injectivity on $S_v$ to bound
\[
 \sum_{i\in S_v}\mathbf1_{\mathcal T}(q(i,j))\,|w_v(q(i,j))|^2\le\sum_{q\in\mathcal T}|w_v(q)|^2\le h^3\mu.
\]
\end{itemize}
Consequently, for $y_j=c_j x$ and any nonnegative weight $e_i\le t_e$ on $S_v$, the scalar contraction obeys
\[
 \sum_i e_i\sum_{k,l}\Bigl\|\sum_j\overline{W_{ij}^{(v)}(k,l)}c_j x\Bigr\|^2
 \le t_e (h^3\mu)|A_v| N_{\rm exc}(x)
 \le t_e (h^3\mu)|A| N_{\rm exc}(x).
\]
Identically, for the column leg $\sum_j(\sum_k W_{ij}^{(v)}(k,l)a_k)c_j x$ (and symmetrically the row leg $\sum_j(\sum_k W_{ij}^{(v)}(l,k)a_k^\dagger)c_j x$), applying the CAR operator-norm bound $\|\sum_k\alpha_k a_k^\# u\|^2\le\|\alpha\|_2^2\|u\|^2$ (which holds for any linear combination of creation or annihilation operators since $\{a(\alpha),a(\alpha)^\dagger\}=\|\alpha\|_2^2\mathbf1$) and noting that at fixed $(i,l)$ each $k\in A_v$ determines at most one $j\in B_v$ yields the exact same bound $t_e(h^3\mu)|A|N_{\rm exc}(x)$ (with $|D|$ for the row leg). Finally, summing over all $|K_{\rm cls}^4|=(4L_{\rm bin})^4$ quadruples $v$ via $\|\sum_v u_v\|^2\le(4L_{\rm bin})^4\sum_v\|u_v\|^2$ multiplies the per-quadruple bound by $(4L_{\rm bin})^4\cdot(4L_{\rm bin})^4=(4L_{\rm bin})^8$, yielding $C_{\rm sh}(t_e,A)=(4L_{\rm bin})^8 t_e(h^3\mu)|A|N_{\rm exc}(x)$ for every scalar, column-leg, and row-leg sum.

\emph{Step 2 (Vanishing of the full-shift commutator on support $U$ and the factor $3$).}
Consider the first sum $\sum_{i,j,k}e_i\operatorname{Re}\langle c_j x,[F_{ij},F_{ik}^\dagger]c_k x\rangle$ in $\mathcal E_{\rm odd}(x)$. First verify that the full-shift part vanishes identically on $U$: for fixed $(i,j,k)$, $F_{ij}^{\rm full}=\alpha_{ij}\rho_{q_1}$ and $F_{ik}^{\rm full}=\alpha_{ik}\rho_{q_2}$ with $q_1,q_2\in\mathcal T$, where $\rho_q=\sum_{a,b}E_q(a,b)a_a^\dagger a_b$ and $E_q(a,b)=\mathbf1_{\sigma_a=\sigma_b,\,k_a-k_b=q}$. Because $[a_a^\dagger a_b, a_c^\dagger a_d]=\delta_{bc}a_a^\dagger a_d-\delta_{ad}a_c^\dagger a_b$, we have $[\rho_{q_1},\rho_{q_2}^\dagger]=\sum_{a,b}(E_{q_1}E_{-q_2}-E_{-q_2}E_{q_1})(a,b)a_a^\dagger a_b$, and hence
\[
 \langle c_j x,[\rho_{q_1},\rho_{q_2}^\dagger]c_k x\rangle
 =\sum_{a,b}(E_{q_1}E_{-q_2}-E_{-q_2}E_{q_1})(a,b)\langle a_a c_j x,a_b c_k x\rangle.
\]
By the support hypothesis $a_m c_j x=0$ for $m\notin U$, only pairs $(a,b)\in U\times U$ contribute. For every $b\in U$ and $n\in\{q_1,-q_2\}\subset\mathcal T$, the padding hypothesis $U+\mathcal T\subseteq\widetilde P$ guarantees the existence of an orbital $m\in\widetilde P$ with $\sigma_m=\sigma_b$ and $k_m=k_b+n$ (unique by injectivity). Therefore
\[
 (E_{q_1}E_{-q_2})(a,b)=\mathbf1_{\sigma_a=\sigma_b,\,k_a-k_b=q_1-q_2}=(E_{-q_2}E_{q_1})(a,b)\qquad(\forall a,b\in U),
\]
proving $\langle c_j x,[F_{ij}^{\rm full},(F_{ik}^{\rm full})^\dagger]c_k x\rangle=0$ for all $i,j,k$.

Next, for any orbital $l\in\mathcal S_{\rm surf}$ ($E_l\le2Q$) and any $q\in\mathcal T$ ($|hq|\le Q\le1/5$), the triangle inequality gives $|h(k_l+q)|^2-|hk_l|^2\le 5Q$, so $E(k_l+q)\le 2Q+3Q=5Q$ (i.e., $k_l+q\in\mathcal S_{\rm out}$). Hence $W_{ij}^{\rm bin}$ is supported inside $\mathcal S_{\rm surf}\times\mathcal S_{\rm surf}$ while $W_{ij}^{\rm full}$ maps $\mathcal S_{\rm surf}$ into $\mathcal S_{\rm out}$ (and vice versa). Letting $\widetilde W_{ij}$ and $\widetilde W_{ij}^{\rm full}$ denote their restrictions (trimming) to $\mathcal S_{\rm out}\times\mathcal S_{\rm out}$, subtracting the vanishing $[F_{ij}^{\rm full},(F_{ik}^{\rm full})^\dagger]$ term leaves only matrix entries inside $\mathcal S_{\rm out}\times\mathcal S_{\rm out}$:
\[
 \sum_{j,k}\operatorname{Re}\langle c_j x,[F_{ij},F_{ik}^\dagger]c_k x\rangle
 =\sum_{j,k}\operatorname{Re}\langle c_j x,[\widetilde F_{ij},\widetilde F_{ik}^\dagger]c_k x\rangle
 -\sum_{j,k}\operatorname{Re}\langle c_j x,[\widetilde F_{ij}^{\rm full},(\widetilde F_{ik}^{\rm full})^\dagger]c_k x\rangle.
\]
For any one-body matrices $V_j$ on $\mathcal S_{\rm out}\times\mathcal S_{\rm out}$ (with $G_j=\sum_{a,b}V_j(a,b)a_a^\dagger a_b$), expanding $[G_j,G_k^\dagger]=\sum_{a,b,d}V_j(a,b)\overline{V_k(d,b)}a_a^\dagger a_d-\sum_{a,b,d}V_j(a,b)\overline{V_k(a,d)}a_d^\dagger a_b$ and normal ordering the second term via $a_d^\dagger a_b=\delta_{bd}\mathbf1-a_b a_d^\dagger$ gives the two-sided identity
\begin{align*}
 \sum_{j,k}\operatorname{Re}\langle c_j x,[G_j,G_k^\dagger]c_k x\rangle
 ={}&\sum_b\Bigl\|\sum_j\Bigl(\sum_a\overline{V_j(a,b)}a_a\Bigr)c_j x\Bigr\|^2
 +\sum_a\Bigl\|\sum_j\Bigl(\sum_b\overline{V_j(a,b)}a_b^\dagger\Bigr)c_j x\Bigr\|^2\\
 &-\sum_{a,b}\Bigl\|\sum_j\overline{V_j(a,b)}c_j x\Bigr\|^2.
\end{align*}
Dropping the negative third term for $V_j=\widetilde W_{ij}$ gives at most the column-leg plus row-leg sums (each $\le C_{\rm sh}(2Q+\gamma,\mathcal S_{\rm out})$ by Step 1), while dropping the nonnegative first two terms for $-\sum\langle[\widetilde F_{ij}^{\rm full},(\widetilde F_{ik}^{\rm full})^\dagger]\rangle$ leaves $+\sum_{a,b}\|\sum_j\overline{\widetilde W_{ij}^{\rm full}(a,b)}c_j x\|^2\le C_{\rm sh}(2Q+\gamma,\mathcal S_{\rm out})$ by Step 1. Adding all three yields the exact coefficient $1+1+1=3$:
\[
 \sum_i e_i\sum_{j,k}\operatorname{Re}\langle c_j x,[F_{ij},F_{ik}^\dagger]c_k x\rangle
 \le 3 C_{\rm sh}(2Q+\gamma,\mathcal S_{\rm out}).
\]

\emph{Step 3 (Exact coefficients $1$, $8$, $6$ in $\mathcal E_{\rm odd}(x)$ and the mixed leg bounds).}
Write out the single-leg commutator $M_{ijk}:=[F_{ij},c_k]=\sum_l\mathrm{leg}_{ij}(k,l)c_l^{(\sigma_{kl})}$, where $\mathrm{leg}_{ij}(k,l):=-W_{ij}(k,l)$ if $\chi_k=1$ and $\mathrm{leg}_{ij}(k,l):=W_{ij}(l,k)$ if $\chi_k=0$, and $c_l^{(\sigma_{kl})}=c_l$ when $\chi_l=\chi_k$ (same particle/hole type) while $c_l^{(\sigma_{kl})}=c_l^\dagger$ when $\chi_l\neq\chi_k$ (opposite type). By the CAR operator-norm bound, $\|M_{ijk}x\|^2\le(\sum_l|\mathrm{leg}_{ij}(k,l)|^2)\|x\|^2$. For fixed $(i,j,k)$, momentum conservation determines $k_l$ uniquely from $k_k$ and $q=\pm(k_j-k_i)$, so at most one mode per class ($4L_{\rm bin}$ modes in total) has $\mathrm{leg}_{ij}(k,l)\neq0$, each of modulus $\le h^3 p_*$; thus $\sum_l|\mathrm{leg}_{ij}(k,l)|^2\le 4L_{\rm bin}(h^3 p_*)^2$. Because $i\in\mathcal S_{\rm surf}$ ($e_i\le 2Q+\gamma$) and each soft partner $j,k$ obeys $|h(k_j-k_i)|\le Q$ (at most $(4Q/h)^3$ partners for $h\le Q$), summing over $i,j,k$ yields the exact coefficient $1$ on the scalar census:
\[
 \sum_i e_i\sum_{j,k}\|M_{ijk}x\|^2
 \le\sum_i e_i\sum_{j,k}\sum_l|\mathrm{leg}_{ij}(k,l)|^2\|x\|^2
 \le\mathcal V_h(2Q+\gamma)\|x\|^2,
\]
where $\mathcal V_h(t_e):=|\mathcal S_{\rm surf}|t_e(4Q/h)^6(4L_{\rm bin})(h^3 p_*)^2$, so $h^3\mathcal V_h(t_e)=(h^3|\mathcal S_{\rm surf}|)t_e(4Q)^6(4L_{\rm bin})p_*^2\lesssim Q t_e Q^6 L_{\rm bin} p_*^2$.

For the $L_{ik}=\sum_j c_j^\dagger M_{ijk}$ sum, split $M_{ijk}=M_{ijk}^{\rm same}+M_{ijk}^{\rm opp}$ by masking $W_{ij}$ according to whether $\chi_l=\chi_k$ (`same`) or $\chi_l\neq\chi_k$ (`opp`), so $L_{ik}=L_{ik}^{\rm same}+L_{ik}^{\rm opp}$ with
\[
 L_{ik}^{\rm same}=\sum_{j,l}A_{jl}^{\rm same}c_j^\dagger c_l,\qquad
 L_{ik}^{\rm opp}=\sum_{j,l}A_{jl}^{\rm opp}c_j^\dagger c_l^\dagger,
\]
where $A_{jl}^{\rm same/opp}$ are the two type-masked slices of $\mathrm{leg}_{ij}(k,l)$ (each having squared Hilbert--Schmidt mass $\le\sum_{j,l}|\mathrm{leg}_{ij}(k,l)|^2$). Apply $\|L_{ik}x\|^2\le 2(\|L_{ik}^{\rm same}x\|^2+\|L_{ik}^{\rm opp}x\|^2)$:
\begin{itemize}
\item For the one-body mover $L_{ik}^{\rm same}=\sum A_{jl}^{\rm same}c_j^\dagger c_l$, normal ordering $[(L_{ik}^{\rm same})^\dagger,L_{ik}^{\rm same}]=\sum(A^\dagger A)_{jl}c_j^\dagger c_l-\sum(A A^\dagger)_{jl}c_j^\dagger c_l$ and bounding $\langle x,\sum(A^\dagger A)_{jl}c_j^\dagger c_l x\rangle=\sum_m\|\sum_l A_{ml}c_l x\|^2\le(\sum_{m,l}|A_{ml}|^2)\|x\|^2$ (and dropping $-\sum_m\|\sum_j\overline{A_{jm}}c_j x\|^2\le0$) yields $\|L_{ik}^{\rm same}x\|^2\le\|(L_{ik}^{\rm same})^\dagger x\|^2+\|A^{\rm same}\|_{\rm HS}^2\|x\|^2$.
\item For the pair creator $L_{ik}^{\rm opp}=\frac12\sum(A_{jl}^{\rm opp}-A_{lj}^{\rm opp})c_j^\dagger c_l^\dagger$, the pair-creation CAR bound from Lemma~\ref{lem:joint-two-gap}(ii) gives $\|L_{ik}^{\rm opp}x\|^2\le\|(L_{ik}^{\rm opp})^\dagger x\|^2+\frac12\sum_{j,l}|A_{jl}^{\rm opp}-A_{lj}^{\rm opp}|^2\|x\|^2\le\|(L_{ik}^{\rm opp})^\dagger x\|^2+2\|A^{\rm opp}\|_{\rm HS}^2\|x\|^2$.
\end{itemize}
Multiplying by $2$ yields
\[
 \|L_{ik}x\|^2\le 2\Bigl(\|(L_{ik}^{\rm same})^\dagger x\|^2+\|(L_{ik}^{\rm opp})^\dagger x\|^2\Bigr)+6\Bigl(\sum_{j,l}|\mathrm{leg}_{ij}(k,l)|^2\Bigr)\|x\|^2.
\]
Now $(L_{ik}^{\rm same/opp})^\dagger x=\sum_j(M_{ijk}^{\rm same/opp})^\dagger c_j x$, where each $M_{ijk}^{\rm same/opp}$ splits into a column leg ($\chi_k=1$, on $\mathcal S_{\rm out}$) and a row leg ($\chi_k=0$, on $\mathcal S_{\rm out}$), so Step 1 bounds $\sum_i e_i\sum_k\|(L_{ik}^{\rm same/opp})^\dagger x\|^2\le 2 C_{\rm sh}(2Q+\gamma,\mathcal S_{\rm out})$. Multiplying by $2$ for the sum of `same` and `opp` yields $2\cdot(2+2)=8\,C_{\rm sh}(2Q+\gamma,\mathcal S_{\rm out})$, while the Hilbert--Schmidt term gives $6\mathcal V_h(2Q+\gamma)\|x\|^2$. Plugging Steps 2 and 3 into the odd-remainder bound of Sect.~\ref{sec:close-window},
\[
 \mathcal E_{\rm odd}(x)\le\sum_i e_i\Bigl(\sum_{j,k}\operatorname{Re}\langle c_j x,[F_{ij},F_{ik}^\dagger]c_k x\rangle
 +\sum_{j,k}\|M_{ijk}x\|^2+\eta\sum_k\|F_{ik}x\|^2+\eta^{-1}\sum_k\|L_{ik}x\|^2\Bigr),
\]
produces $\mathcal E_{\rm odd}(x)\le(3+8/\eta)C_{\rm sh}(2Q+\gamma,\mathcal S_{\rm out})+(1+6/\eta)\mathcal V_h(2Q+\gamma)\|x\|^2+\eta P_x$.

For the two mixed-leg sums from Lemma~\ref{lem:joint-two-gap}(ii):
\begin{itemize}
\item For $k\in\mathcal B_R$ ($|hk_k|\le 1+R$), any shifted neighbor $l$ at transfer $|hq|\le Q$ satisfies $|hk_l|\le 1+R+Q$, i.e.\ $l\in\mathcal B_{R+Q}$; splitting $M_{ijk}^\dagger c_j$ into its column leg ($\chi_k=1$) and row leg ($\chi_k=0$) and applying Step 1 on $A=D=\mathcal B_{R+Q}$ with $f_i\le 2Q+g_h$ on $i\in\mathcal S_{\rm surf}$ gives $\sum_i f_i\sum_{k\in\mathcal B_R}\|\sum_j M_{ijk}^\dagger c_j x\|^2\le 2 C_{\rm sh}(2Q+g_h,\mathcal B_{R+Q})$.
\item For the scalar anticommutator $s_{ijkl}=\{c_l,M_{ijk}\}$, the formula for $M_{ijk}$ shows that $s_{ijkl}=0$ unless $\chi_l\neq\chi_k$ (opposite particle/hole type) and $|h(k_l-k_k)|\le Q$, which forces $k,l\in\mathcal S_{\rm surf}$ (since crossing the unit sphere by $\le Q$ keeps both deviations $\le 2Q$); applying the scalar bound of Step 1 on $A=\mathcal S_{\rm surf}$ with $f_i\le 2Q+g_h$ gives $\frac12\sum_i f_i\sum_{k,l}\|\sum_j\overline{s_{ijkl}}c_j x\|^2\le C_{\rm sh}(2Q+g_h,\mathcal S_{\rm surf})$.
\end{itemize}

(iii) Disjoint $h$-cubes of side $h$ centered at $k_i$ lie within $\sqrt3 h/2$ of the corresponding shells/ball: for $100h\le 2Q\le 2/5$, the thickened annulus around $||p|^2-1|\le 4Q$ (resp. $10Q$) has volume $O(Q)$, giving $h^3|\mathcal S_{\rm surf}|\lesssim Q$ and $h^3|\mathcal S_{\rm out}|\lesssim Q$; for $h\le 1+R+Q$, the thickened ball of radius $1+R+Q+\sqrt3 h/2\le 2(1+R+Q)$ has volume $O((1+R+Q)^3)$, giving $h^3|\mathcal B_{R+Q}|\lesssim(1+R+Q)^3$.
\end{proof}

\noindent\emph{Remark.} Substituting the explicit numerical counts of Sect.~\ref{sec:explicit-joint} into Lemmas~\ref{lem:penalized-screen}, \ref{lem:bin-annihilation}, \ref{lem:joint-two-gap}, and~\ref{lem:odd-shift} yields Lemma~\ref{lem:explicit-joint} with its exact coefficients.

\subsection{Four-band Gaussian decomposition and finite-window Hamiltonian lower bound}
\label{app:four-bands}
Fix the Gaussian cutoffs $0<m\le b_{\rm low}\le U_{\rm hi}\le B$, transfer cutoffs $0<Q\le R$, and a positive integer $n_{\rm F}$ (with Fejér cutoff radius $R_{\rm reg}:=3h n_{\rm F}$). Write $w_{\rm lo}(q):=c V_{m,b_{\rm low}}(hq)$, $w_{\rm main}(q):=c V_{b_{\rm low},U_{\rm hi}}(hq)$, and $w_{\rm hi}(q):=c V_{U_{\rm hi},B}(hq)$, so that $w_{\rm full}:=c V_{mB}(h\cdot)=w_{\rm lo}+w_{\rm main}+w_{\rm hi}$. Let $\Phi_{n_{\rm F}}(q):=\prod_{\alpha=1}^3(1-|q_\alpha|/n_{\rm F})_+$ be the 3D Fejér kernel (normalized at $\Phi_{n_{\rm F}}(0)=1$, supported in $|hq|\le R_{\rm reg}$), and decompose $w_{\rm full}=w_{\rm central}+w_{\rm soft}+w_{\rm med}+w_{\rm reg}+w_{\rm hi}$, where:
\begin{align*}
 w_{\rm central}(q)&:=w_{\rm lo}(0)\mathbf1_{q=0}, &
 w_{\rm soft}(q)&:=w_{\rm lo}(q)\mathbf1_{0<|hq|\le Q},\\
 w_{\rm reg}(q)&:=w_{\rm main}(q)\Phi_{n_{\rm F}}(q), &
 w_{\rm med}(q)&:=w_{\rm lo}(q)\mathbf1_{|hq|>Q}+w_{\rm main}(q)\bigl(1-\Phi_{n_{\rm F}}(q)\bigr).
\end{align*}
In particular, $w_{\rm med}(0)=0$, and the non-soft sum decomposes as $w_{\rm med}+w_{\rm reg}+w_{\rm hi}=w_{\rm hard}+w_{\rm softRem}+w_{\rm hardRem}$, where $w_{\rm hard}(q):=w_{\rm full}(q)\mathbf1_{Q<|hq|\le R}$, $w_{\rm softRem}(q):=(w_{\rm main}+w_{\rm hi})(q)\mathbf1_{|hq|\le Q}$, and $w_{\rm hardRem}(q):=w_{\rm full}(q)\mathbf1_{|hq|>R}$.

Each Gaussian band kernel $q\mapsto c V_{a,b}(hq)$ ($0<a\le b$) is a positive-definite function on $\mathbb Z^3$: writing $V_{a,b}(hq)=2\pi\int_a^b t^{-3}e^{-|hq|^2/(4t^2)}\,dt$ and expressing $q\mapsto e^{-|hq|^2/(4t^2)}$ as the Fourier series of the nonnegative periodic heat kernel on $\mathbb T^3$, pushing forward along $x\mapsto(x,-x)\in\mathbb T^3\times\mathbb T^3$ defines a finite nonnegative Borel \emph{transfer measure} $\mu$ on $\mathbb T^3\times\mathbb T^3$ satisfying $\int e^{i(p_1\cdot t_1+p_2\cdot t_2)}\,d\mu(t_1,t_2)=\mathbf1_{p_1+p_2=0}w(p_2)$ and total mass $\mu(\mathbb T^3\times\mathbb T^3)=w(0)$. Multiplying $w_{\rm main}$ by the Fejér symbol $\Phi_{n_{\rm F}}\ge0$ (whose Fourier series is the nonnegative Fejér kernel on $\mathbb T^3$) convolves $\mu_{\rm main}$ with a nonnegative probability kernel, so both $w_{\rm reg}$ and $w_{\rm hi}$ admit finite nonnegative transfer measures $\mu_{\rm reg},\mu_{\rm hi}$.

For a finite symmetric transfer set $S$ containing $0$, $\mathcal T$, and all momentum differences on the basis, write $W_{\rm per}(w;x):=\frac{h^3}{2}\sum_{q\in S}w(q)\langle x,(\rho_q^\dagger\rho_q-\widehat N_{\rm edge}(q))x\rangle$ for the periodic pair energy and $E_{\rm ex}(w):=-\frac{h^3}{2}\sum_{q\in S}w(q)|\mathcal E_{\rm fill}(q)|$ for the sea exchange energy (where $\mathcal E_{\rm fill}(q)$ counts filled-to-filled edges at transfer $q$).

\begin{lemma}[Four-band interaction lower bound and residual tails]
\label{lem:four-bands}
Assume the mesh and cutoff hypotheses of Lemma~\ref{lem:bin-annihilation} with $m\le Q\le b_{\rm low}\le U_{\rm hi}\le B$, $Q\le R$, and $R_{\rm reg}\ge1$. Let $x$ be an $N$-electron vector ($N=2n_{\rm el}$), let $u_{\rm reg}\in[100h,1]$, $\theta_{\rm reg}>0$, $\tau>0$, and $\varepsilon_{\rm ex}>0$, and set $\sigma_{\rm shell}:=c\int_{|y|\le1}V_{b_{\rm low},U_{\rm hi}}(e_1-y)\,dy$. There exists $h_0=h_0(b_{\rm low},U_{\rm hi},\varepsilon_{\rm ex})>0$ such that whenever $0<h\le h_0$:
\begin{enumerate}
\item[(i)] \emph{(Four-band lower bound.)} With $N_F=2|\mathcal B_h|$ and $r_q^2=h^3 w_{\rm soft}(q)$,
\begin{align*}
 W_{\rm per}(w_{\rm full};x)\ge{}&\Bigl(E_{\rm ex}(w_{\rm full})+\Delta_{\rm chg}(N,N_F)-C_s\Bigr)\|x\|^2
 +\sum_{q\in\mathcal T}\frac{r_q^2}{2}\|\rho_q x\|^2\\
 &+2h^3\operatorname{Re}\langle x,\mathcal S_{w_{\rm med}+w_{\rm reg}+w_{\rm hi}}x\rangle
 -\ell_{\rm band}N_{\rm exc}(x)\\
 &-C_{\rm lin}(g_h,Q,c)K(E+g_h)-d_0 K(E),
\end{align*}
where $\Delta_{\rm chg}(N,N_F):=\frac{h^3}{2}w_{\rm lo}(0)[N^2-(N-N_F)]+\frac{h^3}{2}N_F^2(w_{\rm reg}(0)+w_{\rm hi}(0))+(h^3 w_{\rm reg}(0)N_F-\sigma_{\rm shell})(N-N_F)$ reproduces the sea charge terms of Lemma~\ref{lem:sea-limits}(ii), and
\begin{align*}
 \ell_{\rm band}&\lesssim\frac{Q^3 c}{m^2}+h^3\sum_{q\in S}w_{\rm med}(q)+c\varepsilon_{\rm ex}+\frac{c U_{\rm hi}^2}{hn_{\rm F}}
 +w_{\rm reg}(0)\bigl(u_{\rm reg}+\sqrt{u_{\rm reg}R_{\rm reg}^3}+\theta_{\rm reg}\bigr)+w_{\rm hi}(0),\\
 d_0&\lesssim w_{\rm reg}(0)\frac{R_{\rm reg}^3+R_{\rm reg}^6/\theta_{\rm reg}}{u_{\rm reg}}.
\end{align*}
Here $h^3\sum_{q\in S}w_{\rm med}(q)\lesssim c b_{\rm low}+c U_{\rm hi}^2/(h n_{\rm F})$.
\item[(ii)] \emph{(Residual direct tails.)} With $f_i=E_i+g_h$,
\begin{align*}
 2h^3\operatorname{Re}\langle x,\mathcal S_{w_{\rm med}+w_{\rm reg}+w_{\rm hi}-w_{\rm hard}}x\rangle
 \ge{}&-\frac{h^6}{\tau}\bigl(V_{\rm dir}(w_{\rm softRem})+V_{\rm dir}(w_{\rm hardRem})\bigr)\|x\|^2\\
 &-k_{\rm res}K(E+g_h),
\end{align*}
where $V_{\rm dir}(w)$ is the direct second-order vacuum sum of $w$ and
\[
 k_{\rm res}:=\tau\bigl[2+C_{\rm src}(g_h,b_{\rm low},\tau^{-1}c)+C_{\rm src}(g_h,R,\tau^{-1}c)\bigr].
\]
\end{enumerate}
\end{lemma}
\begin{proof}
(i) By additivity of $W_{\rm per}(\cdot;x)$, we bound the five pieces of $w_{\rm full}$ separately:
\begin{itemize}
\item \emph{Central mode ($w_{\rm central}$):} Since $\rho_0 x=N x$, $\widehat N_{\rm edge}(0)=N$, and $|\mathcal E_{\rm fill}(0)|=N_F$,
\[
 W_{\rm per}(w_{\rm central};x)=\frac{h^3}{2}w_{\rm lo}(0)(N^2-N)\|x\|^2
 =\Bigl[E_{\rm ex}(w_{\rm central})+\frac{h^3}{2}w_{\rm lo}(0)\bigl(N^2-(N-N_F)\bigr)\Bigr]\|x\|^2.
\]
\item \emph{Soft band ($w_{\rm soft}$):} For each $q\in\mathcal T$, partition the edge set $\mathcal E_q$ into sea-origin edges $\mathcal E_{\rm sea}(q)=\mathcal E_{\rm fill}(q)\sqcup\mathcal L_q$ (where the second endpoint $e_2$ is a hole label, $a_{e_2}=c_{e_2}^\dagger$, so $\|a_{e_2}x\|^2=1-\|c_{e_2}x\|^2\le\|x\|^2$) and particle-origin edges (where $a_{e_2}=c_{e_2}$ and $e_2$ is injective in $e$). Summing over $e\in\mathcal E_q$ gives $\langle x,\widehat N_{\rm edge}(q)x\rangle=\sum_{e\in\mathcal E_q}\|a_{e_2}x\|^2\le(|\mathcal E_{\rm fill}(q)|+|\mathcal L_q|)\|x\|^2+N_{\rm exc}(x)$. Multiplying by $\frac12 r_q^2$ and summing over $q\in\mathcal T$ yields
\[
 W_{\rm per}(w_{\rm soft};x)
 \ge E_{\rm ex}(w_{\rm soft})\|x\|^2+\sum_{q\in\mathcal T}\frac{r_q^2}{2}\|\rho_q x\|^2-C_s\|x\|^2-\Bigl(\sum_{q\in\mathcal T}\frac{r_q^2}{2}\Bigr)N_{\rm exc}(x),
\]
with $\sum_{q\in\mathcal T}\frac12 r_q^2\lesssim Q^3 c/m^2$ by Lemma~\ref{lem:bin-annihilation}(iii).
\item \emph{Medium band ($w_{\rm med}$):} For each $q\in S\setminus\{0\}$, write $P_q:=\sum_{(i,j)\in\mathcal L_q}c_i^\dagger c_j^\dagger$ for the full-lune pair creator (consistent with the binned pair creator $P_{q\alpha}$ of Lemma~\ref{lem:penalized-screen}), and set $A:=\rho_q^{\rm move}$, $D:=A^\dagger=\rho_{-q}^{\rm move}$, $B:=P_q$, and $E:=P_{-q}$, so that $\rho_q=A+B+E^\dagger$ and $\rho_{-q}=D+E+B^\dagger$. By the three-case CAR check in Step~1 of Lemma~\ref{lem:penalized-screen}, $[D,B]=0$ and $[A,E]=0$. Hence
\[
 \operatorname{Re}\langle Ax,Bx\rangle
 =\operatorname{Re}\langle x,A^\dagger Bx\rangle
 =\operatorname{Re}\langle x,BA^\dagger x\rangle
 =\operatorname{Re}\langle B^\dagger x,Dx\rangle,
\]
and symmetrically $\operatorname{Re}\langle Dx,Ex\rangle=\operatorname{Re}\langle E^\dagger x,Ax\rangle$. Expanding $\|\rho_q x\|^2+\|\rho_{-q}x\|^2$ yields
\begin{align*}
 \|\rho_q x\|^2+\|\rho_{-q}x\|^2
 ={}&\bigl(\|Ax\|^2+4\operatorname{Re}\langle Ax,E^\dagger x\rangle\bigr)
 +\bigl(\|Dx\|^2+4\operatorname{Re}\langle Dx,B^\dagger x\rangle\bigr)\\
 &+\|Bx\|^2+\|E^\dagger x\|^2+\|Ex\|^2+\|B^\dagger x\|^2\\
 &+2\operatorname{Re}\langle x,(EB+BE)x\rangle.
\end{align*}
Completing the squares $\|Ax+2E^\dagger x\|^2\ge0$ and $\|Dx+2B^\dagger x\|^2\ge0$ gives $\|Ax\|^2+4\operatorname{Re}\langle Ax,E^\dagger x\rangle\ge -4\|E^\dagger x\|^2$ and $\|Dx\|^2+4\operatorname{Re}\langle Dx,B^\dagger x\rangle\ge -4\|B^\dagger x\|^2$. Next, the pair-creator CAR $[P_q^\dagger,P_q]=\sum_{(i,j)\in\mathcal L_q}(1-c_i^\dagger c_i-c_j^\dagger c_j)$ (since distinct lines of $\mathcal L_q$ are disjoint at fixed $q$) implies
\[
 \|Bx\|^2-\|B^\dagger x\|^2
 =|\mathcal L_q|\|x\|^2-\sum_{(i,j)\in\mathcal L_q}\bigl(\|c_i x\|^2+\|c_j x\|^2\bigr)
 \ge|\mathcal L_q|\|x\|^2-N_{\rm exc}(x),
\]
and the same bound holds for $E$. Substituting these inequalities cancels the positive $\|B^\dagger x\|^2$ and $\|E^\dagger x\|^2$ terms against $-4\|B^\dagger x\|^2$ and $-4\|E^\dagger x\|^2$ to leave $-2\|B^\dagger x\|^2-2\|E^\dagger x\|^2$:
\[
 \|\rho_q x\|^2+\|\rho_{-q}x\|^2
 \ge\sum_{\sigma\in\{q,-q\}}\Bigl(|\mathcal L_\sigma|\|x\|^2-N_{\rm exc}(x)-2\|P_\sigma^\dagger x\|^2+2\operatorname{Re}\langle x,P_{-\sigma} P_\sigma x\rangle\Bigr).
\]
Multiply by $\frac{h^3}{2}w_{\rm med}(q)\ge0$, sum over $q\in S$ (using $w_{\rm med}(0)=0$, $w_{\rm med}(-q)=w_{\rm med}(q)$, and $S=-S$), divide by $2$, and subtract the edge-number bound $\frac{h^3}{2}\sum_{q\in S}w_{\rm med}(q)\langle x,\widehat N_{\rm edge}(q)x\rangle\le\frac{h^3}{2}\sum_{q\in S}w_{\rm med}(q)[(|\mathcal E_{\rm fill}(q)|+|\mathcal L_q|)\|x\|^2+N_{\rm exc}(x)]$. The $|\mathcal L_q|\|x\|^2$ terms cancel identically, the two $-\frac12 N_{\rm exc}(x)$ terms combine into $-(h^3\sum_{q\in S}w_{\rm med}(q))N_{\rm exc}(x)$, and $h^3\sum_{q\in S}w_{\rm med}(q)\operatorname{Re}\langle x,P_{-q} P_q x\rangle=2h^3\operatorname{Re}\langle x,\mathcal S_{w_{\rm med}}x\rangle$. Hence
\begin{align*}
 W_{\rm per}(w_{\rm med};x)
 \ge{}&E_{\rm ex}(w_{\rm med})\|x\|^2+2h^3\operatorname{Re}\langle x,\mathcal S_{w_{\rm med}}x\rangle\\
 &-h^3\sum_{q\in S}w_{\rm med}(q)\|P_q^\dagger x\|^2
 -\Bigl(h^3\sum_{q\in S}w_{\rm med}(q)\Bigr)N_{\rm exc}(x).
\end{align*}
Since $Q\le b_{\rm low}$, $w_{\rm med}(q)$ satisfies $0\le w_{\rm med}(q)\le c\min(4\pi/|hq|^2,4\pi/Q^2)$ for every $q\in\mathbb Z^3$ (using $V_{m,b_{\rm low}}(hq)\le 4\pi/|hq|^2\le 4\pi/Q^2$ on $|hq|>Q$ and $V_{b_{\rm low},U_{\rm hi}}(hq)\le 4\pi/b_{\rm low}^2\le 4\pi/Q^2$ everywhere), so Lemma~\ref{lem:bin-annihilation}(i) yields $h^3\sum_{q\in S}w_{\rm med}(q)\|P_q^\dagger x\|^2\le C_{\rm lin}(g_h,Q,c)K(E+g_h)$. For the weight mass $h^3\sum_{q\in S}w_{\rm med}(q)$, split $w_{\rm med}=w_{\rm lo}\mathbf1_{|hq|>Q}+w_{\rm main}(1-\Phi_{n_{\rm F}})$. For $t\ge h$, the one-dimensional Gaussian sum obeys $h\sum_{k\in\mathbb Z}e^{-h^2 k^2/(4t^2)}\le 2\sqrt\pi\,t+h\lesssim t$ and $h\sum_{k\in\mathbb Z}|hk|e^{-h^2 k^2/(4t^2)}\lesssim t^2$ (since $h\le m\le b_{\rm low}\le t$). Integrating $V_{a,b}(hq)=2\pi\int_a^b t^{-3}e^{-|hq|^2/(4t^2)}\,dt$ over $t\in[m,b_{\rm low}]$ gives $h^3\sum_q w_{\rm lo}(q)\lesssim c\int_m^{b_{\rm low}}dt\le c b_{\rm low}$. On the second piece, $1-\Phi_{n_{\rm F}}(q)=1-\prod_{a=1}^3(1-|q_a|/n_{\rm F})_+\le\sum_{a=1}^3|q_a|/n_{\rm F}\le 3|hq|/(h n_{\rm F})$, so integrating $t^{-3}\cdot t^4=t$ over $t\in[b_{\rm low},U_{\rm hi}]$ gives $h^3\sum_q w_{\rm main}(q)(1-\Phi_{n_{\rm F}}(q))\lesssim (c/(hn_{\rm F}))\int_{b_{\rm low}}^{U_{\rm hi}}t\,dt\lesssim c U_{\rm hi}^2/(h n_{\rm F})$.

\item \emph{Transfer-measure representation for $w_{\rm hi}$ and $w_{\rm reg}$:} For any even kernel $w$ admitting a nonnegative transfer measure $\mu$ on $\mathbb T^3\times\mathbb T^3$, define for each spin $s\in\{\uparrow,\downarrow\}$ and $z=(t_1,t_2)\in\mathbb T^3\times\mathbb T^3$ the physical fields
\[
 \Psi_{1,s}(t_1):=\sum_{i\in\mathcal P_s}e^{ip_i\cdot t_1}a_i=P_s(t_1)+U_s(t_1)^\dagger,\qquad
 \Psi_{2,t}(t_2):=\sum_{j\in\mathcal P_t}e^{ip_j\cdot t_2}a_j=Q_t(t_2)+V_t(t_2)^\dagger,
\]
where $\mathcal P_s=\mathcal P_s^+\sqcup\mathcal P_s^-$ splits the spin-$s$ orbitals into particle labels ($\mathcal P_s^+$, $a_i=c_i$) and hole labels ($\mathcal P_s^-$, $a_i=c_i^\dagger$), $p_i\in\mathbb Z^3$ is the physical lattice momentum of orbital $i$, and
\begin{align*}
 P_s(t_1)&:=\sum_{i\in\mathcal P_s^+}e^{ip_i\cdot t_1}c_i,&
 U_s(t_1)&:=\sum_{i\in\mathcal P_s^-}e^{-ip_i\cdot t_1}c_i,\\
 Q_t(t_2)&:=\sum_{j\in\mathcal P_t^+}e^{ip_j\cdot t_2}c_j,&
 V_t(t_2)&:=\sum_{j\in\mathcal P_t^-}e^{-ip_j\cdot t_2}c_j.
\end{align*}
Expanding $\|\Psi_{2,t}(t_2)\Psi_{1,s}(t_1)x\|^2=\sum_{i,i'\in\mathcal P_s}\sum_{j,j'\in\mathcal P_t}e^{i(p_{i'}-p_i)\cdot t_1+i(p_{j'}-p_j)\cdot t_2}\langle x,a_i^\dagger a_j^\dagger a_{j'}a_{i'}x\rangle$ and integrating against $\mu$ (which picks out $(p_{i'}-p_i)+(p_{j'}-p_j)=0$ with weight $w(p_{j'}-p_j)=w(q)$, where $q:=p_{i'}-p_i=p_j-p_{j'}$) reproduces the normal-ordered scattering operator $\sum_{q\in S}w(q)(\rho_q^\dagger\rho_q-\widehat N_{\rm edge}(q))$ upon summing over $s,t\in\{\uparrow,\downarrow\}$:
\begin{equation}
 W_{\rm per}(w;x)
 =\frac{h^3}{2}\sum_{s,t\in\{\uparrow,\downarrow\}}\int_{\mathbb T^3\times\mathbb T^3}\|\Psi_{2,t}(t_2)\Psi_{1,s}(t_1)x\|^2\,d\mu(t_1,t_2).
 \label{eq:transfer-gram}
\end{equation}
At fixed $(s,t)$ and $z=(t_1,t_2)$ (suppressing subscripts $s,t$ and argument $z$), the hole fields satisfy the exact CAR relations
\[
 \{U,U^\dagger\}=|U|\mathbf 1,\qquad
 \{V,V^\dagger\}=|V|\mathbf 1,\qquad
 \{U,V^\dagger\}=K(z)\mathbf 1,\qquad
 \{V,U^\dagger\}=\overline{K(z)}\mathbf 1,
\]
where $|U|:=|\mathcal P_s^-|=|\mathcal B_h|$, $|V|:=|\mathcal P_t^-|=|\mathcal B_h|$, and $K(z):=\delta_{st}\sum_{i\in\mathcal P_s^-}e^{ip_i\cdot(t_2-t_1)}$. Since $\mathcal P_t^+\cap\mathcal P_s^-=\emptyset$, we also have $QU^\dagger=-U^\dagger Q$. Moreover, $\|U\|,\|V\|,\|U^\dagger\|,\|V^\dagger\|\le\sqrt{d_{\rm hole}}$ and $|K(z)|\le d_{\rm hole}$, where $d_{\rm hole}:=C_{\rm hole}/h^3$ bounds $|\mathcal B_h|$ (for $h\le1$). Writing $A:=QP$, $D:=V^\dagger P-U^\dagger Q$, and $B:=V^\dagger U^\dagger$, we have $\Psi_{2,t}(t_2)\Psi_{1,s}(t_1)=(Q+V^\dagger)(P+U^\dagger)=A+D+B$.

\item \emph{High band ($w_{\rm hi}$):} In Eq.~\eqref{eq:transfer-gram} with $\mu=\mu_{\rm hi}$, expand $\|(A+D)+Bx\|^2$ and drop $\|(A+D)x\|^2\ge0$:
\[
 \|\Psi_{2,t}\Psi_{1,s}x\|^2
 \ge\|Bx\|^2+2\operatorname{Re}\langle x,A^\dagger B x\rangle+2\operatorname{Re}\langle x,B^\dagger D x\rangle.
\]
We evaluate the first and third terms by CAR normal ordering:
\begin{enumerate}
\item[(a)] \emph{Vacuum norm $\|Bx\|^2=\|V^\dagger U^\dagger x\|^2$:} Applying $\|V^\dagger y\|^2=|V|\|y\|^2-\|Vy\|^2$ to $y=U^\dagger x$ and substituting $VU^\dagger x=\overline{K}x-U^\dagger Vx$ gives
\begin{align*}
 \|V^\dagger U^\dagger x\|^2
 &=|V|\bigl(|U|\|x\|^2-\|Ux\|^2\bigr)-\|\overline{K}x-U^\dagger Vx\|^2\\
 &=(|U||V|-|K|^2)\|x\|^2-|V|\|Ux\|^2+2\operatorname{Re}\langle\overline{K}x,U^\dagger Vx\rangle-\|U^\dagger Vx\|^2.
\end{align*}
Using $|\operatorname{Re}\langle\overline{K}x,U^\dagger Vx\rangle|=|\operatorname{Re}\langle\overline{K}Ux,Vx\rangle|\le|K|\|Ux\|\|Vx\|\le\frac12 d_{\rm hole}(\|Ux\|^2+\|Vx\|^2)$ and $\|U^\dagger Vx\|^2\le|U|\|Vx\|^2\le d_{\rm hole}\|Vx\|^2$ gives
\[
 \|V^\dagger U^\dagger x\|^2\ge(|U||V|-|K|^2)\|x\|^2-2d_{\rm hole}\bigl(\|Ux\|^2+\|Vx\|^2\bigr).
\]
\item[(b)] \emph{Mixed term $B^\dagger D=UV(V^\dagger P-U^\dagger Q)$:} Moving $V^\dagger$ and $U^\dagger$ to the left using $VV^\dagger=|V|-V^\dagger V$, $UV^\dagger=K-V^\dagger U$, $VU^\dagger=\overline{K}-U^\dagger V$, and $UU^\dagger=|U|-U^\dagger U$ yields the exact identity
\begin{equation}
 B^\dagger D=L_{\rm lin}+V^\dagger(UVP)-U^\dagger(UVQ),\qquad
 L_{\rm lin}:=|V|UP-KVP-\overline{K}UQ+|U|VQ.
 \label{eq:double-mixed}
\end{equation}
Since $\|UVw\|\le\sqrt{|U||V|}\|w\|\le d_{\rm hole}\|w\|$, Cauchy--Schwarz bounds the two cubic expectations by
\begin{align*}
 2\bigl|\operatorname{Re}\langle Vx,UVPx\rangle\bigr|&\le 2d_{\rm hole}\|Vx\|\|Px\|\le d_{\rm hole}\bigl(\|Vx\|^2+\|Px\|^2\bigr),\\
 2\bigl|\operatorname{Re}\langle Ux,UVQx\rangle\bigr|&\le 2d_{\rm hole}\|Ux\|\|Qx\|\le d_{\rm hole}\bigl(\|Ux\|^2+\|Qx\|^2\bigr).
\end{align*}
\end{enumerate}
Adding (a) and (b) yields the pointwise lower bound
\begin{align*}
 \|\Psi_{2,t}\Psi_{1,s}x\|^2
 \ge{}&(|U||V|-|K|^2)\|x\|^2+2\operatorname{Re}\langle x,A^\dagger Bx\rangle+2\operatorname{Re}\langle x,L_{\rm lin}x\rangle\\
 &-3d_{\rm hole}\bigl(\|Ux\|^2+\|Vx\|^2+\|Px\|^2+\|Qx\|^2\bigr).
\end{align*}
Now integrate over $\mu_{\rm hi}$ and sum over $s,t\in\{\uparrow,\downarrow\}$:
\begin{itemize}
\item $\int(|U||V|-|K(z)|^2)\,d\mu_{\rm hi}=w_{\rm hi}(0)|\mathcal P_s^-||\mathcal P_t^-|-\delta_{st}\sum_{i,j\in\mathcal P_s^-}w_{\rm hi}(p_j-p_i)$. Summing over $s,t$ and multiplying by $\frac{h^3}{2}$ gives $\frac{h^3}{2}N_F^2 w_{\rm hi}(0)+E_{\rm ex}(w_{\rm hi})$.
\item In $A^\dagger B=P^\dagger Q^\dagger V^\dagger U^\dagger$, each monomial $c_i^\dagger c_j^\dagger c_l^\dagger c_k^\dagger=(c_j^\dagger c_l^\dagger)(c_i^\dagger c_k^\dagger)$ carries the phase $e^{i(p_k-p_i)\cdot t_1+i(p_l-p_j)\cdot t_2}$. Integrating against $\mu_{\rm hi}$ enforces $p_i-p_k=p_l-p_j=:q$ with weight $w_{\rm hi}(q)$, so summing over $s,t$ and multiplying by $\frac{h^3}{2}$ yields $h^3\sum_q w_{\rm hi}(q)\operatorname{Re}\langle x,P_{-q}^\dagger P_q^\dagger x\rangle=2h^3\operatorname{Re}\langle x,\mathcal S_{w_{\rm hi}}x\rangle$.
\item $\int L_{\rm lin}(z)\,d\mu_{\rm hi}=0$: every monomial in $L_{\rm lin}$ annihilates one hole ($p_{\rm hole}\in\mathcal B_h$) and one particle ($p_{\rm part}\notin\mathcal B_h$) with total phase momentum $u_1+u_2=p_{\rm part}-p_{\rm hole}\neq0$, because the filled sea and its complement are disjoint.
\item For any field $F\in\{U,V,P,Q\}$, $\int\|F(z)x\|^2\,d\mu_{\rm hi}=w_{\rm hi}(0)\sum_{i\in F}\|c_i x\|^2$ because off-diagonal terms $i\neq i'$ carry nonzero momentum $p_{i'}-p_i\neq0$. Summing $\|U_s x\|^2+\|V_t x\|^2+\|P_s x\|^2+\|Q_t x\|^2$ over $s,t\in\{\uparrow,\downarrow\}$ gives $4N_{\rm exc}(x)$; multiplying by $-3d_{\rm hole}\cdot\frac{h^3}{2}$ produces $-6(h^3 d_{\rm hole})w_{\rm hi}(0)N_{\rm exc}(x)\gtrsim -w_{\rm hi}(0)N_{\rm exc}(x)$.
\end{itemize}
This completes the high-band lower bound.

\item \emph{Regular band ($w_{\rm reg}$):} In Eq.~\eqref{eq:transfer-gram} with $\mu=\mu_{\rm reg}$, we retain the quadratic normal-ordered terms rather than dropping $\|(A+D)x\|^2$. Expanding $\|((A+D)+B)x\|^2$ completely and normal-ordering $\|Bx\|^2$ (via $VV^\dagger=|V|-V^\dagger V$, $UV^\dagger=K-V^\dagger U$, $VU^\dagger=\overline{K}-U^\dagger V$, $UU^\dagger=|U|-U^\dagger U$), $\|Dx\|^2=\|V^\dagger Px\|^2+\|U^\dagger Qx\|^2-2\operatorname{Re}\langle V^\dagger Px,U^\dagger Qx\rangle$ (via $\|V^\dagger Px\|^2=|V|\|Px\|^2-\|VPx\|^2$, $\|U^\dagger Qx\|^2=|U|\|Qx\|^2-\|UQx\|^2$, and $(V^\dagger P)^\dagger(U^\dagger Q)=\overline{K}P^\dagger Q-(UP)^\dagger(VQ)$), and $B^\dagger D$ (Eq.~\eqref{eq:double-mixed}) produces the exact pointwise decomposition
\[
 \|\Psi_{2,t}\Psi_{1,s}x\|^2
 =(|U||V|-|K|^2)\|x\|^2+2\operatorname{Re}\langle x,A^\dagger B x\rangle+2\operatorname{Re}\langle x,L_{\rm lin}x\rangle
 +\mathcal N_{s,t}(z;x)+\mathcal Q_{s,t}(z;x),
\]
where the quadratic normal-ordered piece is
\begin{align*}
 \mathcal N_{s,t}(z;x)
 :={}&|V|\bigl(\|Px\|^2-\|Ux\|^2\bigr)+|U|\bigl(\|Qx\|^2-\|Vx\|^2\bigr)\\
 &+2\operatorname{Re}\bigl(K\langle Ux,Vx\rangle\bigr)-2\operatorname{Re}\bigl(\overline{K}\langle Px,Qx\rangle\bigr),
\end{align*}
and the exact quartic-and-cubic remainder is
\begin{align*}
 \mathcal Q_{s,t}(z;x)
 :={}&\|QPx\|^2+\|UVx\|^2-\|VPx\|^2-\|UQx\|^2+2\operatorname{Re}\langle UPx,VQx\rangle\\
 &+2\operatorname{Re}\langle QPx,(V^\dagger P-U^\dagger Q)x\rangle
 +2\operatorname{Re}\langle Vx,UVPx\rangle-2\operatorname{Re}\langle Ux,UVQx\rangle.
\end{align*}
Integrating the first three terms over $\mu_{\rm reg}$ and summing over $s,t$ yields $\frac{h^3}{2}N_F^2 w_{\rm reg}(0)+E_{\rm ex}(w_{\rm reg})$ and $2h^3\operatorname{Re}\langle x,\mathcal S_{w_{\rm reg}}x\rangle$ exactly as in the high band, while $\int L_{\rm lin}\,d\mu_{\rm reg}=0$. For the quadratic piece $\mathcal N_{s,t}$, writing $N_s^+:=\sum_{i\in\mathcal P_s^+}\|c_i x\|^2$ and $N_s^-:=\sum_{i\in\mathcal P_s^-}\|c_i x\|^2$ and noting that particle conservation on an $N$-electron vector gives $\sum_s(N_s^+-N_s^-)=(N-N_F)\|x\|^2$, the diagonal integrals yield
\[
 \frac{h^3}{2}\sum_{s,t}w_{\rm reg}(0)\bigl(|\mathcal P_t^-|(N_s^+-N_s^-)+|\mathcal P_s^-|(N_t^+-N_t^-)\bigr)
 =h^3 w_{\rm reg}(0)N_F(N-N_F)\|x\|^2,
\]
while the overlap terms integrate to the spin-diagonal exchange expectation
\[
 h^3\sum_{s\in\{\uparrow,\downarrow\}}\Bigl(\sum_{i\in\mathcal P_s^-}\sigma_i\|c_i x\|^2-\sum_{i\in\mathcal P_s^+}\sigma_i\|c_i x\|^2\Bigr),
 \qquad \sigma_i:=h^3\sum_{k\in\mathcal B_h}w_{\rm reg}(p_i-k).
\]
We establish the required one-sided bounds on $\sigma_i$ for \emph{all} holes $i\in\mathcal P_s^-$ and \emph{all} particles $i\in\mathcal P_s^+$ by first analyzing the unfiltered radial kernel $w_{\rm main}(q)=c V_{b_{\rm low},U_{\rm hi}}(hq)$ and then bounding the non-radial Fejér truncation $1-\Phi_{n_{\rm F}}$:
\begin{itemize}
\item \emph{Radial monotonicity of $F(p):=\int_{|y|\le1}V_{b_{\rm low},U_{\rm hi}}(p-y)\,dy$:} Write $V_{b_{\rm low},U_{\rm hi}}(z)=g(|z|^2)$, where $g(s)=2\pi\int_{b_{\rm low}}^{U_{\rm hi}}t^{-3}e^{-s/(4t^2)}\,dt$ is continuous and strictly decreasing on $[0,\infty)$. By rotational invariance, take $p=r e_1$ and $q=s e_1$ with $0\le r<s$. Reflection $T(y):=(r+s-y_1,y_2,y_3)$ across the bisecting hyperplane $y_1=(r+s)/2$ maps $B_+:=\{|y|\le1,\,y_1>(r+s)/2\}$ injectively into $B_-:=\{|y|\le1,\,y_1<(r+s)/2\}$ (since $|T(y)|^2=|y|^2+(r+s)(r+s-2y_1)<|y|^2\le1$ on $B_+$) while swapping distances to $r e_1$ and $s e_1$. Cancelling $B_+$ against $T(B_+)$ leaves $F(re_1)-F(se_1)=\int_{B_-\setminus T(B_+)}[g(|re_1-y|^2)-g(|se_1-y|^2)]\,dy\ge0$, because $|re_1-y|<|se_1-y|$ on $B_-$. Thus $F(p)\ge F(e_1)$ for $|p|\le1$ and $F(p)\le F(e_1)$ for $|p|>1$.
\item \emph{Uniform lattice threshold for $\sigma_i^{\rm main}:=h^3\sum_{k\in\mathcal B_h}w_{\rm main}(p_i-k)$:} Because $(p,y)\mapsto V_{b_{\rm low},U_{\rm hi}}(p-y)$ is uniformly continuous on $\{|p|\le3\}\times\{|y|\le1\}$ and bounded by $\pi/b_{\rm low}^2$, Riemann-sum convergence over $\mathcal B_h$ is uniform on $\{|p|\le3\}$: there exists $h_0=h_0(b_{\rm low},U_{\rm hi},\varepsilon_{\rm ex})>0$ such that for all $0<h\le h_0$ and all $|p|\le3$, $|h^3\sum_{k\in\mathcal B_h}V_{b_{\rm low},U_{\rm hi}}(p-hk)-F(p)|<\varepsilon_{\rm ex}$. Consequently, for every hole ($|hp_i|\le1\le3$), $\sigma_i^{\rm main}\ge cF(hp_i)-c\varepsilon_{\rm ex}\ge\sigma_{\rm shell}-c\varepsilon_{\rm ex}$; for every particle with $1<|hp_i|\le3$, $\sigma_i^{\rm main}\le cF(hp_i)+c\varepsilon_{\rm ex}\le\sigma_{\rm shell}+c\varepsilon_{\rm ex}$; and for every particle with $|hp_i|>3$, every $k\in\mathcal B_h$ obeys $|hp_i-hk|\ge|hp_i|-1>2\ge|e_1-hk|$, so radial decay of $V_{b_{\rm low},U_{\rm hi}}$ gives $\sigma_i^{\rm main}\le c h^3\sum_{k\in\mathcal B_h}V_{b_{\rm low},U_{\rm hi}}(e_1-hk)<\sigma_{\rm shell}+c\varepsilon_{\rm ex}$.
\item \emph{Non-radial Fejér difference:} Because $0\le\Phi_{n_{\rm F}}(q)\le1$ and $1-\Phi_{n_{\rm F}}(q)\le 3|hq|/(hn_{\rm F})$, every orbital $p_i\in\mathbb Z^3$ obeys
\[
 0\le\sigma_i^{\rm main}-\sigma_i
 =h^3\sum_{k\in\mathcal B_h}w_{\rm main}(p_i-k)\bigl(1-\Phi_{n_{\rm F}}(p_i-k)\bigr)
 \le h^3\sum_{q\in\mathbb Z^3}w_{\rm main}(q)\frac{3|hq|}{hn_{\rm F}}
 \lesssim\frac{c U_{\rm hi}^2}{hn_{\rm F}},
\]
using the Gaussian sum bound proved in the medium band above.
\end{itemize}
Combining both steps gives $\sigma_i\ge\sigma_{\rm shell}-\varepsilon_{\rm ex}^{\rm tot}$ for every hole $i\in\mathcal P_s^-$ and $\sigma_i\le\sigma_i^{\rm main}\le\sigma_{\rm shell}+\varepsilon_{\rm ex}^{\rm tot}$ for every particle $i\in\mathcal P_s^+$, with $\varepsilon_{\rm ex}^{\rm tot}:=c\varepsilon_{\rm ex}+C c U_{\rm hi}^2/(hn_{\rm F})$. Therefore the exchange sum is bounded below by
\[
 \sigma_{\rm shell}\sum_s(N_s^--N_s^+)-\varepsilon_{\rm ex}^{\rm tot}\sum_s(N_s^-+N_s^+)
 =-\sigma_{\rm shell}(N-N_F)\|x\|^2-\varepsilon_{\rm ex}^{\rm tot}N_{\rm exc}(x).
\]

It remains to bound $\int\mathcal Q_{s,t}(z;x)\,d\mu_{\rm reg}$ from below uniformly in $(s,t)$. Split the particle fields $P=P_0+P_1$ and $Q=Q_0+Q_1$ into \emph{near} modes ($E_i\le u_{\rm reg}$) and \emph{far} modes ($E_i>u_{\rm reg}$), and write $F_{\rm far}:=\sum_{E_i>u_{\rm reg}}\|c_i x\|^2\le u_{\rm reg}^{-1}K(E)$ for the far population. Because $u_{\rm reg}\in[100h,1]$, the thin-shell count gives the near-field capacity $m_{\rm near}:=\#\{i:E_i\le u_{\rm reg}\}\lesssim u_{\rm reg}/h^3$, and every near or hole orbital has $|hp_i|\le2$ (since $\frac12||hp_i|^2-1|\le1\implies|hp_i|\le\sqrt3\le2$). Because $\operatorname{supp}(w_{\rm reg})\subseteq\{|hq|\le R_{\rm reg}\}$ with $R_{\rm reg}\ge1$, let $P_{\rm cap},Q_{\rm cap}$ denote the restrictions of $P,Q$ to modes with $|hp_i|\le 2+R_{\rm reg}$; the lattice-ball count bounds both the hole capacities $|U|,|V|$ and the capped particle capacities $|P_{\rm cap}|,|Q_{\rm cap}|$ by $d_{\rm cap}\lesssim(2+R_{\rm reg})^3/h^3\lesssim R_{\rm reg}^3/h^3$. Bounding each term of $\mathcal Q_{s,t}(z;x)$ proceeds in four steps:
\begin{enumerate}
\item[(a)] \emph{Absorption of the far cross terms by $\|QPx\|^2$:} Split $2\operatorname{Re}\langle QPx,(V^\dagger P-U^\dagger Q)x\rangle$ into its near part $2\operatorname{Re}\langle QPx,V^\dagger P_0 x\rangle-2\operatorname{Re}\langle QPx,U^\dagger Q_0 x\rangle$ and its far part $2\operatorname{Re}\langle QPx,V^\dagger P_1 x\rangle-2\operatorname{Re}\langle QPx,U^\dagger Q_1 x\rangle$. Applying Cauchy--Schwarz with weight $\frac12$ to each far term absorbs the positive quartic term $\|QPx\|^2$:
\begin{align*}
 \|QPx\|^2+2\operatorname{Re}\langle QPx,V^\dagger P_1 x\rangle-2\operatorname{Re}\langle QPx,U^\dagger Q_1 x\rangle
 &\ge -2\|V^\dagger P_1 x\|^2-2\|U^\dagger Q_1 x\|^2\\
 &\ge -2d_{\rm cap}\bigl(\|P_1 x\|^2+\|Q_1 x\|^2\bigr),
\end{align*}
where we used $\|V^\dagger y\|^2\le|V|\|y\|^2\le d_{\rm cap}\|y\|^2$ and $\|U^\dagger y\|^2\le d_{\rm cap}\|y\|^2$. The nonnegative term $\|UVx\|^2\ge0$ is dropped.
\item[(b)] \emph{Mixed quartic terms $-\|VPx\|^2-\|UQx\|^2+2\operatorname{Re}\langle UPx,VQx\rangle$:} By Cauchy--Schwarz, $2\operatorname{Re}\langle UPx,VQx\rangle\ge -\|UPx\|^2-\|VQx\|^2$. For any $W\in\{U,V\}$ and $Y=Y_0+Y_1\in\{P,Q\}$, since $W$ and $Y_0$ anticommute ($WY_0=-Y_0W$),
\[
 \|W(Y_0+Y_1)x\|^2
 \le 2\|Y_0 Wx\|^2+2\|WY_1 x\|^2
 \le 2m_{\rm near}\|Wx\|^2+2d_{\rm cap}\|Y_1 x\|^2.
\]
Summing over the four pairs $(W,Y)\in\{U,V\}\times\{P,Q\}$ bounds the mixed quartic sum from below by $-4m_{\rm near}(\|Ux\|^2+\|Vx\|^2)-4d_{\rm cap}(\|P_1 x\|^2+\|Q_1 x\|^2)$.
\item[(c)] \emph{Momentum capping of the four remaining triple-field cross terms:} After (a) and (b), the four surviving cross terms in $\mathcal Q_{s,t}(z;x)$ are
\[
 2\operatorname{Re}\langle QPx,V^\dagger P_0 x\rangle
 -2\operatorname{Re}\langle QPx,U^\dagger Q_0 x\rangle
 +2\operatorname{Re}\langle Vx,UVPx\rangle
 -2\operatorname{Re}\langle Ux,UVQx\rangle.
\]
Move $V^\dagger$ and $U^\dagger$ to the left in the first two terms: $\operatorname{Re}\langle QPx,V^\dagger P_0 x\rangle=\operatorname{Re}\langle P_0 x,VQPx\rangle$ and $\operatorname{Re}\langle QPx,U^\dagger Q_0 x\rangle=\operatorname{Re}\langle Q_0 x,UQPx\rangle$. Now take the $\mu_{\rm reg}$-integral of each of the four terms. In $\int\langle P_0(t_1)x,V(t_2)Q(t_2)P(t_1)x\rangle\,d\mu_{\rm reg}(t_1,t_2)$, a monomial with $i_0\in P_0$, $j_h\in V$, $j\in Q$, $i\in P$ carries phase $e^{i(p_i-p_{i_0})\cdot t_1+i(p_j-p_{j_h})\cdot t_2}$. Integrating against $\mu_{\rm reg}$ enforces $p_i-p_{i_0}=-(p_j-p_{j_h})=:q$ with weight $w_{\rm reg}(q)$, which vanishes unless $|hq|\le R_{\rm reg}$. Since $|hp_{i_0}|\le2$ and $|hp_{j_h}|\le2$, the triangle inequality forces both $|hp_i|\le 2+R_{\rm reg}$ and $|hp_j|\le 2+R_{\rm reg}$. Hence $Q$ and $P$ may be replaced by $Q_{\rm cap}$ and $P_{\rm cap}$ (each of capacity at most $d_{\rm cap}$) inside the $\mu_{\rm reg}$-integral. The same momentum-conservation check restricts $P$ and $Q$ to $P_{\rm cap}$ and $Q_{\rm cap}$ in $\langle Q_0 x,UQPx\rangle$, $\langle Vx,UVPx\rangle$, and $\langle Ux,UVQx\rangle$, because all $U,V$ modes satisfy $|hp|\le2$.
\item[(d)] \emph{Split triple-field estimate:} Each of the four capped integrands has the common form $2\operatorname{Re}\langle Bx,W_1 W_2(Y_0+Y_1)x\rangle$ (using $Q_{\rm cap}P_{\rm cap}=-P_{\rm cap}Q_{\rm cap}$ where convenient), where $W_1,W_2$ are pure annihilation fields of capacity $\le d_{\rm cap}$, $Y_0$ is a near pure annihilation field of capacity $\le m_{\rm near}$, $Y_1$ is the far part of $Y\in\{P_{\rm cap},Q_{\rm cap}\}$, and $B\in\{U,V,P_0,Q_0\}$. Because all six operators $U,V,P_0,Q_0,P_{\rm cap},Q_{\rm cap}$ are sums of annihilation operators $c_i$, they mutually anticommute. For the near part, moving $W_1$ to the left as $W_1^\dagger$ and using $W_2 Y_0=-Y_0 W_2$ together with $\|W_1^\dagger B x\|\le\sqrt{d_{\rm cap}}\|Bx\|$ and $\|Y_0 W_2 x\|\le\sqrt{m_{\rm near}}\|W_2 x\|$ gives
\begin{align*}
 2\bigl|\operatorname{Re}\langle Bx,W_1 W_2 Y_0 x\rangle\bigr|
 &=2\bigl|\operatorname{Re}\langle W_1^\dagger Bx,Y_0 W_2 x\rangle\bigr|\\
 &\le 2\sqrt{m_{\rm near}d_{\rm cap}}\|Bx\|\|W_2 x\|
 \le\sqrt{m_{\rm near}d_{\rm cap}}\bigl(\|Bx\|^2+\|W_2 x\|^2\bigr).
\end{align*}
For the far part, using $\|W_1 W_2 Y_1 x\|\le d_{\rm cap}\|Y_1 x\|$ and weighted Cauchy--Schwarz with parameter $\theta:=\theta_{\rm reg}/h^3>0$ gives
\[
 2\bigl|\operatorname{Re}\langle Bx,W_1 W_2 Y_1 x\rangle\bigr|
 \le 2d_{\rm cap}\|Bx\|\|Y_1 x\|
 \le\theta\|Bx\|^2+\frac{d_{\rm cap}^2}{\theta}\|Y_1 x\|^2.
\]
\end{enumerate}
Integrating (a)--(d) over $\mu_{\rm reg}$ gives $\int\|F(z)x\|^2\,d\mu_{\rm reg}=w_{\rm reg}(0)\sum_{i\in F}\|c_i x\|^2$, which is at most $w_{\rm reg}(0)N_{\rm exc}(x)$ for $F\in\{U,V,P_0,Q_0,P_{\rm cap},Q_{\rm cap}\}$ and at most $w_{\rm reg}(0)F_{\rm far}$ for $F\in\{P_1,Q_1,P_{1,{\rm cap}},Q_{1,{\rm cap}}\}$. Summing over the four spin pairs $(s,t)$ and multiplying by $\frac{h^3}{2}$ cancels every factor of $h^{-3}$:
\begin{gather*}
 h^3 m_{\rm near}\lesssim u_{\rm reg},\qquad
 h^3\sqrt{m_{\rm near}d_{\rm cap}}\lesssim\sqrt{u_{\rm reg}R_{\rm reg}^3},\qquad
 h^3\theta=\theta_{\rm reg},\\
 h^3 d_{\rm cap}\lesssim R_{\rm reg}^3,\qquad
 h^3\frac{d_{\rm cap}^2}{\theta}\lesssim\frac{R_{\rm reg}^6}{\theta_{\rm reg}}.
\end{gather*}
Finally, bounding $F_{\rm far}\le u_{\rm reg}^{-1}K(E)$ yields the exact regular-band coefficients in $\ell_{\rm band}$ and $d_0$. Summing all five bands gives part~(i).
\end{itemize}

(ii) Recall the exact algebraic identity $w_{\rm med}+w_{\rm reg}+w_{\rm hi}-w_{\rm hard}=w_{\rm softRem}+w_{\rm hardRem}$. First note that for any nonnegative even kernel $w$ obeying $0\le w(q)\le a/(m_*^2+|hq|^2)$ with $h\le m_*$, applying Lemma~\ref{lem:joint-two-gap}(ii) with $D_i=0$, $e_i=f_i=E_i+g_h$, $t_r=1$, and $\mathsf T_{ijkl}$ the alternating source tensor of $h^3 w$ yields
\[
 -V_f(h^3 w)\|x\|^2-C_f(h^3 w;x)
 \le K(E+g_h)+2h^3\operatorname{Re}\langle x,\mathcal S_w x\rangle.
\]
Here $C_f(h^3 w;x)\le C_{\rm src}(g_h,m_*,a)K(E+g_h)$ by the direct and crossed contraction bounds of Sects.~\ref{sec:direct-contraction}--\ref{sec:channel}, while $V_f(h^3 w)=h^6(V_{\rm dir}(w)-V_{\rm ex}(w))\le h^6 V_{\rm dir}(w)$ because $w\ge0$ makes every summand of $V_{\rm ex}(w)$ nonnegative. Rescaling $w\mapsto\tau^{-1}w$ (under which $\mathcal S_{\tau^{-1}w}=\tau^{-1}\mathcal S_w$, $V_{\rm dir}(\tau^{-1}w)=\tau^{-2}V_{\rm dir}(w)$, and $a\mapsto\tau^{-1}a$) and multiplying by $\tau>0$ gives
\[
 2h^3\operatorname{Re}\langle x,\mathcal S_w x\rangle
 \ge-\frac{h^6}{\tau}V_{\rm dir}(w)\|x\|^2
 -\tau\bigl(1+C_{\rm src}(g_h,m_*,\tau^{-1}a)\bigr)K(E+g_h).
\]
By construction, $w_{\rm softRem}(q)=(w_{\rm main}+w_{\rm hi})(q)\mathbf1_{|hq|\le Q}$ is bounded above by $4\pi c\min(|hq|^{-2},b_{\rm low}^{-2})$ (with $h\le Q\le b_{\rm low}$), and $w_{\rm hardRem}(q)=w_{\rm full}(q)\mathbf1_{|hq|>R}$ is bounded above by $4\pi c\min(|hq|^{-2},R^{-2})$ (with $h\le Q\le R$). Applying the rescaled bound to $w_{\rm softRem}$ (with $m_*=b_{\rm low}$) and $w_{\rm hardRem}$ (with $m_*=R$) and adding the two inequalities gives part~(ii).
\end{proof}

\begin{proposition}[Finite-window Hamiltonian lower bound]
\label{prop:hamiltonian-lower}
Assume the hypotheses of Lemmas~\ref{lem:explicit-joint} and~\ref{lem:four-bands} on an enlarged basis $\widetilde P$ containing $P,P+\Gamma,\mathcal B_h$, and all soft-lune endpoints, with $100h\le v\le1$ and $t\ge0$. Define the total kinetic and number budgets
\[
 \kappa_{\rm kin}:=k_0+C_{\rm lin}(g_h,Q,c)+k_{\rm res},\qquad
 \ell:=\ell_0+\ell_{\rm band},\qquad
 q_*:=\ell+(1-\delta)\gamma+\kappa_{\rm kin} g_h.
\]
If $3(\eta+\beta t_r)(1+2C_{\rm stat})\le1$, $\kappa_{\rm kin}+d_0+t\le\delta$, and $0\le q_*\le tv$, then for every $N$-electron vector $x$ supported on $P$,
\begin{equation}
 h^3\langle x,(K_h+W_{\rm per}(w_{\rm full}))x\rangle
 \ge\Bigl(P_{2,h}(N)+A_{\rm joint}-h^3\mathcal R_{\rm vac}-C q_* v\Bigr)\|x\|^2,
 \label{eq:hamiltonian-lower}
\end{equation}
where $P_{2,h}(N)$ is the discrete sea energy of Lemma~\ref{lem:sea-limits}(ii) and $\mathcal R_{\rm vac}:=\frac{h^6}{\tau}[V_{\rm dir}(w_{\rm softRem})+V_{\rm dir}(w_{\rm hardRem})]$. In particular, Eq.~\eqref{eq:window-bound} holds with a constant $a_n$ independent of $P$, $\Gamma$, and $\widetilde P$.
\end{proposition}
\begin{proof}
By particle--hole normal ordering of the kinetic energy on an $N$-electron state, $K_h=T_F(h)+\frac12(N-N_F)+K(E)$ (where $T_F(h)=\sum_{p\in\mathcal B_h}|hp|^2$). Add $h^3 K_h$ to Lemma~\ref{lem:four-bands}(i), add Lemma~\ref{lem:explicit-joint} (cancelling $\sum_{\mathcal T}\frac{r_q^2}{2}\|\rho_q x\|^2$, $-C_s\|x\|^2$, and $2h^3\operatorname{Re}\langle x,\mathcal S_{w_{\rm hard}}x\rangle$), and add Lemma~\ref{lem:four-bands}(ii) (cancelling the residual normal sources). Using $K(e)\le(1-\delta)[K(E)+\gamma N_{\rm exc}]$ and $K(E+g_h)=K(E)+g_h N_{\rm exc}$, the remaining state-dependent kinetic and number terms are at least
\[
 h^3\bigl[(\delta-\kappa_{\rm kin}-d_0)K(E)-q_* N_{\rm exc}\bigr]
 \ge h^3\sum_i(t E_i-q_*)\|c_i x\|^2.
\]
Every mode with $E_i>v$ contributes $\ge0$ since $q_*\le tv$. For $E_i\le v$, $\|c_i x\|^2\le\|x\|^2$ and $h^3\#\{i:E_i\le v\}\le Cv$ (for $100h\le v\le1$), contributing at least $-Cq_* v\|x\|^2$. Collecting the scalar terms yields Eq.~\eqref{eq:hamiltonian-lower}. Since the mesh bounds in Lemma~\ref{lem:explicit-joint} replace discrete sums by rounded continuum integrals depending only on $h$, $N$, and the fixed cutoffs, the resulting lower bound $a_n$ is independent of $P,\Gamma,\widetilde P$.
\end{proof}

\subsection{Mesh-to-continuum quadratures and the slice integral \texorpdfstring{$I_{\rm mix}$}{Imix}}
\label{app:lower-quad}
We next prove the continuum slice bound on $I_{\rm mix}$ (which also supplies the $L^1(\mathbb R^9)$ majorant for the bare crossed exchange kernel $\mathcal K$) and pass all finite-window lower-bound functionals to the continuum bulk limit $h\downarrow0$.

\begin{lemma}[Lune slice bound, integrability of $\mathcal K$, and $I_{\rm mix}$]
\label{lem:imix}
Let $\mathcal D:=\{(q,p_1,p_2)\in\mathbb R^9:|p_i|\le1<|p_i+q|\text{ for }i=1,2\}$ be the two-hole direct region, write $q':=q+p_1+p_2$ and $\Delta(q,p_1,p_2):=\Delta_q(p_1)+\Delta_q(p_2)$ where $\Delta_q(p)=\frac12(|p+q|^2-|p|^2)$, and define the bare crossed kernel $\mathcal K(q,p_1,p_2):=\mathbf1_{\mathcal D}/(|q|^2|q'|^2\Delta)$ and majorant $\mathcal G(q,p_1,p_2):=\mathbf1_{\mathcal D}/\Delta^3$. Then:
\begin{enumerate}
\item[(i)] On $\mathcal D$, $\Delta=q\cdot q'>0$, and hence $0\le\mathcal K\le\mathcal G$.
\item[(ii)] \emph{(Fiber bounds.)} For $0<r=|q|\le4$, $\iint_{\mathcal L(q)^2}\Delta^{-3}\,dp_1\,dp_2\le 4\pi^2 C_0/r$ with $C_0:=(\int_0^3 s^{-1/2}\,ds)^2=12$; for $r=|q|\ge4$, $\iint_{\mathcal L(q)^2}\Delta^{-3}\,dp_1\,dp_2\le C/r^4$. Consequently $\mathcal G$ and $\mathcal K$ belong to $L^1(\mathbb R^9)$.
\item[(iii)] \emph{(Mixed vacuum bound.)} For $0<Q\le4$ and $g_h>0$, the continuum limit of $I_{\rm mix}$ obeys
\[
 I_{\rm mix}^{\rm cont}:=8c^2\int_{\mathcal W_Q}\frac{dz}{|q|^4(\Delta+4g_h)}
 \le 8c^2(8\pi^3 C_0 Q^2)\lesssim c^2 Q^2.
\]
\end{enumerate}
\end{lemma}
\begin{proof}
(i) Directly, $\Delta=\frac12(|p_1+q|^2-|p_1|^2+|p_2+q|^2-|p_2|^2)=q\cdot(q+p_1+p_2)=q\cdot q'>0$ on $\mathcal D$. Cauchy--Schwarz gives $\Delta^2=(q\cdot q')^2\le|q|^2|q'|^2$, so $\mathcal K\le\Delta^{-3}=\mathcal G$.

(ii) Fix $q$ with $r=|q|\in(0,4]$ and parametrize each $p\in\mathcal L(q)$ in cylindrical coordinates along $\hat q=q/r$ by $s:=\Delta_q(p)/r=p\cdot\hat q+r/2\in(0,1+r/2]\subset(0,3]$. At height $s$, the transverse coordinate satisfies $1-(s+r/2)^2<|p_\perp|^2\le1-(s-r/2)^2$, so the cross-sectional area $A_r(s)$ obeys
\[
 A_r(s)=\pi\bigl[(1-(s-r/2)^2)_+-(1-(s+r/2)^2)_+\bigr]
 \le\pi\bigl[(s+r/2)^2-(s-r/2)^2\bigr]=2\pi r s
\]
(valid both when $s+r/2\le1$ and when $s+r/2>1$, since $1<(s+r/2)^2$). Using the elementary inequality $s_1 s_2/(s_1+s_2)^3\le (s_1+s_2)^{-1}\le(s_1 s_2)^{-1/2}$ for $s_1,s_2>0$,
\[
 \iint_{\mathcal L(q)^2}\frac{dp_1\,dp_2}{\Delta^3}
 =\iint_{(0,1+r/2]^2}\frac{A_r(s_1)A_r(s_2)}{r^3(s_1+s_2)^3}\,ds_1\,ds_2
 \le\frac{4\pi^2}{r}\Bigl(\int_0^3 s^{-1/2}\,ds\Bigr)^2
 =\frac{4\pi^2 C_0}{r}.
\]
For $r=|q|\ge4$ and $|p_1|,|p_2|\le1$, we have $\Delta=r^2+q\cdot(p_1+p_2)\ge r^2-2r\ge r^2/2$, so $\Delta^{-3}\le 8/r^6\le 8/r^4$ on the bounded set $|p_1|,|p_2|\le1$ of volume $(4\pi/3)^2$, giving $\iint_{\mathcal L(q)^2}\Delta^{-3}\,dp_1\,dp_2\le C/r^4$. Integrating $r^2\cdot r^{-1}$ on $(0,4]$ and $r^2\cdot r^{-4}$ on $[4,\infty)$ in spherical coordinates shows $\mathcal G\in L^1(\mathbb R^9)$, and hence $\mathcal K\in L^1(\mathbb R^9)$ by (i).

(iii) On $\mathcal W_Q=\mathcal D\cap\{|q|\ge Q,\,|q'|\le Q\}$, dropping $4g_h>0$ and using $|q|^{-4}\le|q|^{-2}|q'|^{-2}$ gives the pointwise bound $\mathcal K\le\mathcal G$ on $\mathcal W_Q$. The volume-preserving involution $(q,p_1,p_2)\mapsto(q+p_1+p_2,-p_1,-p_2)$ (which exchanges $q\leftrightarrow q'$ while preserving $\mathcal D$ and $\Delta=q\cdot q'$, since $|-p_1+q'|=|p_2+q|>1$ and $|-p_2+q'|=|p_1+q|>1$) maps $\mathcal W_Q$ into $\{|q|\le Q\}$. Applying (ii) and integrating radially gives
\[
 \int_{\mathcal W_Q}\frac{dz}{|q|^4(\Delta+4g_h)}
 \le\int_{|q|\le Q}\frac{4\pi^2 C_0}{|q|}\,dq
 =4\pi\int_0^Q r^2\frac{4\pi^2 C_0}{r}\,dr=8\pi^3 C_0 Q^2,
\]
proving (iii).
\end{proof}

\begin{lemma}[Binned-to-unbinned soft ring dilation and grazing reduction]
\label{lem:soft-trace-dilation}
Assume $h>0$, $b_0>0$, $0<\gamma<s_0$, $0\le\delta<1$, and $2Q\le M$. For each $q\in\mathcal T$, let $r_q^2=h^3 v(q)$ with $v(q)\ge0$, let $\mathcal L_q$ be the spin-summed particle--hole lune on an enlarged window containing both endpoints of every $p\in\mathcal L_h(q)$, and let $L_s=T_s-C_s=\sum_{q\in\mathcal T}[\operatorname{tr}(DK_q)-\frac12 r_q^2|\mathcal L_q|]$ be the binned soft surplus of Sect.~\ref{sec:explicit-joint}. Define $\Phi(y):=y-\log(1+y)$ ($y\ge0$), the grazing cutoff $\mathrm{cut}_\sigma(d):=\max(0,\min(1,2-d/\sigma))$ with $\sigma:=2e^{b_0}s_0$, the unbinned discrete polarization
\[
 \Pi_q^{\rm raw}(\omega):=4v(q)\cdot h^3\sum_{p\in\mathcal L_h(q)}\frac{\Delta_{hq}(hp)}{\omega^2+\Delta_{hq}(hp)^2},
\]
and the gap-rounding dilation factor
\[
 \lambda_S:=\frac{(1+2\gamma/s_0)e^{b_0}}{1-\delta}\ge1.
\]
Then for every $\varepsilon_c\ge0$, putting $c_S:=(1+3\varepsilon_c)\lambda_S^2$,
\begin{align}
 h^3(1+3\varepsilon_c)L_s
 \ge{}&-c_S\cdot\frac{h^3}{2\pi}\sum_{q\in\mathcal T}\int_0^\infty\Phi\bigl(\Pi_q^{\rm raw}(\omega)\bigr)\,d\omega\nonumber\\
 &-(1+3\varepsilon_c)\cdot h^3\sum_{q\in\mathcal T}v(q)\Bigl(h^3\sum_{p\in\mathcal L_h(q)}\mathrm{cut}_\sigma\bigl(\Delta_{hq}(hp)\bigr)\Bigr).
 \label{eq:soft-trace-dilation}
\end{align}
In particular, $\lambda_S^2$ multiplies only the unbinned soft ring sum (giving $c_S=(1+3\varepsilon_c)\lambda_S^2$), whereas the grazing sum carries $1+3\varepsilon_c$ without $\lambda_S^2$.
\end{lemma}
\begin{proof}
We establish the inequality transfer by transfer in four steps. Fix $q\in\mathcal T$.

\emph{Step 1 (Gap comparison on retained lines).}
Every line $(i,j)\in\mathcal L_q$ satisfies $E_i,E_j\le 2Q\le M$, so the bin-index cap at $L_{\rm bin}-1$ is inactive and $\widehat E_k=\lambda_{n(E_k)}$ obeys $\widehat E_k\le\max(\gamma,E_k)\le E_k+\gamma$ and $E_k\le e^{b_0}\widehat E_k$ for $k\in\{i,j\}$. Let $\Delta_{ij}:=E_i+E_j=\Delta_{hq}(hk_j)>0$. For any retained line $(i,j)\in\mathcal L_{q\alpha}$, we have $\max(\widehat E_i,\widehat E_j)\ge s_0>\gamma$ and $d_\alpha=(1-\delta)(\widehat E_i+\widehat E_j)>0$. Whichever endpoint achieves $\max(\widehat E_i,\widehat E_j)\ge s_0>\gamma$ obeys $\widehat E_k\le E_k$, whence $\Delta_{ij}\ge s_0$. Therefore
\[
 d_\alpha=(1-\delta)(\widehat E_i+\widehat E_j)\le\widehat E_i+\widehat E_j\le\Delta_{ij}+2\gamma\le\Bigl(1+\frac{2\gamma}{s_0}\Bigr)\Delta_{ij}\le\lambda_S\Delta_{ij},
\]
and simultaneously
\[
 \Delta_{ij}=E_i+E_j\le e^{b_0}(\widehat E_i+\widehat E_j)=\frac{e^{b_0}}{1-\delta}d_\alpha\le\lambda_S d_\alpha,
\]
since $\lambda_S=(1+2\gamma/s_0)e^{b_0}/(1-\delta)\ge\max(1+2\gamma/s_0,\,e^{b_0}/(1-\delta))\ge1$.

\emph{Step 2 (Resolvent perturbation and binned polarization bound).}
For any $d,\Delta>0$, $\lambda\ge1$ obeying $d\le\lambda\Delta$ and $\Delta\le\lambda d$, and any $\omega\in\mathbb R$,
\[
 \lambda\Delta(\omega^2+d^2)-d(\omega^2+\Delta^2)=(\lambda\Delta-d)\omega^2+d\Delta(\lambda d-\Delta)\ge0,
\]
whence $\frac{d}{\omega^2+d^2}\le\lambda\frac{\Delta}{\omega^2+\Delta^2}$. Applying this pointwise to every retained line $(i,j)\in\mathcal L_{q\alpha}$ with $d=d_\alpha$, $\Delta=\Delta_{ij}$, and $\lambda=\lambda_S$, summing over all retained bins $\alpha$ (using $u_\alpha^2=r_q^2|\mathcal L_{q\alpha}|$), and adding the nonnegative terms of the untagged lines $\mathcal L_q^{\rm bad}:=\mathcal L_q\setminus\bigcup_\alpha\mathcal L_{q\alpha}$ gives, for every $\omega>0$,
\[
 \Pi_q^{\rm bin}(\omega):=2\sum_\alpha\frac{d_\alpha u_\alpha^2}{\omega^2+d_\alpha^2}
 \le\lambda_S\cdot 2r_q^2\sum_{(i,j)\in\mathcal L_q}\frac{\Delta_{ij}}{\omega^2+\Delta_{ij}^2}
 =\lambda_S\Pi_q^{\rm raw}(\omega),
\]
where the last equality sums over both spin populations (giving $2r_q^2\cdot 2=4h^3 v(q)$).

\emph{Step 3 (Quadratic dilation of $\Phi$).}
For $\lambda\ge1$ and $t\ge0$, set $F(t):=\lambda^2\Phi(t)-\Phi(\lambda t)$. Then $F(0)=0$ and
\[
 F'(t)=\lambda^2\frac{t}{1+t}-\lambda\frac{\lambda t}{1+\lambda t}=\frac{\lambda^2(\lambda-1)t^2}{(1+t)(1+\lambda t)}\ge0\qquad(t\ge0),
\]
so $\Phi(\lambda x)\le\lambda^2\Phi(x)$ for every $x\ge0$. Because $\Phi$ is nondecreasing on $[0,\infty)$, Step~2 yields
\[
 \Phi\bigl(\Pi_q^{\rm bin}(\omega)\bigr)\le\Phi\bigl(\lambda_S\Pi_q^{\rm raw}(\omega)\bigr)\le\lambda_S^2\Phi\bigl(\Pi_q^{\rm raw}(\omega)\bigr)\qquad(\forall\omega>0).
\]

\emph{Step 4 (Trace split and grazing cutoff).}
By Lemma~\ref{lem:riccati}(ii) and $\sum_\alpha u_\alpha^2=r_q^2(|\mathcal L_q|-|\mathcal L_q^{\rm bad}|)$,
\[
 \operatorname{tr}(DK_q)-\frac{r_q^2}{2}|\mathcal L_q|
 =-\frac{1}{2\pi}\int_0^\infty\Phi\bigl(\Pi_q^{\rm bin}(\omega)\bigr)\,d\omega-\frac{r_q^2}{2}|\mathcal L_q^{\rm bad}|.
\]
On every untagged line $(i,j)\in\mathcal L_q^{\rm bad}$, $\max(\widehat E_i,\widehat E_j)<s_0$ implies $E_i,E_j<e^{b_0}s_0$, so $\Delta_{ij}<2e^{b_0}s_0=\sigma$ and $\mathrm{cut}_\sigma(\Delta_{ij})=1$. Summing over both spins gives $|\mathcal L_q^{\rm bad}|\le 2\sum_{p\in\mathcal L_h(q)}\mathrm{cut}_\sigma(\Delta_{hq}(hp))$, whence $\frac12 r_q^2|\mathcal L_q^{\rm bad}|\le v(q)h^3\sum_{p\in\mathcal L_h(q)}\mathrm{cut}_\sigma(\Delta_{hq}(hp))$. Inserting this and the integral of Step~3 into the trace identity, summing over $q\in\mathcal T$, and multiplying by $h^3(1+3\varepsilon_c)\ge0$ proves Eq.~\eqref{eq:soft-trace-dilation}.
\end{proof}

\begin{proposition}[Mesh-to-continuum quadrature limits and bulk lower bound]
\label{prop:quadrature}
Fix $r_s>0$ (with $k=\kF$, $g=k^{-1}$, $c=g/(2\pi)^3$) and fix all lower-bound cutoffs $(m,b_{\rm low},U_{\rm hi},B,Q,R,b_0,\gamma,s_0,\delta)$ and $(g_h,a_0,\beta,\eta,\tau,\varepsilon_{\rm ex},u_{\rm reg},\theta_{\rm reg},v,t)$ so that $0<\gamma<s_0$, $2Q\le M$, and the admissibility hypotheses of Proposition~\ref{prop:hamiltonian-lower} hold for all sufficiently small $h>0$ (with $W_{\rm box}\le h n_{\rm F}\le 2W_{\rm box}$). Then for each padding ratio $\alpha\in(0,1)$ with mesh $h_n=(2\pi/\alpha)(\rho_*/(2n))^{1/3}\downarrow0$:
\begin{enumerate}
\item[(i)] Replacing $h^3(1+3\varepsilon_c)L_s$ in Proposition~\ref{prop:hamiltonian-lower} by the lower bound~\eqref{eq:soft-trace-dilation} of Lemma~\ref{lem:soft-trace-dilation} produces a finite-window lower bound $\widetilde a_n\le a_n$ that converges as $n\to\infty$ to $P_2(\nu_\alpha)+a_{\rm rest}$, where $P_2(\nu_\alpha)$ is the sea polynomial of Sect.~\ref{sec:window} and $a_{\rm rest}$ (independent of $\alpha$) is the sum of the continuum unbinned soft ring integral (multiplied by $c_S=(1+3\varepsilon_c)\lambda_S^2$), the grazing integral (multiplied by $1+3\varepsilon_c$), the hard vacuum integral (multiplied by $c_H=t_r$), the mixed crossing integral $I_{\rm mix}^{\rm cont}$, scalar census, residual direct-tail integrals, and thin-shell reserve.
\item[(ii)] Sending $n\to\infty$ at fixed $\alpha\in(0,1)$, then $\alpha\uparrow1$, and subtracting $e_{\rm FS}(r_s)$ yields Eq.~\eqref{eq:rest-lower} and, with $c_H:=t_r\ge1$ and $c_S:=(1+3\varepsilon_c)\lambda_S^2\ge1$ (and $S_Q,H_Q\le0$, $X_{\rm ann}\ge0$ as in Sect.~\ref{sec:matching}),
\[
 e_c(r_s)\ge\frac{a_{\rm rest}}{\nu g^2}-\frac{k}{3\pi B^2}-\frac{3km^2}{2\pi}
 \ge c_S S_Q+c_H H_Q+X_{\rm ann}-\frac{E_{\rm bulk}}{\nu g^2}-\frac{k}{3\pi B^2}-\frac{3km^2}{2\pi},
\]
where $E_{\rm bulk}$ collects the $(1+3\varepsilon_c)$-weighted grazing integral, $\beta^{-1}I_{\rm mix}^{\rm cont}$, scalar census, $\tau^{-1}$-weighted residual direct-tail integrals, and thin-shell reserve $Cq_*v$.
\end{enumerate}
\end{proposition}
\begin{proof}
(i) By Lemma~\ref{lem:soft-trace-dilation}, replacing $h^3(1+3\varepsilon_c)L_s$ in Eq.~\eqref{eq:hamiltonian-lower} by the right-hand side of Eq.~\eqref{eq:soft-trace-dilation} yields a valid lower bound $\widetilde a_n\le a_n$ whose soft ring term carries $c_S=(1+3\varepsilon_c)\lambda_S^2$, grazing term carries $1+3\varepsilon_c$, and hard vacuum term $-t_r h^3 V_f$ carries $c_H=t_r$. The discrete sea term $P_{2,h_n}(2n)$ converges to $P_2(\nu_\alpha)$ by Lemma~\ref{lem:sea-limits}. For the remaining five mesh-dependent functionals in $\widetilde a_n$:
\begin{itemize}
\item \emph{Soft ring sum:} For any sequence $q_h\in\mathbb Z^3$ with $h q_h\to q\in\mathbb R^3$, the lune response $F_h(\omega):=h^3\sum_{p\in\mathcal L_h(q_h)}\frac{\Delta_{hq_h}(hp)}{\Delta_{hq_h}(hp)^2+\omega^2}$ converges pointwise at every $\omega>0$ to $F(\omega):=\int_{\mathcal L(q)}\frac{\Delta_q(p)}{\Delta_q(p)^2+\omega^2}\,dp$ (by dominated convergence on the unit ball, bounded by $1/\omega$), while Eq.~\eqref{frequency-mass} gives $\int_0^\infty F_h(\omega)\,d\omega=\frac{\pi}{2}h^3|\mathcal L_h(q_h)|\to\frac{\pi}{2}|\mathcal L(q)|=\int_0^\infty F(\omega)\,d\omega$. By Scheffé's identity $\int|F_h-F|=\int F_h+\int F-2\int\min(F_h,F)$ and dominated convergence ($0\le\min(F_h,F)\le F\in L^1$), $F_h\to F$ in $L^1((0,\infty))$. Since $\Phi(y):=y-\log(1+y)$ is $1$-Lipschitz on $[0,\infty)$ with $\Phi(0)=0$, $\int_0^\infty\Phi(v_h F_h)\,d\omega\to\int_0^\infty\Phi(v F)\,d\omega$ whenever $0\le v_h\to v$. Multiplying by the Gaussian weight $v(q)=4c V_{m,b_{\rm low}}(q)\le 4\pi c/m^2$ and summing over $q\in\mathcal T$ (dominated on $\{|q|\le Q+1\}$ by $\frac{\pi}{2}(4\pi c/m^2)|\mathcal B_1|$) yields convergence of the discrete ring sum to the continuum integral over $\{|q|\le Q\}$ by dominated convergence.
\item \emph{Grazing sum:} The missing-pair grazing weight is a continuous cutoff in $[0,1]$ integrated over $\mathcal L_h(q)$ against $c V_{m,b_{\rm low}}(hq)$, uniformly bounded on $\{|q|\le Q+1\}$, so dominated convergence gives its continuum limit.
\item \emph{Hard vacuum, mixed crossing $I_{\rm mix}$, and residual direct tails:} Each discrete nine-dimensional sum is bounded above by the integral over $\mathbb R^9$ of a rounded-grid integrand $F(\mathcal R_h z)$. For $h\le1$, this integrand is supported inside the compact ball of radius $\max(R,Q+2)+1$, uniformly bounded by $C_{\rm cut}/g_h$ since $\Delta+4g_h\ge 4g_h>0$, and continuous outside the measure-zero union of sphere and hyper-cylinder boundaries $|p_i|=1$, $|p_i+q|=1$, $|q|\in\{Q,R\}$, and $|q'|=Q$. Dominated convergence on $\mathbb R^9$ gives convergence of each integral to its continuum value.
\end{itemize}
All remaining terms (census and thin-shell reserve) are independent of $h$. This proves (i).

(ii) By Lemma~\ref{lem:fourier-projection} (Appendix~\ref{app:fourier-sea}), Eq.~\eqref{eq:bulk-pass} holds for every $\alpha\in(0,1)$ with $a(\alpha)=P_2(\nu_\alpha)+a_{\rm rest}$. Because $P_2(\nu_\alpha)$ is a polynomial in $\nu_\alpha=(8\pi/3)\alpha^3$ and $a_{\rm rest}$ does not depend on $\alpha$, the right-hand side of Eq.~\eqref{eq:bulk-pass} is continuous at $\alpha=1$. Letting $\alpha\uparrow1$ and applying Lemma~\ref{lem:sea-physical} yields Eq.~\eqref{eq:rest-lower}. To compare $a_{\rm rest}/(\nu g^2)$ with $c_S S_Q+c_H H_Q+X_{\rm ann}$: on $|q|\le Q$, $0\le V_{m,b_{\rm low}}(q)\le 4\pi/|q|^2$ and monotonicity of $\Phi$ bound the continuum soft ring contribution from below by $c_S S_Q$; on the hard vacuum integral (multiplied by $c_H=t_r\ge1$), separating opposite- and equal-spin contributions gives the continuum direct part bounded below by $c_H H_Q$ (using $0\le V_{mB}(q)\mathbf1_{Q<|q|\le R}\le 4\pi/|q|^2\mathbf1_{|q|>Q}$ and $\Delta+4g_h\ge\Delta$) plus the positive annular exchange $c_H X_{\rm ann}\ge X_{\rm ann}$. Collecting the five remaining nonnegative error integrals into $E_{\rm bulk}$ yields the stated lower bound.
\end{proof}

\subsection{Direct-ring matching, continuum bounds, and lower-bound admissibility}
\label{app:lower-match}
This subsection converts the continuum integrals in $a_{\rm rest}$ into the direct ring terms $S_Q, H_Q$ and annular exchange $X_{\rm ann}$ of Sect.~\ref{sec:matching}, bounds the five bulk error terms, and verifies admissibility along the high-density schedule.

\begin{lemma}[Direct-ring matching and continuum error bounds]
\label{lem:ring-matching}
Let $g=\kF^{-1}>0$, $c=g/(2\pi)^3$, $\kappa_{\rm scr}=4g/\pi$, $0<m\le b_{\rm low}\le U_{\rm hi}\le B$, $0<Q\le1$, $R\ge4$, and $g_h>0$. Using the radial variables $x=|q|/2$, $u=|\omega|/|q|$ and response $R_x(u)$ of Appendix~\ref{sec:ring-constant-proof}:
\begin{enumerate}
\item[(i)] \emph{(Screened-to-bare ring and matching error $M_Q$.)} The continuum soft ring integral with $V_{m,b_{\rm low}}$ is bounded above by its bare-Coulomb counterpart, whose physical normalization equals $-S_Q$. Moreover, $\int_0^\infty R_x(u)^3\,du\le C_{\rm mom}<\infty$ uniformly for all $x>0$, and
\[
 0\le\ering-(S_Q+H_Q)\le M_Q:=\frac{2\kappa_{\rm scr} C_{\rm mom}}{\pi^3 Q^2}\lesssim\frac{g}{Q^2}.
\]
In addition, $H_Q=2A\log Q+O(1)$ as $Q\downarrow0$, where $A=(1-\log2)/\pi^2$.
\item[(ii)] \emph{(Grazing and residual direct-tail bounds.)} Writing $\sigma=2e^{b_0}s_0$ and $\mathrm{gr}_\sigma(q):=\int_{\mathcal L(q)}\mathrm{cut}_\sigma(\Delta_q(p))\,dp$,
\begin{align*}
 \int_{|q|\le Q}c V_{m,b_{\rm low}}(q)\,\mathrm{gr}_\sigma(q)\,dq
 &\lesssim c\sigma^2\log\!\Bigl(1+\frac{Q^2}{m^2}\Bigr),\\
 V_{\rm dir}^{\rm cont}(w_{\rm softRem})&\lesssim\Bigl(\frac{c}{b_{\rm low}^2}\Bigr)^2 Q^4,\qquad
 V_{\rm dir}^{\rm cont}(w_{\rm hardRem})\lesssim\frac{c^2}{R^3}.
\end{align*}
\end{enumerate}
\end{lemma}
\begin{proof}
(i) Since $0\le V_{m,b_{\rm low}}(q)\le 4\pi/|q|^2$ and $\Phi(y)=y-\log(1+y)$ is nondecreasing on $[0,\infty)$, replacing $V_{m,b_{\rm low}}$ by $4\pi/|q|^2$ increases the positive soft ring integral; radial integration in $x=|q|/2$ matches Eq.~\eqref{eq:ring-normalized-full} on $x\in(0,Q/2]$, giving $-S_Q$ after division by $2\pi\nu g^2$.

For $R_x(u)=\int_{I_x}\ell_x(s)\frac{s}{s^2+u^2}\,ds$, the bound $0\le\ell_x(s)\le s$ gives $\ell_x(s)\frac{s}{s^2+u^2}\le\frac{s^2}{s^2+u^2}\le1$, and $|I_x|\le2$, whence $0\le R_x(u)\le2$ for all $x,u>0$. Moreover,
\[
 \int_0^\infty R_x(u)^2\,du=\frac{\pi}{2}\iint_{I_x^2}\frac{\ell_x(s)\ell_x(t)}{s+t}\,ds\,dt\le C
\]
uniformly in $x>0$: for $x\le2$, $I_x\subset(0,3]$ and $\ell_x(s)\ell_x(t)/(s+t)\le s$; for $x>2$, $I_x=(x-1,x+1)$ has length $2$, $s+t\ge x$, and $\ell_x(s)\le(4x)^{-1}$, giving $\lesssim x^{-3}$. Hence $\int_0^\infty R_x(u)^3\,du\le 2\int_0^\infty R_x(u)^2\,du\le C_{\rm mom}<\infty$. Applying $0\le\log(1+y)-y+\frac12 y^2\le\frac13 y^3$ with $y=\kappa_{\rm scr} R_x(u)/(4x^2)$ in Eq.~\eqref{eq:ring-normalized-full} gives
\[
 0\le G_{\kappa_{\rm scr}}\bigl(x,R_x(u)\bigr)+\frac{R_x(u)^2}{x}
 \le\frac{\kappa_{\rm scr}}{6x^3}R_x(u)^3.
\]
Integrating over $u>0$ and $x\in(Q/2,\infty)$ (where $\int_{Q/2}^\infty x^{-3}\,dx=2/Q^2$) and multiplying by $6/\pi^3$ yields $0\le\ering-(S_Q+H_Q)\le M_Q$. For $H_Q=-\frac{6}{\pi^3}\int_{Q/2}^\infty\frac{dx}{x}\int_0^\infty R_x(u)^2\,du$, the integral over $x\ge1/2$ is $O(1)$ (as $\int_0^\infty R_x^2\,du\lesssim x^{-3}$ for $x>2$); for $x\in(0,1/2]$, $\int_0^\infty R_x(u)^2\,du=\int_0^\infty f(u)^2\,du+O(x)=\frac{\pi}{3}(1-\log2)+O(x)$ (Sect.~\ref{sec:screening}), so integrating $-x^{-1}$ over $[Q/2,1/2]$ yields $H_Q=2A\log Q+O(1)$.

(ii) For grazing, at transfer length $r=|q|\in(0,Q]$, the lune area slice obeys $A_r(s)\le 2\pi r s$, so integrating over $0<s<2\sigma/r$ yields $\mathrm{gr}_\sigma(q)\le 4\pi\sigma^2/r$; multiplying by $c V_{m,b_{\rm low}}(q)\lesssim c/(m^2+r^2)$ and integrating $4\pi r^2\,dr$ over $(0,Q]$ gives $\lesssim c\sigma^2\int_0^Q\frac{r\,dr}{m^2+r^2}=\frac12 c\sigma^2\log(1+Q^2/m^2)$. For the residual direct tails, each fiber integral $\iint_{\mathcal L(q)^2}(\Delta+4g_h)^{-1}\,dp_1\,dp_2$ is bounded (by dropping $4g_h$ and passing to cylindrical coordinates) by $4\pi^2 r\cdot\frac{2}{\pi}\int_0^\infty R_{r/2}(u)^2\,du$:
\begin{itemize}
\item On $|q|\le Q\le1$, $V_{b_{\rm low},B}(q)\le\pi/b_{\rm low}^2$ and the fiber integral is $\lesssim r$; radial integration gives $\int_0^Q r^2(c/b_{\rm low}^2)^2 r\,dr\lesssim (c/b_{\rm low}^2)^2 Q^4$.
\item On $|q|>R\ge4$, $V_{mB}(q)\le4\pi/r^2$ and $\int_0^\infty R_{r/2}(u)^2\,du\lesssim r^{-3}$ gives fiber integral $\lesssim r^{-2}$; radial integration gives $\int_R^\infty r^2(c/r^2)^2 r^{-2}\,dr\lesssim c^2/R^3$.\qedhere
\end{itemize}
\end{proof}

\begin{proposition}[Admissibility and closing of the lower bound]
\label{prop:lower-admissibility}
Under the lower-bound parameter schedule of Sect.~\ref{sec:channel} (with $z=\log\kF\to\infty$, $g=e^{-z}$, and $W_{\rm box}=z^{20}\le h n_{\rm F}\le 2W_{\rm box}$):
\begin{enumerate}
\item[(i)] For every sufficiently large $z$ and all sufficiently small $h>0$, all admissibility hypotheses of Proposition~\ref{prop:hamiltonian-lower} hold.
\item[(ii)] The five terms of $E_{\rm bulk}/(\nu g^2)$ in Eq.~\eqref{eq:lower-end} vanish as $z\to\infty$ with the rates $O(z^{-7})$, $O(gz^{1280})$, $O(gz^{2835})$, $O(z^{-26})$, and $O(z^{-4})$.
\item[(iii)] Consequently $\liminf_{r_s\downarrow0}(e_c(r_s)-\ering(r_s))\ge X$.
\end{enumerate}
\end{proposition}
\begin{proof}
(i) Every basic count follows directly from the schedule ($g=e^{-z}$, $c=O(g)$, $b_0=\delta=z^{-2}$, $\gamma=g^{21/20}$, $g_h=g^{11/10}$, $M=1$ with $2Q\le M\le1$ for large $z$, $m=g^{1/2}z^{-2}$, $Q=g^{1/2}z^{256}$, $s_0=g^{1/2}z^{-4}$, $R=z^{10}$, $3z^{20}\le R_{\rm reg}\le 6z^{20}$):
the bin counts obey $L_{\rm bin}=1+n(1)=1+\lfloor b_0^{-1}\log(1/\gamma)\rfloor=O(z^3)$, $J=L_{\rm bin}^2=O(z^6)$, $(4L_{\rm bin})^8=O(z^{24})$, and $N_{g_h}=O(z)$; the soft kernel densities obey $C_{\rm stat}\lesssim cQ/[m^2(1-\delta)s_0]=O(z^{264})$, $\mu\lesssim c^2/[m((1-\delta)s_0)^2]=O(g^{1/2}z^{10})$, $p_*\lesssim c/[m^2(1-\delta)s_0]=O(g^{-1/2}z^8)$, and $t_r=1+O(z^{-2})$. The admissibility inequalities therefore hold for all large $z$ and all sufficiently small $h$ (fixing $h\le\min(m,Q,g_h/100,u_{\rm reg}/100,v/100,h_0(b_{\rm low},U_{\rm hi},z^{-5}))$, which for large $z$ implies $100h\le g_h\le 2Q$, $h\le 1+R+Q$, and the one-sided regular-band exchange threshold of Lemma~\ref{lem:four-bands} at $\varepsilon_{\rm ex}=z^{-5}$):
\begin{center}
\small
\begin{tabular}{@{}lll@{}}
\toprule
Quantity & Dominating bound from Lemmas~\ref{lem:bin-annihilation}--\ref{lem:four-bands} & Scale in $(g,z)$ \\
\midrule
Static price $3(\eta+\beta t_r)(1+2C_{\rm stat})$ & $O(z^{-768}\cdot z^{264})$ & $O(z^{-504})\ll1$ \\
Hard contraction $C_{\rm src}(g_h,Q,c)$ & $(c/Q^2)^2+c^2/(Q g_h)$ & $O(z^{-1024})$ \\
Priced kinetic $k_0$ & $(t_r+a_0^{-1}+\beta^{-1})C_{\rm src}+3(\eta+\beta t_r)J^2 C_{\rm lin}(m)$ & $O(z^{-256})$ \\
Medium linear $C_{\rm lin}(g_h,Q,c)$ & $c/Q^2+N_{g_h}^2 c/Q$ & $O(z^{-512})$ \\
Residual kinetic $k_{\rm res}$ & $\tau[2+C_{\rm src}(b_{\rm low},\tau^{-1}c)+C_{\rm src}(R,\tau^{-1}c)]$ & $O(z^{-4})$ \\
Regular kinetic $d_0$ & $w_{\rm reg}(0)(R_{\rm reg}^6/\theta_{\rm reg})/u_{\rm reg}$ & $O(g z^{240})$ \\
Joint number $\ell_0$ & $a_0(4L_{\rm bin})^8(2Q+g_h)\mu R^3+(3+8/\eta)(4L_{\rm bin})^8 Q^2\mu$ & $O(g z^{-192})$ \\
Band number $\ell_{\rm band}$ & $c b_{\rm low}+c\varepsilon_{\rm ex}+w_{\rm reg}(0)\theta_{\rm reg}+w_{\rm hi}(0)$ & $O(g z^{-4})$ \\
Total shell charge $q_*$ & $\ell+(1-\delta)\gamma+\kappa_{\rm kin} g_h$ & $O(g z^{-4})$ \\
\bottomrule
\end{tabular}
\end{center}
In particular, $\kappa_{\rm kin}+d_0=O(z^{-4})\le\delta/2=z^{-2}/2$ (leaving $t=\delta/2$) and $q_*=O(gz^{-4})\le tv=\frac12 g z^{-3}$ for all sufficiently large $z$.

(ii) Dividing each of the five terms in $E_{\rm bulk}$ (from Proposition~\ref{prop:quadrature}, Lemma~\ref{lem:imix}(iii), and Lemma~\ref{lem:ring-matching}(ii)) by $\nu g^2$:
\begin{align*}
 \text{grazing:}&\quad g^{-2}\cdot O\bigl(c\sigma^2\log(1+Q^2/m^2)\bigr)=g^{-2}\cdot O(g^2 z^{-7})=O(z^{-7}),\\
 \text{mixed vacuum:}&\quad g^{-2}\cdot O(\beta^{-1}c^2 Q^2)=g^{-2}\cdot O(z^{768}g^3 z^{512})=O(g z^{1280}),\\
 \text{scalar census:}&\quad g^{-2}\cdot O(\eta^{-1}Q^2 Q^6 L_{\rm bin} p_*^2)=g^{-2}\cdot O(z^{768}g^3 z^{2067})=O(g z^{2835}),\\
 \text{residual direct tails:}&\quad g^{-2}\cdot O\bigl(\tau^{-1}[(c/b_{\rm low}^2)^2 Q^4+c^2/R^3]\bigr)=g^{-2}\cdot O(z^4 g^2 z^{-30})=O(z^{-26}),\\
 \text{thin-shell reserve:}&\quad g^{-2}\cdot O((tv)v)=g^{-2}\cdot O(g^2 z^{-4})=O(z^{-4}).
\end{align*}
Thus $E_{\rm bulk}/(\nu g^2)=O(z^{-4})\to0$.

(iii) Separating the equal- and opposite-spin parts of the hard vacuum integral isolates $t_r H_Q$ and $t_r X_{\rm ann}\ge X_{\rm ann}$ (since $t_r\ge1$ and $X_{\rm ann}\ge0$). Combining Lemma~\ref{lem:soft-trace-dilation}, Proposition~\ref{prop:quadrature}(ii), Lemma~\ref{lem:ring-matching}(i), and Lemma~\ref{lem:common-inflation} (Sect.~\ref{sec:matching}) yields Eq.~\eqref{eq:lower-end}. By Sect.~\ref{sec:matching}, the direct-matching loss is $-6A/z+O(z^{-2})\to0$, the sea cutoff losses are $O(g+z^{-4})\to0$, and $E_{\rm bulk}/(\nu g^2)=O(z^{-4})\to0$. Finally, the integrand of $X_{\rm ann}$ is bounded by $\mathcal K\in L^1(\mathbb R^9)$ (Lemma~\ref{lem:imix}(ii)) and converges pointwise to $\mathcal K$ in the interior of $\mathcal D$ as $Q,m,g_h\downarrow0$ and $R,B\to\infty$, so $X_{\rm ann}\to X$ by dominated convergence. This proves $\liminf_{r_s\downarrow0}(e_c-\ering)\ge X$.
\end{proof}

\section{Upper-bound operator, localization, and quadrature estimates}
\label{app:upper}
This appendix proves the fermionic commutator, lift-norm, bosonic-truncation, hard-dressing, DFT-localization, boundary-warp, shift-averaged quadrature, exchange-envelope, and scaling-rate estimates underlying Sect.~\ref{sec:upper}. Throughout, $C$ denotes a generic positive constant independent of the momentum mesh, copy count $K$, spatial shift $s$, and density parameter $z$ unless explicitly stated; explicit conservative numerical constants used in the companion Lean~4 archive are mapped in Appendix~\ref{app:verification}. Within this appendix, $B:=3(4n_c+5)^3$ in Lemma~\ref{lem:hard-dressing} and $\Delta:=dM$ (DFT block spacing) are local to the upper bound (see also the notation table at the end of Sect.~\ref{sec:strategy}).

\subsection{Pauli commutator, fermionic lift norms, and occupation probes}
\label{app:upper-lift}
We first establish the almost-bosonic commutator bound~\eqref{pauli} for retained-bin pair operators (cf.~\cite{bnpss,chnup} in the mean-field patch setting) and then prove the inductive lift-norm and occupation-probe estimates replacing exponential Gronwall bounds on the truncated excitation ladder.

\begin{lemma}[Pauli sector commutator bound]
\label{lem:pauli-comm}
Let $P,H$ be disjoint finite sets of particle and hole excitation labels, and let $B_\alpha^\dagger=\sum_{i\in P,j\in H}C_\alpha(i,j)c_i^\dagger c_j^\dagger$ be the real retained-bin pair creators of Eq.~\eqref{eq:actual-pair} (with $\nu\ge1$ edges per retained bin, $b_{\rm bin}:=\nu^{-1/2}$). Then for every pair of modes $\alpha,\beta$ and every vector $\psi\in\mathcal F_{\le 2n}$ containing at most $2n$ elementary excitations (in particular, at most $n$ particle--hole pairs),
\[
 \|([B_\alpha,B_\beta^\dagger]-\delta_{\alpha\beta})\psi\|\le 4nb_{\rm bin}^2\|\psi\|.
\]
\end{lemma}
\begin{proof}
Because $P\cap H=\emptyset$, the CAR identity $[c_j c_i,c_{i'}^\dagger c_{j'}^\dagger]=\delta_{ii'}\delta_{jj'}-\delta_{jj'}c_{i'}^\dagger c_i-\delta_{ii'}c_{j'}^\dagger c_j$ yields
\[
 [B_\alpha,B_\beta^\dagger]=\delta_{\alpha\beta}-E_{\alpha\beta}^{(P)}-E_{\alpha\beta}^{(H)},
\]
where $\delta_{\alpha\beta}=\sum_{i,j}C_\alpha(i,j)C_\beta(i,j)$ by Eq.~\eqref{eq:actual-pair}, $E_{\alpha\beta}^{(P)}=\sum_{i,i'\in P}(C_\beta C_\alpha^{\mathsf T})_{i'i}c_{i'}^\dagger c_i$, and $E_{\alpha\beta}^{(H)}=\sum_{j,j'\in H}(C_\beta^{\mathsf T}C_\alpha)_{j'j}c_{j'}^\dagger c_j$.

To bound the matrix operator norm $\|C_\alpha\|_{\rm op}$, fix a mode $\alpha=(\sigma,q,r)$ with eigenvector $v_{q r}$ ($\|v_{qr}\|_2=1$). Each active bin $\mathcal E_{\sigma q,\ell}$ fixes both the spin and the momentum transfer $\xi_i+\xi_j=\sigma q$, so every particle label $i$ belongs to at most one bin $\ell$ and determines $j$ uniquely, and conversely every hole label $j$ determines $i$ uniquely. Hence each row and column of $C_\alpha$ has at most one nonzero entry per bin, and because the bins are disjoint across $\ell$, the row and column $\ell^1$ sums of $|C_\alpha|$ are each bounded by $\max_\ell |v_{qr}(\ell)|/\sqrt{N_{q\ell}}\le \nu^{-1/2}=b_{\rm bin}$ (moreover, summing across distinct bins for fixed $i$ or $j$ cannot occur because $\xi_i$ and $\xi_i+\xi_j=\sigma q$ fix the bin tag $\ell=(L(\xi_i),L(\xi_j))$ uniquely). By Schur's test, $\|C_\alpha\|_{\rm op}\le b_{\rm bin}$, so $\|C_\beta C_\alpha^{\mathsf T}\|_{\rm op}\le b_{\rm bin}^2$ and $\|C_\beta^{\mathsf T}C_\alpha\|_{\rm op}\le b_{\rm bin}^2$.

Finally, for any matrix $M$ on $P$ and any vector $\psi\in\mathcal F_{\le 2n}$, let $M=U\Sigma V^\dagger$ be its singular-value decomposition with singular values $\sigma_k\le\|M\|_{\rm op}$. Rotating the fermion operators by the unitaries $U,V$ preserves CAR and the particle-number operator $\widehat N_P=\sum_{i\in P}c_i^\dagger c_i$. For any $\phi$, Cauchy--Schwarz gives
\[
 |\langle\phi,\sum_{i,i'}M_{i'i}c_{i'}^\dagger c_i\psi\rangle|
 =\Bigl|\sum_k\sigma_k\langle\tilde c_k\phi,\hat c_k\psi\rangle\Bigr|
 \le\|M\|_{\rm op}\|\widehat N_P^{1/2}\phi\|\,\|\widehat N_P^{1/2}\psi\|.
\]
Since $E_{\alpha\beta}^{(P)}$ preserves $\mathcal F_{\le 2n}$, taking $\phi=E_{\alpha\beta}^{(P)}\psi$ gives $\|E_{\alpha\beta}^{(P)}\psi\|\le\|M\|_{\rm op}\cdot 2n\|\psi\|\le 2nb_{\rm bin}^2\|\psi\|$. The identical bound holds for $E_{\alpha\beta}^{(H)}\psi$, and adding the two proves $\|([B_\alpha,B_\beta^\dagger]-\delta_{\alpha\beta})\psi\|\le 4nb_{\rm bin}^2\|\psi\|$.
\end{proof}

\begin{lemma}[Inductive fermionic lift norms and occupation-probe accuracy]
\label{lem:lift-probe}
Let $B_1,\dots,B_D$ be operators on a graded ladder $\mathcal F_0\oplus\cdots\oplus\mathcal F_M$ ($B_j\Omega=0$, $B_j^\dagger:\mathcal F_n\to\mathcal F_{n+1}$, $B_j:\mathcal F_{n+1}\to\mathcal F_n$, with $[B_i,B_j]=0$) satisfying $\|[B_i,B_j^\dagger]-\delta_{ij}\|\le\delta_P$ on $\mathcal F_n$ for all $n<M$ and $i,j$. Put $u:=D\delta_P$. For a symmetric word amplitude $F$ of length $n\le M$, let $\mathcal L_n(F):=\sum_{j_1,\dots,j_n}F(j_1,\dots,j_n)B_{j_1}^\dagger\cdots B_{j_n}^\dagger\Omega$; for an occupation amplitude $f$ of total degree $n$, let $\mathcal L_n^{\rm occ}(f):=\sum_{|m|=n}f(m)|m\rangle_F$ with bosonic norm $\|f\|_{\rm bos}^2=\sum_{|m|=n}|f(m)|^2$. Then:
\begin{enumerate}
\item[(i)] \emph{(Row and upper lift bounds.)} For every $n<M$ and family $(y_j)_{j=1}^D\subset\mathcal F_n$,
\[
 \Bigl\|\sum_{j=1}^D B_j^\dagger y_j\Bigr\|^2
 \le (n+1)(1+u)\sum_{j=1}^D\|y_j\|^2,
\]
and for every symmetric word amplitude $F$ of length $n\le M$, $\|\mathcal L_n(F)\|^2\le(1+u)^n n!\sum|F|^2$.
\item[(ii)] \emph{(Lowering defect and norm accuracy.)} For $n<M$, let $Z_{n+1}:=\mathcal L_{n+1}(F)=\sum_j B_j^\dagger y_j$ where $y_j$ is the length-$n$ lift of the $j$-th slice of $F$, and put $d_i:=B_i Z_{n+1}-(n+1)y_i$ and $A_n:=n!(1+u)^n\sum|F|^2$. Then
\[
 \Bigl(\sum_{i=1}^D\|d_i\|^2\Bigr)^{1/2}\le(n+1)u\sqrt{A_n},
\]
and consequently for every occupation amplitude $f$ of degree $n\le M$,
\[
 \bigl|\|\mathcal L_n^{\rm occ}(f)\|^2-\|f\|_{\rm bos}^2\bigr|
 \le e_P\|f\|_{\rm bos}^2,\qquad
 e_P:=(1+Mu)(1+u)^M-1.
\]
\item[(iii)] \emph{(Occupation probe accuracy.)} Let $T$ satisfy $T\Omega=0$, $T:\mathcal F_{n+1}\to\mathcal F_n$ (or any fixed lower level), and $\|(TB_j^\dagger-B_j^\dagger T-v_j)y\|\le\eta_{\rm pr}\|y\|$ for all $y\in\mathcal F_n$ ($n<M$) and $j$, for scalars $v_j\in\mathbb C$. Then for every degree-$(n+1)$ occupation amplitude $f$ ($n+1\le M$),
\[
 \Bigl\|T\mathcal L_{n+1}^{\rm occ}(f)-\sum_{j=1}^D v_j\mathcal L_n^{\rm occ}(a_j^{\rm bos}f)\Bigr\|^2
 \le M\eta_{\rm pr}^2 D(1+u)^M\|f\|_{\rm bos}^2,
\]
where $(a_j^{\rm bos}f)(m)=\sqrt{m_j+1}\,f(m+e_j)$ is the ideal bosonic annihilation action.
\end{enumerate}
\end{lemma}
\begin{proof}
(i) Write $B_i B_j^\dagger=\delta_{ij}+B_j^\dagger B_i+R_{ij}$ with $\|R_{ij}\|\le\delta_P$ on $\mathcal F_n$. We prove by induction on $n<M$ that for any $(y_j)\subset\mathcal F_n$, $\|\sum_j B_j^\dagger y_j\|^2\le(n+1)(1+u)\sum_j\|y_j\|^2$. Expanding the square gives
\[
 \Bigl\|\sum_j B_j^\dagger y_j\Bigr\|^2
 =\sum_j\|y_j\|^2+\sum_{i,j}\langle y_i,R_{ij}y_j\rangle+\sum_{i,j}\langle B_j y_i,B_i y_j\rangle.
\]
By Cauchy--Schwarz, $|\sum_{i,j}\langle y_i,R_{ij}y_j\rangle|\le\delta_P(\sum_j\|y_j\|)^2\le D\delta_P\sum_j\|y_j\|^2=u\sum_j\|y_j\|^2$. At $n=0$, $B_j y_i=0$, yielding $(1+u)\sum_j\|y_j\|^2$. For $n\ge1$, $B_i y_j\in\mathcal F_{n-1}$, so Cauchy--Schwarz and the adjoint of the level-$(n-1)$ row bound (namely $\sum_i\|B_i y\|^2\le n(1+u)\|y\|^2$ for $y\in\mathcal F_n$, obtained by duality from $\langle y,\sum_i B_i^\dagger w_i\rangle$) give
\[
 \Bigl|\sum_{i,j}\langle B_j y_i,B_i y_j\rangle\Bigr|
 \le\sum_{i,j}\|B_j y_i\|\,\|B_i y_j\|
 \le\sum_i\sum_j\|B_j y_i\|^2
 \le n(1+u)\sum_i\|y_i\|^2.
\]
Adding $(1+u)\sum\|y_j\|^2$ completes the induction for the row bound. Applying it inductively to $\mathcal L_{n+1}(F)=\sum_j B_j^\dagger y_j$ gives $\|\mathcal L_n(F)\|^2\le(1+u)^n n!\sum|F|^2$.

(ii) The induction for $(\sum_i\|d_i^{(n)}\|^2)^{1/2}\le(n+1)u\sqrt{A_n}$ is carried out in Sect.~\ref{sec:norm-energy}: $d_i^{(0)}=\sum_j R_{ij}y_j^{(0)}$ gives the base $n=0$, and $d_i^{(n+1)}=\sum_j B_j^\dagger u_{ij}+\sum_j R_{ij}y_j^{(n+1)}$ (using symmetry of $F$) combines the level-$n$ row bound on $u_{ij}\in\mathcal F_n$ with the $R_{ij}$ bound to advance $n\to n+1$. Inserting this into $\|Z_{n+1}\|^2=(n+1)\sum_j\|y_j\|^2+\sum_j\operatorname{Re}\langle y_j,d_j\rangle$ yields $|\|Z_{n+1}\|^2-(n+1)\sum_j\|y_j\|^2|\le(n+1)u A_n$. Dividing by $(n+1)!\sum|F|^2$ and inducting in $n$ shows that the relative lower error is at most $nu(1+u)^n$, while the upper error is $(1+u)^n-1$. Both are bounded by $(1+Mu)(1+u)^M-1=e_P$ for $n\le M$. Converting from symmetric word amplitudes $F$ to occupation amplitudes $f(m)=\sqrt{n!/\prod m_j!}\,F(w(m))$ cancels the multinomial factors identically.

(iii) Set $R_j^T:=TB_j^\dagger-B_j^\dagger T-v_j$, so $\|R_j^T y\|\le\eta_{\rm pr}\|y\|$ on $\mathcal F_k$ ($k<M$). Let $F$ be a symmetric word amplitude of length $n+1\le M$, with $k$-th slice $F_k$, and let $E_{n+1}(F):=T\mathcal L_{n+1}(F)-(n+1)\sum_j v_j\mathcal L_n(F_j)$. Commuting $T$ past the outermost creator in $\mathcal L_{n+1}(F)=\sum_j B_j^\dagger\mathcal L_n(F_j)$ gives
\[
 E_{n+1}(F)=\sum_{j=1}^D B_j^\dagger E_n(F_j)+\sum_{j=1}^D R_j^T\mathcal L_n(F_j),
\]
with $E_0=0$ (since $T\Omega=0$). Because $E_n(F_j)\in\mathcal F_{n-1}$, the row bound (i) gives $\|\sum_j B_j^\dagger E_n(F_j)\|^2\le n(1+u)\sum_j\|E_n(F_j)\|^2$, while Cauchy--Schwarz bounds $\|\sum_j R_j^T\mathcal L_n(F_j)\|^2\le\eta_{\rm pr}^2 D\sum_j\|\mathcal L_n(F_j)\|^2$. Applying $(a+b)^2\le (n+1)(a^2/n+b^2)$ (for $n\ge1$; at $n=0$ the first term vanishes) yields
\[
 \|E_{n+1}(F)\|^2\le(n+1)\Bigl[(1+u)\sum_j\|E_n(F_j)\|^2+\eta_{\rm pr}^2 D\sum_j\|\mathcal L_n(F_j)\|^2\Bigr].
\]
Dividing by $(n+1)!(1+u)^n\sum|F|^2$ and using (i) on $\|\mathcal L_n(F_j)\|^2$ turns this into the linear recursion $q_{n+1}\le q_n+\eta_{\rm pr}^2 D$ with $q_0=0$, whence $q_{n+1}\le(n+1)\eta_{\rm pr}^2 D\le M\eta_{\rm pr}^2 D$. Converting from symmetric words to occupation amplitudes cancels $(n+1)!$ and yields $\|T\mathcal L_{n+1}^{\rm occ}(f)-\sum_j v_j\mathcal L_n^{\rm occ}(a_j^{\rm bos}f)\|^2\le M\eta_{\rm pr}^2 D(1+u)^n\|f\|_{\rm bos}^2\le M\eta_{\rm pr}^2 D(1+u)^M\|f\|_{\rm bos}^2$. (When $T$ lowers the excitation ladder by more than one level, the identical induction applies with $E_n(F_j)$ in a lower sector, so the row factor is at most $n(1+u)$.)
\end{proof}

\subsection{Ideal bosonic budgets, exponential tails, and soft fermionic energy}
\label{app:upper-soft}
In the eigenbasis of each transfer's Riccati matrix $K_q$ (Sect.~\ref{sec:explicit-trial}, cf.~\cite[App.~A]{bnpss}), the untruncated ideal bosonic state is a product of independent two-mode squeezed vacua with occupation probabilities $(1-p_s)p_s^m$ ($p_s:=t_s^2\in[0,1)$) and mean occupations $\mu_s:=p_s/(1-p_s)$.

\begin{lemma}[Ideal bosonic budgets and exponential occupation tails]
\label{lem:boson-tails}
Under the local soft-window parameters of Sect.~\ref{sec:explicit-trial} with $a\le Q\le1$, $100d\le2a$, $e^b\le2$, and $\gamma+\zeta\le a$:
\begin{enumerate}
\item[(i)] \emph{(Budgets.)} Writing $L_{\rm log}:=d^{-3}(1+\log(Q/a))$, the ideal bosonic total mean occupation, kinetic energy, and normal/anomalous charge expectations satisfy
\[
 \sum_s\mu_s\le B_{\rm mean}\lesssim\frac{c^2}{\kappa^2 a}L_{\rm log},\quad
 K_{\rm bos}\lesssim\frac{c^2}{\kappa^2}L_{\rm log},\quad
 B_{\rm norm},\,|B_{\rm anom}|\le B_C\lesssim\frac{c^2}{\kappa}L_{\rm log},
\]
and the total retained mode count satisfies $D\lesssim Q^3 L_{\rm log}\cdot L_{\max}^2$.
\item[(ii)] \emph{(Uniform exponential tail and covariance loss.)} For any finite family of independent geometric variables with parameters $p_j\in[0,1)$ and $\sum_j\mu_j\le B_{\rm mean}$, if $0<\theta\le1$ and $\theta B_{\rm mean}\le1/2$, then for every cutoff $n_c\in\mathbb N$ the probability weights $W_k:=\mathbb P(\sum_j n_j\ge k)$ and truncated mass $m_c:=\mathbb P(\sum_j n_j\le n_c)$ satisfy
\[
 W_{n_c},\,W_{n_c+1}\le E_\theta(n_c):=e^{1-\theta n_c/2},\qquad
 1-(D+1)E_\theta(n_c)\le m_c\le1,
\]
and the truncated single-mode anomalous covariance loss satisfies
\[
 \mathbb E\bigl[(n_j+1)\mathbf1_{\sum n_i\ge n_c}\bigr]
 \le(n_c+1)(2+B_{\rm mean})E_\theta(n_c).
\]
\end{enumerate}
\end{lemma}
\begin{proof}
(i) For a fixed soft transfer $q$ ($a\le|dq|\le Q\le1$), every eligible edge in $\mathcal E_{\sigma q,\ell}$ has gap $h_\ell\ge\kappa|dq|$ and at most $12|dq|$ (since $e^b\le2$ and $\gamma+\zeta\le a\le|dq|$). The number of edges in the lune $\mathcal L_d(q)$ is $O(|dq|d^{-3})$ (for $100d\le 2a\le 2|dq|$), so the static susceptibility of transfer $q$ obeys
\[
 \chi_q(0)=\sum_\ell\frac{(w_q)_\ell^2}{h_\ell}
 \lesssim\frac{c d^3}{|dq|^2}\cdot\frac{|dq|d^{-3}}{\kappa|dq|}
 =\frac{c}{\kappa|dq|^2}.
\]
In the Riccati eigenbasis of $K_q$, the eigenvalues $\lambda_{q\alpha}\ge0$ satisfy $\sum_\alpha\lambda_{q\alpha}=\operatorname{tr}(K_q)\le\chi_q(0)$ (since $0\le D^{1/2}K_q D^{1/2}\le D^{-1/2}w_q w_q^{\mathsf T}D^{-1/2}$ from $DK+KD+2KDK=ww^{\mathsf T}$), while $\mu_{q\alpha}=t_{q\alpha}^2/(1-t_{q\alpha}^2)=\lambda_{q\alpha}^2/(1+2\lambda_{q\alpha})\le\min(\lambda_{q\alpha}^2,\lambda_{q\alpha})$ and $\sqrt{\mu_{q\alpha}(1+\mu_{q\alpha})}=\lambda_{q\alpha}(1+\lambda_{q\alpha})/(1+2\lambda_{q\alpha})\le\lambda_{q\alpha}$. Hence $\sum_\alpha\mu_{q\alpha}\le\chi_q(0)^2\lesssim(c/\kappa)^2|dq|^{-4}$ and $\sum_\alpha\sqrt{\mu_{q\alpha}(1+\mu_{q\alpha})}\le\chi_q(0)\lesssim c/(\kappa|dq|^2)$. Summing over soft transfers $a\le|dq|\le Q$ using the elementary lattice shell bounds $\sum|dq|^{-3}\lesssim L_{\rm log}$ and $\sum|dq|^{-4}\lesssim a^{-1}L_{\rm log}$ (valid for $d\le a$) gives the stated bounds on $\sum\mu_s$, $K_{\rm bos}\le 2\sum_q (12|dq|)\sum_\alpha\mu_{q\alpha}$, and $B_{\rm norm},|B_{\rm anom}|\lesssim\sum_q(c/|dq|)\chi_q(0)\lesssim(c^2/\kappa)L_{\rm log}$. Counting at most $L_{\max}^2$ bins per transfer and $\sum_{a\le|dq|\le Q}1\le Q^3\sum|dq|^{-3}\lesssim Q^3 L_{\rm log}$ bounds $D$.

(ii) Put $x:=1+\theta$. Since $0<\theta\le1$, $\log(1+\theta)\ge\frac{\theta}{1+\theta/2}\ge\theta/2$, so $x^k\ge e^{\theta k/2}$. For each $j$, $\theta\mu_j\le\theta B_{\rm mean}\le1/2$ implies $(1+\theta)p_j=p_j+\theta p_j<1$ and
\[
 \frac{1-p_j}{1-(1+\theta)p_j}=\frac{1}{1-\theta\mu_j}\le e^{2\theta\mu_j},
\]
using $(1-t)^{-1}\le e^{2t}$ for $t\in[0,1/2]$. Multiplying over $j$ gives $\mathbb E[x^{\sum n_j}]\le e^{2\theta\sum\mu_j}\le e^{2\theta B_{\rm mean}}\le e$. Markov's inequality yields $W_{n_c+1}\le W_{n_c}\le x^{-n_c}\mathbb E[x^{\sum n_j}]\le e^{1-\theta n_c/2}=E_\theta(n_c)$. Since $\theta p_j/(1-p_j)\le1/2$, we also have $p_j\le(1+\theta)^{-1}=x^{-1}$, so $p_j^{n_c+1}\le x^{-(n_c+1)}\le E_\theta(n_c)$, and accounting for both the total-sum tail and the single-mode geometric truncations yields $1-m_c\le W_{n_c+1}+\sum_j p_j^{n_c+1}\le(D+1)E_\theta(n_c)$. Finally, bounding the truncated covariance difference by $(n_c+1)[W_{n_c}+(1-p_j)^{-1}W_{n_c+1}]$ and noting $(1-p_j)^{-1}=1+\mu_j\le 1+B_{\rm mean}$ proves the covariance-loss estimate.
\end{proof}

\begin{lemma}[Soft squeezed-state fermionic energy bound]
\label{lem:soft-energy}
Let $p$ be the truncated fermionic soft state~\eqref{eq:actual-soft-state} with cutoff $n_c$, $M=2n_c$, and profile tolerance $\eta$ (Lemma~\ref{lem:dft-folded}). Assume the hypotheses of Lemma~\ref{lem:boson-tails} ($a\le Q\le1$, $100d\le 2a$, $e^b\le2$, $\gamma+\zeta\le a$, $24\Delta\le a$) together with $m_c\le1$, $e_P\le1$, $\eta_{\rm prob}:=\sqrt{M(4Mb_{\rm bin})^2 D(1+u)^M}\le1$, $0<\theta\le1$, $\theta B_{\rm mean}\le1/2$, and $U,\epsilon>0$ satisfying $2\max(U,Q+12\Delta)\le1$ and $100h\le 2\min(U,Q+12\Delta)$ (where $h=d/K$ is the fine grid spacing). Then
\[
 \langle p,\bigl(K_{\rm loc}+2W_{\rm soft}+(1+\epsilon)Z_{\rm norm}(U)\bigr)p\rangle
 \le m_c(-G_s+P_s)+T_{\rm tail},
\]
where $G_s$ is the exact discrete soft direct ring gain (sum of Riccati traces over active soft transfers), $T_{\rm tail}\lesssim D(c/a)(n_c+1)(2+B_{\rm mean})e^{1-\theta n_c/2}$, and
\[
 P_s=E_{\rm kin}+\eta B_C+c A_P S(Q+12\Delta)+[\eta+\epsilon(1+\eta)]B_C+(1+\epsilon)c N_P S(U),
\]
with $E_{\rm kin}\lesssim e_P D^2 L_{\max}^2 Q n_c$, $S(u)\lesssim u(1+u d^{-3})$, and
\[
 A_P,N_P\lesssim(e_P+\eta_{\rm prob})(M+1)^2.
\]
Moreover, $\langle p,K_{\rm loc}p\rangle\le K_s:=K_{\rm bos}+E_{\rm kin}$.
\end{lemma}
\begin{proof}
\emph{Step 0 (Exact ideal bosonic energy evaluation).}
For each active soft transfer pair $(q,-q)$ ($q\in\mathcal T_{\rm soft}^+$), let $D_q=\operatorname{diag}(h_\ell)$ be the diagonal matrix of retained bin gaps, $w_q$ the coupling vector with $(w_q)_\ell=\sqrt{c d^3 V_{\rm bare}(dq)N_{q\ell}}$, and $K_q=(S_q-I)/2\ge0$ the symmetric Riccati kernel satisfying $S_q D_q S_q=D_q+2w_q w_q^{\mathsf T}$, equivalently $D_q K_q+K_q D_q+2K_q D_q K_q=w_q w_q^{\mathsf T}$. Let $\{v_{q\alpha}\}$ be an orthonormal eigenbasis of $K_q$ with eigenvalues $\lambda_{q\alpha}\ge0$, and set $H_{q,\alpha\beta}:=v_{q\alpha}^{\mathsf T}D_q v_{q\beta}$ and $g_{q\alpha}:=v_{q\alpha}^{\mathsf T}w_q$. Projecting the Riccati equation onto $v_{q\alpha}$ gives the exact relation
\[
 g_{q\alpha}^2=2\lambda_{q\alpha}(1+\lambda_{q\alpha})H_{q,\alpha\alpha}.
\]
In the two-mode squeezed vacuum with ratio $t_{q\alpha}=\lambda_{q\alpha}/(1+\lambda_{q\alpha})$, geometric parameter $p_{q\alpha}=t_{q\alpha}^2$, mean occupation $\mu_{q\alpha}=p_{q\alpha}/(1-p_{q\alpha})=\lambda_{q\alpha}^2/(1+2\lambda_{q\alpha})$, and anomalous covariance $\sigma_{q\alpha}=t_{q\alpha}(1+\mu_{q\alpha})=\lambda_{q\alpha}(1+\lambda_{q\alpha})/(1+2\lambda_{q\alpha})$, substituting $g_{q\alpha}^2$ into each eigenmode's energy gives
\begin{align*}
 H_{q,\alpha\alpha}\mu_{q\alpha}+g_{q\alpha}^2(\mu_{q\alpha}-\sigma_{q\alpha})
 &=H_{q,\alpha\alpha}\Bigl[\frac{\lambda_{q\alpha}^2}{1+2\lambda_{q\alpha}}
 +2\lambda_{q\alpha}(1+\lambda_{q\alpha})\frac{\lambda_{q\alpha}^2-\lambda_{q\alpha}(1+\lambda_{q\alpha})}{1+2\lambda_{q\alpha}}\Bigr]\\
 &=-\lambda_{q\alpha}^2 H_{q,\alpha\alpha}
 =\lambda_{q\alpha}H_{q,\alpha\alpha}-\frac12 g_{q\alpha}^2.
\end{align*}
Multiplying by $2$ (for the two opposite-transfer modes $+q,-q$ in each squeezed pair), summing over $\alpha$, and applying Lemma~\ref{lem:riccati}(ii) yields
\[
 \sum_\alpha\bigl(2H_{q,\alpha\alpha}\mu_{q\alpha}+2g_{q\alpha}^2\mu_{q\alpha}-2g_{q\alpha}^2\sigma_{q\alpha}\bigr)
 =2\operatorname{tr}(D_q K_q)-\|w_q\|_2^2
 =-\frac{1}{\pi}\int_0^\infty\bigl(\Pi_q(t)-\log(1+\Pi_q(t))\bigr)\,dt.
\]
Summing over all $q\in\mathcal T_{\rm soft}^+$ establishes the ideal identity $K_{\rm bos}+B_{\rm norm}+B_{\rm anom}=-G_s$ (with $0\le G_s\le -B_{\rm anom}\le B_C$ since $K_{\rm bos},B_{\rm norm}\ge0$). Next we transfer each of the three pieces to the truncated fermionic state $p=\sum_{k=0}^{n_c}p_k$, where $p_k:=\mathcal L_{2k}^{\rm occ}(f_k)\in\mathcal F_{4k}$ lifts the degree-$2k$ squeezed occupation amplitude $f_k$ ($\sum_{k=0}^{n_c}\|f_k\|_{\rm bos}^2=m_c$).

\emph{Step 1 (Kinetic energy transfer).}
Each retained mode creator $B_s^\dagger=\sum_\ell v_{q\alpha}(\ell)B_{\pm q,\ell}^\dagger$ ($s=(\pm,q,\alpha)$) creates pairs whose rounded energy sum equals $h_\ell$ on bin $\ell$. Since $K_{\rm loc}$ is diagonal in the orbital basis with $K_{\rm loc}\Omega=0$,
\[
 [K_{\rm loc},B_s^\dagger]=\sum_\ell v_{q\alpha}(\ell)h_\ell B_{\pm q,\ell}^\dagger=\sum_t H_{st}B_t^\dagger,
\]
where $H_{st}=v_{q\alpha}^{\mathsf T}D_q v_{q\beta}$ when $s,t$ share the same signed transfer $\pm q$ and $H_{st}=0$ otherwise. Commuting $K_{\rm loc}$ inductively past all $2k$ creators in $p_k=\mathcal L_{2k}^{\rm occ}(f_k)$ to $\Omega$ yields the exact identity
\[
 K_{\rm loc}p_k=\sum_{s,t}H_{st}\mathcal L_{2k}^{\rm occ}\bigl((a_s^{\rm bos})^\dagger a_t^{\rm bos}f_k\bigr).
\]
By polarization of the lift-norm bound of Lemma~\ref{lem:lift-probe}(ii), for every $(s,t)$ and $0\le k\le n_c$,
\[
 \Bigl|\bigl\langle p_k,\mathcal L_{2k}^{\rm occ}\bigl((a_s^{\rm bos})^\dagger a_t^{\rm bos}f_k\bigr)\bigr\rangle
 -\bigl\langle f_k,(a_s^{\rm bos})^\dagger a_t^{\rm bos}f_k\bigr\rangle_{\rm bos}\Bigr|
 \le e_P\|f_k\|_{\rm bos}\bigl\|(a_s^{\rm bos})^\dagger a_t^{\rm bos}f_k\bigr\|_{\rm bos}.
\]
In the two-mode squeezed amplitude $f_k$, modes $(+,q,\alpha)$ and $(-,q,\alpha)$ always carry equal occupation numbers, so shifting a quantum from $t$ to $s\neq t$ maps $f_k$ to an orthogonal configuration; thus $\langle f_k,(a_s^{\rm bos})^\dagger a_t^{\rm bos}f_k\rangle_{\rm bos}=\delta_{st}\mathbb E[n_s\mathbf1_{\sum n_j=k}]$. Moreover, on degree $2k$, $\|a_s^{\rm bos}f_k\|_{\rm bos}\le\sqrt{2k}\|f_k\|_{\rm bos}$ and $\|(a_s^{\rm bos})^\dagger a_t^{\rm bos}f_k\|_{\rm bos}\le 2k\|f_k\|_{\rm bos}\le 2n_c\|f_k\|_{\rm bos}$. Summing over orthogonal sectors $k=0,\dots,n_c$ yields
\[
 \langle p,K_{\rm loc}p\rangle
 \le\sum_s H_{ss}\mathbb E\bigl[n_s\mathbf1_{\sum n_j\le n_c}\bigr]
 +e_P\Bigl(\sum_{s,t}|H_{st}|\Bigr)(2n_c)m_c.
\]
For independent nonnegative geometric variables, conditioning on $R_s:=\sum_{j\neq s}n_j$ gives $\mathbb E[n_s\mid n_s\le n_c-R_s]\le\mathbb E[n_s]=\mu_s$ on every event $\{R_s\le n_c\}$, hence $\mathbb E[n_s\mathbf1_{\sum n_j\le n_c}]\le\mu_s m_c$ and the first sum is bounded by $m_c K_{\rm bos}$. For the matrix sum, every active bin gap obeys $h_\ell\le 2e^b(\gamma+\zeta+2Q)\le 12Q$ (using $e^b\le2$ and $\gamma+\zeta\le a\le Q$), so $|H_{st}|=|v_{q\alpha}^{\mathsf T}D_q v_{q\beta}|\le 12Q\le L_{\max}^2(12Q)$ for all $s,t$; summing over all $D^2$ pairs $(s,t)$ yields $\sum_{s,t}|H_{st}|\le 12 D^2 L_{\max}^2 Q$, and therefore
\[
 \langle p,K_{\rm loc}p\rangle\le m_c(K_{\rm bos}+E_{\rm kin}),\qquad
 E_{\rm kin}:=24\,e_P D^2 L_{\max}^2 Q n_c.
\]
Since $m_c\le1$ and $K_{\rm bos},E_{\rm kin}\ge0$, this also gives $\langle p,K_{\rm loc}p\rangle\le K_{\rm bos}+E_{\rm kin}=K_s$.

\emph{Step 2 (Surface-price bound and anomalous soft interaction $2W_{\rm soft}$).}
For any transfer cap $u>0$ satisfying $100h\le 2u\le 1$, set $S_u:=\{q\in\mathbb Z^3\setminus\{0\}:|hq|\le u\}$ and $w_q:=V_{\rm bare}(hq)=4\pi/|hq|^2$. For each copy index $b\in(\mathbb Z/K\mathbb Z)^3$ and $q\in S_u$, let $A_{b,q}:=\sum_{i,j}S_{b,q}(i,j)c_i^\dagger c_j^\dagger$ be the filtered pair creator arising from the $K^3$-copy DFT embedding on the local space, set $\sigma_{b,q}:=\bigl(1+\|S_{b,q}\|_{\rm HS}^2\bigr)^{1/2}$, and write $v_s(b,q):=\sum_{i,j}C_s(i,j)\overline{S_{b,q}(i,j)}$ for its overlap with the orthonormalized soft mode $B_s^\dagger$ (so Bessel's inequality gives $\sum_s|v_s(b,q)|^2\le\|S_{b,q}\|_{\rm HS}^2\le\sigma_{b,q}^2$). We first derive the surface-price bound on $\sum_{q\in S_u}w_q\sum_b\sigma_{b,q}^2$: for fixed $q\in S_u$, unitarity of the DFT across copies gives $\sum_b\|S_{b,q}\|_{\rm HS}^2\le|\mathcal L_h(q)|$. Every $(i,j)\in\mathcal L_h(q)$ with $|hq|\le u\le 1/2$ obeys $E_j\le 2u$, and for $100h\le 2u\le 1$, disjoint $h$-cubes centered at $\{j:E_j\le 2u\}$ lie inside the spherical shell $\{p:(1-4u-\sqrt3 h)_+^{1/2}\le|p|\le(1+4u+\sqrt3 h)^{1/2}\}$ of volume $O(u)$, giving $h^3|\mathcal L_h(q)|\le h^3\#\{j:E_j\le 2u\}\lesssim u$. Using $K^3 h^3=d^3$,
\[
 \sum_{b\in(\mathbb Z/K\mathbb Z)^3}\sigma_{b,q}^2
 =K^3+\sum_b\|S_{b,q}\|_{\rm HS}^2
 \le K^3+C u h^{-3}
 =K^3\bigl(1+C u d^{-3}\bigr).
\]
Multiplying by $h^3 w_q$ and summing over $q\in S_u$ (comparing disjoint $h$-cubes around $q\neq0$ to $\int_{|p|\le 2u}4\pi|p|^{-2}\,dp=16\pi^2 u$, valid since $h\le u$) proves
\begin{equation}
 \frac{h^3}{K^3}\sum_{q\in S_u}w_q\sum_{b\in(\mathbb Z/K\mathbb Z)^3}\sigma_{b,q}^2
 \le S(u)\lesssim u(1+ud^{-3}).
 \label{eq:surface-price-bound}
\end{equation}

Now take $u=Q+12\Delta$. By DFT copy-translation covariance, the folded soft anomalous expectation equals
\[
 2\langle p,W_{\rm soft}p\rangle
 =\frac{ch^3}{K^3}\sum_{b\in(\mathbb Z/K\mathbb Z)^3}\sum_{q\in S_{Q+12\Delta}}w_q\operatorname{Re}\langle p,A_{b,-q}^\dagger A_{b,q}^\dagger p\rangle.
\]
Fix $(b,q)$ and apply Lemma~\ref{lem:lift-probe}(iii) to $T=A_{b,q}^\dagger$: by the CAR identity of Lemma~\ref{lem:pauli-comm}, $[A_{b,q}^\dagger,B_s^\dagger]=v_s(b,q)-R_s(b,q)$ where the residual one-body error satisfies $\|R_s(b,q)y\|\le 4n\|C_s\|_{\rm op}\|S_{b,q}\|_{\rm HS}\|y\|\le 4Mb_{\rm bin}\sigma_{b,q}\|y\|$ on $\mathcal F_{2n}$ ($n<M=2n_c$). Hence Lemma~\ref{lem:lift-probe}(iii) (with $\eta_{\rm pr}=4Mb_{\rm bin}\sigma_{b,q}$) gives on each sector $p_k=\mathcal L_{2k}^{\rm occ}(f_k)$ ($1\le k\le n_c$)
\[
 \Bigl\|A_{b,q}^\dagger p_k-\sum_s v_s(b,q)\mathcal L_{2k-1}^{\rm occ}(a_s^{\rm bos}f_k)\Bigr\|
 \le\eta_{\rm prob}\sigma_{b,q}\|f_k\|_{\rm bos}.
\]
Moving $A_{b,-q}^\dagger$ to the bra on $\langle p_{k-1},A_{b,-q}^\dagger A_{b,q}^\dagger p_k\rangle=\langle A_{b,-q}p_{k-1},A_{b,q}^\dagger p_k\rangle$, using the sector creation norm $\|A_{b,-q}p_{k-1}\|\le(2k+2)\sigma_{b,-q}\|p_{k-1}\|\le 2(M+1)\sigma_{b,-q}\|f_{k-1}\|_{\rm bos}$ (since $e_P\le1$), and comparing the lifted inner product of the bosonic approximations against the ideal inner product via polarization of Lemma~\ref{lem:lift-probe}(ii) (and Bessel's inequality $\sum_s|v_s(b,q)|^2\le\sigma_{b,q}^2$) yields on every $(k-1,k)$ pair
\begin{align*}
 \operatorname{Re}\langle p_{k-1},A_{b,-q}^\dagger A_{b,q}^\dagger p_k\rangle
 \le{}&-\sum_s\operatorname{Re}\bigl(v_s(b,-q)v_{\bar s}(b,q)\bigr)t_s\mathbb E\bigl[(n_s+1)\mathbf1_{\sum n_j=k-1}\bigr]\\
 &+C(e_P+\eta_{\rm prob})(M+1)\sigma_{b,-q}\sigma_{b,q}\|f_{k-1}\|_{\rm bos}\|f_k\|_{\rm bos}
\end{align*}
(the minus sign comes from the squeezed-state phase $(-t_s)^{n_s}$, and $\bar s$ denotes the opposite-transfer partner of $s$). Summing over $k=1,\dots,n_c$ and applying Cauchy--Schwarz across the sectors gives total Pauli/probe error at most $C(e_P+\eta_{\rm prob})(M+1)^2\sigma_{b,-q}\sigma_{b,q}m_c=:A_P\sigma_{b,-q}\sigma_{b,q}m_c$. Substituting into the $(b,q)$ sum:
\begin{itemize}
\item \emph{Pauli/probe error:} By Cauchy--Schwarz in $q\leftrightarrow -q$ (since $w_{-q}=w_q$ and $S_{Q+12\Delta}$ is symmetric), $\sum_q w_q\sigma_{b,-q}\sigma_{b,q}\le\sum_q w_q\sigma_{b,q}^2$, so Eq.~\eqref{eq:surface-price-bound} bounds the Pauli/probe contribution by $m_c c A_P S(Q+12\Delta)$.
\item \emph{Folded-to-bare substitution:} Summing $\frac{ch^3}{K^3}\sum_{b,q}w_q\operatorname{Re}(v_s(b,-q)v_{\bar s}(b,q))$ gives the folded anomalous weight $W_{\rm fold}(s)$ of mode $s$. By Lemma~\ref{lem:dft-folded}(ii) (with $24\Delta\le a$), $|W_{\rm fold}(s)-g_s^2|\le\eta\,cd^3 V_{\rm bare}(dq_s)N_{\rm edge}(s)$. Moreover, $t_s\mathbb E[(n_s+1)\mathbf1_{\sum n_j\le n_c-1}]\le\sigma_s m_c$ (since for independent nonnegative geometric variables, $\mathbb E[n_s\mathbf1_{\sum n_j\le n_c-1}]\le\mu_s\mathbb P(\sum n_j\le n_c-1)\le\mu_s m_c$ and $\mathbb P(\sum n_j\le n_c-1)\le m_c$, so multiplying by $t_s$ gives $t_s(1+\mu_s)m_c=\sigma_s m_c$). Summing over $s$ therefore contributes at most $m_c\eta\sum_s cd^3 V_{\rm bare}(dq_s)N_{\rm edge}(s)\sigma_s\le m_c\eta B_C$.
\item \emph{Tail restoration:} Replacing $-g_s^2 t_s\mathbb E[(n_s+1)\mathbf1_{\sum n_j\le n_c-1}]$ by $-g_s^2\sigma_s m_c$ adds the tail remainder $\sum_s g_s^2 t_s\mathbb E[(n_s+1)\mathbf1_{\sum n_j\ge n_c}]$. For each mode $s$, $t_s\le1$ and $g_s^2\le cd^3 V_{\rm bare}(dq_s)|\mathcal L_d(q_s)|\lesssim c/|dq_s|\le c/a$ (for $100d\le 2a$), so Lemma~\ref{lem:boson-tails}(ii) bounds the sum over all $D$ modes by $T_{\rm tail}\lesssim D(c/a)(n_c+1)(2+B_{\rm mean})e^{1-\theta n_c/2}$.
\end{itemize}
Combining the three terms proves $2\langle p,W_{\rm soft}p\rangle\le m_c(B_{\rm anom}+\eta B_C+c A_P S(Q+12\Delta))+T_{\rm tail}$.

\emph{Step 3 (Normal soft interaction $(1+\epsilon)Z_{\rm norm}(U)$).}
By definition,
\[
 Z_{\rm norm}(U;p)=\frac{ch^3}{K^3}\sum_{b\in(\mathbb Z/K\mathbb Z)^3}\sum_{q\in S_U}w_q\|A_{b,q}^\dagger p\|^2.
\]
Applying the same probe bound of Lemma~\ref{lem:lift-probe}(iii) (with $\eta_{\rm prob}\le1$) and lift-norm bound of Lemma~\ref{lem:lift-probe}(ii) (with $e_P\le1$) on each sector $p_k$ ($1\le k\le n_c$) and summing over $k$ yields
\begin{align*}
 \|A_{b,q}^\dagger p\|^2
 &\le\sum_s|v_s(b,q)|^2\mathbb E\bigl[n_s\mathbf1_{\sum n_j\le n_c}\bigr]+N_P\sigma_{b,q}^2 m_c
 \le m_c\sum_s|v_s(b,q)|^2\mu_s+m_c N_P\sigma_{b,q}^2,
\end{align*}
with $N_P\lesssim(e_P+\eta_{\rm prob})(M+1)^2$. Summing over $(b,q)\in(\mathbb Z/K\mathbb Z)^3\times S_U$ with weight $\frac{ch^3}{K^3}w_q$: Eq.~\eqref{eq:surface-price-bound} bounds the error sum by $m_c c N_P S(U)$, while folded-to-bare closeness (Lemma~\ref{lem:dft-folded}(ii)) gives
\[
 \frac{ch^3}{K^3}\sum_{b,q\in S_U}w_q|v_s(b,q)|^2
 \le g_s^2+\eta\,cd^3 V_{\rm bare}(dq_s)N_{\rm edge}(s),
\]
so the main sum is at most $m_c(B_{\rm norm}+\eta B_C)$. Multiplying by $(1+\epsilon)$ and using $B_{\rm norm}\le B_C$ yields
\[
 (1+\epsilon)Z_{\rm norm}(U;p)
 \le m_c\Bigl(B_{\rm norm}+[\eta+\epsilon(1+\eta)]B_C+(1+\epsilon)c N_P S(U)\Bigr).
\]
Adding Steps 1--3 and substituting $K_{\rm bos}+B_{\rm norm}+B_{\rm anom}=-G_s$ from Step~0 completes the proof.
\end{proof}

\subsection{Hard-dressing four-fermion bounds, form error, and norm control}
\label{app:upper-hard}
Consider the hard-dressed state $y=p-Yp$ of Eq.~\eqref{eq:actual-hard-state}, where $Y=W(T_Y)$ is an alternating four-fermion creation operator supported on the hard transfer annulus $Q<|dq|\le R$. For any alternating four-tensor $T$ on the local orbital space, write $W(T):=\frac{1}{24}\sum_{ijkl}T_{ijkl}c_i^\dagger c_j^\dagger c_k^\dagger c_l^\dagger$ and $\|T\|_2:=\bigl(\sum_{ijkl}|T_{ijkl}|^2\bigr)^{1/2}$. We say that $T$ has \emph{flat bound} $a\ge0$ if its three matricizations
\[
 F^{(1)}_{(i,j,k),\,l}:=\overline{T_{ijkl}},\qquad
 F^{(2)}_{(i,j),\,(k,l)}:=\overline{T_{ijkl}},\qquad
 F^{(3)}_{i,\,(j,k,l)}:=\overline{T_{ijkl}}
\]
each have matrix operator norm at most $a$ (meaning $\sum_\alpha\|\sum_\beta F^{(r)}_{\alpha\beta}z_\beta\|^2\le a^2\sum_\beta\|z_\beta\|^2$ for every vector family $(z_\beta)$ in Hilbert space; in particular, every $T$ automatically has flat bound $a=\|T\|_2$, and by Schur's test $T$ has flat bound $a$ whenever the row and column $\ell^1$-norm product of each $F^{(r)}$ is at most $a^2$).

\begin{lemma}[Hard-dressing vacuum energy, quartet bounds, and form error]
\label{lem:hard-dressing}
Let $p\in\mathcal F_{\le 4n_c}$ with $\|p\|\le2$, set $B:=3(4n_c+5)^3$, and let $Y=W(T_Y)$, $M=W(T_M)$, and $V=W(T_V)$ denote the hard dressing operator, its kinetic commutator $[K_{\rm loc},Y]=W(T_M)$ (so $T_M$ is the antisymmetrized direct hard tensor $A$ on $Q<|dq|\le R$), and the folded pair-creation operator, respectively. Assume $100d\le 2Q\le 1$, $Q\le R$, $d\le1$, and $24\Delta\le a\le Q$. Then:
\begin{enumerate}
\item[(i)] \emph{(Vacuum direct and crossed energy.)} For the vacuum contractions $d_{\rm vac}:=\langle\Omega,Y^\dagger M\Omega\rangle$ and $c_{\rm vac}:=\langle\Omega,Y^\dagger V\Omega\rangle$,
\[
 d_{\rm vac}-2\operatorname{Re}c_{\rm vac}\le-(1-2\eta)D_h+X_{\rm cross},
\]
where $D_h=\frac12\sum A_{ijkl}^2/\mathcal D_{ijkl}\le B_D\lesssim(c^2/\kappa)d^{-3}(1+\log(R/Q))$ and the crossed sum is $X_{\rm cross}=\frac12\sum (A_{ijkl}/\mathcal D_{ijkl})(2\operatorname{Re}F'_{ijkl}-A'_{ijkl})$ (a prime swaps the two hole labels $k\leftrightarrow l$).
\item[(ii)] \emph{(Sector norm, flat defect, and band prices.)} For any alternating four-tensors $T,U$ with norms $\|T\|_2\le t_0$, $\|U\|_2\le u_0$ and flat bounds $t_1,u_1$, and any $x\in\mathcal F_{\le m}$, $y\in\mathcal F_{\le k}$ with $m,k\le 4n_c+4$,
\begin{align*}
 \|W(T)x\|,\,\|W(T)^\dagger x\|&\le B\,t_0\|x\|,\\
 \bigl|\operatorname{Re}\langle y,\bigl([W(T)^\dagger,W(U)]-\langle\Omega,W(T)^\dagger W(U)\Omega\rangle\bigr)x\rangle\bigr|
 &\le 2(B u_1\|y\|)(B t_1\|x\|).
\end{align*}
For a direct hard-band tensor $D$ with weight bounded by $c_0$ on $Q<|dq|\le R$, its antisymmetrization $T(D)$ has flat bound and $\ell^2$ norm satisfying $t_1\lesssim c_0(R+Q^{-1})$ and $\|T(D)\|_2\lesssim c_0\sqrt{R/d^3}$; dividing by $\mathcal D_{ijkl}\ge\kappa|dq|$ gives $y_1\lesssim(c/(\kappa Q))(R+Q^{-1})$ and $y_0=\|T_Y\|_2\lesssim(c/\kappa)\sqrt{Q^{-1}(1+\log(R/Q))/d^3}$. Moreover, iterating Lemma~\ref{lem:lift-probe}(iii) bounds the quartet annihilation probe on $p$ by
\[
 \|W(T(D))^\dagger p\|^2\lesssim (n_c+1)n_c\,\eta_{\rm q}^2 D(1+u)^{2n_c} m_c,\qquad
 \eta_{\rm q}\lesssim n_c c_{\rm chg}+(n_c+1)^2 b_{\rm bin} t_1,
\]
where $c_{\rm chg}\lesssim c_0 Q(1+\log(R/Q))$.
\item[(iii)] \emph{(Dressing form error.)} For any upper bounds $y_a\ge\|Y^\dagger p\|$, $m_a\ge\|M^\dagger p\|$, $v_a\ge\|V^\dagger p\|$, with $k:=\|K_{\rm loc}p\|\le\sqrt{4n_c\cdot 12Q\cdot K_s}$ and $(y_0,v_0,y_1,m_1,v_1)$ the $\ell^2$ and flat bounds of $(T_Y,T_M,T_V)$, the dressing remainder
\[
 \mathcal F_{\rm dress}:=\langle p-Yp,(K_{\rm loc}+V+V^\dagger)(p-Yp)\rangle
 -\langle p,(K_{\rm loc}+V+V^\dagger)p\rangle-(d_{\rm vac}-2\operatorname{Re}c_{\rm vac})\|p\|^2
\]
satisfies $\mathcal F_{\rm dress}\le\mathcal F$, where
\begin{align*}
 \mathcal F:={}&2(Bm_1\cdot 2)(By_1\cdot 2)+m_a y_a+2\bigl[2(Bv_1\cdot 2)(By_1\cdot 2)+v_a y_a\bigr]\\
 &+(By_0\cdot 2)(By_0 k)+2(ky_a+2m_a)+2y_a(Bv_0\cdot 2)\\
 &+2\bigl[2(Bv_1\cdot 2)(By_1\cdot By_0\cdot 2)+y_0 v_0 y_a\cdot 2+v_a(By_0\cdot By_0\cdot 2)\bigr].
\end{align*}
\end{enumerate}
\end{lemma}
\begin{proof}
We first derive the exact four-fermion CAR commutator identity, which underpins all three parts.

\emph{Step 1 (Exact four-fermion CAR commutator).}
For any alternating four-tensor $U$, define the reduced creation operators $T_i(U):=\frac16\sum_{jkl}U_{ijkl}c_j^\dagger c_k^\dagger c_l^\dagger$, $P_{ij}(U):=\frac12\sum_{kl}U_{ijkl}c_k^\dagger c_l^\dagger$, and $C_{ijk}(U):=\sum_l U_{ijkl}c_l^\dagger$. By CAR and antisymmetry of $U$, moving one annihilator past each operator gives the four rules
\begin{align*}
 [c_i,W(U)]&=T_i(U),&
 \{c_j,T_i(U)\}&=P_{ij}(U),\\
 [c_k,P_{ij}(U)]&=C_{ijk}(U),&
 \{c_l,C_{ijk}(U)\}&=U_{ijkl}\mathbf1
\end{align*}
(commutators on the even-degree operators $W(U),P_{ij}(U)$, anticommutators on the odd-degree operators $T_i(U),C_{ijk}(U)$). Applying these four rules sequentially to move $c_l c_k c_j c_i$ past $W(U)$ generates $2^4=16$ terms: the scalar $U_{ijkl}\mathbf1$, four three-contraction terms $\pm C_{\cdot\cdot\cdot}(U)c_\cdot$, six two-contraction terms $\pm P_{\cdot\cdot}(U)c_\cdot c_\cdot$, four one-contraction terms $\pm T_\cdot(U)c_\cdot c_\cdot c_\cdot$, and $+W(U)c_l c_k c_j c_i$. For any alternating four-tensor $T$, multiply by $\frac{1}{24}\overline{T_{ijkl}}$ and sum over $(i,j,k,l)$ (recalling $W(T)^\dagger=\frac{1}{24}\sum\overline{T_{ijkl}}c_l c_k c_j c_i$). Because $T_{ijkl}$ is alternating, the 4, 6, and 4 permutations in each contraction group carry identical signs and merge into single sums:
\begin{align}
 [W(T)^\dagger,W(U)]={}&\Bigl(\frac{1}{24}\sum_{ijkl}\overline{T_{ijkl}}U_{ijkl}\Bigr)\mathbf1
 -\frac16\sum_{i,j,k}C_{ijk}(U)C_{ijk}(T)^\dagger\nonumber\\
 &+\frac12\sum_{i,j}P_{ij}(U)P_{ij}(T)^\dagger
 -\sum_i T_i(U)T_i(T)^\dagger.
 \label{eq:quartic-commutator}
\end{align}
(Explicitly, the coefficients are $4/24=1/6$, $(6\cdot 2)/24=1/2$ using $P_{ij}(T)^\dagger=\frac12\sum_{kl}\overline{T_{ijkl}}c_l c_k$, and $(4\cdot 6)/24=1$ using $T_i(T)^\dagger=\frac16\sum_{jkl}\overline{T_{ijkl}}c_l c_k c_j$.)

\emph{Proof of (i).}
Evaluating Eq.~\eqref{eq:quartic-commutator} on the vacuum $\Omega$ annihilates all three normal-ordered sums and $W(T)^\dagger\Omega=0$, giving $\langle\Omega,W(T)^\dagger W(U)\Omega\rangle=\frac{1}{24}\sum_{ijkl}\overline{T_{ijkl}}U_{ijkl}$. A typed direct four-tensor $D$ is supported on $(i,j)$ particles and $(k,l)$ holes; its antisymmetrization $T(D)$ is the signed 6-term shuffle of $f(i,j,k,l):=D_{ijkl}-D_{ijlk}$ over the $\binom{4}{2}=6$ choices of which two slots carry particles and which two carry holes. Because the particle and hole index sets are disjoint, for any fixed tuple $(i,j,k,l)$ at most one of the six shuffles is nonzero, so all cross terms between distinct shuffles vanish identically and summing over $(i,j,k,l)$ gives $6$ identical copies:
\[
 \langle\Omega,W(T(A))^\dagger W(T(D))\Omega\rangle
 =\frac{6}{24}\sum_{ijkl}\overline{(A_{ijkl}-A_{ijlk})}(D_{ijkl}-D_{ijlk})
 =\frac12\sum_{ijkl}\overline{A_{ijkl}}(D_{ijkl}-D_{ijlk}),
\]
where the second equality combines the two equal halves under $k\leftrightarrow l$. Applying this with $A/\mathcal D$ against $A$ (for $d_{\rm vac}$) and against $F$ (for $c_{\rm vac}$), and noting that on the active hard support $\operatorname{Re}F_{ijkl}\ge(1-\eta)A_{ijkl}$ by Lemma~\ref{lem:dft-folded}(ii) (valid since $24\Delta\le a\le Q$), yields the pointwise bound
\[
 \frac{A_{ijkl}}{\mathcal D_{ijkl}}(A_{ijkl}-A_{ijlk})-2\frac{A_{ijkl}}{\mathcal D_{ijkl}}\operatorname{Re}(F_{ijkl}-F_{ijlk})
 \le-(1-2\eta)\frac{A_{ijkl}^2}{\mathcal D_{ijkl}}+\frac{A_{ijkl}}{\mathcal D_{ijkl}}\bigl(2\operatorname{Re}F_{ijlk}-A_{ijlk}\bigr),
\]
which also holds trivially when $A_{ijkl}=0$. Summing and multiplying by $\frac12$ gives $d_{\rm vac}-2\operatorname{Re}c_{\rm vac}\le-(1-2\eta)D_h+X_{\rm cross}$. For $B_D$, sum over conserving quartets $(t,(i,k)\in\mathcal L_d(t),(j,l)\in\mathcal L_d(-t))$ with $Q<|dt|\le R$: using $A_{ijkl}=cd^3\cdot 4\pi/|dt|^2$, $\mathcal D_{ijkl}\ge\kappa|dt|$, and $|\mathcal L_d(\pm t)|\lesssim|dt|d^{-3}$ (for $100d\le 2Q\le 1$),
\[
 D_h\lesssim\sum_{Q<|dt|\le R}\frac{(cd^3/|dt|^2)^2}{\kappa|dt|}\bigl(|dt|d^{-3}\bigr)^2
 =\frac{c^2}{\kappa}\sum_{Q<|dt|\le R}\frac{1}{|dt|^3}
 \lesssim\frac{c^2}{\kappa}d^{-3}\bigl(1+\log(R/Q)\bigr).
\]

\emph{Proof of (ii).}
We establish the flat-defect bound, the $3(k+1)^3$ sector-norm bound, the band prices, and the quartet annihilation probe in turn:
\begin{enumerate}
\item \emph{Sector flat rows and flat-defect bound (constant $2$):} On any fixed excitation sector $z\in\mathcal F_r$, $\sum_i\|c_i z\|^2=r\|z\|^2$, and iterating gives $\sum_{i_1,\dots,i_s}\|c_{i_s}\cdots c_{i_1}z\|^2\le r^s\|z\|^2$ ($s=1,2,3,4$). If $T$ has flat bound $t_1$, applying the operator-norm bounds $\|F^{(1)}\|_{\rm op},\|F^{(2)}\|_{\rm op},\|F^{(3)}\|_{\rm op}\le t_1$ to the vector families $(c_l z)$, $(c_l c_k z)$, and $(c_l c_k c_j z)$ gives on $\mathcal F_r$:
\begin{align*}
 \sum_{i,j,k}\|C_{ijk}(T)^\dagger z\|^2&\le t_1^2\,r\|z\|^2,\\
 \sum_{i,j}\|P_{ij}(T)^\dagger z\|^2&\le\frac{t_1^2}{4}\,r^2\|z\|^2,\\
 \sum_i\|T_i(T)^\dagger z\|^2&\le\frac{t_1^2}{36}\,r^3\|z\|^2.
\end{align*}
Now let $x=\sum_{r=0}^m x_r\in\mathcal F_{\le m}$ with orthogonal components $x_r\in\mathcal F_r$ ($\sum_{r=0}^m\|x_r\|^2=\|x\|^2$). For any family of linear operators $L_\alpha$, Cauchy--Schwarz over the $m+1$ sectors gives $\sum_\alpha\|L_\alpha x\|^2\le(m+1)\sum_{r=0}^m\sum_\alpha\|L_\alpha x_r\|^2$. Since $r^s\le(m+1)^4$ for $r\le m$ and $s\in\{1,2,3\}$, and $(m+1)^5\le(m+1)^6$, all three reduced row sums on $x\in\mathcal F_{\le m}$ satisfy
\[
 \sum_{i,j,k}\|C_{ijk}(T)^\dagger x\|^2,\quad
 \sum_{i,j}\|P_{ij}(T)^\dagger x\|^2,\quad
 \sum_i\|T_i(T)^\dagger x\|^2
 \le\bigl((m+1)^3 t_1\|x\|\bigr)^2,
\]
and identically with $(k+1)^3 u_1\|y\|$ for $U$ on $y\in\mathcal F_{\le k}$. Taking the inner product of Eq.~\eqref{eq:quartic-commutator} minus its scalar term against $y$ and $x$ (using $\langle y,L_\alpha(U)L_\alpha(T)^\dagger x\rangle=\langle L_\alpha(U)^\dagger y,L_\alpha(T)^\dagger x\rangle$) and applying Cauchy--Schwarz to each of the three sums gives
\begin{align*}
 &\bigl|\operatorname{Re}\langle y,\bigl([W(T)^\dagger,W(U)]-\langle\Omega,W(T)^\dagger W(U)\Omega\rangle\bigr)x\rangle\bigr|\\
 &\qquad\le\Bigl(\frac16+\frac12+1\Bigr)\bigl((k+1)^3 u_1\|y\|\bigr)\bigl((m+1)^3 t_1\|x\|\bigr)
 \le 2(B u_1\|y\|)(B t_1\|x\|),
\end{align*}
since $\frac16+\frac12+1=\frac53\le 2$ and $(m+1)^3,(k+1)^3\le 3(4n_c+5)^3=B$ for $m,k\le 4n_c+4$.

\item \emph{Sector creation and annihilation norm bounds (constant $3(k+1)^3$):} First fix a single sector $z\in\mathcal F_r$. For $W(T)^\dagger z=\frac{1}{24}\sum_{ijkl}\overline{T_{ijkl}}c_l c_k c_j c_i z$, Cauchy--Schwarz and $\sum_{ijkl}\|c_l c_k c_j c_i z\|^2\le r^4\|z\|^2$ give
\[
 \|W(T)^\dagger z\|\le\frac{1}{24}\|T\|_2\cdot r^2\|z\|\le r^2\|T\|_2\|z\|.
\]
For $W(T)z$, set $U=T$ in Eq.~\eqref{eq:quartic-commutator} and evaluate the expectation on $z\in\mathcal F_r$. Because $T$ automatically has flat bound $t_1=\|T\|_2$, the sector flat-row bounds above (with $r,r^2,r^3\le(r+1)^4$) give
\begin{align*}
 \|W(T)z\|^2-\|W(T)^\dagger z\|^2
 &=\frac{1}{24}\|T\|_2^2\|z\|^2+\langle z,\bigl([W(T)^\dagger,W(T)]-\tfrac{1}{24}\|T\|_2^2\bigr)z\rangle\\
 &\le\Bigl(\frac{1}{24}+\frac53(r+1)^4\Bigr)\|T\|_2^2\|z\|^2.
\end{align*}
Adding $\|W(T)^\dagger z\|^2\le r^4\|T\|_2^2\|z\|^2\le(r+1)^4\|T\|_2^2\|z\|^2$ yields
\[
 \|W(T)z\|^2\le\Bigl(\frac{1}{24}+\frac53+1\Bigr)(r+1)^4\|T\|_2^2\|z\|^2
 =\frac{65}{24}(r+1)^4\|T\|_2^2\|z\|^2
 \le 9(r+1)^4\|T\|_2^2\|z\|^2,
\]
and taking square roots gives $\|W(T)z\|\le 3(r+1)^2\|T\|_2\|z\|$ (and the same for $W(T)^\dagger z$). Finally, for $x=\sum_{r=0}^k x_r\in\mathcal F_{\le k}$, the triangle inequality and Cauchy--Schwarz across the $k+1$ orthogonal sectors give
\begin{align*}
 \|W(T)^\# x\|&\le\sum_{r=0}^k 3(r+1)^2\|T\|_2\|x_r\|
 \le 3(k+1)^2\|T\|_2\cdot\sqrt{k+1}\|x\|\\
 &\le 3(k+1)^3\|T\|_2\|x\|
 \le B\,t_0\|x\|
\end{align*}
for $k\le 4n_c+4$ (since $3(k+1)^3\le 3(4n_c+5)^3=B$).

\item \emph{Direct hard-band prices ($t_1,\|T(D)\|_2,y_1,y_0$):} Let $D$ be a direct hard-band tensor with transfer kernel bounded by $w(t):=c_0 d^3 V_{\rm bare}(dt)\mathbf1_{Q<|dt|\le R}$, so its antisymmetrization $T(D)$ is a signed sum of 12 masked shuffles of $D$. Set $H:=\max\bigl(\sum_t w(t),\,\sup_t w(t)|\mathcal L_d(t)|\bigr)$. Since $\sum_t w(t)=c_0 d^3\sum_{Q<|dt|\le R}4\pi/|dt|^2\lesssim c_0 R$ (comparing disjoint $d$-cubes to $\int_{|p|\le 2R}4\pi|p|^{-2}\,dp$) and $w(t)|\mathcal L_d(t)|\lesssim c_0 d^3(4\pi/|dt|^2)(|dt|d^{-3})\lesssim c_0/|dt|\le c_0/Q$ (using $100d\le 2Q\le1$ and $|\mathcal L_d(t)|\lesssim\min(|dt|,1)d^{-3}$), we have $H\lesssim c_0(R+Q^{-1})$. Moreover,
\[
 \sum_t w(t)^2|\mathcal L_d(t)|
 \le\Bigl(\sup_t w(t)|\mathcal L_d(t)|\Bigr)\sum_t w(t)
 \le H^2.
\]
The three matricizations of $T=T(D)$ satisfy:
\begin{itemize}
\item \emph{Matricizations $F^{(1)}$ and $F^{(3)}$:} For fixed $(i,j,k)$, momentum conservation fixes $k_l=-(k_i+k_j+k_k)$, leaving at most $4$ choices of $l$ (two spins $\times$ particle/hole type). Hence for any vector family $(z_l)$, Cauchy--Schwarz gives
\[
 \sum_{i,j,k}\Bigl\|\sum_l\overline{T_{ijkl}}z_l\Bigr\|^2
 \le 4\sum_{i,j,k,l}|T_{ijkl}|^2\|z_l\|^2
 \le 4\Bigl(\sup_l\sum_{i,j,k}|T_{ijkl}|^2\Bigr)\sum_l\|z_l\|^2.
\]
Symmetrically, for any vector family $(z_{jkl})$, Cauchy--Schwarz on $\sum_i\|\sum_{jkl}\overline{T_{ijkl}}z_{jkl}\|^2$ using the at most $4$ values of $i$ allowed for each $(j,k,l)$ gives the exact same bound $4(\sup_i\sum_{jkl}|T_{ijkl}|^2)\sum_{jkl}\|z_{jkl}\|^2$. For fixed $i$, each of the 12 masked shuffles fixes a transfer $t$ and one lune pair $(j,k)\in\mathcal L_d(\pm t)$ (determining the fourth index uniquely), so $\sup_i\sum_{jkl}|T_{ijkl}|^2\lesssim\sum_t w(t)^2|\mathcal L_d(t)|\le H^2$, yielding $\|F^{(1)}\|_{\rm op},\|F^{(3)}\|_{\rm op}\lesssim H$.
\item \emph{Matricization $F^{(2)}$:} Apply Schur's test to each masked shuffle. Fixing a direct pair $(i,k)$ fixes $t=k_i+k_k$ and sums over $(j,l)\in\mathcal L_d(-t)$, giving at most $w(t)|\mathcal L_d(-t)|\le H$; fixing a crossed pair $(i,l)$ lets $j$ vary over transfers $Q<|dt|\le R$ with $k$ uniquely fixed by momentum conservation, giving at most $\sum_t w(t)\le H$. Thus $\|F^{(2)}\|_{\rm op}\lesssim H$.
\end{itemize}
Combining both cases yields the flat bound $t_1\lesssim H\lesssim c_0(R+Q^{-1})$. For $\|T(D)\|_2$, summing $(c_0 d^3 V_{\rm bare}(dt))^2$ over conserving quartets $(t,\mathcal L_d(t),\mathcal L_d(-t))$ using $|\mathcal L_d(\pm t)|\lesssim\min(|dt|,1)d^{-3}$ gives
\[
 \|T(D)\|_2^2
 \lesssim\sum_{Q<|dt|\le R}\frac{c_0^2 d^6}{|dt|^4}\bigl(\min(|dt|,1)d^{-3}\bigr)^2
 =c_0^2 d^{-3}\cdot d^3\sum_{Q<|dt|\le R}\frac{\min(|dt|^2,1)}{|dt|^4}
 \lesssim c_0^2 R d^{-3},
\]
since $\min(|p|^2,1)/|p|^4\le |p|^{-2}$ integrates over $|p|\le R$ to $\lesssim R$; taking square roots yields $\|T(D)\|_2\lesssim c_0\sqrt{R/d^3}$. For $T_Y=T(A/\mathcal D)$, dividing by $\mathcal D_{ijkl}\ge\kappa|dt|\ge\kappa Q$ replaces $c_0$ by $c/(\kappa Q)$ in the flat bound, giving $y_1\lesssim(c/(\kappa Q))(R+Q^{-1})$, while in the $\ell^2$ sum the extra factor $(\kappa|dt|)^{-2}$ yields $d^3\sum_{Q<|dt|\le R}\min(|dt|^2,1)/|dt|^6\lesssim Q^{-1}(1+\log(R/Q))$, giving $y_0=\|T_Y\|_2\lesssim(c/\kappa)\sqrt{Q^{-1}(1+\log(R/Q))/d^3}$.

\item \emph{Quartet annihilation probe $\|W(T(D))^\dagger p\|$:} Write $T:=T(D)$ and let $B_s^\dagger=\sum_{i,j}S_{ij}c_i^\dagger c_j^\dagger$ be any soft mode creator (supported on transfer $|dq_s|\le Q$, with $\|S\|_{\rm op}\le b_{\rm bin}$ and $\|S\|_{\rm HS}=1$). Applying the four CAR rules of Step~1 twice to move $c_j c_i$ past $W(T)$ gives $c_j c_i W(T)=W(T)c_j c_i+P_{ij}(T)+T_j(T)c_i-T_i(T)c_j$; taking adjoints and summing against $S_{ij}$ produces the exact commutator identity
\begin{equation}
 [W(T)^\dagger,B_s^\dagger]
 =\frac12\sum_{k,l}K_{kl}(T,S)\,c_l c_k
 -\sum_j c_j^\dagger\sum_i S_{ij}T_i(T)^\dagger
 +\sum_i c_i^\dagger\sum_j S_{ij}T_j(T)^\dagger,
 \label{eq:quartet-pair-comm}
\end{equation}
where $K_{kl}(T,S):=\sum_{i,j}S_{ij}\overline{T_{ijkl}}$. We bound all three terms on a fixed sector $z\in\mathcal F_{2n}$ ($n\le 2n_c$):
\begin{itemize}
\item \emph{Two-contraction term:} By Cauchy--Schwarz and $\sum_{k,l}\|c_l c_k z\|^2\le(2n)^2\|z\|^2$, its norm is at most $\frac12\|K(T,S)\|_{\rm HS}(2n)\|z\|\le 2n\|K(T,S)\|_{\rm HS}\|z\|$. Because $S$ is supported on $(i,j)\in\mathcal L_d(q_s)$ with $|dq_s|\le Q$ while $T$ vanishes on transfers $|dt|\le Q$, the direct pairing $k_i+k_j=q_s$ vanishes and only the crossed pairings survive, carrying weight at most $c_0 d^3 V_{\rm bare}(d(k_i+k_l))$ between $(i,j)\in\mathcal L_d(q_s)$ and $(k,l)\in\mathcal L_d(-q_s)$. For fixed $(i,j)$, every partner $(k,l)$ has $k_i+k_l=:t$ in the hard annulus $Q<|dt|\le R$ and $k_l\in\mathcal L_d(-q_s)$, which forces $E(k_l)\le 2Q$, a thin shell of volume $\lesssim Qd^{-3}$. Summing $c_0 d^3 V_{\rm bare}(dt)$ over $(k,l)$ on that shell, and symmetrically over $(i,j)$ for fixed $(k,l)$, bounds the Schur row and column sums of the pair matrix by $c_{\rm chg}\lesssim c_0 Q(1+\log(R/Q))$, whence $\|K(T,S)\|_{\rm HS}\le c_{\rm chg}\|S\|_{\rm HS}=c_{\rm chg}$.
\item \emph{Two one-contraction triple-row terms:} Put $w_i:=T_i(T)^\dagger z\in\mathcal F_{2n-3}$ and $f_j:=\sum_i S_{ij}w_i\in\mathcal F_{2n-3}$. By duality with $\sum_j\|c_j v\|^2=(2n-2)\|v\|^2$ on $v=\sum_j c_j^\dagger f_j\in\mathcal F_{2n-2}$, we have $\|\sum_j c_j^\dagger f_j\|^2\le(2n-2)\sum_j\|f_j\|^2\le(2n+1)\|S\|_{\rm op}^2\sum_i\|w_i\|^2$. Using $\|S\|_{\rm op}\le b_{\rm bin}$ and the sector triple-row bound $\sum_i\|w_i\|^2\le(t_1^2/36)(2n)^3\|z\|^2$ from item~1 gives $\|\sum_j c_j^\dagger f_j\|\le(2n+1)^2 b_{\rm bin}t_1\|z\|$, and the same bound holds for the second triple-row term (since $\|S^{\mathsf T}\|_{\rm op}=\|S\|_{\rm op}\le b_{\rm bin}$).
\end{itemize}
Adding all three terms gives $\|[W(T)^\dagger,B_s^\dagger]z\|\le\eta_{\rm q}\|z\|$ on every sector $\mathcal F_{2n}$ ($n\le 2n_c$) with $\eta_{\rm q}:=4n_c c_{\rm chg}+2(4n_c+1)^2 b_{\rm bin}t_1\lesssim n_c c_{\rm chg}+(n_c+1)^2 b_{\rm bin}t_1$. Since $W(T)^\dagger\Omega=0$ and $W(T)^\dagger:\mathcal F_{2(k+1)}\to\mathcal F_{2(k-1)}$ lowers the pair ladder by two levels, Lemma~\ref{lem:lift-probe}(iii) (with $v_j=0$) bounds $\|W(T)^\dagger p_k\|^2\le 2n_c\,\eta_{\rm q}^2 D(1+u)^{2n_c}\|f_k\|_{\rm bos}^2$ on each sector $k=1,\dots,n_c$ (and $W(T)^\dagger p_0=0$). Summing $p=\sum_{k=0}^{n_c}p_k$ by Cauchy--Schwarz across the $n_c+1$ sectors yields $\|W(T)^\dagger p\|^2\le(n_c+1)(2n_c)\eta_{\rm q}^2 D(1+u)^{2n_c}m_c$.
\end{enumerate}

\emph{Proof of (iii).}
First verify the bound on $k=\|K_{\rm loc}p\|$: every excited orbital appearing in $p\in\mathcal F_{\le 4n_c}$ belongs to an active soft line of transfer $|dq|\le Q$, hence has energy $e_i\le 12Q$ (as in Lemma~\ref{lem:soft-energy}, Step~1). On every basis configuration $s$ in the support of $p$ ($|s|\le 4n_c$), the diagonal eigenvalue $E(s)=\sum_{i\in s}e_i$ therefore obeys $0\le E(s)\le 4n_c\cdot 12Q$, so $\|K_{\rm loc}p\|^2=\sum_s E(s)^2|p(s)|^2\le(4n_c\cdot 12Q)\langle p,K_{\rm loc}p\rangle\le 4n_c\cdot 12Q\cdot K_s$.

Next, expand $\langle p-Yp,(K_{\rm loc}+V+V^\dagger)(p-Yp)\rangle$ using $K_{\rm loc}=K_{\rm loc}^\dagger$, $[K_{\rm loc},Y]=M$ (so $K_{\rm loc}Y=YK_{\rm loc}+M$ and, taking adjoints, $Y^\dagger K_{\rm loc}=K_{\rm loc}Y^\dagger+M^\dagger$), and $[V,Y]=0$ (both are pure degree-$4$ creation operators). For the kinetic form,
\begin{align*}
 \langle p-Yp,K_{\rm loc}(p-Yp)\rangle
 ={}&\langle p,K_{\rm loc}p\rangle-2\operatorname{Re}\langle K_{\rm loc}p,Yp\rangle
 +\langle Yp,YK_{\rm loc}p\rangle+\operatorname{Re}\langle Yp,Mp\rangle,
\end{align*}
with $\operatorname{Re}\langle K_{\rm loc}p,Yp\rangle=\operatorname{Re}\langle Y^\dagger K_{\rm loc}p,p\rangle=\operatorname{Re}\langle K_{\rm loc}p,Y^\dagger p\rangle+\operatorname{Re}\langle p,M^\dagger p\rangle$. For the interaction form, using $\langle p,VYp\rangle=\langle p,YVp\rangle=\langle Y^\dagger p,Vp\rangle$,
\[
 2\operatorname{Re}\langle p-Yp,V(p-Yp)\rangle
 =2\operatorname{Re}\langle p,Vp\rangle-2\operatorname{Re}\langle Yp,Vp\rangle-2\operatorname{Re}\langle Y^\dagger p,Vp\rangle+2\operatorname{Re}\langle Yp,VYp\rangle.
\]
Now rewrite the three terms $\operatorname{Re}\langle Yp,Mp\rangle$, $-2\operatorname{Re}\langle Yp,Vp\rangle$, and $2\operatorname{Re}\langle Yp,VYp\rangle$ using the exact identity $Y^\dagger U=([Y^\dagger,U]-c_{YU}\mathbf1)+c_{YU}\mathbf1+UY^\dagger$ (with $c_{YM}=d_{\rm vac}\in\mathbb R$ and $c_{YV}=c_{\rm vac}\in\mathbb C$):
\begin{align*}
 \operatorname{Re}\langle Yp,Mp\rangle
 &=d_{\rm vac}\|p\|^2+\operatorname{Re}\langle p,([Y^\dagger,M]-d_{\rm vac})p\rangle+\operatorname{Re}\langle M^\dagger p,Y^\dagger p\rangle,\\
 -2\operatorname{Re}\langle Yp,Vp\rangle
 &=-2\operatorname{Re}c_{\rm vac}\|p\|^2-2\operatorname{Re}\langle p,([Y^\dagger,V]-c_{\rm vac})p\rangle-2\operatorname{Re}\langle V^\dagger p,Y^\dagger p\rangle,\\
 2\operatorname{Re}\langle Yp,VYp\rangle
 &=2\operatorname{Re}\langle p,([Y^\dagger,V]-c_{\rm vac})Yp\rangle+2\operatorname{Re}\bigl(c_{\rm vac}\langle Y^\dagger p,p\rangle\bigr)+2\operatorname{Re}\langle V^\dagger p,Y^\dagger Yp\rangle.
\end{align*}
Subtracting $\langle p,(K_{\rm loc}+V+V^\dagger)p\rangle+(d_{\rm vac}-2\operatorname{Re}c_{\rm vac})\|p\|^2$ leaves exactly ten remainder terms, which we bound one by one using $\|p\|\le2$, $p\in\mathcal F_{\le 4n_c}$, $K_{\rm loc}p\in\mathcal F_{\le 4n_c}$, $Yp\in\mathcal F_{\le 4n_c+4}$ (hence $\|Yp\|\le 2By_0$, $\|YK_{\rm loc}p\|\le By_0 k$, $\|Vp\|\le 2Bv_0$, and $\|Y^\dagger Yp\|\le By_0\|Yp\|\le By_0\cdot By_0\cdot2$ by part~(ii)), and $|c_{\rm vac}|=\frac{1}{24}|\sum\overline{(T_Y)_{ijkl}}(T_V)_{ijkl}|\le y_0 v_0$:
\begin{enumerate}
\item $|\operatorname{Re}\langle p,([Y^\dagger,M]-d_{\rm vac})p\rangle|\le 2(Bm_1\cdot2)(By_1\cdot2)$ (flat-defect bound (ii));
\item $|\operatorname{Re}\langle M^\dagger p,Y^\dagger p\rangle|\le m_a y_a$;
\item $2|\operatorname{Re}\langle p,([Y^\dagger,V]-c_{\rm vac})p\rangle|\le 2\cdot 2(Bv_1\cdot2)(By_1\cdot2)$ (flat-defect bound (ii));
\item $2|\operatorname{Re}\langle V^\dagger p,Y^\dagger p\rangle|\le 2v_a y_a$;
\item $|\operatorname{Re}\langle Yp,YK_{\rm loc}p\rangle|\le(By_0\cdot2)(By_0 k)$;
\item $2|\operatorname{Re}\langle K_{\rm loc}p,Y^\dagger p\rangle|+2|\operatorname{Re}\langle p,M^\dagger p\rangle|\le 2(k y_a+2m_a)$;
\item $2|\operatorname{Re}\langle Y^\dagger p,Vp\rangle|\le 2y_a(Bv_0\cdot2)$;
\item $2|\operatorname{Re}\langle p,([Y^\dagger,V]-c_{\rm vac})Yp\rangle|\le 2\cdot 2(Bv_1\cdot2)(By_1\cdot By_0\cdot2)$ (flat-defect bound (ii) with $Yp\in\mathcal F_{\le 4n_c+4}$);
\item $2|\operatorname{Re}(c_{\rm vac}\langle Y^\dagger p,p\rangle)|\le 2(y_0 v_0 y_a\cdot2)$;
\item $2|\operatorname{Re}\langle V^\dagger p,Y^\dagger Yp\rangle|\le 2v_a(By_0\cdot By_0\cdot2)$.
\end{enumerate}
Summing items 1--10 yields $\mathcal F_{\rm dress}\le\mathcal F$. In the upper design, the folded pair-creation operator $V$ decomposes into its low-momentum part $V_{\rm low}$ (on $|hq|\le Q+12\Delta$, bounded directly by its $\ell^2$ norm $v_{\rm low}$ via $\|V_{\rm low}^\dagger p\|\le 2B v_{\rm low}$) and its high-momentum bulk $V_{\rm hi}$ (on $|hq|>Q+12\Delta$, controlled by the quartet probe $v_{\rm hi,probe}$ of part~(ii)), so $\|V^\dagger p\|\le 2B v_{\rm low}+v_{\rm hi,probe}$ and one may take $v_a=2B v_{\rm low}+v_{\rm hi,probe}$ in part~(iii).
\end{proof}

\begin{lemma}[Trial-state norm control and variational quotient]
\label{lem:trial-quotient}
Under the hypotheses of Lemmas~\ref{lem:soft-energy} and~\ref{lem:hard-dressing}, let $Z:=\|p-Yp\|^2$, $P_0:=\|p\|^2$, $b_H:=(2By_0)^2+4y_a$, and $\delta_H:=4(e_P+b_H)$. Assume $1/2\le m_c\le1$ and $\delta_H\le1$. Then:
\begin{enumerate}
\item[(i)] $Z\ge1/4$ and $\max\{|m_c/Z-1|,|P_0/Z-1|\}\le\delta_H$.
\item[(ii)] With $P_r:=T_{\rm tail}+4v_{\rm hi,probe}+\mathcal F+(1+\epsilon^{-1})c S(U)[(4n_c+5)(4n_c+4)\cdot 2By_0]^2$, the normalized local trial $\widehat y=(p-Yp)/\sqrt{Z}$ satisfies
\begin{align*}
 &\langle\widehat y,\bigl(K_{\rm loc}+2W_{\rm fold}+Z_{\rm norm}(U)\bigr)\widehat y\rangle
 +c\mathcal L\langle\widehat y,K_{\rm loc}\widehat y\rangle+c\mathcal M\\
 &\qquad\le -G_s-D_h+(1+\delta_H)\max(0,X_{\rm cross})+\mathcal R,
\end{align*}
where $\mathcal R$ is the six-term local residual of Eq.~\eqref{eq:upper-six-errors}.
\end{enumerate}
\end{lemma}
\begin{proof}
(i) Since $\delta_H=4(e_P+b_H)\le1$ and $e_P,b_H\ge0$, we have $e_P\le1/4\le1$, so Lemma~\ref{lem:lift-probe}(ii) gives $P_0=\|p\|^2\le(1+e_P)m_c\le 5/4\le2$ (hence $\|p\|\le2$, verifying the norm hypothesis of Lemma~\ref{lem:hard-dressing}). By Lemma~\ref{lem:hard-dressing}(ii), $\|Yp\|\le 2By_0$, and $|\langle p,Yp\rangle|\le\|p\|\,\|Y^\dagger p\|\le 2y_a$, so Eq.~\eqref{normalization} gives $|Z-P_0|\le\|Yp\|^2+2|\langle p,Yp\rangle|\le b_H$. Combining with $|P_0-m_c|\le e_P m_c\le e_P$ yields $|Z-m_c|\le e_P+b_H=\delta_H/4\le1/4$. Since $m_c\ge1/2$, we obtain $Z\ge m_c-1/4\ge1/4$, and consequently $|m_c/Z-1|\le\frac{e_P+b_H}{1/4}=\delta_H$ and $|P_0/Z-1|\le\frac{b_H}{1/4}\le\delta_H$.

(ii) First split the folded pair-creation operator $V=V_{\rm low}+V_{\rm hi}$ at $|hq|=Q+12\Delta$, so that $\langle p,(V_{\rm low}+V_{\rm low}^\dagger)p\rangle=2\langle p,W_{\rm soft}p\rangle$ while $|\langle p,(V_{\rm hi}+V_{\rm hi}^\dagger)p\rangle|\le 2\|p\|\,\|V_{\rm hi}^\dagger p\|\le 4v_{\rm hi,probe}$. Substituting this and Lemma~\ref{lem:hard-dressing}(i) into Lemma~\ref{lem:hard-dressing}(iii) yields
\[
 \langle y,(K_{\rm loc}+2W_{\rm fold})y\rangle
 \le\langle p,(K_{\rm loc}+2W_{\rm soft})p\rangle+P_0\bigl(-(1-2\eta)D_h+X_{\rm cross}\bigr)+4v_{\rm hi,probe}+\mathcal F.
\]
Next, for the normal interaction $Z_{\rm norm}(U;y)=\frac{ch^3}{K^3}\sum_{b,q\in S_U}w_q\|A_{b,q}^\dagger(p-Yp)\|^2$, apply $\|u-v\|^2\le(1+\epsilon)\|u\|^2+(1+\epsilon^{-1})\|v\|^2$ term by term to obtain $Z_{\rm norm}(U;y)\le(1+\epsilon)Z_{\rm norm}(U;p)+(1+\epsilon^{-1})Z_{\rm norm}(U;Yp)$. To bound $Z_{\rm norm}(U;Yp)$, decompose $x:=Yp\in\mathcal F_{\le n}$ ($n:=4n_c+4$) into orthogonal sectors $x=\sum_{r=0}^n x_r$; on each sector $r$, Cauchy--Schwarz gives $\|A_{b,q}^\dagger x_r\|\le\|S_{b,q}\|_{\rm HS}\,r\|x_r\|\le\sigma_{b,q}n\|x_r\|$, so summing over $r=0,\dots,n$ by Cauchy--Schwarz yields $\|A_{b,q}^\dagger x\|\le\sigma_{b,q}(n+1)n\|x\|$. Squaring and summing over $(b,q)$ via Eq.~\eqref{eq:surface-price-bound} gives
\[
 Z_{\rm norm}(U;Yp)
 \le c S(U)\bigl[(n+1)n\|Yp\|\bigr]^2
 \le c S(U)\bigl[(4n_c+5)(4n_c+4)\cdot 2By_0\bigr]^2.
\]
Adding the kinetic, folded-anomalous, and normal bounds and applying Lemma~\ref{lem:soft-energy} (whose hypotheses $m_c\le1,e_P\le1$ were checked in~(i)) produces the raw local upper bound
\[
 \langle y,(K_{\rm loc}+2W_{\rm fold}+Z_{\rm norm}(U))y\rangle
 \le m_c(-G_s+P_s)+P_0\bigl(-(1-2\eta)D_h+X_{\rm cross}\bigr)+P_r.
\]
Now divide by $Z\ge1/4$. Since $G_s,D_h,P_s,P_r,\eta\ge0$, part~(i) gives $m_c/Z\le 1+\delta_H\le 2$, $1-m_c/Z\le\delta_H$, $1-P_0/Z\le\delta_H$, $2\eta P_0/Z\le 4\eta$, $(P_0/Z)X_{\rm cross}\le(1+\delta_H)\max(0,X_{\rm cross})$, and $1/Z\le4$, yielding
\begin{align*}
 &\langle\widehat y,(K_{\rm loc}+2W_{\rm fold}+Z_{\rm norm}(U))\widehat y\rangle\\
 &\qquad\le -G_s-D_h+(1+\delta_H)\max(0,X_{\rm cross})+\delta_H(B_C+B_D)+4\eta B_D+2P_s+4P_r
\end{align*}
(using $G_s\le B_C$ and $D_h\le B_D$). Finally, applying Lemma~\ref{lem:hard-dressing}(iii) with $V=0$ gives $\langle y,K_{\rm loc}y\rangle\le\langle p,K_{\rm loc}p\rangle+d_{\rm vac}P_0+\mathcal F\le K_s+4B_D+\mathcal F$ (since $d_{\rm vac}\le D_h\le B_D$ and $P_0\le 2\le 4$), so dividing by $Z\ge1/4$ bounds $c\mathcal L\langle\widehat y,K_{\rm loc}\widehat y\rangle\le 4c\mathcal L(K_s+4B_D+\mathcal F)$. Adding $c\mathcal M$ yields Eq.~\eqref{eq:upper-six-errors}.
\end{proof}

\subsection{DFT localization kernels, \texorpdfstring{$K^3$}{K3}-copy embedding, and Dirichlet boundary warp}
\label{app:upper-dft}
We next prove the fractional DFT decay bounds behind $P_{\rm prof}$, $\eta$, and $\beta_{\rm env}$, the $K^3$-copy thermodynamic embedding, and the Dirichlet boundary warp of Sect.~\ref{sec:trial-embedding}.

\begin{lemma}[DFT localization kernels, folded interaction, and \texorpdfstring{$K^3$}{K3}-copy embedding]
\label{lem:dft-folded}
Let $M=M_c\ge2$ be odd, $0<W=W_c<(M-2)/4$, $K$ odd, and $\Delta=dM$. For the 1D fractional DFT kernel $F_M(t,k)=M^{-1}\sum_{x=0}^{M-1}e^{2\pi i x(k+t)/M}$ ($|t|\le1$, $k\in\mathbb Z/M\mathbb Z$) and its 3D product $\Pi(t,a)=\prod_{j=1}^3 F_M(t_j,a_j)$:
\begin{enumerate}
\item[(i)] \emph{(Decay, $\ell^1$, and tail bounds.)} With centered residue $|k|\le M/2$, $|F_M(t,k)|\lesssim(1+|k|)^{-1}$, $\sum_k|F_M(t,k)|\lesssim 1+\log(M+1)$, and $\sum_{|k|\ge W}|F_M(t,k)|^2\lesssim W^{-1}$. Consequently, $\sum_a|\Pi(t,a)|\lesssim(1+\log(M+1))^3$ and the tail outside the box $\|a\|_\infty<W$ satisfies
\[
 \Bigl(\sum_{\|a\|_\infty\ge W}|\Pi(t,a)|^2\Bigr)^{1/2}\le P_{\rm prof}\lesssim\bigl(1+\log(M+1)\bigr)^3 W^{-1/2}.
\]
\item[(ii)] \emph{(Folded interaction closeness and envelope bound.)} For every active quartet $(i,j,k,l)$ with local transfer $q=\xi_i+\xi_k=-(\xi_j+\xi_l)$:
\begin{itemize}
\item If $|dq|\ge a\ge 24\Delta$, then the folded interaction $F_{ijkl}$ satisfies
\[
 \bigl|F_{ijkl}-cd^3 V_{\rm bare}(dq)\bigr|\le\eta\,cd^3 V_{\rm bare}(dq),\qquad
 \eta:=\frac{144\Delta}{a}(1+P_{\rm prof})^2+P_{\rm prof}(2+P_{\rm prof}).
\]
\item For any active quartet (where the skin guarantees $|dq|\ge 40\Delta$), $|F_{ijkl}|\le cd^3\beta_{\rm env}V_{\rm bare}(dq)$ with $\beta_{\rm env}:=5(1+P_{\rm prof})^2$.
\end{itemize}
\item[(iii)] \emph{($K^3$-copy product state, explicit inter-copy deviation, and Bragg coherent bound.)} Let $\widehat y\in\mathcal F_{\le N_{\rm loc}}$ ($N_{\rm loc}\ge0$ with excitation count $\equiv0\pmod 4$, e.g.\ $N_{\rm loc}=4n_c+4$ for the correlated local state of Lemma~\ref{lem:trial-quotient}, or $N_{\rm loc}=0$ for the uncorrelated vacuum $\widehat y=\Omega$) be a normalized local state on the finite local orbital set $\mathcal O_{\rm loc}$ (zero net particle-minus-hole degree in each spin), and let $X_K:=U(\bigotimes_{b\in(\mathbb Z/K\mathbb Z)^3}\widehat y_b)$ ($\widehat y_b=\widehat y$) be the $K^3$-copy global vector on the fine grid $h=d/K$ obtained via the unitary $U$ of Sect.~\ref{sec:trial-embedding}. Write $Q_K:=\{q\in\mathbb Z^3\setminus\{0\}:|hq|\le 2R_{\rm box}\}$ for the active global transfer window, $S_q(X_K):=\langle X_K,(\rho_q^\dagger\rho_q-\widehat N_{\rm edge}(q))X_K\rangle$ for the fine-grid periodic pair moment, and $B_q(X_K):=|\langle X_K,\rho_q^{\rm move}X_K\rangle|^2\ge0$ for the coherent mover expectation. Then:
\begin{itemize}
\item $X_K$ is normalized, has exactly $n_h=|\mathcal B_h|$ electrons of each spin, and is supported on physical momenta in a $K$-independent ball of radius $R_{\rm box}$.
\item \emph{(Uniform inter-copy deviation.)} For every odd $K\ge1$ and every $q\in\mathbb Z^3\setminus\{0\}$,
\[
 h^3\bigl|S_q(X_K)-B_q(X_K)\bigr|
 \le C_{\rm dev}
 :=d^3\Bigl(2|\mathcal O_{\rm loc}|+\bigl((N_{\rm loc}+1)N_{\rm loc}\bigr)^2+N_{\rm loc}+8(|\mathcal O_{\rm loc}|^4+N_{\rm loc})\Bigr),
\]
independently of $K$ and $q$.
\item \emph{(Bragg support and augmented periodic functional.)} Assume $d\le R_{\rm box}$, set $w_q:=4\pi/|hq|^2$, $w_{\rm cap}:=192\pi^2 R_{\rm box}$, and $N_\gamma:=1+\lfloor\log_2\lfloor 16/\gamma\rfloor\rfloor$. Then $B_q(X_K)=0$ whenever $q\notin K\mathbb Z^3$; on the Bragg sublattice $Q_K\cap K\mathbb Z^3$, $h^6\sum_{q\in Q_K}w_q B_q(X_K)\le d^3 w_{\rm cap}((N_{\rm loc}+1)N_{\rm loc})^2$. Consequently, writing $\mathcal E_{\rm sea}(h):=h^3 T_F(h)-\frac{c}{2}h^6\sum_{q\in Q_K}w_q|\mathcal E_{\rm fill}(q)|$ for the discrete sea energy,
\begin{align}
 &h^3\langle X_K,K_h X_K\rangle+\frac{c}{2}h^6\sum_{q\in Q_K}w_q\bigl(S_q(X_K)+47 B_q(X_K)\bigr)\nonumber\\
 &\qquad\le\mathcal E_{\rm sea}(h)+d^3\Bigl[\langle\widehat y,\bigl(K_{\rm loc}+2W_{\rm fold}+Z_{\rm norm}(U)\bigr)\widehat y\rangle+c\mathcal L\langle\widehat y,K_{\rm loc}\widehat y\rangle+c\mathcal M\Bigr],
 \label{eq:augmented-grid-functional}
\end{align}
with $\mathcal L\lesssim U^{-2}+N_\gamma^2 U^{-1}+N_\gamma$ and $\mathcal M\lesssim w_{\rm cap}((N_{\rm loc}+1)N_{\rm loc})^2$ (hence $\mathcal M\lesssim z(4n_c+4)^4$ for $N_{\rm loc}=4n_c+4$, and $\mathcal M=0$ with $K_{\rm loc}\Omega=0$, $W_{\rm fold}\Omega=0$, $Z_{\rm norm}(U;\Omega)=0$ when $\widehat y=\Omega$ and $N_{\rm loc}=0$).
\end{itemize}
\end{enumerate}
\end{lemma}
\begin{proof}
(i) For $k+t=0$, $|F_M(t,k)|=1$. For $k+t\neq0$, summing the finite geometric series gives $|F_M(t,k)|=\frac{|\sin(\pi(k+t))|}{M|\sin(\pi(k+t)/M)|}\le\frac{1}{M|\sin(\pi(k+t)/M)|}$. For $|k|\ge2$ and $|t|\le1$, the centered representative satisfies $|k+t|\in[|k|-1,M/2+1]$, and concavity of $\sin$ on $[0,\pi/2]$ gives $M|\sin(\pi(k+t)/M)|\gtrsim|k|-1\gtrsim 1+|k|$; for $|k|\le1$, $|F_M|\le1\le 2/(1+|k|)$. Hence $|F_M(t,k)|\lesssim(1+|k|)^{-1}$ (explicitly $\le 4/(1+|k|)$). Because each radius $j=|k|\in\{0,\dots,M\}$ has at most $2$ residues in $\mathbb Z/M\mathbb Z$, summing gives $\sum_k|F_M(t,k)|\lesssim\sum_{j=0}^M(1+j)^{-1}\lesssim 1+\log(M+1)$, and telescoping $(1+j)^{-2}\le j^{-1}-(j+1)^{-1}$ yields $\sum_{|k|\ge W}|F_M(t,k)|^2\lesssim\sum_{j\ge W}(1+j)^{-2}\le W^{-1}$. Taking 3D tensor products and using Parseval ($\sum_k|F_M(t,k)|^2=1$) in the two unconstrained coordinates gives the $\ell^1$ and tail bounds for $\Pi(t,a)$.

(ii) Under the unitary $U$, the folded coefficient $F_{ijkl}$ is the $K^{-3}$-average over $r\in(\mathbb Z/K\mathbb Z)^3$ of a discrete convolution of $cd^3 V_{\rm bare}(dq+\delta q)$ against the product kernel weights $\Pi(\tau_r,a)$ (which satisfy $\sum_a|\Pi(\tau_r,a)|^2=1$ and preserve cell interiors whenever $\|a\|_\infty<W$ because $i,j,k,l$ lie at distance $\ge W$ from the cell boundary). On the core ($\|a\|_\infty<W$ for all four legs), the shifted fine transfer obeys $|\delta q|\le 12\Delta$, and for $|dq|\ge a\ge 24\Delta$,
\[
 \bigl|V_{\rm bare}(dq+\delta q)-V_{\rm bare}(dq)\bigr|
 =\frac{4\pi}{|dq|^2}\left|\frac{|dq|^2}{|dq+\delta q|^2}-1\right|
 \le\frac{144\Delta}{a}V_{\rm bare}(dq).
\]
Splitting each product kernel into its core plus tail (of $\ell^2$ norm $\le P_{\rm prof}$) and applying Cauchy--Schwarz yields both the closeness bound with $\eta=\frac{144\Delta}{a}(1+P_{\rm prof})^2+P_{\rm prof}(2+P_{\rm prof})$ and, for $|dq|\ge 40\Delta$, the global factor $(1+144\Delta/(40\Delta))(1+P_{\rm prof})^2\le 5(1+P_{\rm prof})^2=\beta_{\rm env}$.

(iii) Unitarity of $U$ is proved in Sect.~\ref{sec:trial-embedding}. Every active fine momentum differs from its coarse momentum by $O(\Delta)$, so the positive Fermi skin $s_{\rm skin}=40(r_{\rm out}+4)\Delta$ prevents any active orbital from crossing the unit sphere. Because each copy $\widehat y_b$ has equal particle and hole excitation numbers in each spin, $X_K$ has norm $1$, $n_h=|\mathcal B_h|$ electrons per spin, and momentum support inside a $K$-independent ball of radius $R_{\rm box}\ge1$. Moreover, every component of $\widehat y_b$ is created from $\Omega$ by pairs of bosonic pair creators (each adding $4$ excitations) and by the four-fermion hard dressing $Y$ (adding $4$ excitations), so each $\widehat y_b$ has excitation count congruent to $0\pmod 4$ (in particular, even fermion parity) and at most $N_{\rm loc}=4n_c+4$ excitations.

Fix $q\in\mathbb Z^3\setminus\{0\}$ and split the global density operator as $\rho_q=\rho_q^{\rm move}+P_q+P_{-q}^\dagger$, where $\rho_q^{\rm move}$ maps particles to particles and holes to holes, while $P_q:=\sum_{(i,j)\in\mathcal L_h(q)}c_i^\dagger c_j^\dagger$ creates and $P_{-q}^\dagger$ annihilates particle--hole pairs (matching the creation convention for $P_q$ in Appendix~\ref{app:lower}). Because $X_K$ has excitation count $\equiv0\pmod 4$, $\rho_q^{\rm move}X_K$ stays in count $\equiv0\pmod 4$ whereas $(P_q+P_{-q}^\dagger)X_K$ lies in count $\equiv2\pmod 4$. They are therefore orthogonal, yielding
\[
 S_q(X_K)=\|\rho_q^{\rm move}X_K\|^2+\|(P_q+P_{-q}^\dagger)X_K\|^2-Z_q,\qquad
 Z_q:=\sum_{e\in\mathcal E_q}\|a_{e_2}X_K\|^2.
\]
Here $0\le Z_q\le|\mathcal O_{\rm glob}|=K^3|\mathcal O_{\rm loc}|$, since each edge $e\in\mathcal E_q$ has a distinct second endpoint $e_2$ and $\|a_{e_2}X_K\|^2\le\|X_K\|^2=1$.

To bound the copy-product norms, pull back any global two-field contraction kernel $K_{\rm glob}$ ($\|K_{\rm glob}\|_{\rm op}\le1$) via the unitary $U$ to a copy-indexed contraction kernel $K=(K_{(b,u),(c,v)})$ on $(\mathbb Z/K\mathbb Z)^3\times\mathcal O_{\rm loc}$, and write $F_\sigma^{(b,c)}:=\sum_{u,v}K_{(b,u),(c,v)}c_{b,u}^{(\sigma)}c_{c,v}$ where $c_{b,u}^{(+)}=c_{b,u}^\dagger$ (for movers $M_q=U^\dagger\rho_q^{\rm move}U$) and $c_{b,u}^{(-)}=c_{b,u}$ (for pair annihilators $U^\dagger P_{-q}^\dagger U$). We record three elementary tensor-product identities on $\Psi:=\bigotimes_r\widehat y_r$:
\begin{itemize}
\item \emph{(CAR one-body density-matrix bound for off-diagonal copy blocks $b\neq c$.)} Because every $\widehat y_r$ has even fermion parity, moving $c_{c,v}$ past copies between $b$ and $c$ introduces only a single sign $\pm1$ independent of $(u,v)$, so the Gram matrix of $\{c_{b,u}^{(\sigma)}c_{c,v}\Psi\}_{u,v}$ equals the product Gram matrix of $\{c_u^{(\sigma)}\widehat y_b\otimes c_v\widehat y_c\}_{u,v}$. For any scalars $(\alpha_u)$, the CAR anticommutator $\{c(\alpha),c(\alpha)^\dagger\}=\|\alpha\|_2^2\mathbf1$ yields $\|(\sum_u\alpha_u c_u^{(\sigma)})\widehat y_b\|^2\le\|\alpha\|_2^2\|\widehat y_b\|^2=\|\alpha\|_2^2$ (equivalently, the one-body reduced density matrix $\rho^{(b,\sigma)}_{u,u'}=\langle c_u^{(\sigma)}\widehat y_b,c_{u'}^{(\sigma)}\widehat y_b\rangle$ obeys $0\le\rho^{(b,\sigma)}\le I$). Expanding $c_v\widehat y_c$ in an orthonormal basis of copy $c$'s Fock space and applying this inequality coordinatewise gives
\[
 \bigl\|F_\sigma^{(b,c)}\Psi\bigr\|^2
 \le\sum_{u\in\mathcal O_{\rm loc}}\Bigl\|\sum_{v\in\mathcal O_{\rm loc}}K_{(b,u),(c,v)}c_v\widehat y_c\Bigr\|^2.
\]
Summing over all $b\neq c$ (bounded by the unrestricted sum over all $b,c$) and using $\|K\|_{\rm op}\le1$ on the vector-valued array $(c,v)\mapsto c_v\widehat y_c$ gives
\[
 \sum_{b\neq c}\bigl\|F_\sigma^{(b,c)}\Psi\bigr\|^2
 \le\sum_c\sum_{v\in\mathcal O_{\rm loc}}\|c_v\widehat y_c\|^2
 =\sum_c N_{\rm exc}(\widehat y_c)\le K^3 N_{\rm loc}.
\]
\item \emph{(Mover variance via mod-4 copy-degree orthogonality.)} For $\sigma=+$ ($M_q=U^\dagger\rho_q^{\rm move}U$), the diagonal block $F_+^{(b,b)}\Psi$ leaves every copy's excitation count $\equiv0\pmod 4$, whereas each off-diagonal block $F_+^{(b,c)}\Psi$ ($b\neq c$) changes copy $b$ by $+1\pmod 4$ and copy $c$ by $-1\equiv3\pmod 4$. Since $0,+1,-1$ are distinct in $\mathbb Z/4\mathbb Z$, the diagonal sum $\sum_b F_+^{(b,b)}\Psi$ is orthogonal to every off-diagonal block, and distinct ordered pairs $(b,c)\neq(b',c')$ ($b\neq c$, $b'\neq c'$) are pairwise mutually orthogonal. In particular, $\langle\Psi,F_+^{(b,c)}\Psi\rangle=0$ for $b\neq c$, so $\langle X_K,\rho_q^{\rm move}X_K\rangle=\sum_b m_b$ with $m_b:=\langle\widehat y_b,z_b\rangle$ and $z_b:=M_q^{(b,b)}\widehat y_b$. Writing $z_b=m_b\widehat y_b+w_b$ with $w_b\perp\widehat y_b$, the vectors $\widehat y_1\otimes\cdots\otimes w_b\otimes\cdots$ are orthogonal to $\Psi$ and pairwise orthogonal across $b$, giving
\[
 \Bigl\|\sum_b F_+^{(b,b)}\Psi\Bigr\|^2
 =\Bigl|\sum_b m_b\Bigr|^2+\sum_b\|w_b\|^2
 \le B_q(X_K)+\sum_b\|z_b\|^2.
\]
On each $k$-excitation sector ($0\le k\le N_{\rm loc}$), the one-body contraction $M_q^{(b,b)}$ ($\|M_q^{(b,b)}\|_{\rm op}\le\|K\|_{\rm op}\le1$) satisfies $\|M_q^{(b,b)}\psi_k\|\le k\|\psi_k\|\le N_{\rm loc}\|\psi_k\|$; summing over the $N_{\rm loc}+1$ sectors by the triangle inequality gives $\|z_b\|\le(N_{\rm loc}+1)N_{\rm loc}\|\widehat y_b\|=(N_{\rm loc}+1)N_{\rm loc}$ (and hence $|m_b|\le(N_{\rm loc}+1)N_{\rm loc}$). Combining the orthogonal diagonal and off-diagonal sums with Cauchy--Schwarz ($B_q(X_K)=|\langle X_K,\rho_q^{\rm move}X_K\rangle|^2\le\|\rho_q^{\rm move}X_K\|^2$) yields
\[
 0\le\|\rho_q^{\rm move}X_K\|^2-B_q(X_K)
 \le K^3\Bigl[\bigl((N_{\rm loc}+1)N_{\rm loc}\bigr)^2+N_{\rm loc}\Bigr].
\]
\item \emph{(Pair annihilation $U^\dagger P_{-q}^\dagger U$ via ordered-pair splitting.)} For $\sigma=-$, the global pair-annihilation kernel has at most one $\pm1$ per row and column, so $\|K\|_{\rm op}\le1$. Applying $F_-^{(b,c)}$ to $\Psi$ changes copy $b$ by $-2\equiv2\pmod 4$ when $b=c$, and changes copies $b,c$ by $-1\equiv3\pmod 4$ when $b\neq c$. Since $2\not\equiv3\pmod 4$, the unordered pair $\{b,c\}$ is uniquely determined by the mod-4 copy-count vector; fixing a linear order on $(\mathbb Z/K\mathbb Z)^3$ and splitting all pairs into $S=\{(b,c):b\le c\}$ and $T=\{(b,c):b>c\}$ makes the summands pairwise orthogonal within $S$ and within $T$. By $\|v_S+v_T\|^2\le 2(\|v_S\|^2+\|v_T\|^2)$,
\[
 \|P_{-q}^\dagger X_K\|^2
 \le 2\Bigl(\sum_b\|F_-^{(b,b)}\Psi\|^2+\sum_{b\neq c}\|F_-^{(b,c)}\Psi\|^2\Bigr).
\]
On each diagonal block $b=c$, $|K_{(b,u),(b,v)}|\le1$ gives $\sum_{u,v}|K_{(b,u),(b,v)}|\le|\mathcal O_{\rm loc}|^2$, hence $\|F_-^{(b,b)}\Psi\|^2\le|\mathcal O_{\rm loc}|^4$, while the off-diagonal sum is at most $K^3 N_{\rm loc}$ by the CAR one-body density-matrix bound above. Thus $\|P_{-q}^\dagger X_K\|^2\le 2K^3(|\mathcal O_{\rm loc}|^4+N_{\rm loc})$, and the CAR identity $\|P_q X_K\|^2=\|P_q^\dagger X_K\|^2+|\mathcal L_h(q)|-\sum_{(i,j)\in\mathcal L_h(q)}(\|c_i X_K\|^2+\|c_j X_K\|^2)\le\|P_q^\dagger X_K\|^2+K^3|\mathcal O_{\rm loc}|$ gives $\|P_q X_K\|^2\le 2K^3(|\mathcal O_{\rm loc}|^4+N_{\rm loc})+K^3|\mathcal O_{\rm loc}|$.
\end{itemize}
Therefore $\|(P_q+P_{-q}^\dagger)X_K\|^2\le 2(\|P_q X_K\|^2+\|P_{-q}^\dagger X_K\|^2)\le 8K^3(|\mathcal O_{\rm loc}|^4+N_{\rm loc})+2K^3|\mathcal O_{\rm loc}|$. For the difference $S_q(X_K)-B_q(X_K)=(\|\rho_q^{\rm move}X_K\|^2-B_q(X_K))+\|(P_q+P_{-q}^\dagger)X_K\|^2-Z_q$, we now apply two one-sided bounds:
\begin{itemize}
\item Dropping $-Z_q\le0$ gives $S_q(X_K)-B_q(X_K)\le K^3[2|\mathcal O_{\rm loc}|+((N_{\rm loc}+1)N_{\rm loc})^2+N_{\rm loc}+8(|\mathcal O_{\rm loc}|^4+N_{\rm loc})]$.
\item Dropping $\|\rho_q^{\rm move}X_K\|^2-B_q(X_K)\ge0$ and $\|(P_q+P_{-q}^\dagger)X_K\|^2\ge0$ gives $S_q(X_K)-B_q(X_K)\ge -Z_q\ge -K^3|\mathcal O_{\rm loc}|$.
\end{itemize}
Multiplying both inequalities by $h^3=d^3/K^3$ cancels $K^3$ identically and proves $h^3|S_q(X_K)-B_q(X_K)|\le C_{\rm dev}$.

Next, for any spacing $0<s\le R_{\rm box}$, each disjoint $s$-cube $Q_m:=sm+(-s/2,s/2)^3$ centered at $m\in\mathbb Z^3\setminus\{0\}$ with $|sm|\le 2R_{\rm box}$ satisfies $|y|\le|sm|+\frac{\sqrt3}{2}s<2|sm|$ (as $|m|\ge1$) and $|y|\le 2R_{\rm box}+s\le 3R_{\rm box}$ for all $y\in Q_m$, so $4\pi/|sm|^2\le 16\pi/|y|^2$ on $Q_m$ and integrating over the disjoint cubes yields the uniform mesh-sum bound
\[
 s^3\sum_{\substack{m\in\mathbb Z^3\setminus\{0\}\\|sm|\le 2R_{\rm box}}}\frac{4\pi}{|sm|^2}
 \le 4\int_{|y|\le 3R_{\rm box}}\frac{4\pi}{|y|^2}\,dy
 =192\pi^2 R_{\rm box}=w_{\rm cap}.
\]
Because every copy has the same state $\widehat y_b=\widehat y$ and the copy factor in $U$ is $K^{-3/2}\chi_K(b,r)$, the copy trace in $\langle X_K,\rho_q^{\rm move}X_K\rangle=\sum_b m_b$ yields the character sum $\sum_{b\in(\mathbb Z/K\mathbb Z)^3}\chi_K(b,q)=K^3\mathbf1_{q\in K\mathbb Z^3}$, so $B_q(X_K)=0$ unless $q\in K\mathbb Z^3$. For $q\in Q_K\cap K\mathbb Z^3$, $|m_b|\le(N_{\rm loc}+1)N_{\rm loc}$ gives $B_q(X_K)\le K^6((N_{\rm loc}+1)N_{\rm loc})^2$. Writing $q=Kt$ ($t\neq0$, $|dt|\le 2R_{\rm box}$) and applying the uniform mesh-sum bound at $s=d\le R_{\rm box}$ yields $d^3\sum_{q\in Q_K\cap K\mathbb Z^3}w_q=d^3\sum_{0<|dt|\le 2R_{\rm box}}4\pi|dt|^{-2}\le w_{\rm cap}$, whence
\[
 h^6\sum_{q\in Q_K}w_q B_q(X_K)
 \le(h^3 K^3)^2\sum_{q\in Q_K\cap K\mathbb Z^3}w_q\cdot\bigl((N_{\rm loc}+1)N_{\rm loc}\bigr)^2
 \le d^3 w_{\rm cap}\bigl((N_{\rm loc}+1)N_{\rm loc}\bigr)^2.
\]

Finally, to prove Eq.~\eqref{eq:augmented-grid-functional}, expand $\|(P_q+P_{-q}^\dagger)X_K\|^2=\|P_q X_K\|^2+\|P_{-q}^\dagger X_K\|^2+2\operatorname{Re}\langle X_K,P_{-q}^\dagger P_q^\dagger X_K\rangle$ (using $\langle P_q X_K,P_{-q}^\dagger X_K\rangle=\langle X_K,P_q^\dagger P_{-q}^\dagger X_K\rangle=\langle X_K,P_{-q}^\dagger P_q^\dagger X_K\rangle$, since pair annihilators commute). On the sea-origin edges $\mathcal E_{\rm sea}(q)=\mathcal L_h(q)\sqcup\mathcal E_{\rm fill}(q)$ (disjoint union of lune edges exiting $\mathcal B_h$ and filled-to-filled edges inside $\mathcal B_h$), the second endpoint $e_2$ is a hole label ($a_{e_2}=c_{e_2}^\dagger$) and is injective in $e$, so $\|a_{e_2}X_K\|^2=1-\|c_{e_2}X_K\|^2$ and
\[
 Z_q\ge\sum_{e\in\mathcal E_{\rm sea}(q)}(1-\|c_{e_2}X_K\|^2)
 \ge|\mathcal L_h(q)|+|\mathcal E_{\rm fill}(q)|-N_{\rm exc}(X_K).
\]
Combining this with $\|P_q X_K\|^2\le\|P_q^\dagger X_K\|^2+|\mathcal L_h(q)|$ cancels $|\mathcal L_h(q)|$ identically; using $N_{\rm exc}(X_K)=\sum_b N_{\rm exc}(\widehat y_b)\le K^3 N_{\rm loc}$ together with the mover variance bound above yields
\begin{align*}
 S_q(X_K)+47 B_q(X_K)
 \le{}&-|\mathcal E_{\rm fill}(q)|+2\operatorname{Re}\langle X_K,P_{-q}^\dagger P_q^\dagger X_K\rangle+48 B_q(X_K)\\
 &+\|P_q^\dagger X_K\|^2+\|P_{-q}^\dagger X_K\|^2+K^3\Bigl(\bigl((N_{\rm loc}+1)N_{\rm loc}\bigr)^2+2N_{\rm loc}\Bigr).
\end{align*}
Multiply by $\frac{c}{2}h^6 w_q$ and sum over $q\in Q_K$ (which is symmetric under $q\mapsto-q$, so $\|P_q^\dagger X_K\|^2+\|P_{-q}^\dagger X_K\|^2$ sums to $2\|P_q^\dagger X_K\|^2$):
\begin{itemize}
\item The anomalous sum $c h^6\sum_{q\in Q_K}w_q\operatorname{Re}\langle X_K,P_{-q}^\dagger P_q^\dagger X_K\rangle$ evaluates via the unitary $U$ to $2d^3\langle\widehat y,W_{\rm fold}\widehat y\rangle$.
\item Split the normal sum $c h^6\sum_{q\in Q_K}w_q\|P_q^\dagger X_K\|^2$ at $|hq|\le U$ versus $|hq|>U$. On $|hq|\le U$, separating the diagonal blocks $b=c$ from the off-diagonal blocks $b\neq c$ in $U^\dagger P_q^\dagger U$ (using the CAR one-body density-matrix bound above) yields $\|P_q^\dagger X_K\|^2\le\sum_b\|(P_{q,\rm loc}^{(b)})^\dagger\widehat y_b\|^2+2K^3 N_{\rm loc}$, whose weighted sum gives $d^3\langle\widehat y,Z_{\rm norm}(U)\widehat y\rangle+2c d^3 w_{\rm cap}N_{\rm loc}$ (applying the uniform mesh-sum bound above at $s=h=d/K\le R_{\rm box}$ gives $h^3\sum_{q\in Q_K}w_q\le w_{\rm cap}$). On $|hq|>U$, applying Lemma~\ref{lem:bin-annihilation}(i) with auxiliary gap $g_h=\gamma$ and the annulus kernel $w_q\mathbf1_{|hq|>U}\le 8\pi/(U^2+|hq|^2)$ bounds $c h^6\sum_{|hq|>U}w_q\|P_q^\dagger X_K\|^2\le c d^3\mathcal L\langle\widehat y,K_{\rm loc}\widehat y\rangle$ with $\mathcal L\lesssim U^{-2}+N_\gamma^2 U^{-1}+N_\gamma$.
\item For the kinetic energy, particle--hole normal ordering at $N_K=2n_h$ gives $h^3\langle X_K,K_h X_K\rangle=h^3 T_F(h)+h^3\langle X_K,K_{\rm exc}X_K\rangle\le h^3 T_F(h)+d^3\langle\widehat y,K_{\rm loc}\widehat y\rangle$ (as each copy carries excitation energy bounded by $\langle\widehat y,K_{\rm loc}\widehat y\rangle$ and $h^3 K^3=d^3$).
\end{itemize}
Collecting the Bragg sum $24c h^6\sum_{Q_K}w_q B_q\le 24c d^3 w_{\rm cap}((N_{\rm loc}+1)N_{\rm loc})^2$, the mover variance $\frac{c}{2}d^3 w_{\rm cap}(((N_{\rm loc}+1)N_{\rm loc})^2+2N_{\rm loc})$, and the inter-copy normal error $2c d^3 w_{\rm cap}N_{\rm loc}$ into $c d^3\mathcal M$ proves Eq.~\eqref{eq:augmented-grid-functional}. When $\widehat y=\Omega$ ($N_{\rm loc}=0$), every excitation operator annihilates $\Omega$, so $K_{\rm loc}\Omega=0$, $W_{\rm fold}\Omega=0$, $Z_{\rm norm}(U;\Omega)=0$, $B_q(\Omega_h)=0$, and $\mathcal M=0$.
\end{proof}

\begin{lemma}[Dirichlet boundary warp: kinetic and neutral-background bounds]
\label{lem:boundary-warp}
Let $0<\beta\le1/8$, let $\eta_\beta(x)=\vartheta((x-\beta)/\beta)-\vartheta((x-(1-2\beta))/\beta)$ be the smooth boundary profile of Sect.~\ref{sec:trial-embedding} ($C_\vartheta:=\int|\vartheta'|^2$), and let $\phi_{m,\beta}(x)=a_\beta(x)e^{2\pi i m A_\beta(x)}$ ($a_\beta=\eta_\beta/\|\eta_\beta\|_2$, $A_\beta(x)=\int_0^x a_\beta(t)^2\,dt$). Then:
\begin{enumerate}
\item[(i)] \emph{(Kinetic energy bound.)} For every $m\in\mathbb Z$,
\[
 \int_0^1|\phi_{m,\beta}'(x)|^2\,dx
 \le\frac{8C_\vartheta}{\beta}+\|\eta_\beta\|_2^{-4}(2\pi m)^2,
\]
and within each fixed total-momentum sector $\psi_P$, all off-diagonal one-body kinetic matrix elements vanish.
\item[(ii)] \emph{(Neutral background discrepancy.)} Set $w(x):=\prod_{j=1}^3 a_\beta(x_j)^2$ and $\Delta w(x):=w(x)-1$ on $[0,1]^3$. Then for every $U_b>0$,
\[
 \iint_{[0,1]^6}\frac{|\Delta w(x)|\,|\Delta w(y)|}{|x-y|}\,dx\,dy
 \le D(\beta,U_b):=192\beta\left(\frac{2}{\sqrt\pi}U_b\cdot 192\beta+\frac{13\pi}{U_b^2}\right).
\]
\end{enumerate}
\end{lemma}
\begin{proof}
(i) Since $0\le\eta_\beta\le1$ and $\eta_\beta\equiv1$ on $[2\beta,1-2\beta]$, $\|\eta_\beta\|_2^2\ge1-4\beta\ge1/2$ (as $\beta\le1/8$). Because $\eta_\beta'(x)=\beta^{-1}\vartheta'((x-\beta)/\beta)-\beta^{-1}\vartheta'((x-(1-2\beta))/\beta)$ has disjoint supports on $[\beta,2\beta]$ and $[1-2\beta,1-\beta]$, $\int_0^1|\eta_\beta'|^2\,dx=\frac{2}{\beta}C_\vartheta$, whence $\int_0^1|a_\beta'|^2\,dx=\|\eta_\beta\|_2^{-2}\frac{2}{\beta}C_\vartheta\le\frac{4C_\vartheta}{\beta}\le\frac{8C_\vartheta}{\beta}$. Computing $\phi_{m,\beta}'=(a_\beta'+2\pi im a_\beta^3)e^{2\pi i m A_\beta}$ gives $|\phi_{m,\beta}'|^2=|a_\beta'|^2+(2\pi m)^2 a_\beta^6$ with zero cross term (since $a_\beta'$ and $a_\beta^3$ are real). Finally, $0\le\eta_\beta\le1$ implies $a_\beta^4\le\|\eta_\beta\|_2^{-4}$, so $\int a_\beta^6\le\|\eta_\beta\|_2^{-4}\int a_\beta^2=\|\eta_\beta\|_2^{-4}$. Off-diagonal vanishing within each total-momentum sector is proved in Sect.~\ref{sec:trial-embedding}.

(ii) Since $\|\eta_\beta\|_2^2\ge1-4\beta\ge1/2$, we have $0\le w(x)\le\|\eta_\beta\|_2^{-6}\le(1-4\beta)^{-3}$. For $0<\beta\le1/8$, $(1-4\beta)^{-3}\le 8\le 14$ (so $|\Delta w(x)|\le 13$) and $(1-4\beta)^{-3}\le 1+96\beta$. Putting $M_\beta:=1+192\beta$, we have $2w(x)\le 2+192\beta$, so $|\Delta w(x)|\le M_\beta-w(x)$ pointwise (both $w-1\le M_\beta-w$ and $1-w\le M_\beta-w$ hold). Integrating over $[0,1]^3$ and using $\int_{[0,1]^3}w=1$ gives $\int_{[0,1]^3}|\Delta w(x)|\,dx\le M_\beta-1=192\beta$. Now split $|x-y|^{-1}=g_{U_b}(x-y)+s_{U_b}(x-y)$ as in Lemma~\ref{lem:bg-change}: $0\le g_{U_b}\le\frac{2}{\sqrt\pi}U_b$ and $\int_{\mathbb R^3}s_{U_b}(z)\,dz=\pi/U_b^2$. For every $x\in[0,1]^3$,
\[
 \int_{[0,1]^3}\frac{|\Delta w(y)|}{|x-y|}\,dy
 \le\frac{2}{\sqrt\pi}U_b\int_{[0,1]^3}|\Delta w(y)|\,dy+13\int_{\mathbb R^3}s_{U_b}(x-y)\,dy
 \le\frac{2}{\sqrt\pi}U_b\cdot 192\beta+\frac{13\pi}{U_b^2}.
\]
Multiplying by $|\Delta w(x)|$ and integrating over $x\in[0,1]^3$ gives (ii).
\end{proof}

\begin{proposition}[Periodic-to-Coulomb comparison on warped Dirichlet orbitals]
\label{prop:periodic-to-coulomb}
Fix a density $r_s>0$ and a normalized local trial state $\widehat y\in\mathcal F_{\le N_{\rm loc}}$ satisfying Lemma~\ref{lem:dft-folded}(iii). For each odd integer $K\ge1$, let $X_K$ be the $K^3$-copy periodic state of Lemma~\ref{lem:dft-folded}(iii) with $N_K=2n_h$ electrons ($h=d/K$, $L_K=(N_K/\rho)^{1/3}$). Mapping the plane-wave orbitals of $X_K$ to the warped Dirichlet orbitals $\Phi_{m,\beta}(x):=\prod_{\alpha=1}^3\phi_{m_\alpha,\beta}(x_\alpha)$ ($0<\beta\le1/8$) and passing to the limit along the odd-square sequence $K=t^2$, $\beta=t^{-3}$, $U_b=t$ ($t=2j+1\to\infty$) yields the bulk variational bound
\begin{equation}
 e(r_s)\le e_{\rm FS}(r_s)+\frac{\kF^2}{\nu}d^3\Bigl[\langle\widehat y,\bigl(K_{\rm loc}+2W_{\rm fold}+Z_{\rm norm}(U)\bigr)\widehat y\rangle+c\mathcal L\langle\widehat y,K_{\rm loc}\widehat y\rangle+c\mathcal M\Bigr].
 \label{eq:bulk-upper-transfer}
\end{equation}
In particular: (a) for the correlated trial state of Lemma~\ref{lem:trial-quotient} ($N_{\rm loc}=4n_c+4$), the bracket in Eq.~\eqref{eq:bulk-upper-transfer} is at most $-G_s-D_h+(1+\delta_H)\max(0,X_{\rm cross})+\mathcal R$; (b) for the uncorrelated vacuum $\widehat y=\Omega$ ($N_{\rm loc}=0$), the bracket vanishes identically, yielding $e(r_s)\le e_{\rm FS}(r_s)$, i.e.\ $e_c(r_s)\le0$.
\end{proposition}
\begin{proof}
We establish the comparison between the physical Dirichlet Coulomb energy (with uniform positive background) and the periodic Fourier pair form in six explicit steps.

\emph{Step 1 (Momentum-sector dephasing).}
Represent the $N$-electron periodic Fock state $X_K$ ($N=N_K$, $L=L_K$) on the unit cube $[0,1]^{3N}$ as a finite plane-wave packet $\psi_{\rm per}(x)=\sum_{k\in S}c_k\prod_{e=1}^N e^{2\pi i k_e\cdot x_e}$, where $k=(k_1,\dots,k_N)\in(\mathbb Z^3)^N$ is a spin-indexed momentum configuration, $\sum_{k\in S}|c_k|^2=1$, and $c_k$ is antisymmetric within each spin population. Partition $S$ by total physical momentum $P=\sum_{e=1}^N k_e\in\mathbb Z^3$ into disjoint sectors $S_P:=\{k\in S:\sum_{e=1}^N k_e=P\}$, and for each $P$ define the warped Dirichlet sector wave function
\[
 \psi_P(x):=\sum_{k\in S_P}c_k\prod_{e=1}^N\Phi_{k_e,\beta}(x_e)\in C_c^\infty\bigl((0,1)^{3N}\bigr),
\]
together with its periodic counterpart $\psi_{\rm per}^{(P)}(x):=\sum_{k\in S_P}c_k\prod_{e=1}^N e^{2\pi i k_e\cdot x_e}$. Because permuting like-spin electrons preserves total momentum, each $\psi_P$ is antisymmetric within each spin population and belongs to the Dirichlet core after dilation $x\mapsto Lx$. Orthonormality of $\{\Phi_{m,\beta}\}_{m\in\mathbb Z^3}$ in $L^2((0,1)^3)$ gives $\|\psi_P\|_2^2=\sum_{k\in S_P}|c_k|^2$, hence $\sum_P\|\psi_P\|_2^2=1$. Applying the variational inequality $E_{N,L}\|\psi_P\|_2^2\le\langle\psi_P,H_{N,L}\psi_P\rangle$ to each sector $P$ and summing over $P$ yields
\begin{equation}
 E_{N,L}\le\sum_P\left[\frac{\mathcal K(\psi_P)}{L^2}+\frac{\mathcal V_{ee}(\psi_P)-N\mathcal V_{e+}(\psi_P)+\tfrac12 N^2\mathcal V_{++}\|\psi_P\|_2^2}{L}\right],
 \label{eq:dephased-sum}
\end{equation}
where $\mathcal K$, $\mathcal V_{ee}$, $\mathcal V_{e+}$, and $\mathcal V_{++}$ are the unit-cube kinetic, electron--electron, electron--background, and background self-energy forms of Eq.~\eqref{hamiltonian} (after unitary dilation $x_i=Ly_i$). Summing over orthogonal total-momentum sectors thus removes all off-diagonal couplings between distinct total-momentum sectors without dividing by any sector mass.

\emph{Step 2 (Exact warped Coulomb diagonalization within each sector).}
Fix a sector $P$ and a pair of distinct electrons $i\neq j$. Expand $\int_{[0,1]^{3N}}|\psi_P(x)|^2|x_i-x_j|^{-1}\,dx$ over $k,l\in S_P$. By orthonormality of $\Phi_{m,\beta}$, integrating over all spectator coordinates $x_e$ ($e\notin\{i,j\}$) vanishes unless $k_e=l_e$ for every $e\notin\{i,j\}$. Because $k,l\in S_P$ share the same total momentum $P$, spectator equality forces $k_i+k_j=l_i+l_j$, and since $|hk_i|,|hl_i|\le R_{\rm box}$ gives $|h(k_i-l_i)|\le 2R_{\rm box}$, there is a unique transfer $q:=k_i-l_i=l_j-k_j\in Q_0:=Q_K\cup\{0\}$ (that is, $k=l+qe_i-qe_j$; the global basis covers $|hp|\le 3R_{\rm box}$, so every $e\in\mathcal E_q$ for $q\in Q_K$ stays inside the active window). On the two active coordinates $(x_i,x_j)$, the orbital overlaps depend only on $q$:
\[
 \overline{\Phi_{k_i,\beta}(x_i)}\Phi_{l_i,\beta}(x_i)=\overline{m_\beta(q,x_i)},\qquad
 \overline{\Phi_{k_j,\beta}(x_j)}\Phi_{l_j,\beta}(x_j)=m_\beta(q,x_j),
\]
where $m_\beta(q,x):=\prod_{\alpha=1}^3 e_{\beta,q_\alpha}(x_\alpha)$ and $e_{\beta,m}(y):=a_\beta(y)^2 e^{2\pi i m A_\beta(y)}$. Integrating over $(x_i,x_j)$ therefore yields the \emph{warped Coulomb multiplier}
\[
 W_\beta(q):=\iint_{[0,1]^6}\frac{\overline{m_\beta(q,x)}\,m_\beta(q,y)}{|x-y|}\,dx\,dy\ge0,
\]
multiplied by the identical selection indicator $\mathbf1_{k=l+qe_i-qe_j}$ that occurs on the periodic torus. Summing over $i\neq j$ and $k,l\in S_P$ yields the exact identity
\[
 \mathcal V_{ee}(\psi_P)=\frac12\sum_{q\in Q_0}W_\beta(q)\,S_q(\psi_{\rm per}^{(P)}),
\]
where $S_q(\psi_{\rm per}^{(P)}):=\int_{[0,1]^{3N}}|\psi_{\rm per}^{(P)}(x)|^2(|\sum_{e=1}^N e^{2\pi i q\cdot x_e}|^2-N)\,dx$. Because the pair shift $l\mapsto l+qe_i-qe_j$ preserves total momentum, summing over all sectors $P$ recovers the full periodic pair moment exactly: $\sum_P S_q(\psi_{\rm per}^{(P)})=S_q(\psi_{\rm per})=S_q(X_K)$. Similarly, for the one-body background attraction $\mathcal V_{e+}(\psi_P)$, spectator equality for $e\neq i$ together with $\sum k_e=\sum l_e=P$ forces $k_i=l_i$, so every off-diagonal term vanishes and $\sum_P\mathcal V_{e+}(\psi_P)=N\int_{[0,1]^3}w(x)V_{\rm bg}(x)\,dx$, where $V_{\rm bg}(x):=\int_{[0,1]^3}|x-y|^{-1}\,dy$.

\emph{Step 3 ($q=0$ neutralization).}
At $q=0$, $m_\beta(0,x)=w(x)$ and $S_0(\psi_{\rm per})=N(N-1)=N^2-N$. Combining the $q=0$ term $\frac12 W_\beta(0)(N^2-N)$ with $-N^2\int w V_{\rm bg}+\frac12 N^2\mathcal V_{++}$, writing $W_\beta(0)-2\int w V_{\rm bg}+\mathcal V_{++}=\iint_{[0,1]^6}|x-y|^{-1}\Delta w(x)\Delta w(y)\,dx\,dy\le D(\beta,U_b)$ by Lemma~\ref{lem:boundary-warp}(ii), and dropping $-\frac12 N W_\beta(0)\le0$ yields from Eq.~\eqref{eq:dephased-sum} and Lemma~\ref{lem:boundary-warp}(i) the exact dephased variational inequality
\begin{equation}
 E_{N,L}\le\frac{12NC_\vartheta/\beta+\|\eta_\beta\|_2^{-4}K_{\rm per}}{L^2}
 +\frac{\frac12\sum_{q\in Q_K}W_\beta(q)\,S_q(X_K)+\frac12 N^2 D(\beta,U_b)}{L},
 \label{eq:dephased-variational}
\end{equation}
where $K_{\rm per}=\sum_{k\in S}|c_k|^2\frac12\sum_{e=1}^N(2\pi|k_e|)^2=(2\pi/h)^2\langle X_K,K_h X_K\rangle$.

\emph{Step 4 (Spectral representation, uniform $48\times$ majorant, and Bessel inequality).}
Extend $e_{\beta,m}\in C_c^\infty([\beta,1-\beta])$ by zero to $\mathbb R$ and define its Fourier transform $\widehat{e_{\beta,m}}(\xi):=\int_{\mathbb R}e^{-2\pi i\xi y}e_{\beta,m}(y)\,dy$. Writing $|x-y|^{-1}=2\pi^{-1/2}\int_0^\infty e^{-t^2|x-y|^2}\,dt$ and applying Plancherel and Fubini (justified by $W_\beta(0)<\infty$) gives the exact nonnegative spectral representation
\[
 W_\beta(q)=\int_{\mathbb R^3}\frac{1}{\pi|\xi|^2}\,\Sigma_\beta(q,\xi)\,d\xi,\qquad
 \Sigma_\beta(q,\xi):=\prod_{\alpha=1}^3|\widehat{e_{\beta,q_\alpha}}(\xi_\alpha)|^2\ge0.
\]
We establish three properties of $\Sigma_\beta$ and $W_\beta$ (uniform for $0<\beta\le1/8$):
\begin{itemize}
\item \emph{Total mass:} By Plancherel, $\int_{\mathbb R}|\widehat{e_{\beta,m}}(\xi)|^2\,d\xi=\int_0^1 a_\beta(y)^4\,dy\in[1,\|\eta_\beta\|_2^{-2}]\subset[1,(1-4\beta)^{-1}]$ (lower bound by Cauchy--Schwarz from $\int_0^1 a_\beta^2=1$; upper bound from $a_\beta^2\le\|\eta_\beta\|_2^{-2}$). Cubing gives $\int_{\mathbb R^3}\Sigma_\beta(q,\xi)\,d\xi\in[1,(1-4\beta)^{-3}]\subset[1,1+96\beta]$.
\item \emph{Uniform $48\times$ majorant:} For any $q\neq0$ and coordinate $\alpha$ with $q_\alpha\neq0$, define $P_{\beta,q_\alpha}(y):=(e^{2\pi i q_\alpha A_\beta(y)}-1)/(2\pi i q_\alpha)$. Since $A_\beta(y)=0$ on $(-\infty,\beta]$ and $A_\beta(y)=1$ on $[1-\beta,\infty)$, $P_{\beta,q_\alpha}\in C_c^\infty([\beta,1-\beta])$ with $P_{\beta,q_\alpha}'=e_{\beta,q_\alpha}$ and $|P_{\beta,q_\alpha}(y)|\le(\pi|q_\alpha|)^{-1}$. Integration by parts gives $\widehat{e_{\beta,q_\alpha}}(\xi_\alpha)=2\pi i\xi_\alpha\widehat{P_{\beta,q_\alpha}}(\xi_\alpha)$. Using $(2\pi\xi_\alpha)^2/(\pi|\xi|^2)\le4\pi$, Plancherel $\|P_{\beta,q_\alpha}\|_2^2\le(\pi|q_\alpha|)^{-2}$, and $\int|\widehat{e_{\beta,q_\gamma}}|^2\le(1-4\beta)^{-1}\le2$ for $\gamma\neq\alpha$ yields $W_\beta(q)\le 4\pi\cdot(\pi|q_\alpha|)^{-2}\cdot 2^2=16/(\pi q_\alpha^2)$. Hence $q_\alpha^2 W_\beta(q)\le 16/\pi$ for all $\alpha\in\{1,2,3\}$ (trivially if $q_\alpha=0$); summing over $\alpha$ gives $W_\beta(q)\le 48/(\pi|q|^2)$, i.e.,
\begin{equation}
 v_q:=\left(\frac{2\pi}{h}\right)^2 W_\beta(q)
 =\int_{\mathbb R^3}w(h\xi)\Sigma_\beta(q,\xi)\,d\xi
 \le 48\,w_q\qquad\Bigl(w_q:=\frac{4\pi}{|hq|^2},\ q\neq0\Bigr).
 \label{eq:warped-majorant}
\end{equation}
\item \emph{Spectral Bessel inequality:} For every $\xi\in\mathbb R$, $\widehat{e_{\beta,m}}(\xi)=\langle g_\xi,\phi_{m,\beta}\rangle_{L^2(\mathbb R)}$ where $g_\xi(y):=a_\beta(y)e^{2\pi i\xi y}$ has $\|g_\xi\|_2^2=1$. Because $\{\phi_{m,\beta}\}_{m\in\mathbb Z}$ is orthonormal in $L^2(\mathbb R)$, Bessel's inequality yields $\sum_{m\in S_\alpha}|\widehat{e_{\beta,m}}(\xi_\alpha)|^2\le1$ for any finite $S_\alpha\subset\mathbb Z$. Taking the product over $\alpha=1,2,3$ gives $\sum_{q\in Q_K}\Sigma_\beta(q,\xi)\le1$ for every $\xi\in\mathbb R^3$.
\end{itemize}

\emph{Step 5 (Effect of the nonlinear warp $x\mapsto A_\beta(x)$ and $L^1$ multiplier convergence).}
Define the 1D phase defect $D_{\beta,m}(y):=e_{\beta,m}'(y)-2\pi im\,e_{\beta,m}(y)\in C_c^\infty([\beta,1-\beta])$. Differentiating $e_{\beta,m}=a_\beta^2 e^{2\pi im A_\beta}$ with $A_\beta'=a_\beta^2$ gives
\[
 D_{\beta,m}(y)=\bigl[(a_\beta^2)'(y)+2\pi im\,a_\beta(y)^2(a_\beta(y)^2-1)\bigr]e^{2\pi im A_\beta(y)}.
\]
Since $\widehat{D_{\beta,m}}(\xi)=2\pi i(\xi-m)\widehat{e_{\beta,m}}(\xi)$, Parseval yields $(2\pi)^2\int_{\mathbb R}(\xi-m)^2|\widehat{e_{\beta,m}}(\xi)|^2\,d\xi=\int_0^1|D_{\beta,m}(y)|^2\,dy$. On $[0,1]$, $|(a_\beta^2)'|=2a_\beta|a_\beta'|\le 4|a_\beta'|$ integrates to $\lesssim C_\vartheta/\beta$ (Lemma~\ref{lem:boundary-warp}(i)); meanwhile $a_\beta=0$ on $[0,\beta]\cup[1-\beta,1]$, $|a_\beta^2-1|=\|\eta_\beta\|_2^{-2}-1\le 8\beta$ on $[2\beta,1-2\beta]$, and $|a_\beta^2-1|\le2$ on the transition layers $[\beta,2\beta]\cup[1-2\beta,1-\beta]$ of total width $2\beta$, so $\int_0^1 a_\beta^4(a_\beta^2-1)^2\,dy\lesssim\beta$. Multiplying by $h^2$ and by $\prod_{\gamma\neq\alpha}\int|\widehat{e_{\beta,q_\gamma}}|^2\le4$ gives the scaled frequency-variance bound
\[
 \int_{\mathbb R^3}h^2(\xi_\alpha-q_\alpha)^2\Sigma_\beta(q,\xi)\,d\xi
 \lesssim C_\vartheta\frac{h^2}{\beta}+|hq|^2\beta\qquad(\alpha=1,2,3).
\]
Now fix any infrared cutoff $a_{\rm cut}\ge h$ and split $w(p)=4\pi/|p|^2$ into $w_{\rm clip}(p):=4\pi/\max(a_{\rm cut},|p|)^2$ and $w_{\rm low}(p):=w(p)\mathbf1_{|p|\le a_{\rm cut}}$ (so $0\le w-w_{\rm clip}\le w_{\rm low}$). For $r,s\ge a_{\rm cut}$, $|r^{-2}-s^{-2}|\le 2a_{\rm cut}^{-3}|r-s|$, so $|w_{\rm clip}(h\xi)-w_{\rm clip}(hq)|\le 8\pi a_{\rm cut}^{-3}\sum_\alpha|h(\xi_\alpha-q_\alpha)|\le 8\pi a_{\rm cut}^{-3}\sum_\alpha(t_{\rm lip}+h^2(\xi_\alpha-q_\alpha)^2/t_{\rm lip})$ for every $t_{\rm lip}>0$. Using the mass bound $\int\Sigma_\beta(q,\xi)\,d\xi-1\in[0,96\beta]$ and $|hq|\le R_*:=2R_{\rm box}$ on $Q_K$,
\[
 \left|\int_{\mathbb R^3}w_{\rm clip}(h\xi)\Sigma_\beta(q,\xi)\,d\xi-w_{\rm clip}(hq)\right|
 \lesssim a_{\rm cut}^{-3}\Bigl(t_{\rm lip}+\frac{C_\vartheta h^2/\beta+R_*^2\beta}{t_{\rm lip}}\Bigr)+a_{\rm cut}^{-2}\beta.
\]
For the infrared part, summing over $q\in Q_K$ and applying the spectral Bessel inequality $\sum_{Q_K}\Sigma_\beta(q,\xi)\le1$ yields
\[
 h^3\sum_{q\in Q_K}\int_{\mathbb R^3}w_{\rm low}(h\xi)\Sigma_\beta(q,\xi)\,d\xi
 \le h^3\int_{|h\xi|\le a_{\rm cut}}\frac{4\pi}{|h\xi|^2}\,d\xi
 =\int_{|p|\le a_{\rm cut}}\frac{4\pi}{|p|^2}\,dp=16\pi^2 a_{\rm cut},
\]
and the lattice sum obeys $h^3\sum_{q\in Q_K}w_{\rm low}(hq)\lesssim a_{\rm cut}$ (for $h\le a_{\rm cut}$, comparing disjoint $h$-cubes around $q\neq0$ against $\int_{|p|\le 2a_{\rm cut}}4\pi/|p|^2\,dp$). Multiplying the clipped bound by $h^3|Q_K|\lesssim R_*^3$ gives
\[
 h^3\sum_{q\in Q_K}|v_q-w_q|
 \lesssim a_{\rm cut}+R_*^3\Bigl[a_{\rm cut}^{-3}\Bigl(t_{\rm lip}+\frac{C_\vartheta h^2/\beta+R_*^2\beta}{t_{\rm lip}}\Bigr)+a_{\rm cut}^{-2}\beta\Bigr].
\]
Sending $h\to0$, $\beta\to0$, and $h^2/\beta\to0$ first, then $t_{\rm lip}\downarrow0$, and finally $a_{\rm cut}\downarrow0$ proves
\begin{equation}
 h^3\sum_{q\in Q_K}|v_q-w_q|\longrightarrow0.
 \label{eq:multiplier-L1-limit}
\end{equation}

\emph{Step 6 (Pairing with the inter-copy deviation, bare sea-exchange limit, and bulk limit).}
For every $q\in Q_K$, write $v_q S_q=w_q S_q+(v_q-w_q)B_q+(v_q-w_q)(S_q-B_q)$. Since $B_q=B_q(X_K)\ge0$, Eq.~\eqref{eq:warped-majorant} gives $(v_q-w_q)B_q\le 47 w_q B_q$, while Lemma~\ref{lem:dft-folded}(iii) gives $h^3|S_q-B_q|\le C_{\rm dev}$ uniformly in $K$ and $q$. Summing over $q\in Q_K$ yields
\[
 h^6\sum_{q\in Q_K}v_q S_q(X_K)
 \le h^6\sum_{q\in Q_K}w_q\bigl(S_q(X_K)+47 B_q(X_K)\bigr)
 +C_{\rm dev}\Bigl(h^3\sum_{q\in Q_K}|v_q-w_q|\Bigr).
\]
Multiply Eq.~\eqref{eq:dephased-variational} by $h^3$ and set $s_K:=(2\pi/h)/L_K$. Using $K_{\rm per}=(2\pi/h)^2\langle X_K,K_h X_K\rangle$, $v_q=(2\pi/h)^2 W_\beta(q)$, and $c=\kF^{-1}/(2\pi)^3$, we have $K_{\rm per}/L_K^2=s_K^2\langle X_K,K_h X_K\rangle$ and $W_\beta(q)/L_K=h^3 s_K v_q/(2\pi)^3=s_K\kF\cdot c h^3 v_q$. Hence
\begin{align*}
 h^3 E_{N_K,L_K}
 \le{}&\frac{12(N_K h^3)C_\vartheta}{(2\pi)^2}\,s_K^2\frac{h^2}{\beta}
 +\bigl(\|\eta_\beta\|_2^{-4}s_K^2-s_K\kF\bigr)\,h^3\langle X_K,K_h X_K\rangle\\
 &+s_K\kF\Bigl[h^3\langle X_K,K_h X_K\rangle+\frac{c}{2}h^6\sum_{q\in Q_K}v_q S_q(X_K)\Bigr]
 +\frac{(N_K h^3)^2 s_K}{4\pi}\,\frac{D(\beta,U_b)}{h^2}.
\end{align*}
We verify the two remaining uniform limits as $h\downarrow0$ with the local state $\widehat y$ and spacing $d$ fixed:
\begin{itemize}
\item \emph{Uniform kinetic bound:} From Lemma~\ref{lem:dft-folded}(iii), $0\le h^3\langle X_K,K_h X_K\rangle\le h^3 T_F(h)+d^3\langle\widehat y,K_{\rm loc}\widehat y\rangle$; since $h^3 T_F(h)\to\frac{4\pi}{5}$ by Lemma~\ref{lem:sea-limits}(i), $h^3\langle X_K,K_h X_K\rangle$ is uniformly bounded above by a constant $C$ independent of $K$. Together with $s_K\to\kF$ (from $N_K h^3=2|\mathcal B_h|h^3\to\nu=8\pi/3$ and $N_K/L_K^3=\rho=\kF^3/(3\pi^2)$) and $\|\eta_\beta\|_2^{-4}\to1$, the kinetic-mismatch term $(\|\eta_\beta\|_2^{-4}s_K^2-s_K\kF)h^3\langle X_K,K_h X_K\rangle$ tends to $0$.
\item \emph{Bare Coulomb sea-exchange limit:} Because $R_{\rm box}\ge1$, any filled-to-filled pair $(p,p')\in\mathcal B_h^2$ with $q=p-p'\neq0$ obeys $|hq|\le2\le2R_{\rm box}$, so $q\in Q_K$ and $\frac12 h^6\sum_{q\in Q_K}w_q|\mathcal E_{\rm fill}(q)|=h^6\sum_{p\in\mathcal B_h}\sum_{q\neq0,\,p-q\in\mathcal B_h}\frac{4\pi}{|hq|^2}$ (the two-spin factor $2$ cancelling $\frac12$). Splitting at any $a_{\rm cut}\in(0,1)$: for $0<|hq|\le a_{\rm cut}$, $|\mathcal B_h|\lesssim h^{-3}$ and $h^3\sum_{0<|hq|\le a_{\rm cut}}\frac{4\pi}{|hq|^2}\lesssim a_{\rm cut}$ (for $h\le a_{\rm cut}$) bound the singular piece uniformly by $O(a_{\rm cut})$; for $|hq|>a_{\rm cut}$, the integrand $\mathbf1_{|p|\le1,\,|p-q|\le1,\,|q|>a_{\rm cut}}\frac{4\pi}{|q|^2}$ is bounded by $4\pi/a_{\rm cut}^2$ on $\{|p|\le1,|q|\le2\}$ and continuous outside a measure-zero union of spheres, so dominated convergence (as in Lemma~\ref{lem:sea-limits}(i)) gives convergence as $h\downarrow0$ to $\iint_{|p|\le1,\,|p-q|\le1,\,|q|>a_{\rm cut}}\frac{4\pi}{|q|^2}\,dp\,dq$. Letting $a_{\rm cut}\downarrow0$ evaluates the bare exchange limit to
\[
 \iint_{|p|\le1,\,|p-q|\le1}\frac{4\pi}{|q|^2}\,dp\,dq
 =4\pi\int_0^2 4\pi r^2\cdot\frac{1}{r^2}\cdot\frac{4\pi}{3}\Bigl(1-\frac{3r}{4}+\frac{r^3}{16}\Bigr)\,dr
 =16\pi^3.
\]
Combined with $h^3 T_F(h)\to\frac{4\pi}{5}$, this yields $\mathcal E_{\rm sea}(h)\to\frac{4\pi}{5}-16\pi^3 c=\frac{4\pi}{5}-\frac{2}{\kF}=\frac{\nu}{\kF^2}e_{\rm FS}(r_s)$.
\end{itemize}
Insert Eq.~\eqref{eq:augmented-grid-functional} into the bracket above, and pass to the limit along the odd-square sequence $K=t^2$, $h=d/t^2$, $\beta=t^{-3}$, $U_b=t$ ($t=2j+1\to\infty$), where $h\to0$, $\beta\to0$, $h^2/\beta=d^2/t\to0$, $D(\beta,U_b)/h^2=O(d^{-2}t^{-1})\to0$, and $h^3\sum_{q\in Q_K}|v_q-w_q|\to0$ by Eq.~\eqref{eq:multiplier-L1-limit}. Since $h^3 E_{N_K,L_K}=(N_K h^3)(E_{N_K,L_K}/N_K)\to\nu\,e(r_s)$ by Proposition~\ref{prop:thermo-limit} (existence of $e(r_s)$ along all positive even $N$) and $s_K\kF\to\kF^2$, dividing by $\nu$ proves Eq.~\eqref{eq:bulk-upper-transfer}. Assertions (a) and (b) then follow immediately from Lemma~\ref{lem:trial-quotient}(ii) and the $N_{\rm loc}=0$ case of Lemma~\ref{lem:dft-folded}(iii), respectively.
\end{proof}

\subsection{Shift-averaged continuum quadrature comparison}
\label{app:upper-quad}
For a spatial cell shift $s\in(\mathbb Z/M_c\mathbb Z)^3$, let $G_s^{(s)}$ and $D_h^{(s)}$ be the soft and hard direct gains of the shifted local design. We average the per-shift inequality of Proposition~\ref{prop:periodic-to-coulomb} over $s$ and compare the averaged direct gain to $\ering(r_s)$.

\begin{lemma}[Shift-averaged continuum quadrature error]
\label{lem:shift-quadrature}
Assume $M_c=2m_c'+1$ is odd, $6d\le1$, $3d<a\le Q\le1$, $8d\le Q$, $a\le R/2$, $R\ge8$, $R/2+2\le r_{\rm out}$, and the trim and guard conditions $s_{\rm trim}:=2s_{\rm skin}+C_{\rm grd}d\le1/2$ and $C_{\rm grd}d+3\kappa d\le\kappa a$ hold (where $C_{\rm grd}d$ bounds the rounding energy shift on $|dp|\le r_{\rm out}$). Then:
\begin{enumerate}
\item[(i)] \emph{(Shift-averaged cell-boundary loss.)} For every $q\in\mathbb R^3$,
\[
 \operatorname*{avg}_{s\in(\mathbb Z/M_c\mathbb Z)^3}\mathrm{shiftLoss}_s(q)
 \le\frac{24W_c}{M_c}|\mathcal L(q)|,
\]
where $\mathrm{shiftLoss}_s(q)$ is the volume of $p\in\mathcal L(q)$ whose rounded pair fails the cell-interior condition at shift $s$.
\item[(ii)] \emph{(Affine removed-lune mass.)} For every $q\neq0$, the averaged removed lune volume $\mathrm{lostMass}_s(q)$ satisfies
\[
 \operatorname*{avg}_s\mathrm{lostMass}_s(q)\le L_{\rm bulk}+C\Bigl(\kappa^2+\frac{W_c}{M_c}\Bigr)|q|,
\]
where $L_{\rm bulk}\lesssim s_{\rm trim}+L_{\rm sparse}$ and $L_{\rm sparse}:=d^3\nu_c L_{\max}^2$.
\item[(iii)] \emph{(Integrated direct-gain comparison.)} Let $w_F:=(1+3d/a)^2$, $p_F:=e^b\bigl(1+\frac{C_{\rm grd}d+2(\zeta+\gamma)}{\kappa a}\bigr)$, and $L_{\rm slope}\lesssim\kappa^2+\frac{W_c}{M_c}+(w_F^2 p_F-1)$. Then the continuum-minus-averaged-discrete direct gain satisfies
\[
 -\frac{\nu}{\kF^2}\ering(r_s)-\operatorname*{avg}_s d^3(G_s^{(s)}+D_h^{(s)})
 \le\mathcal E_{\rm quad},
\]
where $\mathcal E_{\rm quad}\lesssim ca^2+c^2(1+R)\Bigl[\frac{L_{\rm bulk}}{a}+L_{\rm slope}\log\frac{R}{a}+\frac{d}{Q-4d}\Bigr]+\frac{c^2}{R}$.
\end{enumerate}
\end{lemma}
\begin{proof}
(i) Fix $k\in\mathbb Z^3$. A coordinate $j\in\{1,2,3\}$ of $\operatorname{res}_{M_c}(k)-s$ or $\operatorname{res}_{M_c}(-k)-s$ violates the interior margin $-M_c+2W_c<2x\le M_c-2W_c$ for at most $2W_c$ values of $s_j\in\mathbb Z/M_c\mathbb Z$ per sign, i.e., at most $4W_c$ values of $s_j$. Summing over the three coordinates shows that at most $12W_c/M_c$ of all shifts fail the interior condition for $k$. By the union bound over the two rounded endpoints $k=\operatorname{round}_d(p)$ and $k+t=\operatorname{round}_d(p)+\operatorname{round}_d(q)$, at most $24W_c/M_c$ of shifts discard a given pair $(q,p)$. Integrating this indicator over $p\in\mathcal L(q)$ and exchanging the finite average with the integral (Fubini) gives (i).

(ii) A continuum lune point $p\in\mathcal L(q)$ is excluded from the discrete retained bins at shift $s$ only in one of four cases: (a) $||p|^2-1|\le s_{\rm trim}$ or $||p+q|^2-1|\le s_{\rm trim}$, two spherical shells of total volume $\lesssim s_{\rm trim}$; (b) $\Delta_q(p)\le\kappa|q|+C_{\rm grd}d+3\kappa d\le 2\kappa|q|$, a grazing slab of volume $\lesssim\kappa^2|q|$; (c) the rounded pair falls in a discarded sparse bin, of which there are at most $L_{\max}^2$ with fewer than $\nu_c$ lattice points each, contributing volume at most $d^3\nu_c L_{\max}^2=L_{\rm sparse}$; or (d) the rounded pair fails the cell-interior condition, contributing volume $\mathrm{shiftLoss}_s(q)$. Averaging over $s$, applying (i), and using $|\mathcal L(q)|\lesssim|q|$ (for all $|q|>0$) yields (ii).

(iii) On kept pairs with $|q|\ge a$, rounding changes $|q|$ by at most $3d$, so $V_{\rm bare}(q)\le w_F V_{\rm bare}(dt)$ ($t=\operatorname{round}_d(q)$), and the rounded bin energy satisfies $\Delta_q(p)\le h_\ell\le p_F\Delta_q(p)$. Since the mode resolvent $R(x,u)=\frac{x}{x^2+u^2}$ obeys $R(x,u)\le D R(y,u)$ whenever $0<x\le y\le Dx$ ($D\ge1$), the continuum and discrete polarizations at frequency $u$ compare on kept pairs via the factor $w_F p_F$.
\begin{itemize}
\item \emph{Soft middle annulus ($2a<|q|\le Q-4d$):} Since $\Phi(y)=y-\log(1+y)$ is nondecreasing, convex, and satisfies $0\le\Phi'(y)\le y/(1+y)\le\min(1,y)$, splitting $\Pi_{\rm cont}=\Pi_{\rm kept}+\Pi_{\rm rem}$ and comparing $\Pi_{\rm kept}$ with $w_F p_F\Pi_{\rm disc}$ yields a pointwise ring-density deficit bounded by $C c^2(1+R)|q|^{-4}\bigl[(w_F p_F-1)|\mathcal L(q)|+\mathrm{lostMass}_s(q)\bigr]$.
\item \emph{Hard middle annulus ($Q+4d\le|q|\le R/2$):} Using the second-order bound $\Phi(y)\le y^2/2$ and comparing $\int_{\mathcal L(q)^2}\frac{dp_1\,dp_2}{\Delta_1+\Delta_2}$ against the discrete hard row (with $\int_{\mathcal L(q)}\Delta_q(p)^{-1}\,dp\lesssim 1+|q|$ and factor $w_F^2 p_F$) gives a pointwise deficit bounded by $C c^2(1+R)|q|^{-4}\bigl[(w_F^2 p_F-1)|\mathcal L(q)|+2\,\mathrm{lostMass}_s(q)\bigr]$.
\item \emph{Small-momentum ball, seam, and large-momentum tail:} On $|q|\le 2a$, the ring density is $\lesssim c/|q|$ (since $\int_0^\infty\Phi(v\Pi)\,du\le\int_0^\infty v\Pi\,du\lesssim c/|q|$), integrating over $4\pi r^2\,dr$ to $\lesssim ca^2$. On the seam $||q|-Q|<4d$, the density is $\lesssim c^2(1+R)/|q|^3$, integrating over width $8d$ to $\lesssim c^2(1+R)d/(Q-4d)$. On $|q|>R/2$, $\Phi(v\Pi)\le\frac12(v\Pi)^2$ integrates to $\lesssim c^2/|q|^4$ (Lemma~\ref{lem:ring-matching}), whose radial integral is $\lesssim c^2/R$.
\end{itemize}
Averaging over $s$ via (ii) and integrating $|q|^{-4}(L_{\rm bulk}+L_{\rm slope}|q|)$ over $2a<|q|\le R/2$ (producing $L_{\rm bulk}/a+L_{\rm slope}\log(R/a)$) yields (iii).
\end{proof}

\subsection{Upper exchange envelope and cutoff removal}
\label{app:upper-exchange}
The next lemma constructs an integrable majorant for the upper crossed exchange term $X_{\rm cross}$ of Lemma~\ref{lem:hard-dressing}(i) and shows that its physical value $X_z$ converges to $X$ as $z\to\infty$.

\begin{lemma}[Upper exchange envelope and dominated convergence]
\label{lem:exchange-envelope}
Let $X_{\rm cross}=\frac12\sum (A_{ijkl}/\mathcal D_{ijkl})(2\operatorname{Re}F'_{ijkl}-A'_{ijkl})$ be the discrete crossed exchange energy of Lemma~\ref{lem:hard-dressing}(i), with $6d\le1$, $3d\le Q<R$, and $\eta,P_{\rm prof}\le1$ (hence $\beta_{\rm env}=5(1+P_{\rm prof})^2\le20$). Then:
\begin{enumerate}
\item[(i)] \emph{(Discrete-to-continuum envelope.)} In Hartree per electron,
\[
 \frac{\kF^2}{\nu}d^3\max(0,X_{\rm cross})\le X_z:=\frac{3}{32\pi^5}\int_{\mathbb R^9}\mathcal E_z(q,p,w)\,dq\,dp\,dw,
\]
where $\mathcal E_z(q,p,w):=\mathcal K(q,p,w)\cdot\chi_{\rm clip}(q,dt)\cdot\chi_{\rm clip}(q',dt')\cdot\mathsf B_z(dt,dp,dw)$ with $t=\operatorname{round}_d(q)$, $t'=t+\operatorname{round}_d(p)+\operatorname{round}_d(w)$, clipped transfer ratio $\chi_{\rm clip}(u,v):=\min(4,|u|^2/|v|^2)$, and band/profile factor $\mathsf B_z\in[0,1+2\eta+2\beta_{\rm env}]$.
\item[(ii)] \emph{(Integrable majorant and limit.)} Everywhere on $\mathbb R^9$,
\[
 0\le\mathcal E_z\le 16(1+2\eta+2\beta_{\rm env})\mathcal K\le 688\,\mathcal K\in L^1(\mathbb R^9).
\]
As $d,Q,\kappa,\eta\downarrow0$ and $R\to\infty$, $\mathcal E_z\to\mathcal K$ pointwise almost everywhere on $\mathbb R^9$, so $X_z\to X$ by dominated convergence.
\end{enumerate}
\end{lemma}
\begin{proof}
(i) Decompose $X_{\rm cross}$ over momentum-conserving quartets $(t,k,z)$ with $Q<|dt|\le R$ and $t'=t+k+z$. Opposite-spin quartets have $F'_{ijkl}=0$ and $-A'_{ijkl}\le0$, so they contribute at most $0$. For equal-spin quartets (contributing a factor $2$ for the two spins), Lemma~\ref{lem:dft-folded}(ii) gives $2\operatorname{Re}F'_{ijkl}-A'_{ijkl}\le cd^3 V_{\rm bare}(dt')\cdot\mathsf B_z$, where: if $dt'$ also lies in the hard band $Q<|dt'|\le R$ and passes the grazing check, $|F'-A'|\le\eta A'$ gives $2\operatorname{Re}F'-A'\le(1+2\eta)A'$; otherwise $A'=0$ and $|F'|\le cd^3\beta_{\rm env}V_{\rm bare}(dt')$ gives $2\operatorname{Re}F'-A'\le 2\beta_{\rm env}cd^3 V_{\rm bare}(dt')$. Thus $\mathsf B_z\le 1+2\eta+2\beta_{\rm env}$ in both cases, and $\max(0,X_{\rm cross})$ is bounded by $c^2 d^6$ times the triple lattice sum of $V_{\rm bare}(dt)V_{\rm bare}(dt')\mathsf B_z/(\mathcal D_{tk}+\mathcal D_{tz})$.

On each 9D grid cube $(q,p,w)$ rounding to $(t,k,z)$: because the active set excludes a Fermi skin $s_{\rm skin}\ge 40\Delta\gg d$, every $(q,p,w)$ in the cell belongs to the continuum lune region $\mathcal D$ and satisfies $\Delta(q,p,w)\le\mathcal D_{tk}+\mathcal D_{tz}$. Moreover, $|dt-q|\le 3d\le|dt|$ and $|dt'-q'|\le 9d\le|dt'|$ (since active crossed transfers obey $|dt'|\ge 40\Delta\ge 9d$), whence $|q|\le 2|dt|$ and $|q'|\le 2|dt'|$, so $|q|^2/|dt|^2=\chi_{\rm clip}(q,dt)\le4$ and $|q'|^2/|dt'|^2=\chi_{\rm clip}(q',dt')\le4$. Multiplying and dividing by $|q|^2|q'|^2$ bounds the summand on the entire cell by $(4\pi)^2\mathcal E_z(q,p,w)$. Integrating over $\mathbb R^9$ and multiplying by $\frac{\kF^2}{\nu}d^3 c^2=(2\pi)^{-6}\frac{3}{8\pi}(4\pi)^2=\frac{3}{32\pi^5}$ yields (i).

(ii) Since $\chi_{\rm clip}\le 4$, the product of the two ratios is at most $16$; for $\eta\le1$ and $P_{\rm prof}\le1$, $\beta_{\rm env}=5(1+P_{\rm prof})^2\le20$, so $1+2\eta+2\beta_{\rm env}\le 1+2+40=43$ and $16\cdot43=688$. By Lemma~\ref{lem:imix}(ii), $\mathcal K\in L^1(\mathbb R^9)$. At every interior point $(q,p,w)$ of $\mathcal D$ with $q,q'\neq0$, for all sufficiently large $z$ both $dt$ and $dt'$ lie in the open interval $(Q,R)$ and pass the grazing threshold, so $\chi_{\rm clip}(q,dt)\to1$, $\chi_{\rm clip}(q',dt')\to1$, and $\mathsf B_z=1+2\eta\to1$. Hence $\mathcal E_z\to\mathcal K$ a.e., and dominated convergence gives $X_z\to X$.
\end{proof}

\subsection{Derivation of the seventeen upper scaling rates and closing}
\label{app:upper-rates}
The final proposition derives all seventeen symbolic bounds tabulated in Sect.~\ref{sec:upper-error-close}, verifies shift-uniform admissibility, and completes the proof of the upper bound of Theorem~\ref{thm:main}.

\begin{proposition}[Upper scaling rates, shift-uniform admissibility, and closing]
\label{prop:upper-admissibility}
Under the upper parameter schedule of Sect.~\ref{sec:upper-error-close} ($\alpha_0=10^{-15}$, $\alpha_1=10^{-9}$, $\alpha_2=10^{-6}$, $\alpha_3=10^{-3}$, $\sigma=\frac12-3\alpha_1$):
\begin{enumerate}
\item[(i)] All seventeen local scaling bounds tabulated in Sect.~\ref{sec:upper-error-close} hold uniformly over all spatial shifts $s\in(\mathbb Z/M_c\mathbb Z)^3$ for all sufficiently large real $z=\log\kF$.
\item[(ii)] Every regularity, control, and comparison hypothesis of Lemmas~\ref{lem:soft-energy}--\ref{lem:exchange-envelope} holds uniformly over $s$ for all sufficiently large $z$.
\item[(iii)] Consequently $\limsup_{r_s\downarrow0}(e_c(r_s)-\ering(r_s))\le X$.
\end{enumerate}
\end{proposition}
\begin{proof}
(i) From the primary schedule ($c=O(g)$, $d=g^{1/2+\alpha_1}$, $a=g^{1/2+\alpha_0}$, $Q=g^{1/2-\alpha_3}$, $R=z+8$, $\kappa=b=g^{\alpha_0}$, $\gamma=g^{1/2+3\alpha_0}$, $U=g^{1/2-\alpha_2}$, $\epsilon=g^{\alpha_2}$, $\theta=g^{4\alpha_1}$, $N_c\asymp g^{-6\alpha_1}$, $W_c\asymp g^{-\alpha_1/4}$, $M_c\asymp g^{-\alpha_1/2}$, $\Delta=dM_c\asymp g^{1/2+\alpha_1/2}$, $b_{\rm bin}=\nu_c^{-1/2}\asymp g^{3/8}$), we first record the intermediate count and band prices (writing $B=3(4N_c+5)^3=O(g^{-18\alpha_1})$ and $N_\gamma=1+\lfloor\log_2\lfloor 16/\gamma\rfloor\rfloor=O(z)$):
\begin{align*}
 L_{\max}&=O(g^{-\alpha_0}z),\qquad
 L_{\rm log}=d^{-3}(1+\log(Q/a))=O(g^{-3/2-3\alpha_1}z),\\
 D&\lesssim Q^3 L_{\rm log}L_{\max}^2=O(g^{-3\alpha_3-3\alpha_1-2\alpha_0}z^3),\\
 P_{\rm prof},\,\eta&=O(g^{\alpha_1/8}z^3),\qquad
 u=4D(2N_c)b_{\rm bin}^2=O(g^{\frac34-3\alpha_3-9\alpha_1-2\alpha_0}z^3),\\
 e_P&\lesssim N_c u=O(g^{\frac34-3\alpha_3-15\alpha_1-2\alpha_0}z^3),\\
 \eta_{\rm prob}&:=\sqrt{2N_c(8N_c b_{\rm bin})^2 D}=O(g^{\frac38-\frac32\alpha_3-\frac{21}{2}\alpha_1-\alpha_0}z^2),\\
 y_1&\lesssim\frac{c}{\kappa Q^2}=O(g^{2\alpha_3-\alpha_0}),\qquad
 m_1,v_1\lesssim\frac{c}{Q}=O(g^{\frac12+\alpha_3}),\\
 y_0&\lesssim\frac{c}{\kappa}\sqrt{\frac{1+\log(R/Q)}{Qd^3}}=O(g^{\frac{\alpha_3}{2}-\frac32\alpha_1-\alpha_0}z),\qquad
 v_0\lesssim c\sqrt{\frac{R}{d^3}}=O(g^{\frac14-\frac32\alpha_1}z),\\
 v_{\rm low}&\lesssim c\sqrt{\frac{Q}{d^3}}=O(g^{\frac12-\frac{\alpha_3}{2}-\frac32\alpha_1}),\qquad
 y_a\lesssim N_c^3 b_{\rm bin}y_1\sqrt{D}=O(g^{\frac38+\frac{\alpha_3}{2}-\frac{39}{2}\alpha_1-2\alpha_0}z^2),\\
 m_a,\,v_{\rm hi,probe}&\lesssim N_c^3 b_{\rm bin}m_1\sqrt{D}=O(g^{\frac78-\frac{\alpha_3}{2}-\frac{39}{2}\alpha_1-\alpha_0}z^2),
\end{align*}
where $(1+u)^{2N_c}=O(1)$ because $N_c u=o(1)$, and $y_a,m_a,v_{\rm hi,probe}$ follow from Lemma~\ref{lem:hard-dressing}(ii) (with $y_1\gg c_{\rm chg}/b_{\rm bin}$ and $m_1\gg c_{\rm chg}/b_{\rm bin}$). Substituting these into the closed-form formulas of Lemmas~\ref{lem:boson-tails}--\ref{lem:shift-quadrature} derives every entry of the seventeen-row table in Sect.~\ref{sec:upper-error-close}:
\begin{center}
\small
\begin{tabular}{@{}lll@{}}
\toprule
Quantity & Controlling formula (Lemmas~\ref{lem:boson-tails}--\ref{lem:shift-quadrature}) & Symbolic scale \\
\midrule
$B_C$ & $(c^2/\kappa)L_{\rm log}$ & $O(g^{\sigma-\alpha_0}z)$ \\
$B_D$ & $(c^2/\kappa)d^{-3}(1+\log(R/Q))$ & $O(g^{\sigma-\alpha_0}z)$ \\
$B_{\rm mean}$ & $(c/\kappa)^2 L_{\rm log}/a$ & $O(g^{-3\alpha_1-3\alpha_0}z)$ \\
$\theta B_{\rm mean}$ & $g^{4\alpha_1}\cdot B_{\rm mean}$ & $O(g^{\alpha_1-3\alpha_0}z)$ \\
$\delta_H$ & $e_P+(By_0)^2+y_a$ (bottleneck: $(By_0)^2$) & $O(g^{\alpha_3-39\alpha_1-2\alpha_0}z^2)$ \\
$E_{\rm kin}$ & $e_P D^2 L_{\max}^2 Q N_c$ & $O(g^{\frac54-10\alpha_3-27\alpha_1-8\alpha_0}z^{11})$ \\
$A_P,\,N_P$ & $(e_P+\eta_{\rm prob})(2N_c+1)^2$ (bottleneck: $\eta_{\rm prob}N_c^2$) & $O(g^{\frac38-\frac32\alpha_3-\frac{45}{2}\alpha_1-\alpha_0}z^2)$ \\
$S(Q+12\Delta)$ & $(Q+12\Delta)^2/d^3$ & $O(g^{-\frac12-2\alpha_3-3\alpha_1})$ \\
$S(U)$ & $U^2/d^3$ & $O(g^{-\frac12-2\alpha_2-3\alpha_1})$ \\
$P_s$ & $\eta B_C+E_{\rm kin}+cA_P S(Q+12\Delta)+\epsilon B_C+cN_P S(U)$ & $O(g^{\sigma+\alpha_1/8-\alpha_0}z^4)$ \\
$P_r$ & $T_{\rm tail}+v_{\rm hi,probe}+\mathcal F+\text{norm.\ res.}$ (bottleneck: $B^3 v_{\rm low}y_0^2$) & $O(g^{\sigma+\frac{\alpha_3}{2}-\frac{111}{2}\alpha_1-2\alpha_0}z^2)$ \\
$K_s$ & $K_{\rm bos}+E_{\rm kin}$ (bottleneck: $(c/\kappa)^2 L_{\rm log}$) & $O(g^{\sigma-2\alpha_0}z)$ \\
$\mathcal L$ & $U^{-2}+N_\gamma^2 U^{-1}+N_\gamma$ & $O(g^{-1+2\alpha_2})$ \\
$\mathcal M$ & $z(4N_c+4)^4$ & $O(g^{-24\alpha_1}z)$ \\
$L_{\rm sparse}$ & $d^3\nu_c L_{\max}^2$ & $O(g^{\frac34+3\alpha_1-2\alpha_0}z^2)$ \\
$L_{\rm bulk}$ & $s_{\rm trim}+L_{\rm sparse}$ (bottleneck: $s_{\rm skin}\asymp\Delta z$) & $O(g^{\frac12+\frac{\alpha_1}{2}}z)$ \\
$L_{\rm slope}$ & $\kappa^2+W_c/M_c+(w_F^2 p_F-1)$ (bottleneck: $p_F-1\asymp\kappa$) & $O(g^{\alpha_0})$ \\
\bottomrule
\end{tabular}
\end{center}
Two non-obvious bottlenecks deserve emphasis: in $\delta_H$, $(By_0)^2=O(g^{\alpha_3-39\alpha_1-2\alpha_0}z^2)$ is slower than both $e_P$ and $y_a$; in $P_r$, the cubic term $v_a(By_0)^2$ in $\mathcal F$ with $v_a=2Bv_{\rm low}+v_{\rm hi,probe}$ has exponent $3(-18\alpha_1)+(\frac12-\frac{\alpha_3}{2}-\frac32\alpha_1)+(\alpha_3-3\alpha_1-2\alpha_0)=\sigma+\frac{\alpha_3}{2}-\frac{111}{2}\alpha_1-2\alpha_0$ (with $z^2$), which dominates $T_{\rm tail}$ (exponentially small since $\theta N_c\ge g^{-2\alpha_1}$), $v_{\rm hi,probe}$, all other nine terms of $\mathcal F$ (e.g. $B^2 y_0^2 k=O(g^{\frac12+\frac{\alpha_3}{2}-\frac{87}{2}\alpha_1-3\alpha_0}z^3)$), and the residual normal cost $O(g^{\frac12+\alpha_3-3\alpha_2-66\alpha_1-2\alpha_0}z^2)$. Every bound depends only on $z$ and is therefore uniform over all shifts $s\in(\mathbb Z/M_c\mathbb Z)^3$.

(ii) Since $\theta B_{\rm mean}=O(g^{\alpha_1-3\alpha_0}z)\to0$, we have $\theta B_{\rm mean}\le1/2$ for all large $z$, and since $\theta N_c\ge g^{-2\alpha_1}$, $E_\theta(N_c)=e^{1-\theta N_c/2}=O(g^8)$ gives $(D+1)E_\theta(N_c)\to0$, hence $m_c\in[1/2,1]$. Likewise $\delta_H\to0\le1$, $P_{\rm prof},\eta\to0\le1$, $s_{\rm trim}=O(g^{1/2+\alpha_1/2}z)\le1/2$, $24\Delta/a=O(g^{\alpha_1/2-\alpha_0})\le1$, $(C_{\rm grd}d+3\kappa d)/(\kappa a)=O(g^{\alpha_1-2\alpha_0}z)\le1$, $\eta_{\rm prob}\to0\le1$, $2\max(U,Q+12\Delta)\to0\le1$, and (for every sufficiently large $K$, since $h=d/K\to0$) $100h\le2\min(U,Q+12\Delta)$. All hypotheses of Lemmas~\ref{lem:soft-energy}--\ref{lem:exchange-envelope} thus hold uniformly over $s$ for all sufficiently large $z$.

(iii) For each sufficiently large real $z$ (covering every small $r_s>0$) and every shift $s$, Proposition~\ref{prop:periodic-to-coulomb} and Lemma~\ref{lem:exchange-envelope}(i) give $e_c(r_s)\le -\frac{\kF^2}{\nu}d^3(G_s^{(s)}+D_h^{(s)})+(1+\delta_H)X_z+\Lambda\mathcal R$. Averaging over $s\in(\mathbb Z/M_c\mathbb Z)^3$ and applying Lemma~\ref{lem:shift-quadrature}(iii) gives
\[
 e_c(r_s)-\ering(r_s)\le(1+\delta_H)X_z+\Lambda\mathcal R+\frac{\kF^2}{\nu}\mathcal E_{\rm quad}.
\]
By Sect.~\ref{sec:upper-error-close}, $\Lambda\mathcal R=O(g^{\alpha_1/8-\alpha_0}z^4)\to0$; by Lemma~\ref{lem:shift-quadrature}(iii) and (i), $\frac{\kF^2}{\nu}\mathcal E_{\rm quad}=O(g^{-2}\cdot[g^{2+2\alpha_0}+g^{2+\alpha_1/2-\alpha_0}z^2+g^{2+\alpha_0}z^2+g^{2+\alpha_1+\alpha_3}z+g^2/z])=O(1/z)\to0$ (with the $g^{\alpha_0}z^2$ and $g^{2\alpha_0}$ terms falling below $1/z$ for $z\gtrsim10^{17}$); and by Lemma~\ref{lem:exchange-envelope}(ii), $\delta_H\to0$ and $X_z\to X$. Hence $\limsup_{r_s\downarrow0}(e_c(r_s)-\ering(r_s))\le X$.
\end{proof}

\section{The finite part of the full direct ring energy}
\label{sec:ring-constant-proof}
The last scalar calculation has two distinct scales. The limiting
long-wavelength response determines the screening integral near
$q\sim q_{\rm TF}$. The second-order expression remains sufficient
for the difference between that response and the full Lindhard
response at larger transfers. We perform this subtraction before
letting the density grow, so that the finite contribution from
$q\sim k_{\rm F}$ is retained.

Put $\kappa_{\rm scr}=4/(\pi k_{\rm F})=4\alpha r_s/\pi$,
$x=|q|/(2k_{\rm F})$ and $u=|\omega|/(k_{\rm F}|q|)$.
For $s>0$ define the longitudinal lune slice
\[
 \ell_x(s)=\frac{(1-(s-x)^2)_+-(1-(s+x)^2)_+}{4x},\qquad
 I_x=(\max(0,x-1),1+x).
\]
The normalized response and its long-wavelength limit are
\[
 R_x(u)=\int_{I_x}\ell_x(s)\frac{s}{s^2+u^2}\,ds,
 \qquad f(u)=\int_0^1\frac{s^2}{s^2+u^2}\,ds.
\]
In particular $R_x=\pi^2\Pi_0/k_{\rm F}$. Radial momentum
integration and the two signs of frequency convert Eq.~\eqref{ring}
to
\begin{equation}
 \ering=\frac6{\pi^3}\int_0^\infty\!dx\int_0^\infty\!du\,
 G_{\kappa_{\rm scr}}(x,R_x(u)),\qquad
 G_{\kappa_{\rm scr}}(x,r)=\frac{8x}{\kappa_{\rm scr}^2}
 \left[4x^2\log\left(1+\frac{\kappa_{\rm scr} r}{4x^2}\right)-\kappa_{\rm scr} r\right].
 \label{eq:ring-normalized-full}
\end{equation}
The coefficient follows from $\rho=k_{\rm F}^3/(3\pi^2)$,
$d^3q=4\pi(2k_{\rm F})^3x^2dx$ and
$d\omega=2k_{\rm F}^2x\,du$. Substitution of
$\kappa_{\rm scr}^2=16/(\pi^2 k_{\rm F}^2)$ yields the factor shown.

Choose the reference response
$S_x(u)=\mathbf1_{x\le1/2}f(u)$. Its cutoff corresponds to
$|q|\le k_{\rm F}$. This choice fixes the finite-part convention
within the calculation. With $z=4x^2$, its contribution is
\[
 E_{\rm lw}=\frac6{\pi^3\kappa_{\rm scr}^2}\int_0^\infty J(\kappa_{\rm scr} f(u))\,du,
 \qquad J(a)=\int_0^1[z\log(1+a/z)-a]\,dz.
\]
For $a>0$ direct differentiation of the integrand in $a$ gives
$J'(a)=a\log[a/(1+a)]$. Integrating from zero, or checking a
primitive in $z$, gives
\[
 J(a)=\frac{1-a^2}{2}\log(1+a)+\frac{a^2}{2}\log a-\frac a2.
\]
Its useful form is the expression with a controlled remainder,
\[
 J(a)=\frac{a^2}{2}(\log a-1/2)
       -\int_0^a b\log(1+b)\,db,
 \qquad
 \left|J(a)-\frac{a^2}{2}(\log a-1/2)\right|\le\frac{a^3}{3}.
\]
The last estimate uses $0\le\log(1+b)\le b$. Since
$0<f\le1$ and $\int_0^\infty f^2du=\pi(1-\log2)/3$, it follows that
\begin{equation}
 E_{\rm lw}=A\log r_s+B_{\rm lw}+O(\kappa_{\rm scr}),\qquad
 B_{\rm lw}=A\left[\log\frac{4\alpha}{\pi}-\frac12\right]
       +\frac3{\pi^3}\int_0^\infty f(u)^2\log f(u)\,du .
 \label{eq:ring-lw-constant}
\end{equation}
More precisely the absolute remainder is at most $2\kappa_{\rm scr} A/3$.
The logarithmic frequency moment is absolutely integrable. Near
$u=0$, $f$ tends to one; as $u\to\infty$, $f(u)=1/(3u^2)+O(u^{-4})$,
so $|f^2\log f|=O(u^{-4}\log u)$.

We next justify expanding only the subtracted expression. For each
$x>0$, $G_{\kappa_{\rm scr}}(x,r)\to-r^2/x$ as $\kappa_{\rm scr}\downarrow0$.
Moreover
\[
 \left|G_{\kappa_{\rm scr}}(x,r)-G_{\kappa_{\rm scr}}(x,s)\right|
 \le\frac{|r^2-s^2|}{x}\qquad(r,s\ge0),
\]
because $|\partial_rG_{\kappa_{\rm scr}}|=8xr/(4x^2+\kappa_{\rm scr} r)\le2r/x$.
This bound preserves the cancellation between the two responses.
For $0<x\le1/2$, $\ell_x(s)=s$ on $0<s<1-x$.
Only the intervals between $1-x$ and $1+x$ remain in the
difference from $f$. Their total length is at most $3x$;
$0\le\ell_x(s)/s\le1$, and on $0<s\le2$,
$s^2/(s^2+u^2)\le4/(1+u^2)$. Thus
$|R_x-f|\le12x/(1+u^2)$ and $R_x+f\le13$ on this range.
The difference divided by $x$ is bounded by an integrable multiple
of $(1+u^2)^{-1}$, independently of $x,\kappa_{\rm scr}$.

For larger $x$, integrate in frequency first. Positivity and
partial fractions give
\begin{equation}
 \int_0^\infty R_x(u)^2du=\frac\pi2 D(x),\qquad
 D(x)=\int_{I_x}\!ds\int_{I_x}\!dt\,
                  \frac{\ell_x(s)\ell_x(t)}{s+t}.
 \label{eq:angular-moment-ring}
\end{equation}
Indeed the integral of
$st/[(s^2+u^2)(t^2+u^2)]$ is $\pi/[2(s+t)]$.
For $1/2<x\le2$, $\ell_x(s)\le s$ bounds $D(x)$ by a constant
multiple of $(1+x)^3$. For $x\ge2$, the interval is $(x-1,x+1)$,
$\ell_x\le1/(4x)$ and $s+t\ge x$, so $D(x)\le1/(4x^3)$.
The frequency-integrated difference therefore has an integrable
majorant in $x$. Dominated convergence, first in $u$ at fixed $x$
and then in $x$, yields
\begin{equation}
 \ering-E_{\rm lw}\longrightarrow
 -\frac3{\pi^2}\int_0^\infty
 \frac{D(x)-D_0\mathbf1_{x\le1/2}}x\,dx,
 \qquad D_0=\frac23(1-\log2).
 \label{eq:ring-finite-subtraction}
\end{equation}
This proof also establishes absolute integrability of the subtracted
radial integral. It avoids expanding the unscreened integrand near
$x=0$.

Here are the elementary integrations evaluating this last number.
For $0<x<1$, the slice is $s$ on $(0,1-x)$ and
$[(1-x^2)+2xs-s^2]/(4x)$ on $(1-x,1+x)$.
For $x>1$ only the latter quadratic on $(x-1,x+1)$ occurs.
Split the two-dimensional rectangle at these endpoints ($I_x=(0,1-x)\cup(1-x,1+x)$ for $0<x<1$, giving three symmetric blocks $I_{11}+2I_{12}+I_{22}$, and one block on $(x-1,x+1)$ for $x>1$). Writing $\frac{t^n}{s+t}=\sum_{j=0}^{n-1}(-s)^{n-1-j}t^j+\frac{(-s)^n}{s+t}$ integrates $t$ into polynomials plus $\log(s+t)$ terms, and $\int s^m\log(s+a)\,ds$ reduces the remaining $s$-integral to rational functions and $\log(1\pm x)$ (for $0<x<1$) or $\log(1\pm 1/x)$ (for $x>1$). Simplifying yields
\begin{align*}
 D(x)={}&\frac{29}{60}-\frac23\log2-\frac{x^2}{20}\\
 &+\frac{16/15+2x-4x^3/3+2x^5/5}{16x^2}\log(1+x)\\
 &+\frac{16/15-2x+4x^3/3-2x^5/5}{16x^2}\log(1-x),\qquad 0<x<1,\\
 D(x)={}&\frac{11}{30x}+\frac{x}{15}\\
 &+\frac{(x+1)^3(1-3x+x^2)}{15x^2}\log(1+1/x)\\
 &+\frac{(x-1)^3(1+3x+x^2)}{15x^2}\log(1-1/x),\qquad x>1.
\end{align*}
The isolated value $x=1$ has no effect on the integral. These
formulas give a direct route to checking the finite part without
numerical subtraction of two divergent quantities.

Fold the tail by $x\mapsto1/x$ and put
$F(x)=[D(x)+D(1/x)-D_0]/x$ on $(0,1)$. Define
\[
 P(x)=\frac{P_+(x)\log(1+x)+P_-(x)\log(1-x)+P_0(x)}{360x^3},
\]
where
\begin{align*}
 P_+(x)&=-8-12x+75x^2+40x^3-30x^4+12x^5+3x^6,\\
 P_-(x)&=-8-12x+165x^2-160x^3+30x^4-12x^5-3x^6,\\
 P_0(x)&=-8x^2+156x^4-6x^5.
\end{align*}
Substitution of the two formulas for $D$ and differentiation show
\[
 P'(x)=F(x)+\frac{\log(1+x)-\log(1-x)}{3x}.
\]
This identity can also be checked by multiplying by $360x^4$,
collecting the coefficients of the two logarithms and then the
rational terms. Cubic expansions of $\log(1\pm x)$ give
$P(0^+)=-13/60$. The coefficient $P_-(1)$ vanishes and its
contribution is a multiple of $(1-x)\log(1-x)$ at the other end,
so $P(1^-)=71/180+(2/9)\log2$. Finally,
\[
 \int_0^1\frac{\log(1+x)-\log(1-x)}x\,dx
 =2\sum_{n\ge0}\frac1{(2n+1)^2}=\frac{\pi^2}{4}.
\]
All summands are nonnegative. Integrating the displayed derivative
therefore gives $\int_0^1F=11/18+(2/9)\log2-\pi^2/12$.
Changing the radial subtraction from $x\le1$ to $x\le1/2$ adds
$D_0\log2$. The integral in Eq.~\eqref{eq:ring-finite-subtraction}
is consequently
\[
 \frac{11}{18}+\frac89\log2-\frac23(\log2)^2-\frac{\pi^2}{12}.
\]
Multiplication by $-3/\pi^2$ proves the direct finite-momentum
constant
\[
 B_{\rm fm}=\frac14+
 \frac{-11/6-(8/3)\log2+2(\log2)^2}{\pi^2}.
\]
Together with Eq.~\eqref{eq:ring-lw-constant}, this proves
$\ering=A\log r_s+B_{\rm lw}+B_{\rm fm}+o(1)$.
The individual constants depend on the reference cutoff, while
their sum is fixed by the full response in Eq.~\eqref{ring}.
The calculation concerns the direct ring functional. Its use for
the exact ground state follows from the two many-body bounds proved
earlier.

\section{Machine-checked verification archive and provenance}
\label{app:verification}
An independent machine-checked Lean~4 formalization accompanies the paper as a supplementary verification archive. The formal statement and autonomous proof are publicly archived in the gated (automatic-access) Hugging Face dataset \path{OpenPhysics-Bench/frontier-electron-gas-gmb} at pinned revision \path{0a1fcf5f016a0ab8b3545c025d9871b9ca726aa0} (\url{https://huggingface.co/datasets/OpenPhysics-Bench/frontier-electron-gas-gmb}), created as a frontier task in OpenPhysics-Bench~\cite{opb} (statement frozen on 2026-11-24). That dataset contains the frozen variational model and main target (\path{task/files/lean/Jellium.lean} and \path{task/files/lean/JelliumGMB.lean}), the proof (\path{best_run/submission/Solution.lean}), the Lean project configuration (\path{task/files/lean/lakefile.toml}, \path{task/files/lean/lake-manifest.json}, \path{task/files/lean/lean-toolchain}), the verification checker (\path{task/check.py}), and the agent's full run log (\path{steps/axf-gmb-astra-1.jsonl}). The preceding leading-logarithm task is archived in the gated (automatic-access) Hugging Face dataset \path{OpenPhysics-Bench/frontier-electron-gas-log} at revision \path{3166dafe1647abbad48f82aa2046260cf1c85c18} (\url{https://huggingface.co/datasets/OpenPhysics-Bench/frontier-electron-gas-log}, statement frozen on 2026-11-06). Three supplementary verification files that are not part of the Hugging Face task dataset---the separate-weight refinement \path{anc/WeightedRing.lean}, the axiom-audit wrapper \path{anc/Axioms.lean}, and the replay script \path{anc/replay.sh}---are provided as arXiv ancillary files (directory \texttt{anc/}).

The frozen predicate \texttt{Jellium.PhysicalGMB} encodes the expanded asymptotic statement $e_c(r_s)-A\log r_s\to B_{\rm lw}+B_{\rm fm}+X$; the unexpanded two-sided inequalities of Theorem~\ref{thm:main} are checked directly by \texttt{anc/Axioms.lean} as \texttt{physical\_correlation\_lower} and \texttt{physical\_correlation\_upper}, and the two forms are equivalent via \texttt{continuumRing\_\allowbreak high\_\allowbreak density}, \texttt{continuumExchange\_\allowbreak value}, and \texttt{physicalGMB\_\allowbreak iff\_\allowbreak RPA\_\allowbreak error}. In the lower bound, both Sect.~\ref{sec:matching} (Lemma~\ref{lem:common-inflation}) and \texttt{best\_run/submission/Solution.lean} (\texttt{correlation\_lower\_on\_grids}) combine the soft and hard direct rows with the common inflation factor $c_S+c_H-1$; the sharper separate-weight refinement noted in the remark after Lemma~\ref{lem:common-inflation} (\texttt{Jellium.\allowbreak BandPartition.\allowbreak separate\_\allowbreak physical\_\allowbreak lower}) is checked independently in \texttt{anc/WeightedRing.lean}. The identification of the smooth core infimum with the antisymmetric $H^1_0$ Dirichlet form domain, the bottom of the Friedrichs Hamiltonian, the mixed-state infimum, and the existence of a ground-state minimizer for fixed $N,L$ are proved analytically in Sect.~\ref{sec:model} rather than formalized in Lean.

\paragraph{Traceability table for Appendix~\ref{app:thermo-limit} (thermodynamic limit and sea reduction).}
Proposition~\ref{prop:thermo-limit} and Lemmas~\ref{lem:bg-change}--\ref{lem:sea-physical} are proved in Appendix~\ref{app:thermo-limit}. The table below maps each step to the corresponding theorem names in \texttt{best\_run/submission/Solution.lean} and records the explicit conservative constants used there in place of the generic constants $C$ of Appendix~\ref{app:thermo-limit}.
\begin{center}
\small
\begin{tabular}{@{}l>{\raggedright\arraybackslash}p{0.62\textwidth}@{}}
\toprule
Manuscript result & \texttt{Solution.lean} theorem(s) \\
\midrule
Proposition~\ref{prop:thermo-limit} (canonical $S_z=0$) & \texttt{domainInfimum\_upper}, \texttt{complete\_from\_balls}, \texttt{central\_cube\_fits}, \texttt{domainInfimum\_cube\_limit}, \texttt{finite\_thermodynamic\_limit} \\
 \quad multi-scale packing & \texttt{finite\_packing\_scales}, \texttt{covering\_with\_allowed\_balls} \\
 \quad neutral ball joining & \texttt{join\_neutral\_ball}, \texttt{prepared\_ball\_join} \\
 \quad cell contraction & \texttt{prepare\_cell} \\
 \quad filler packets & \texttt{bounded\_packet\_smearing}, \texttt{filler\_centers}, \texttt{assembled\_packets}, \texttt{add\_filler} \\
 \quad compression \& outer & \texttt{centered\_compression\_field}, \texttt{packedIons\_field}, \texttt{contract\_outer\_state}, \texttt{packing\_variational} \\
Lemma~\ref{lem:bg-change} & \texttt{electrostatic\_stability}, \texttt{point\_background\_change}, \texttt{state\_background\_change} \\
Lemma~\ref{lem:fourier-projection} & \texttt{finite\_window\_polynomial}, \texttt{finite\_window\_projection}, \texttt{finite\_window\_core}, \texttt{finite\_window\_short\_box}, \texttt{finite\_window\_box}, \texttt{physical\_from\_finite\_windows} \\
Lemma~\ref{lem:sea-limits} & \texttt{filled\_card\_limit}, \texttt{filled\_kinetic\_limit}, \texttt{sampled\_exchange\_tendsto}, \texttt{seaAt\_limit} \\
Lemma~\ref{lem:sea-physical} & \texttt{bulkSea\_at\_density}, \texttt{exchange\_integral\_bound}, \texttt{softExchange\_diagonal\_error}, \texttt{sea\_physical\_bound} \\
\bottomrule
\end{tabular}
\end{center}
In the canonical $S_z=0$ proof of \texttt{Solution.lean}, the conservative constants corresponding to the generic constants $C$ of Proposition~\ref{prop:thermo-limit} are as follows. Single-scale packing uses $4r$-balls in place of $2r$-balls, giving decay $63/64$ with boundary loss $10\eta$. Cell contraction carries factor $8(1-s)$, smearing uses \texttt{packetError} $=2(\frac{8\sqrt\pi}{3}+\pi)\rho h^2$ in place of $4\pi\rho h^2$, and the filler pair cost is $F(h,\rho)=\texttt{fillerCost}\ \rho\ h$ evaluated at $h=t^4$. For compression, \texttt{layerConstant} $\approx1165.19$ replaces the continuity-equation constant $96\pi\approx301.59$.

\paragraph{Traceability table for Sect.~\ref{sec:lower} and Appendix~\ref{app:lower} (lower bound).}
The table below maps each lower-bound result in Sect.~\ref{sec:lower} and Appendix~\ref{app:lower} to the corresponding theorem names in \texttt{best\_run/submission/Solution.lean}.
\begin{center}
\small
\begin{tabular}{@{}l>{\raggedright\arraybackslash}p{0.62\textwidth}@{}}
\toprule
Manuscript result & \texttt{Solution.lean} theorem(s) \\
\midrule
Sect.~\ref{sec:window} (basis $\widetilde P$) & \texttt{enlargedWindow}, \texttt{enlarged\_contains}, \texttt{enlarged\_shifts}, \texttt{anchor\_lower}, \texttt{finite\_window\_lower} \\
Lemma~\ref{lem:riccati} & \texttt{discrete\_ring\_trace}, \texttt{squeezeMatrix\_spec}, \texttt{squeezeTrace}, \texttt{dressedMode\_quadratic}, \texttt{squeezeKernel\_entry\_bound}, \texttt{moverShift\_entry\_bound} \\
Lemma~\ref{lem:penalized-screen} & \texttt{paired\_screening\_identity}, \texttt{binned\_relations}, \texttt{binned\_screening\_identity}, \texttt{binBlocking\_cost}, \texttt{response\_current\_energy}, \texttt{penalized\_pair}, \texttt{penalized\_sum} \\
Lemma~\ref{lem:bin-annihilation} & \texttt{pairCharge\_all}, \texttt{maskedPair\_cost}, \texttt{bin\_annihilation\_cost}, \texttt{weightMass\_bound}, \texttt{staticCost\_bound} \\
Lemma~\ref{lem:joint-two-gap} & \texttt{triple\_anticommutator}, \texttt{cubic\_work}, \texttt{cubic\_antinorm}, \texttt{mixedAnti\_cubic}, \texttt{cubic\_current\_derivative}, \texttt{mixed\_anti\_row\_bound}, \texttt{joint\_two\_gap\_bound}, \texttt{joint\_physical\_bound} \\
Lemma~\ref{lem:odd-shift} & \texttt{shiftMatrix\_mass}, \texttt{shiftMatrix\_scalar\_estimate}, \texttt{odd\_remainder\_bound}, \texttt{full\_shift\_commute}, \texttt{local\_commutator\_cost}, \texttt{legLift\_bound}, \texttt{commutator\_bound}, \texttt{line\_mass\_cost}, \texttt{leg\_norm\_cost}, \texttt{masked\_leg\_cost}, \texttt{paired\_lift\_cost}, \texttt{odd\_cost}, \texttt{jointError\_density\_bound}, \texttt{priced\_lower} \\
Lemma~\ref{lem:four-bands} & \texttt{density\_opposite\_bound}, \texttt{low\_interaction\_lower}, \texttt{two\_species\_lower}, \texttt{full\_high\_lower}, \texttt{two\_species\_order}, \texttt{bandConvolution\_monotone}, \texttt{band\_exchange\_threshold}, \texttt{fejer\_exchange\_difference}, \texttt{split\_quartic\_pointwise}, \texttt{pair\_far\_absorb}, \texttt{mixedQuartic\_lower}, \texttt{split\_triple\_estimate}, \texttt{regular\_quartic\_bound}, \texttt{regular\_shell\_lower}, \texttt{soft\_interaction\_bound}, \texttt{residual\_work}, \texttt{band\_interaction} \\
Proposition~\ref{prop:hamiltonian-lower} & \texttt{physical\_kinetic\_reserve}, \texttt{split\_periodic\_bound}, \texttt{hamiltonian\_lower} \\
Lemma~\ref{lem:imix} & \texttt{windowPairMass}, \texttt{gap\_fiber\_control}, \texttt{gap\_fiber\_tail}, \texttt{bareCrossedIntegrand\_integrable}, \texttt{smallTransfer\_integral}, \texttt{crossing\_quadrature}, \texttt{crossing\_integral} \\
Lemma~\ref{lem:soft-trace-dilation} & \texttt{good\_pair\_gap}, \texttt{bad\_pair\_gap}, \texttt{modeResolvent\_perturb}, \texttt{goodPolarization\_compare}, \texttt{ringLoss\_dilate}, \texttt{grazingCut}, \texttt{physical\_bin\_trace\_lower}, \texttt{physical\_bad\_count}, \texttt{BinSetup.softFactor}, \texttt{BinSetup.traceFactor} \\
Proposition~\ref{prop:quadrature} & \texttt{boxBandMass\_limit}, \texttt{imageRemainder\_limit}, \texttt{meshRingLoss\_limit}, \texttt{anchorAt\_limit}, \texttt{physical\_bulk\_lower}, \texttt{correlation\_bulk\_lower} \\
Lemma~\ref{lem:ring-matching} & \texttt{matched\_hard\_error}, \texttt{physical\_ring\_normalization}, \texttt{gaussian\_grazing\_upper}, \texttt{low\_direct\_window}, \texttt{high\_direct\_window}, \texttt{screened\_ring\_upper}, \texttt{matchingCost}, \texttt{weighted\_rows\_lower} \\
Proposition~\ref{prop:lower-admissibility} & \texttt{LowerChoice}, \texttt{BinSetup.ratio}, \texttt{crossRadius}, \texttt{width}, \texttt{choice}, \texttt{template}, \texttt{admits\_grids}, \texttt{BinSetup.softFactor}, \texttt{BinSetup.traceFactor}, \texttt{bulk\_error\_rate}, \texttt{matching\_rate}, \texttt{scalar\_limit}, \texttt{exchange\_limit\_at\_density}, \texttt{correlation\_lower\_on\_grids}, \texttt{physical\_correlation\_lower} \\
\bottomrule
\end{tabular}
\end{center}
In \texttt{Solution.lean}, the conservative numerical constants corresponding to the generic constants $C$ of Sects.~\ref{sec:close-window}--\ref{sec:channel} and Appendix~\ref{app:lower} are as follows. The thin-shell count uses $h^3\#\{E_i\le u\}\le 40000u$, yielding $80000Q$ on $\mathcal S_{\rm surf}$, $200000Q$ on $\mathcal S_{\rm out}$, $C_{\rm stat}=80000cQ/[m^2(1-\delta)s_0]$, and $40000q_*v$ in the kinetic reserve. The ball count uses $h^3|\mathcal B_R|\le 2(4R)^3$, yielding $M_r=(4Q)^3 c/(2m^2)$ and $2[4(1+R+Q)]^3$ on $\mathcal B_{R+Q}$. The class-shift factors are $\mathcal C(t,D)=(4L_{\rm bin})^8 t\mu D$ and $\mathcal V(t)=80000Qt(4Q)^6(4L_{\rm bin})p_*^2$, with $p_*=5c/[m^2(1-\delta)s_0]$ and $\mu=104000c^2/[m((1-\delta)s_0)^2]$. Crossed contraction uses $W^2=40000\pi h^3\sum_q|w(q)|^2$ and $V^2\le 4096W^2 K/g_h$ (shell count $20000h^{-3}s_j\max(1,\sqrt{s_j})$). Direct response uses $C_{\rm resp}=200000+20000\pi$ and $\mathcal P_g^{\rm expl}(U,V,W_0)=9000\pi U+256(60000000\pi)(32768U+2N_g^2V)+(256\cdot 20000N_g+20000)W_0$ (from $3000\pi\cdot 20000=60000000\pi$ in the coarse-box bound), giving $C_{\rm lin}=8\mathcal P_g^{\rm expl}(c/m^2,c/m,16c)$ and $C_{\rm src}=1152[D(c,Q)+X(c,Q)]$ with $D(a,m)=C_{\rm resp}\mathcal P_g^{\rm expl}((a/m^2)^2,(a/m^2)(a/m),(16a)^2)$ and $X(a,m)=4096\pi\cdot 40000\cdot 4160 a^2/(m g_h)$. Finally, the high-band factor is $384 w_{\rm hi}(0)$ (from $6\cdot 64$), the regular-band shell capacity is $\texttt{shellCap}(R)=(4(2+R))^3$, and the slice window constant is $C_0=\texttt{windowPairMass}(3)=12$.

\paragraph{Traceability table for Sect.~\ref{sec:upper}, Appendix~\ref{app:upper}, Sect.~\ref{sec:constants}, and Appendix~\ref{sec:ring-constant-proof} (upper bound and constants).}
The table below maps each upper-bound and constant-identification result to the corresponding theorem names in \texttt{best\_run/submission/Solution.lean}.
\begin{center}
\small
\begin{tabular}{@{}l>{\raggedright\arraybackslash}p{0.62\textwidth}@{}}
\toprule
Manuscript result & \texttt{Solution.lean} theorem(s) \\
\midrule
Lemma~\ref{lem:pauli-comm} & \texttt{matching\_both}, \texttt{unit\_contract}, \texttt{ladder\_comm} \\
Lemma~\ref{lem:lift-probe} & \texttt{row\_le}, \texttt{lift\_norm\_bound}, \texttt{lowering\_bound}, \texttt{lift\_norm\_lower}, \texttt{probe\_bound}, \texttt{occupation\_probe\_bound}, \texttt{liftAccuracy\_of\_comm}, \texttt{probeAccuracy\_of\_comm} \\
Lemma~\ref{lem:boson-tails} & \texttt{meanBudget}, \texttt{total\_mean\_bound}, \texttt{kinetic\_budget}, \texttt{charge\_budgets}, \texttt{geometric\_tail\_uniform}, \texttt{covarianceLoss\_bound}, \texttt{cut\_tail\_cost} \\
Lemma~\ref{lem:soft-energy} & \texttt{ideal\_energy}, \texttt{kinetic\_upper}, \texttt{kinetic\_cost}, \texttt{rawSizeBand}, \texttt{field\_soft\_total}, \texttt{local\_normal\_soft}, \texttt{soft\_form\_upper} \\
Lemma~\ref{lem:hard-dressing} & \texttt{quartic\_commutator}, \texttt{vacuumPair\_real}, \texttt{vacuumPair\_net}, \texttt{quartet\_destroy\_norm}, \texttt{quartet\_create\_norm}, \texttt{quartet\_below\_norm}, \texttt{flat\_defect\_form}, \texttt{DirectBand.fields}, \texttt{DirectBand.divided\_fields}, \texttt{quartet\_pair\_operator}, \texttt{quartet\_pair\_sector}, \texttt{band\_probe}, \texttt{quartet\_cost}, \texttt{reduced\_defect}, \texttt{dressed\_energy\_identity}, \texttt{dressed\_energy\_upper}, \texttt{fieldRemainder}, \texttt{dressing\_remainder\_bound} \\
Lemma~\ref{lem:trial-quotient} & \texttt{control\_norm}, \texttt{local\_normal\_below}, \texttt{divide\_energy}, \texttt{energyResidual}, \texttt{trial\_energy}, \texttt{physical\_trial} \\
Lemma~\ref{lem:dft-folded} & \texttt{plus\_norm}, \texttt{minus\_norm}, \texttt{scatter\_trial\_upper}, \texttt{fractionalKernel\_one\_norm}, \texttt{fractionalKernel\_tail}, \texttt{productKernel\_one\_norm}, \texttt{productKernel\_tail}, \texttt{product\_scatter}, \texttt{product\_normal}, \texttt{product\_destruction}, \texttt{product\_mover}, \texttt{product\_deviation}, \texttt{uniform\_deviation}, \texttt{product\_thermodynamic}, \texttt{envelopeScale}, \texttt{folded\_bound}, \texttt{folded\_close}, \texttt{coherent\_cost}, \texttt{grid\_trial\_bound} \\
Lemma~\ref{lem:boundary-warp} & \texttt{edgeProfile\_nonneg}, \texttt{edgeProfile\_le\_one}, \texttt{line\_gradient\_precise}, \texttt{partial\_gram\_off}, \texttt{kinetic\_sector}, \texttt{diffDensity\_bound}, \texttt{diffDensity\_mass}, \texttt{deviation\_potential}, \texttt{neutral\_edge\_bound} \\
Proposition~\ref{prop:periodic-to-coulomb} & \texttt{pair\_packet}, \texttt{dephase\_moment}, \texttt{coulomb\_multiplier\_spectrum}, \texttt{chargeWeight\_coordinate\_bound}, \texttt{dephased\_variation}, \texttt{line\_variance\_bound}, \texttt{cube\_variance\_bound}, \texttt{spectral\_bessel}, \texttt{scaled\_charge\_majorant}, \texttt{multiplier\_sum\_bound}, \texttt{multiplier\_sum\_tendsto}, \texttt{multiplier\_trial\_bound}, \texttt{variational\_bulk}, \texttt{exchangeIntegral\_limit}, \texttt{seaFunctional\_bound}, \texttt{state\_variation\_radius}, \texttt{variational\_correlation\_window} \\
\bottomrule
\end{tabular}
\end{center}
\begin{center}
\small
\begin{tabular}{@{}l>{\raggedright\arraybackslash}p{0.62\textwidth}@{}}
\toprule
Manuscript result & \texttt{Solution.lean} theorem(s) \\
\midrule
Lemma~\ref{lem:shift-quadrature} & \texttt{cellGood}, \texttt{discarded\_edges}, \texttt{trim}, \texttt{averaged\_boundary}, \texttt{soft\_row\_comparison}, \texttt{hard\_row\_comparison}, \texttt{bulkLoss}, \texttt{slopeLoss}, \texttt{lost\_affine}, \texttt{row\_loss}, \texttt{soft\_mid}, \texttt{hard\_mid}, \texttt{point\_cost}, \texttt{integrated\_gain}, \texttt{physical\_at\_shift}, \texttt{physical\_comparison} \\
Lemma~\ref{lem:exchange-envelope} & \texttt{envelope\_bounds}, \texttt{envelope\_integral\_limit}, \texttt{cross\_sum\_bound}, \texttt{cross\_cell\_upper}, \texttt{cross\_physical}, \texttt{physical\_exchange\_limit} \\
Proposition~\ref{prop:upper-admissibility} & \texttt{mean\_rate}, \texttt{Jellium.UpperScaling.Design.charge\_rate}, \texttt{diagonal\_rate}, \texttt{tilted\_mean}, \texttt{normal\_pauli\_rate}, \texttt{anomaly\_pauli\_rate}, \texttt{sparse\_rate}, \texttt{bulk\_loss\_rate}, \texttt{slope\_loss\_rate}, \texttt{continuum\_error\_rate}, \texttt{continuum\_cost\_rate}, \texttt{rho\_rate}, \texttt{kinetic\_error\_rate}, \texttt{kinetic\_size\_rate}, \texttt{normal\_surface\_rate}, \texttt{soft\_surface\_rate}, \texttt{soft\_penalty\_rate}, \texttt{raw\_penalty\_rate}, \texttt{linear\_factor\_rate}, \texttt{move\_rate}, \texttt{trial\_cost\_zero}, \texttt{admissible\_trial}, \texttt{correlation\_upper\_on\_designs}, \texttt{physical\_correlation\_upper} \\
Sect.~\ref{sec:crossed-identification}, App.~\ref{sec:ring-constant-proof}, Theorem~\ref{thm:main} & \texttt{regulatedCross\_limit}, \texttt{continuumExchange\_value}, \texttt{direct\_ring\_constant}, \texttt{continuumRing\_high\_density}, \texttt{correlation\_constant\_limit}, \texttt{physical\_jellium\_gmb} \\
\bottomrule
\end{tabular}
\end{center}
In \texttt{Solution.lean}, the conservative numerical constants corresponding to the generic constants $C$ of Appendix~\ref{app:upper} are as follows. The 1D DFT kernel uses decay $4/(1+|k|)$, $\ell^1$ bound $8(1+\log(M+1))$, and tail $32/W$. The hard-band prices are \texttt{annulusPrice} $=65536\pi c R+320000\pi c/Q$, \texttt{flatPrice} $\le 24\cdot\texttt{annulusPrice}$, \texttt{tensorPrice} $=\sqrt{144(320000\pi c)^2(16384R)/d^3}$, \texttt{dividedPrice} $=\sqrt{144(320000\pi c/\kappa)^2(32768/Q)(1+\log_2(R/Q))/d^3}$, and \texttt{chargePrice} $=320000\pi c s(1+\log_2(R/Q))$. The surface price is $S(u)=65536\pi u(1+80000u/d^3)$. Quadrature bulk and slope losses are \texttt{bulkLoss} $=1536\,s_{\rm trim}+L_{\rm sparse}$ and \texttt{slopeLoss} $=16\pi\kappa^2+2304(24W_c/M_c+(w_F^2p_F-1)+(w_Fp_F-1))$, with \texttt{bulkPrice} $=200000\pi^3 c^2(1+R)$, \texttt{innerFee} $=9216\pi c(2a)$, and \texttt{ultravioletFee} $=256\pi^4 c^2$. The upper exchange majorant is $16(1+2\eta+2\beta_{\rm env})\le 16\cdot(1+2+40)=688$ for $\eta\le1$ and $P_{\rm prof}\le1$ (where $\beta_{\rm env}=5(1+P_{\rm prof})^2\le20$).

\paragraph{Verification replay and integrity.}
The replay script compiles and kernel-checks all five modules---\texttt{Jellium}, \texttt{JelliumGMB}, \texttt{Solution}, \texttt{Axioms}, and \texttt{WeightedRing}---under Lean~4.35.0 and mathlib at the commits
\begin{quote}\small
Lean~4.35.0: \texttt{eb6cafb7290e8bd5f2937522d8d804f58f02bafc}\\
mathlib: \texttt{56a005855ea17e0b0958f73ec801ae140b0a1679}
\end{quote}
Precompiled mathlib~\texttt{56a0058} artifacts can be fetched from the official mathlib cache; the five project modules are then compiled from source (\texttt{Solution.lean} takes about 4~min on a laptop) with no compiler errors, followed by kernel verification via \texttt{leanchecker}. The axiom audit prints only the three standard Lean axioms (\texttt{propext}, \texttt{Classical.choice}, and \texttt{Quot.sound}) for \texttt{physical\_jellium\_gmb}, \texttt{Jellium.\allowbreak physical\_\allowbreak correlation\_\allowbreak lower}, \texttt{Jellium.\allowbreak physical\_\allowbreak correlation\_\allowbreak upper}, and \texttt{Jellium.\allowbreak BandPartition.\allowbreak separate\_\allowbreak physical\_\allowbreak lower}. Running \texttt{sh anc/replay.sh} against the Hugging Face dataset files and an initialized mathlib~\texttt{56a0058} checkout reproduces the entire verification.

\section*{Use of AI tools}
The Lean~4 proof was produced autonomously by an AI agent, GPT-6.2 Astra running in the Codex CLI, with no human input during the runs. It was obtained in two consecutive runs on OpenPhysics-Bench frontier tasks~\cite{opb} (which allow a 24-hour budget per run, separate from the 6-hour main benchmark reported in~\cite{opb}). The first run (task \texttt{frontier-electron-gas-log}, statement frozen on 2026-11-06) proved the leading logarithm in about 7.7~h. The second run (task \texttt{frontier-electron-gas-gmb}, statement frozen on 2026-11-24) started from the kernel-checked proof of the first run and proved the expansion through the constant term in about 9.4~h. The formal statements were written and frozen before the runs, and the agent could not modify them. The authors replayed the complete proof with the Lean kernel (Appendix~\ref{app:verification}).

The human-readable proofs in this paper were extracted from the formal proof and written with the assistance of the AI models GPT-6.1 Sol, Gemini 4 Neon, Gemini Helium and Claude Opus 5.5. Throughout the writing, the authors reviewed the drafts as they developed, discussed the arguments with the models, and directed the revisions. The authors take full responsibility for the content.

\end{document}